\pdfoutput=1
\documentclass[a4paper,final]{techreport}

\reportlogo[1.0cm]{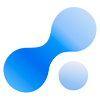}
\reportlogo[0.62cm]{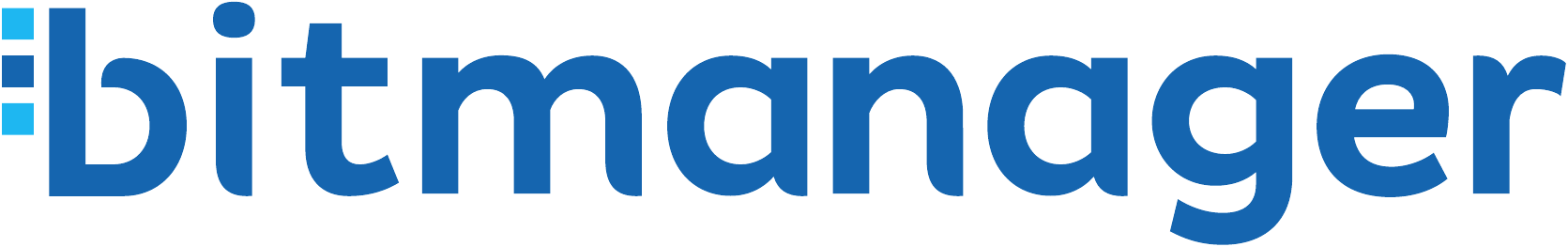}
\reportheadermark{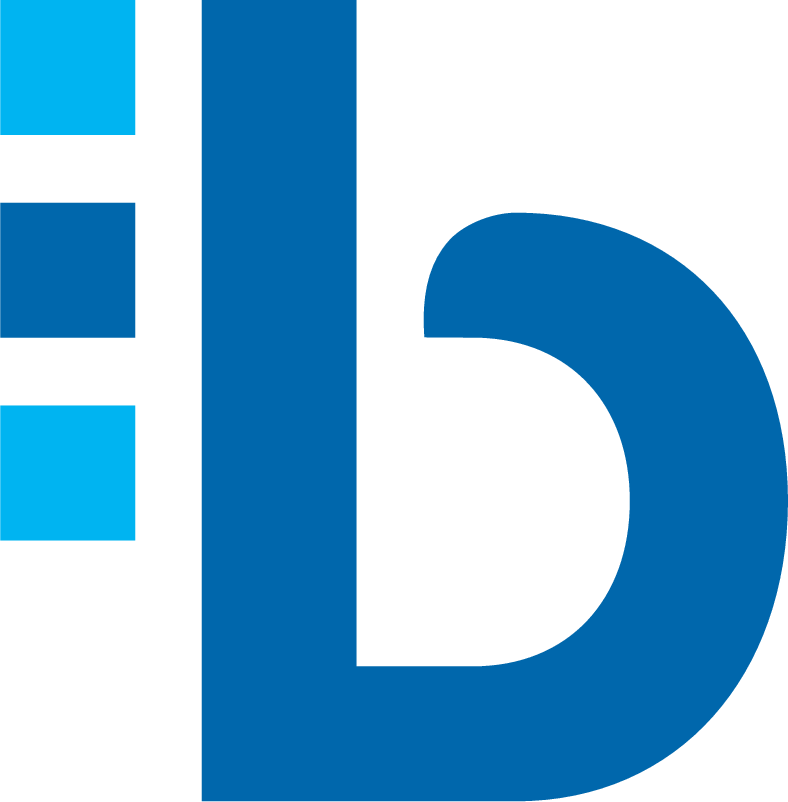}

\reportlabel{Technical Report}
\reportdate{December 2026}
\title{AASIST4: A Large-Scale Study of Speech Deepfake Detection across Foundation Models, Data and Benchmarks}
\subtitle{80+ trained models, 76~systems in an open arena, 15 test benchmarks, 26{,}000 training hours and 3~new datasets}
\shorttitle{AASIST4 Technical Report}

\author[1,2]{Kirill Borodin}
\author[1]{Maxim Maslov}
\author[1,2]{Vasilii Kudryavtsev}
\author[1]{German Berezin}
\author[1]{Ksenia Lysikova}
\author[1,2]{Nikita Vasiliev}
\author[1]{Ivan Viakhirev}
\author[1,2]{Grach Mkrtchian}
\affiliation{1}{lab260, Yerevan, Armenia}
\affiliation{2}{BitmanagerAI, Dubai, UAE}
\correspondence{kborodin.research@gmail.com}

\reportlink{\faGithub}{Code}{https://github.com/lab260ai/AASIST4}
\reportlink{\hficon}{Model}{https://huggingface.co/lab260/AASIST4}
\reportlink{\hficon}{Collection}{https://huggingface.co/collections/bitmanagerai-speech-lab/aasist4}
\reportlink{\faGlobe}{Project page}{https://bitmanagerai-speech-lab.github.io/aasist4_release/}

\abstract{%
Speech deepfake detectors that look solved on their own benchmark break down on audio from new generators, languages
and channels, which is exactly where they are needed. We present \textbf{AASIST4}, a speech deepfake detector that
generalises: a W2V-BERT~2.0 front-end with a scaled, deeper AASIST graph back-end, trained on 26{,}000 hours from 42
corpora in more than 40 languages. We evaluate it on 15 public test benchmarks, plus five new Arabic, Russian
and dysarthric ones. On the 15, AASIST4 reaches a pooled EER of 4.05\%, four times
lower than the best released detector scored on all of them (16.3\%), and it is the best system on 16 of
the 20 test sets. It stays
below 1\% EER on ten benchmarks, and even under strong noise and time stretching it is more accurate than any released
system on clean audio. A study of more than 80 trained models explains why: the front-end matters most; training data, not
architecture, accounts for the gap to released systems; augmentation is essential (without it, pooled EER rises by
59\%); and KAN layers do not help at scale. Transfer experiments and failure analysis locate what remains hard: unseen
generator families, adversarial filtering, unit selection and commercial voices. To make progress measurable, we
introduce the Speech Anti-Spoofing Arena, an open leaderboard of 76 systems on 34 datasets, and three new benchmarks:
LRLspoof (66 languages), EchoOfDysarthria (dysarthric speech) and RuASD (Russian under realistic channels). We release
the model, code, data and the Arena.
}

\begin{document}
\makereporttitle

\clearpage
\tableofcontents
\clearpage

\section{Introduction}
\label{sec:intro}

\begin{figure}[t]
  \centering
  \includegraphics[width=0.8\linewidth]{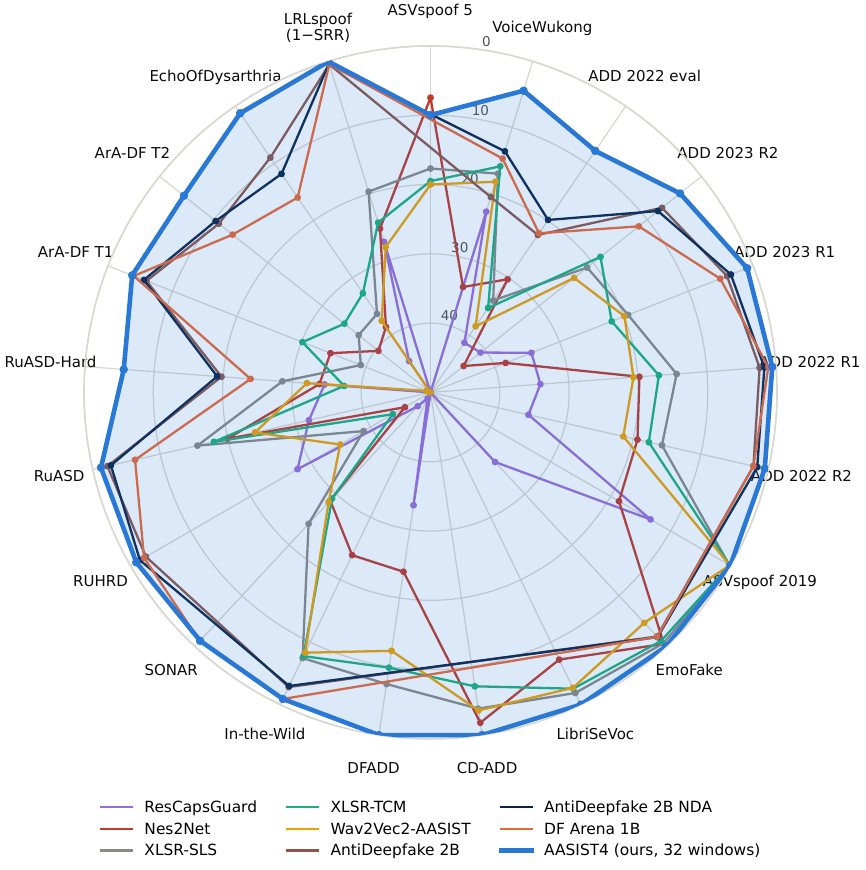}
  \caption[AASIST4 against strong released systems]{AASIST4 (32 test-time windows) against strong released systems on
    the fifteen test sets, the five additional benchmarks and LRLspoof (1$-$SRR). Released systems: the five with the
    lowest pooled test EER among those scored both on all fifteen test sets and on the Arena, and AntiDeepfake 2B, AntiDeepfake 2B NDA and DF Arena 1B,
    whose lines skip the test sets they were trained on (no marker). The radial axis is the error, from 50\% (chance, centre) to 0\%
    (outer ring); a larger polygon is better. Values above 50\% are drawn at the centre.}
  \label{fig:results-radar}
\end{figure}

Voice cloning has become cheap, fast and widely available: a few seconds of reference audio are enough for open-source
and commercial systems to produce convincing speech in a chosen voice. Speech deepfake detectors look ready for this
threat on paper. On ASVspoof~2019 LA, the benchmark most detectors are trained on, the median system in the Speech
Anti-Spoofing Arena reaches an EER of about 1\%. On other data the same detectors fail: in our evaluation the released
systems reach 10--44\% pooled EER on nine public test sets that none of them was trained on (\cref{fig:teaser}), and in the Arena models trained
only on ASVspoof~2019 average 18--25\% on the remaining datasets (\cref{sec:arena}). A low EER on one benchmark says
little about how a detector will behave on new generators, languages and channels.

Two things are missing to close this gap. The first is \emph{evidence about what actually matters}. New detectors usually
change the front-end, the back-end, the training data and the augmentations at once, and are trained on a single corpus,
so it is unclear which choice drives generalisation. The second is \emph{comparable evaluation}. Results are reported on
different splits with different scoring code, and many checkpoints are not released, so numbers from different papers
cannot be compared.

This report addresses both. We build \textbf{AASIST4}, a detector with a W2V-BERT~2.0 front-end and a scaled, deeper
AASIST graph back-end, trained on a 26{,}000-hour mixture of 42 corpora in more than 40 languages. Around it we run a
study of more than 80 trained models that changes one factor at a time --- learning rate, back-end, encoder, graph, front-end,
layer aggregation, amount of data and augmentation --- and a cross-architecture study that holds out whole families of
generators. To evaluate detectors on common ground we build the Speech Anti-Spoofing Arena, an open leaderboard that
runs every system on every dataset, and we release three benchmarks for the axes that existing test sets miss: language
coverage, atypical speech and Russian under realistic channels.

The results point in one direction: \emph{generalisation needs every part of the pipeline to be right: the front-end,
the training data, the augmentations and, not least, the back-end}. With the same front-end, data and recipe, replacing
the AASIST graph back-end with a generic one of the same size, such as ECAPA-TDNN, raises the pooled test EER by 60\%
(from 7.07 to 11.29\%), as much as removing augmentation (59\%). AASIST4 reaches a pooled EER of 4.05\% on
fifteen public test benchmarks, four times lower than the best released detector evaluated on all of them, and is the best
system on 16 of 20 test sets, including new benchmarks for Arabic, Russian and dysarthric speech (\cref{sec:results}).

\subsection{Task formulation}
\label{sec:task}
We address utterance-level detection: given a recording, decide whether it is bona fide speech or was produced by a
speech generator --- text-to-speech, voice conversion, vocoder re-synthesis or a neural codec. A detector outputs a single
score per utterance, with higher scores for bona fide speech; it does not output a decision, which requires a threshold
chosen for the application (\cref{sec:results-threshold}). We evaluate with the equal error rate (EER), on each test set
and on all test trials pooled together (\cref{sec:study-protocol}). The setting is generalisation: test sets contain
generators, languages, speakers and channels that are absent from training.

\begin{keyfindings}[Contributions]
\begin{itemize}
  \item \textbf{Model.} AASIST4, a new state-of-the-art detector: 4.05\% pooled EER on fifteen public test benchmarks,
    four times lower than the best released detector evaluated on all of them, and best on 16 of 20 test sets
    (\cref{sec:model,sec:results}).
  \item \textbf{What matters.} The front-end matters most; training data, not architecture, explains the gap to
    released detectors; coverage of generator families matters more than volume; augmentation is essential; KAN layers
    do not help at scale (\cref{sec:study}).
  \item \textbf{Where detectors fail.} Adversarial filtering, unit-selection synthesis and commercial generators remain
    hard, and a single threshold does not keep the balance between errors across domains (\cref{sec:results}).
  \item \textbf{Datasets.} LRLspoof (66 languages), EchoOfDysarthria (dysarthric speech) and RuASD (Russian under realistic
    channels) (\cref{sec:released-data}).
  \item \textbf{Evaluation.} The Speech Anti-Spoofing Arena: 34 datasets, 76 systems,
    2{,}369 verified results (\cref{sec:arena}).
  \item \textbf{Release.} Model, code, datasets and the Arena (\cref{sec:release}).
\end{itemize}
\end{keyfindings}

\paragraph{Outline} \Cref{sec:data} describes the training and evaluation data and \cref{sec:model} the AASIST4
architecture and training recipe. \Cref{sec:study} presents the controlled study, \cref{sec:results} the results of
AASIST4, \cref{sec:released-data} the released benchmarks and \cref{sec:arena} the Arena.
\section{Data Used in This Study}
\label{sec:data}

\subsection{Overview}
\label{sec:data-overview}
AASIST4 is built to generalise, so its training data is chosen for diversity of generators,
languages and recording conditions rather than for size on any single benchmark. The training
mixture combines 42
sources with 20{,}848\,h of spoofed and
5{,}374\,h of bona fide speech in more than
40 languages
(\cref{tab:data-overview}). Most of the spoofed speech comes from four large synthetic corpora;
the rest covers what they lack: challenge data, diffusion and flow TTS, vocoders and codecs,
emotional speech, non-English corpora, commercial voice cloning and a proprietary in-house
multilingual set. Nine development sets are used only to select
checkpoints, and 15 test sets measure the results, with five more benchmarks reported separately
(\cref{sec:data-eval}). The full per-source list is in \cref{app:data}.

\begin{table}[!htbp]
  \centering
  \caption{Training data of AASIST4 by group. Hours from the per-source table in \cref{app:data};
    languages from per-utterance metadata.}
  \label{tab:data-overview}
  \footnotesize
  \begin{tabular}{@{}l c r r l@{}}
    \toprule
    \textbf{Group} & \textbf{Sources} & \textbf{Spoofed (h)} & \textbf{Bona fide (h)} & \textbf{Languages} \\
    \midrule
    Large synthetic corpora & 4 & 14{,}882 & 482 & 8 languages \\
    Challenge training splits & 5 & 799 & 133 & en, zh \\
    Diffusion and flow TTS & 3 & 662 & 42 & en \\
    Vocoder and codec & 3 & 1{,}300 & 238 & en, ja \\
    Emotional and expressive & 3 & 72 & 8 & en, ru \\
    Non-English and multilingual & 9 & 1{,}503 & 572 & 41 languages \\
    Commercial and in-house & 3 & 482 & 180 & ar, en, zh \\
    Bona fide only & 2 & 0 & 3{,}346 & 7 languages \\
    Other & 10 & 1{,}149 & 374 & 6 languages \\
    \midrule
    \textbf{Total training} & \textbf{42} & \textbf{20{,}848} & \textbf{5{,}374} & 41 languages \\
    \bottomrule

  \end{tabular}
\end{table}

\subsection{Training mixture}
\label{sec:data-train}
\Cref{tab:data-overview} groups the training sources by what they add to the mixture.

\paragraph{Large synthetic corpora} Four corpora provide 71\%
of the spoofed speech: SpeechFake~\citep{speechfake}, ShiftySpeech~\citep{shiftyspeech},
SpMis~\citep{spmis} and SpoofCeleb~\citep{spoofceleb}. They contribute scale and many recent
generators; SpeechFake also adds several languages, and SpoofCeleb real-world source speakers.

\paragraph{Challenge training splits} The training splits of ASVspoof~2019 and
ASVspoof~5~\citep{asvspoof2019,asvspoof5}, ADD~2022~\citep{add22}, including its adaptation sets, and
the LibriTTS part of CD-ADD~\citep{cd_add} keep the model anchored to the standard benchmarks and add
Chinese data. ADD~2023 track~1.2 shares its training data with ADD~2022 and is counted once.

\paragraph{Newer generation methods} Diffusion and flow-matching TTS come from
DiffSSD~\citep{DiffSSD}, DFADD~\citep{dfaad} and DDSD~\citep{ddsd}; neural vocoders and codecs from
WaveFake~\citep{WaveFake}, LibriSeVoc~\citep{librisevoc} and CodecFake~\citep{codecfake}.
Emotional and expressive speech, the hardest condition on the Arena (\cref{sec:arena-benchmarks}),
comes from EmoFake~\citep{emofake}, EmoSpoof~\citep{emospoof} and ToneSpeak~\citep{tonespeak}.

\paragraph{Languages} Non-English data covers Chinese (CFAD~\citep{cfad}), Russian (PyAra~\citep{pyara}),
Arabic~\citep{ArabicAudioDeepfakes}, Spanish (LatinaVoice~\citep{LatinVoice}), Japanese
(J-SPAW~\citep{j_spaw}), Maltese (MASRI~\citep{masri}) and Icelandic (Samromur~\citep{samromur}),
while XMAD~\citep{xmad} and MLAAD~\citep{mlaad} add many languages at once; together the mixture
spans more than 40 languages.

\paragraph{Other sources} The remaining ten add further generators and recording conditions:
DeepFakeEval~\citep{DeepFakeEval}, FMFCC~\citep{fmfcc}, TimitTTS~\citep{timittts},
Fake or Real~\citep{fakeorreal}, VoxCelebSpoof~\citep{voxcelebspoof}, Speech2LaTeX~\citep{speech2latex},
DECRO~\citep{decro}, ODSS~\citep{odss}, CVoiceFake~\citep{cvoicefake} and DeepVoice~\citep{DeepVoice}.
Commercial TTS and our in-house data are described in \cref{sec:data-inhouse}, and real-speech-only
corpora in \cref{sec:data-bonafide}.

\subsection{Commercial and in-house data}
\label{sec:data-inhouse}
Research corpora are built mostly with open-source generators, while many real deepfakes are made
with commercial services. We therefore add three sources of this kind.

\paragraph{ElevenLabs} ElevenLabs is among the most widely used commercial voice-cloning services. We
collect 13 community collections of ElevenLabs
speech published on Hugging Face (27\,h;
links in \cref{app:data}). The collections are small and heterogeneous, ranging from
under a minute to about 10\,h,
but together cover many voices, prompts and model versions. The in-house ElevenLabs voice clones used
for testing (RUHRD, \cref{sec:data-eval}) are separate recordings and are not used for training.

\paragraph{Gemini} Gemini Flash~2.0 speech~\citep{geminiflash} is a public collection of
47{,}575 utterances (142\,h) synthesised
by Google's Gemini model, one of the first speech generators built into a large language model.

\paragraph{In-house multilingual dataset} Our proprietary dataset contains
312.6\,h of spoofed and
180.0\,h of bona fide speech in English, Chinese and
Arabic. The spoofed part comes from seven
TTS and voice-conversion systems, including YourTTS~\citep{yourtts}, VITS~\citep{vits},
FastPitch~\citep{fastpitch} and Tortoise~\citep{tortoise}, as well as singing-voice conversion. The
dataset is not released.

\subsection{Bona fide data}
\label{sec:data-bonafide}
Most spoofing corpora contain far less real speech than synthetic speech, and what they contain is
often read speech from a few audiobook or studio corpora. A detector trained on such data can learn
the recording conditions of the bona fide class instead of the artefacts of the spoofed one. We
therefore add two corpora of real speech only.

\paragraph{Real-speech corpora} VoxCeleb2~\citep{voxceleb2} provides
2{,}355\,h of interviews and talks by
about 6{,}000 speakers, recorded in uncontrolled conditions and
uploaded to YouTube. M-AILABS~\citep{mailabs} provides 991\,h of read
audiobook speech in seven European languages. Together they
make up 62\% of the bona fide training data.

\paragraph{Bona fide speech from spoofing corpora} The remaining
2{,}028\,h come from the bona fide parts of
the spoofing corpora, mainly SpeechFake, XMAD, CodecFake, our in-house set, CFAD and Speech2LaTeX.
This part matches the source speakers and channels of the spoofed speech, so the detector cannot
separate the classes by corpus alone.

\subsection{Development and test sets}
\label{sec:data-eval}
\paragraph{Development} Nine development sets
(1{,}010\,h spoofed, 131\,h bona fide) are used only
to select checkpoints and are never reported as results: the development splits of ADD~2022 and
2023~\citep{add22,add23}, ASVspoof~2019 and ASVspoof~5~\citep{asvspoof2019,asvspoof5}, CD-ADD~\citep{cd_add},
EmoFake~\citep{emofake} and LibriSeVoc~\citep{librisevoc}, and the full ASVspoof~2021 DF and LA evaluation
sets~\citep{asvspoof2021}. Using ASVspoof~2021 for model selection means we do not report it as a test set.

\paragraph{Test} Fifteen test sets
(1{,}879\,h spoofed,
1{,}021\,h bona fide) measure the results
(\cref{tab:data-test}): the test parts of ASVspoof~2019 and 5, ADD~2022 (three tracks) and 2023
(two rounds), LibriSeVoc, EmoFake, DFADD~\citep{dfaad} and CD-ADD (TED-LIUM part), together with
In-the-Wild~\citep{in_the_wild}, recordings of public figures collected from the internet;
SONAR~\citep{sonar}, recent TTS and voice-cloning systems; VoiceWukong~\citep{wukong}, commercial and
open-source generators with manipulated audio; and RUHRD, our Russian set.

\paragraph{RUHRD} The Russian Hard Real Deepfakes set pairs 309 ElevenLabs
voice clones made in-house (1.2\,h), separate from all training data, with
61{,}989 utterances (115.5\,h) from
OpenSTT, annotated with Balalaika~\citep{balalaika}. Its bona fide speech is varied and its spoofed speech comes
from a strong commercial service, so it tests whether a detector can find a few good fakes among much real speech.

\paragraph{Additional benchmarks} Five more test sets are reported separately (\cref{sec:results-new}) and do not
enter the pooled test EER. \textbf{RuASD} (\cref{sec:ruasd}) is our Russian benchmark: 228{,}266 spoofed utterances
from 37 TTS and voice-cloning systems and 147{,}097 bona fide ones from eight open Russian corpora.
\textbf{RuASD-Hard} takes 209{,}990 RuASD utterances, half bona
fide and half spoofed, through 35 reverberation, noise
and codec degradations. \textbf{EchoOfDysarthria} (\cref{sec:dysarthric}) pairs real dysarthric speech in
English, Mandarin and Russian with fakes from 18 generators conditioned on the same speakers
(136{,}227
trials). \textbf{ArA-DF-2026}~\citep{aradf2026} is an Arabic speech deepfake challenge with two final test sets:
Track~1 (144{,}210 clips) tests generalisation across Arabic dialects and
Track~2 (127{,}746 clips) held-out acoustic and channel conditions; we use the
post-challenge labels.

\begin{table}[!htbp]
  \centering
  \caption{Test sets. Hours as reported for each source; DFADD measured on the released files.}
  \label{tab:data-test}
  \footnotesize
  \begin{tabular}{@{}l l l r r@{}}
    \toprule
    \textbf{Code} & \textbf{Test set} & \textbf{Lang.} & \textbf{Spoofed (h)} & \textbf{Bona fide (h)} \\
    \midrule
    AS19E & ASVspoof 2019 LA eval~\citep{asvspoof2019} & en & 54.6 & 6.9 \\
    AS24E & ASVspoof 5 eval~\citep{asvspoof5} & en & 1{,}066.4 & 274.4 \\
    AD2EV & ADD 2022 track 1 eval~\citep{add22} & zh & 75.1 & 31.5 \\
    AD2R1 & ADD 2022 track 3.2, round 1~\citep{add22} & zh & 81.0 & 16.1 \\
    AD2R2 & ADD 2022 track 3.2, round 2~\citep{add22} & zh & 100.2 & 16.1 \\
    AD3R1 & ADD 2023 track 1.2, round 1~\citep{add23} & zh & 69.8 & 101.6 \\
    AD3R2 & ADD 2023 track 1.2, round 2~\citep{add23} & zh & 60.0 & 101.7 \\
    LSVTS & LibriSeVoc test~\citep{librisevoc} & en & 41.8 & 7.0 \\
    EMFTS & EmoFake test~\citep{emofake} & en & 11.2 & 2.7 \\
    DFDTS & DFADD test~\citep{dfaad} & en & 3.4 & 0.8 \\
    CDTED & CD-ADD TED-LIUM~\citep{cd_add} & en & 10.1 & 2.6 \\
    ITWLD & In-the-Wild~\citep{in_the_wild} & en & 17.1 & 20.8 \\
    SONAR & SONAR~\citep{sonar} & en & 2.5 & 5.4 \\
    WUKNG & VoiceWukong~\citep{wukong} & en, zh & 284.7 & 317.5 \\
    RUHRD & RUHRD (ours) & ru & 1.2 & 115.5 \\
    \midrule
    \multicolumn{5}{@{}l}{\textit{Additional benchmarks, reported separately (\cref{sec:results-new})}} \\
    RUASD & RuASD (ours) & ru & 691.6 & 234.1 \\
    RUAHD & RuASD-Hard (ours) & ru & 320.3 & 167.2 \\
    EODYS & EchoOfDysarthria (ours) & en, zh, ru & 272.3 & 39.5 \\
    ARDF1 & ArA-DF-2026 Track 1~\citep{aradf2026} & ar & 270.0 & 96.2 \\
    ARDF2 & ArA-DF-2026 Track 2~\citep{aradf2026} & ar & 245.9 & 83.2 \\
    \bottomrule
  \end{tabular}
\end{table}

\subsection{Preprocessing and augmentations}
\label{sec:data-preproc}
\label{sec:data-aug}
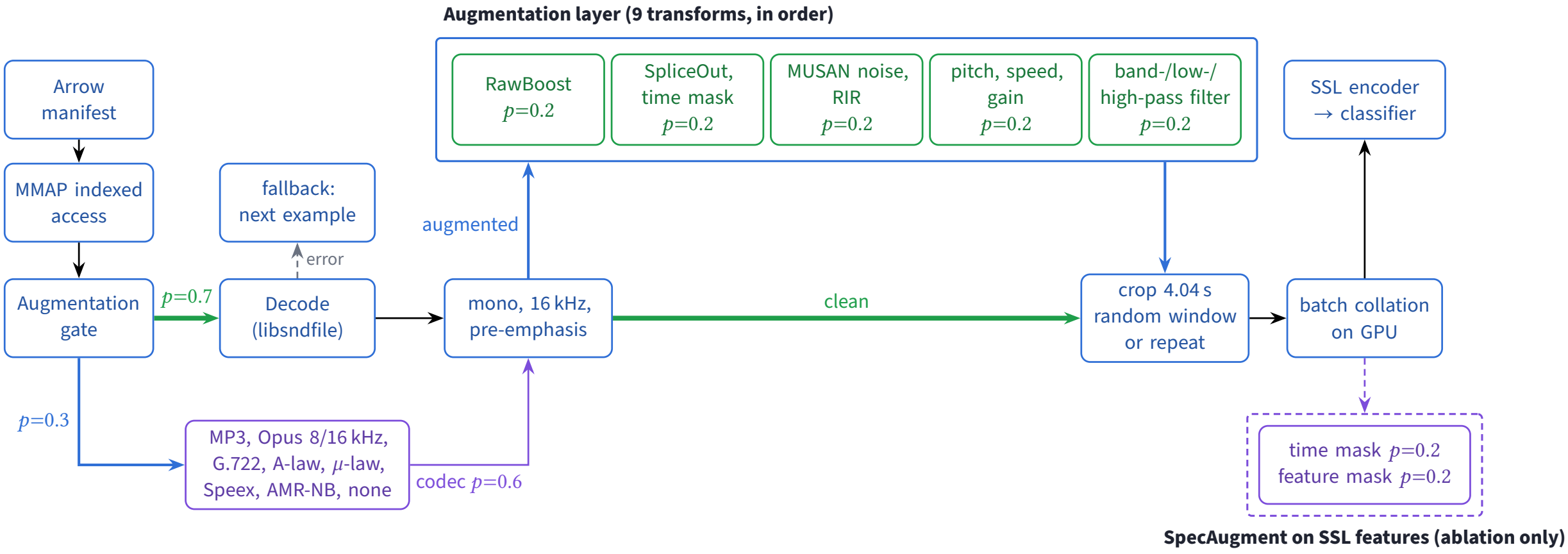
\begin{figure}[!htbp]
  \centering
  \definecolor{pipeblue}{HTML}{2F6FD6}\definecolor{pipegreen}{HTML}{1E9E4A}\definecolor{pipepurple}{HTML}{7C4DDB}%
  \def\pcl{0.7}\def\pau{0.3}\def\pClean{2.2pt}\def\pAug{1.2pt}%
  \resizebox{\linewidth}{!}{%
  \begin{tikzpicture}[
      font=\sffamily\small,
      >={Stealth[length=2.6mm]},
      bx/.style={draw=#1, fill=white, rounded corners=4pt, align=center, inner sep=4pt, line width=0.8pt,
                 text=#1!75!black, minimum height=1.25cm},
      bx/.default=pipeblue,
      tr/.style={bx=pipegreen, text width=2.15cm, minimum height=1.45cm},
      cont/.style={draw=pipeblue, rounded corners=2pt, line width=0.9pt},
      lab/.style={font=\sffamily\small},
      ttl/.style={font=\sffamily\small\bfseries, text=tr-ink, anchor=south west},
    ]
    \node[bx, text width=2.1cm] (man) at (0,3.1) {Arrow\\manifest};
    \node[bx, text width=2.1cm] (mmap) at (0,1.45) {MMAP indexed\\access};
    \node[bx, text width=2.1cm] (gate) at (0,-0.4) {Augmentation\\gate};
    \draw[->, thick] (man) -- (mmap);
    \draw[->, thick] (mmap) -- (gate);
    \node[bx, text width=2.2cm] (dec) at (3.5,-0.4) {Decode\\(libsndfile)};
    \node[bx, text width=2.2cm] (fb) at (3.5,1.45) {fallback:\\next example};
    \node[bx=pipepurple, text width=3.3cm] (codec) at (3.5,-2.75) {MP3, Opus 8/16\,kHz,\\G.722, A-law, $\mu$-law,\\Speex, AMR-NB, none};
    \draw[->, densely dashed, draw=tr-muted, thick] (dec) -- node[right, font=\sffamily\footnotesize, text=tr-muted] {error} (fb);
    \node[bx, text width=2.4cm] (pre) at (7.2,-0.4) {mono, 16\,kHz,\\pre-emphasis};
    \node[tr] (t1) at (7.2,3.1) {RawBoost\\$p{=}0.2$};
    \node[tr] (t2) at (9.75,3.1) {SpliceOut,\\time mask\\$p{=}0.2$};
    \node[tr] (t3) at (12.3,3.1) {MUSAN noise,\\RIR\\$p{=}0.2$};
    \node[tr] (t4) at (14.85,3.1) {pitch, speed,\\gain\\$p{=}0.2$};
    \node[tr] (t5) at (17.4,3.1) {band-/low-/\\high-pass filter\\$p{=}0.2$};
    \node[cont, fit=(t1)(t5), inner sep=7pt] (layer) {};
    \node[ttl] at ($(layer.north west)+(0,0.06)$) {Augmentation layer (9 transforms, in order)};
    \node[bx, text width=2.4cm] (crop) at (17.4,-0.4) {crop 4.04\,s\\random window\\or repeat};
    \node[bx, text width=2.2cm] (batch) at (20.6,-0.4) {batch collation\\on GPU};
    \node[bx, text width=2.3cm] (ssl) at (20.6,3.1) {SSL encoder\\$\rightarrow$ classifier};
    \node[bx=pipepurple, text width=3.1cm] (fm) at (20.6,-2.75) {time mask $p{=}0.2$\\feature mask $p{=}0.2$};
    \node[cont, draw=pipepurple, densely dashed, fit=(fm), inner sep=5pt] (spec) {};
    \node[ttl, anchor=north] at ($(spec.south)+(0,-0.06)$) {SpecAugment on SSL features (ablation only)};
    \draw[->, draw=pipegreen, line width=\pClean] (gate) -- node[above, lab, text=pipegreen] {$p{=}\pcl$} (dec);
    \draw[->, draw=pipeblue, line width=\pAug] (gate.south) |- node[pos=0.3, left, lab, text=pipeblue] {$p{=}\pau$} (codec.west);
    \draw[->, thick] (dec) -- (pre);
    \draw[->, draw=pipepurple, thick] (codec.east) -| node[pos=0.25, below, lab, text=pipepurple] {codec $p{=}0.6$} (pre.south);
    \draw[->, draw=pipeblue, line width=\pAug] (pre.north) -- node[pos=0.45, left, lab, text=pipeblue] {augmented} (pre.north |- layer.south);
    \draw[->, draw=pipegreen, line width=\pClean] (pre) -- node[above, lab, text=pipegreen] {clean} (crop);
    \draw[->, draw=pipeblue, line width=\pAug] (crop.north |- layer.south) -- (crop.north);
    \draw[->, thick] (crop) -- (batch);
    \draw[->, thick] (batch) -- (ssl);
    \draw[->, densely dashed, draw=pipepurple, thick] (batch) -- (spec);
  \end{tikzpicture}}
  \caption{Training-time data pipeline. Each example is indexed through memory-mapped Arrow metadata, sent by
    the augmentation gate to the clean or the augmented path, decoded (through a codec on the augmented path),
    preprocessed, augmented, cropped to 4.04\,s and batched. Line width follows the probability of a branch.
    Development and test data follow the clean path.}
  \label{fig:data-pipeline}
\end{figure}

All data is used as released: no utterance is filtered or relabelled. \Cref{fig:data-pipeline} shows the
path of one training example; it runs on the CPU in the data-loader workers, one utterance at a time.

\paragraph{Sampling} The training sources are concatenated into one table and shuffled uniformly, so each
source is drawn in proportion to its number of utterances, and the classes keep their natural ratio of about
four spoofed hours per bona fide hour; the loss is plain cross-entropy without class weights. For the
data-fraction study (\cref{sec:study}), every source is subsampled by the same percentage before
concatenation, so their shares stay the same.

\paragraph{Two paths} Each time an example is drawn, it takes the \emph{clean} path with probability
0.7 and the \emph{augmented} path otherwise. A new draw is made every
epoch, so the same utterance is seen both clean and degraded. On the augmented path, the file is first
passed through a codec with probability 0.6: the codec is drawn uniformly from MP3
(45--256\,kbit/s), Opus at 16\,kHz (6--30\,kbit/s) and 8\,kHz (4--20\,kbit/s), G.722 (64\,kbit/s),
A-law and $\mu$-law (8\,kHz), Speex (8\,kHz, 3.95--24.6\,kbit/s), AMR-NB (6.6--23.05\,kbit/s) and no codec,
with bitrates drawn uniformly. Narrow-band codecs are decoded back to 16\,kHz, so their missing upper band is
kept as a training condition.

\paragraph{Common preprocessing} Both paths convert the audio to mono by averaging channels, resample it to
16\,kHz and apply pre-emphasis ($y_t = x_t - 0.97\,x_{t-1}$).

\begin{figure}[!htbp]
  \centering
  \includegraphics[width=\linewidth]{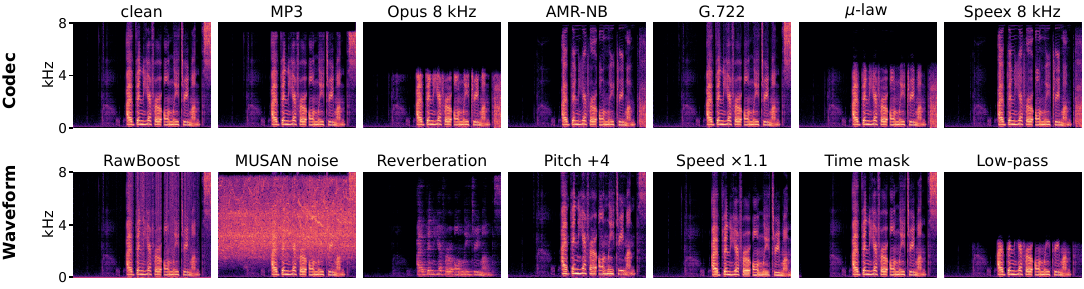}
  \caption{One ASVspoof~2019 bona fide utterance after each codec preset (top) and each waveform transform
    (bottom), produced with the training code; spectrograms before pre-emphasis, 0--8\,kHz. Narrow-band codecs
    remove the band above 4\,kHz; for AMR-NB and Speex, the linear upsampling back to 16\,kHz mirrors the
    remaining band into it. Noise at 5\,dB SNR, pitch +4 semitones and a 2.5\,kHz low-pass are shown for
    illustration.}
  \label{fig:aug-examples}
\end{figure}

\paragraph{Waveform augmentations} The augmented path then applies nine transforms in a fixed order, each
independently with probability 0.2: RawBoost~\citep{tak2022rawboostrawdataboosting}
(linear and non-linear convolutive noise followed by impulsive noise), SpliceOut (8 gaps of up to 100\,ms),
background noise from MUSAN~\citep{snyder2015musanmusicspeechnoise} at 3--15\,dB SNR, room impulse responses
from the Room Impulse Response and Noise Database~\citep{ko2017rirs}, pitch shift ($\pm$4 semitones), speed perturbation ($\times$0.9 or $\times$1.1),
a time mask over 10--30\% of the signal, gain ($-18$ to $+6$\,dB) and one random band-pass, band-stop,
low-pass or high-pass filter (\cref{fig:aug-examples}). When reverberation is enabled, a signal that lost more than 20\% of its peak is
scaled back to 95\% of the original peak. An augmented example receives 1.8 transforms on average.

\paragraph{Cropping} Finally, the waveform is cut to 64{,}600 samples (4.04\,s): a random window for longer signals,
repetition for shorter ones. Development and test data take the clean path and are scored on one such window;
multi-window scoring is studied in \cref{sec:study}. Overall, 72\%
of training examples are unchanged apart from preprocessing and 16\%
pass through a codec.

\paragraph{Implementation} Metadata is kept in memory-mapped Apache Arrow files, audio is read with libsndfile, and
codecs run through FFmpeg on in-memory buffers. Each source has its own codec and augmentation switches, which the
ablations override (\cref{sec:study}). An unreadable file is replaced by the next example, and a failing codec is
retried without G.711 before plain decoding. Data subsampling uses a fixed seed, and runs can also fix the sampler seed for exact replicas.

\section{AASIST4}
\label{sec:model}

\subsection{The AASIST family}
\label{sec:model-family}
AASIST4 is the latest member of a family of detectors built around one idea: that spoofing artefacts live both in
\emph{where} energy sits in frequency and in \emph{when} it changes in time, and that a graph over spectral and
temporal nodes can relate the two. \Cref{tab:aasist-family} summarises the family and its relatives.

\paragraph{Graph attention on spectral and temporal cues} RawGAT-ST~\citep{rawgatst} first modelled raw-waveform
features as two graphs, one over frequency bands and one over time frames, and combined them with graph attention.
AASIST~\citep{aasist} turned this into a single heterogeneous graph: a stacking graph attention layer (HS-GAL) passes
messages across both node types, a stack node gathers information from the whole graph, and a max graph operation lets
two branches compete so that the stronger evidence wins. With about 0.3\,M parameters (85\,k for AASIST-L), it set the
state of the art on ASVspoof~2019~LA~\citep{asvspoof2019} and became the reference back-end of the field.

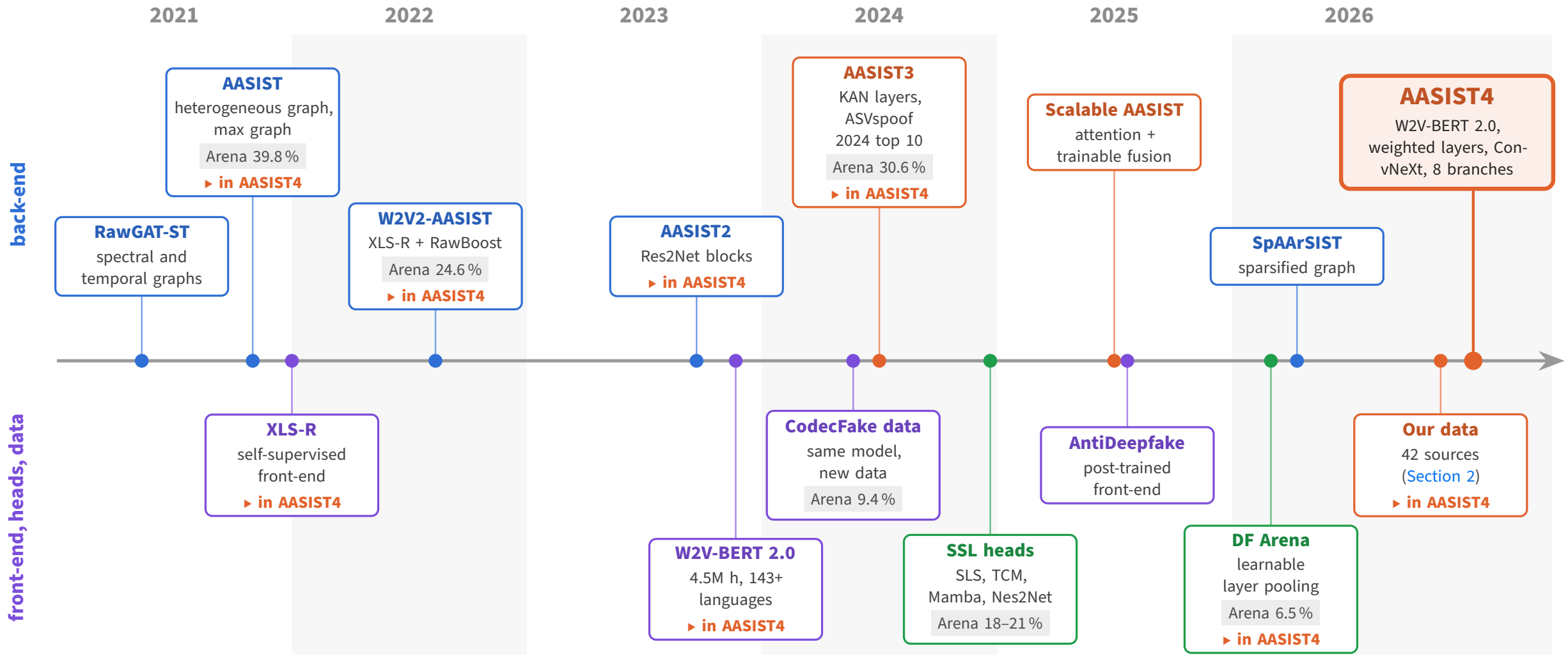
\begin{figure}[!htbp]
  \centering
  \definecolor{cA}{HTML}{2F6FD6}\definecolor{cB}{HTML}{1E9E4A}\definecolor{cC}{HTML}{7C4DDB}\definecolor{cO}{HTML}{E2622C}%
  \newcommand{\card}[6]{%
    \draw[#4!65, line width=0.7pt] (#2,#3) -- (#2,0);
    \fill[#4] (#2,0) circle (3pt);
    \node[draw=#4, fill=white, rounded corners=3pt, line width=0.9pt, text width=2.4cm, align=center,
          inner sep=3.5pt, font=\sffamily\scriptsize, text=black!75, execute at begin node={\hyphenpenalty=10000\exhyphenpenalty=10000}] (#1) at (#2,#3)
          {{\footnotesize\bfseries\color{#4!85!black}#5}\\[1pt]#6};}
  \newcommand{\arena}[1]{\\[2pt]\colorbox{black!7}{\color{black!70}Arena #1\,\%}}
  \newcommand{\used}{\\[2pt]{\color{cO}\bfseries$\blacktriangleright$ in AASIST4}}
  \resizebox{\linewidth}{!}{%
  \begin{tikzpicture}[font=\sffamily]
    \foreach \i/\yr in {0/2021, 1/2022, 2/2023, 3/2024, 4/2025, 5/2026} {
      \pgfmathsetmacro{\xa}{\i*3.6}\pgfmathsetmacro{\xb}{\i<5 ? \i*3.6+3.6 : 22.9}
      \ifodd\i \fill[black!3] (\xa,-4.5) rectangle (\xb,5.0); \fi
      \node[font=\sffamily\bfseries, text=black!45] at ({\xa+1.8},5.3) {\yr};}
    \draw[-{Stealth[length=4mm]}, line width=1.4pt, draw=black!40] (0,0) -- (23.1,0);
    \node[rotate=90, font=\sffamily\small\bfseries, text=cA] at (-0.6,2.4) {back-end};
    \node[rotate=90, font=\sffamily\small\bfseries, text=cC] at (-0.6,-2.4) {front-end, heads, data};
    \card{rg}{1.3}{1.6}{cA}{RawGAT-ST}{spectral and\\temporal graphs}
    \card{aa}{3.0}{3.5}{cA}{AASIST}{heterogeneous graph,\\max graph\arena{39.8}\used}
    \card{wa}{5.8}{1.6}{cA}{W2V2-AASIST}{XLS-R + RawBoost\arena{24.6}\used}
    \card{a2}{9.8}{1.6}{cA}{AASIST2}{Res2Net blocks\used}
    \card{a3}{12.6}{3.5}{cO}{AASIST3}{KAN layers,\\ASVspoof 2024 top 10\arena{30.6}\used}
    \card{sa}{16.2}{3.5}{cO}{Scalable AASIST}{attention +\\trainable fusion}
    \card{sp}{19.0}{1.6}{cA}{SpAArSIST}{sparsified graph}
    \card{xr}{3.6}{-1.6}{cC}{XLS-R}{self-supervised\\front-end\used}
    \card{wb}{10.4}{-3.5}{cC}{W2V-BERT 2.0}{4.5M h, 143+ languages\used}
    \card{cf}{12.2}{-1.6}{cC}{CodecFake data}{same model,\\new data\arena{9.4}}
    \card{hd}{14.3}{-3.5}{cB}{SSL heads}{SLS, TCM,\\Mamba, Nes2Net\arena{18--21}}
    \card{ad}{16.4}{-1.6}{cC}{AntiDeepfake}{post-trained\\front-end}
    \card{rp}{18.6}{-3.5}{cB}{DF Arena}{learnable\\layer pooling\arena{6.5}\used}
    \card{mx}{21.2}{-1.6}{cO}{Our data}{42 sources (\cref{sec:data})\used}
    \draw[cO, line width=1.2pt] (21.7,3.5) -- (21.7,0); \fill[cO] (21.7,0) circle (4pt);
    \node[draw=cO, fill=cO!10, rounded corners=4pt, line width=1.8pt, text width=2.9cm, align=center, inner sep=5pt,
          font=\sffamily\scriptsize, text=black!85] at (21.3,3.5)
          {{\large\bfseries\color{cO!85!black}AASIST4}\\[2pt]W2V-BERT 2.0, weighted layers, ConvNeXt, 8~branches};
  \end{tikzpicture}}
  \caption{Milestones of the AASIST family, 2021--2026. Above the axis: changes to the AASIST back-end (blue); below:
    front-ends and training data (purple) and other heads on self-supervised front-ends (green). Orange: our work.
    Grey: aggregated mean EER on the Arena (\cref{sec:arena}); the same W2V2-AASIST falls from 24.6\% to 9.4\% when only its
    training data changes. \textcolor{cO}{$\blacktriangleright$}: ideas combined in AASIST4.}
  \label{fig:aasist-timeline}
\end{figure}

\paragraph{The self-supervised turn} \citet{Tak2022wav2vec} replaced AASIST's sinc-filter front-end with a fine-tuned
wav2vec~2.0 XLS-R~\citep{wav2vec_xlsr} model and trained it with RawBoost~\citep{tak2022rawboostrawdataboosting}. This
pairing, a large self-supervised encoder followed by a small spoofing-specific head, is now the template for almost every
competitive detector, and most later work changes either the head or the way the encoder is used. Within the AASIST
line, AASIST2~\citep{aasist2} adopted Res2Net blocks and dynamic chunk sizes for short utterances; our
AASIST3~\citep{aasist3} added Kolmogorov--Arnold layers and regularisation and placed in the top ten of the ASVspoof~2024
challenge; Scalable AASIST~\citep{viakhirev2025scalableaasistrefininggraph}, also ours, replaced graph attention with
multi-head attention and a trainable fusion; and SpAArSIST~\citep{spaarsist} sparsified the back-end for efficiency (\cref{fig:aasist-timeline}).
Outside it, the same XLS-R front-end has been paired with layer selection (XLSR-SLS~\citep{xlsr_sls}), learnable layer
pooling (DF Arena / RAPTOR~\citep{raptor}), nested residual heads (Nes2Net~\citep{nes2net}), state-space models
(XLSR-Mamba~\citep{xlsr_mamba}) and temporal-channel attention (XLSR-Conformer-TCM~\citep{TCM}); AntiDeepfake~\citep{antideepfake}
instead post-trains the encoder itself on large speech corpora.

\paragraph{What the Arena says about the family} Measured on the same 34 datasets (\cref{sec:arena}), these refinements
matter much less than the data they are trained on. The 17
systems built on XLS-R~300M and trained only on ASVspoof~2019~LA span 14.1--25.1\%
aggregated mean EER whatever their head, and 12 of them fall between 18 and 21\%: SLS,
Conformer-TCM, Mamba, Nes2Net and three gradient-aligned variants~\citep{dpdaga} are all in this band. The original AASIST, without a self-supervised front-end, averages 39.8\%.
Yet the very same W2V2-AASIST architecture, retrained on CodecFake~\citep{codecfake}, drops from 24.6\%
to 9.4\%, and the best systems on the board share one property: large and
varied training data. Among published systems, changes to the head have mattered far less than changes to the data.

\begin{tcolorbox}[colback=tr-accent!8, colframe=tr-accent!8, boxrule=0pt, arc=0pt, left=3pt, right=3pt, top=2pt, bottom=2pt]
\paragraph{Where AASIST4 fits} AASIST4 changes all three. It takes the lesson of the Arena, a stronger front-end and a
much broader training mixture (\cref{sec:data}): to our knowledge it is the first detector built on
W2V-BERT~2.0~\citep{seamless}, an encoder pre-trained on 4.5\,M hours of speech in more than 143 languages.
But it is also the largest redesign of the AASIST back-end since the original. Rather than extending AASIST3, it returns
to the base AASIST architecture and scales it: a back-end 2.6 times larger, all encoder layers combined with learned weights
instead of the last one alone, ConvNeXt blocks in place of the residual encoder, and eight parallel HS-GAL branches merged
by a max operation instead of two, each branch one graph-attention layer deeper than in AASIST (\cref{sec:model-arch}).
Each of these changes was tested against its alternatives under one data and training protocol (\cref{sec:study}), so
that the contribution of the back-end can be separated from that of the front-end and the data.
\end{tcolorbox}

\begin{table}[!htbp]
  \centering
  \caption{The AASIST family and related heads on self-supervised front-ends. Arena: aggregated mean EER (\%) over the
    Core Set (\cref{sec:arena}, snapshot of 2026-12-14); --: not on the board.
    Back-end: change to the head; Data: training data; 19LA: ASVspoof~2019~LA only.}
  \label{tab:aasist-family}
  \footnotesize
  \setlength{\tabcolsep}{3.5pt}
  \begin{tabular}{@{}l c l l l r r@{}}
    \toprule
    \textbf{System} & \textbf{Year} & \textbf{Front-end} & \textbf{Back-end} & \textbf{Data} & \textbf{Params} & \textbf{Arena} \\
    \midrule
    \multicolumn{7}{@{}l}{\textit{AASIST line}} \\
    RawGAT-ST~\citep{rawgatst} & 2021 & sinc filters & spectral + temporal graphs & 19LA & 0.4\,M & -- \\
    AASIST~\citep{aasist} & 2022 & sinc filters & heterogeneous graph & 19LA & 0.3\,M & 39.8 \\
    AASIST-L~\citep{aasist} & 2022 & sinc filters & lighter AASIST & 19LA & 0.09\,M & 39.1 \\
    W2V2-AASIST~\citep{Tak2022wav2vec} & 2022 & XLS-R 300M & AASIST + RawBoost & 19LA & 318\,M & 24.6 \\
    AASIST2~\citep{aasist2} & 2024 & XLS-R 300M & Res2Net blocks & 19LA & -- & -- \\
    Codecfake W2V2-AASIST~\citep{codecfake} & 2024 & XLS-R 300M & AASIST & CodecFake & 77\,M & 9.4 \\
    AASIST3 (ours)~\citep{aasist3} & 2024 & XLS-R 300M & KAN layers & 19LA, ASV5, MLAAD & 322\,M & 30.6 \\
    Scalable AASIST (ours)~\citep{viakhirev2025scalableaasistrefininggraph} & 2025 & XLS-R 300M & MHSA + fusion & ASV5 & -- & -- \\
    DPDA-GA-AASIST~\citep{dpdaga} & 2025 & XLS-R 300M & gradient alignment & 19LA & 318\,M & 20.5 \\
    SpAArSIST~\citep{spaarsist} & 2026 & XLS-R 300M & sparsified graph & -- & -- & -- \\
    \midrule
    \multicolumn{7}{@{}l}{\textit{Other heads on the same front-end}} \\
    XLSR-SLS~\citep{xlsr_sls} & 2024 & XLS-R 300M & layer selection & 19LA & 341\,M & 18.5 \\
    XLSR-Conformer-TCM~\citep{TCM} & 2024 & XLS-R 300M & temporal-channel attn. & 19LA & 321\,M & 19.8 \\
    XLSR-Mamba~\citep{xlsr_mamba} & 2024 & XLS-R 300M & bidirectional Mamba & 19LA & 319\,M & 19.7 \\
    Nes2Net~\citep{nes2net} & 2025 & XLS-R 300M & nested Res2Net & 19LA & 318\,M & 20.3 \\
    DF Arena 1B~\citep{raptor} & 2026 & XLS-R 1B & learnable layer pooling & multi-corpus & 1.1\,B & 6.5 \\
    \midrule
    \textbf{AASIST4} (ours) & 2026 & W2V-BERT 2.0 & AASIST4 & 42 sources & 581\,M & -- \\
    \bottomrule
  \end{tabular}
\end{table}

\subsection{Architecture}
\label{sec:model-arch}
\begin{figure}[!htbp]
  \centering
  \includegraphics[width=\linewidth]{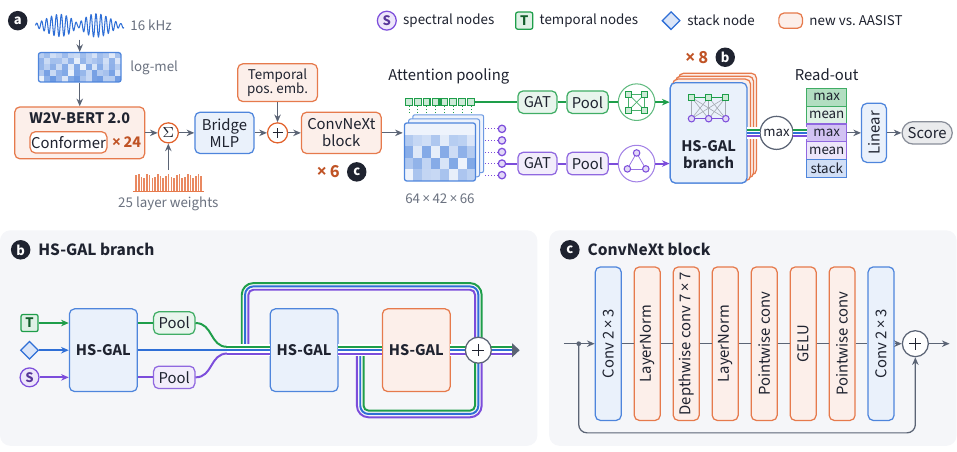}
  \caption{AASIST4 architecture. (a) The whole model, from waveform to score. (b) One of the eight HS-GAL branches:
    three HS-GAL layers, pooling after the first, residual sum. (c) One ConvNeXt block. Orange: new relative to AASIST.}
  \label{fig:aasist4-arch}
\end{figure}

AASIST4 has three parts: a self-supervised front-end, a small bridge, and the AASIST4 back-end
(\cref{fig:aasist4-arch}). The description below follows the released code and the configuration of the trained model
(\texttt{lab260/AASIST4}).

\paragraph{Front-end} The waveform (16\,kHz, the first 64{,}200 samples of the 4.04\,s training
crop) is converted by the W2V-BERT~2.0 feature extractor into 80-band log-mel filterbanks, stacked in pairs to one
160-dimensional frame every 20\,ms, and passed through W2V-BERT~2.0~\citep{seamless}, a 24-layer Conformer encoder with
1024-dimensional states. Instead of keeping the last layer, AASIST4 combines all 25 hidden states
with a softmax over one learned scalar per layer, as layer-weighting heads do~\citep{xlsr_sls,stourbe24_asvspoof}. In the trained
model these weights stay close to uniform (0.038--0.041), so in practice AASIST4 averages all layers rather than
selecting a few. The whole encoder is fine-tuned.

\paragraph{Bridge} A two-layer MLP (1024$\rightarrow$128, SELU, 128$\rightarrow$128, dropout 0.1) maps each frame to the
128 channels the back-end expects. The back-end then adds a learned temporal position embedding to every frame. The
original AASIST~\citep{aasist} and SSL-AASIST~\citep{Tak2022wav2vec} implementations learn a position embedding only for the
spectral nodes\footnote{\url{https://github.com/clovaai/aasist}, \texttt{models/AASIST.py}; \url{https://github.com/TakHemlata/SSL_Anti-spoofing}, \texttt{model.py}.},
so the encoder there has no explicit notion of where in the utterance a frame lies.

\paragraph{Back-end} The back-end keeps the structure of AASIST~\citep{aasist} and enlarges three parts of it:
\begin{itemize}
  \item \textbf{Encoder.} The 200$\times$128 feature map is treated as a one-channel image, max-pooled by 3$\times$3 and
    passed through six residual blocks (1$\rightarrow$32$\rightarrow$32$\rightarrow$64$\rightarrow$64$\rightarrow$64$\rightarrow$64
    channels). Each block keeps AASIST's 2$\times$3 input and output convolutions but replaces the middle with a
    ConvNeXt~\citep{liu2022convnet} unit: layer norm, 7$\times$7 depthwise convolution, layer norm and a 4$\times$-expanded
    pointwise MLP with GELU. The output is a map of 64 channels over 42 spectral and 66 temporal positions. The
    change suits this input: AASIST's residual blocks were designed for a sinc-filter spectrogram and see only
    2$\times$3 neighbourhoods, whereas the 7$\times$7 depthwise kernel relates distant feature channels and frames of the
    SSL map at little cost, and the inverted-bottleneck MLP adds channel-mixing capacity where the original encoder is
    smallest. In our study it gave the best
    pooled test EER among the encoder variants (\cref{sec:study-encoder}).
  \item \textbf{Graphs.} As in AASIST, attention pooling over time gives 42 spectral nodes (plus a learned spectral position
    embedding) and pooling over frequency gives 66 temporal nodes. Each set passes one graph-attention layer and a graph
    pooling that keeps the top half of the nodes, leaving 21 spectral and 33 temporal nodes of dimension 64.
  \item \textbf{Branches.} AASIST lets two branches of heterogeneous stacking graph attention (HS-GAL) compete through an
    element-wise maximum. AASIST4 runs \textbf{eight} such branches in parallel, and each branch is one layer deeper: an
    HS-GAL layer with its own stack node, graph pooling, then two further HS-GAL layers whose outputs are added back
    residually. The eight branches are merged by an element-wise maximum over node features and stack nodes.
\end{itemize}
The read-out is AASIST's: maximum and mean over the temporal and spectral nodes and the stack node, concatenated into
160 features, dropout 0.5 and a linear layer to two classes; the bona fide logit, without softmax, is the score. All projections are plain
linear layers, as in AASIST, not the Kolmogorov--Arnold layers of AASIST3: once the front-end and the data are scaled,
KAN layers no longer help and plain AASIST matches or beats them (\cref{sec:study-classifier}). Graph attention uses temperatures of 2 for the
single-type graphs and 100 for HS-GAL, also as in AASIST.

\paragraph{Size} The model has 581.4\,M parameters, almost all in the front-end (580.5\,M). The back-end has
0.78\,M, 2.6 times AASIST's 0.30\,M: 0.38\,M in the encoder and
0.31\,M in the eight branches; the bridge adds 0.15\,M.

\subsection{From AASIST to AASIST4}
\label{sec:model-path}
\Cref{tab:aasist-generations} compares the four numbered generations. Each kept the heterogeneous graph back-end of
AASIST~\citep{aasist} and changed what surrounds it.

\paragraph{AASIST} The original model reads the raw waveform through sinc filters and a RawNet2-style residual encoder,
learns a position embedding for the spectral nodes only, and runs two competing branches of two HS-GAL layers each, merged
by an element-wise maximum. With 0.3\,M parameters it was trained on ASVspoof~2019~LA; SSL-AASIST~\citep{Tak2022wav2vec}
replaced the sinc front-end with XLS-R~300M and added RawBoost, which became the standard configuration.

\paragraph{AASIST2} \citet{aasist2} targeted short utterances: Res2Net blocks replace the residual encoder blocks to
extract multi-scale features, AM-Softmax replaces cross-entropy, and training uses dynamic chunk sizes and adaptive
large-margin fine-tuning.

\paragraph{AASIST3} Our previous model~\citep{aasist3} replaced every linear projection in the graph layers, the pooling
and the output with Kolmogorov--Arnold layers, added position embeddings for both node types, applied pre-emphasis to the
input, and widened the graph back-end to four branches. It was trained on ASVspoof~2019~LA and~5, MLAAD and M-AILABS and
placed in the top ten of ASVspoof~2024.

\paragraph{AASIST4} AASIST4 keeps what scaled and drops what did not. From AASIST3 it keeps pre-emphasis, the temporal
position embedding and the idea of more branches, but returns to plain linear layers, because at our data scale the KAN
layers no longer helped (\cref{sec:study-classifier}). It then changes four things at once: the front-end (W2V-BERT~2.0 with all
layers weighted instead of the last XLS-R layer), the encoder (ConvNeXt units inside the residual blocks), the width of the
graph back-end (eight branches) and its depth (three HS-GAL layers per branch). The result is a back-end of
0.78\,M parameters, 2.6 times AASIST's, trained on 42 sources instead of
one. \Cref{sec:study} measures each of these choices against its alternatives.

\begin{table}[!htbp]
  \centering
  \caption{The four AASIST generations. --: not reported; est.: estimated from the front-end and the back-end design. Arena: aggregated mean EER (\%) on the Arena Core Set
    (\cref{sec:arena}); AASIST2 is not on the board. For AASIST, the front-end and size of SSL-AASIST~\citep{Tak2022wav2vec}
    are given in brackets.}
  \label{tab:aasist-generations}
  \footnotesize
  \setlength{\tabcolsep}{4pt}
  \renewcommand{\arraystretch}{1.15}
  \begin{tabular}{@{}l >{\raggedright\arraybackslash}p{3.0cm} >{\raggedright\arraybackslash}p{2.5cm} >{\raggedright\arraybackslash}p{3.0cm} >{\raggedright\arraybackslash}p{3.4cm}@{}}
    \toprule
    & \textbf{AASIST}~\citep{aasist} & \textbf{AASIST2}~\citep{aasist2} & \textbf{AASIST3}~\citep{aasist3} & \textbf{AASIST4} (ours) \\
    \midrule
    Year & 2022 & 2024 & 2024 & 2026 \\
    Front-end & sinc filters (XLS-R 300M, last layer) & XLS-R 300M & XLS-R 300M & \textbf{W2V-BERT 2.0, all 25 layers weighted} \\
    Input processing & -- & -- & pre-emphasis & pre-emphasis \\
    Encoder block & residual & Res2Net & residual & \textbf{residual + ConvNeXt unit} \\
    Position embedding & spectral & spectral & spectral + temporal & spectral + temporal \\
    Branches $\times$ HS-GAL layers & 2 $\times$ 2 & 2 $\times$ 2 & 4 $\times$ 2 & \textbf{8 $\times$ 3} \\
    Projections & linear & linear & KAN & linear \\
    Training data & ASVspoof 2019 LA & ASVspoof 2019 LA & ASVspoof 2019 LA and 5, MLAAD, M-AILABS & \textbf{42 sources, 20.8k\,h spoofed} \\
    Parameters & 0.30\,M (318\,M) & $\approx$318\,M (est.) & 322\,M & 581\,M (back-end 0.78\,M) \\
    Arena EER (\%) & 39.8 (24.6) & -- & 30.6 & -- \\
    \bottomrule
  \end{tabular}
\end{table}

\subsection{Training recipe}
\label{sec:model-train}
AASIST4 is trained once, end to end, on the full mixture of \cref{sec:data} with the preprocessing and augmentations of
\cref{sec:data-preproc}.

\paragraph{Objective} Two-class cross-entropy on the logits (bona fide versus spoofed), averaged over the batch, with no
class weights, label smoothing or margin. The classes are left at their natural ratio of about four spoofed hours per bona
fide hour (\cref{sec:data-overview}).

\paragraph{Optimiser and schedule} AdamW with a peak learning rate of $10^{-5}$ for all
parameters, $\beta = (0.9, 0.999)$, $\epsilon = 10^{-8}$ and weight decay $10^{-4}$; biases, normalisation weights and
other one-dimensional parameters are excluded from decay. The learning rate rises linearly over the first 10\% of the
planned steps and then follows a cosine decay. Gradients are clipped to a global norm of 1.0 at every step. The learning
rate was chosen by a search on a smaller configuration (\cref{sec:study-lr}); the same value is used for the front-end and the
back-end, so the pre-trained encoder is fine-tuned as gently as the new layers are trained.

\paragraph{Batches} Each step processes 192 crops of 4.04\,s (32 per GPU on 6 GPUs,
no gradient accumulation), about 13 minutes of audio. The loader shuffles the concatenated mixture every epoch, drops the
last incomplete batch and prepares data in 8 worker processes per GPU, where decoding, codecs and waveform augmentations
run on the CPU (\cref{fig:data-pipeline}).

\paragraph{Length and model selection} The model is evaluated on the pooled development sets (\cref{sec:data-eval}) at
fixed step intervals; the EER over all development trials together decides which checkpoint is kept, and only the best
one is stored. Training stops early once this EER has not improved for 50{,}000 steps. The released
model is the best checkpoint, reached after 312{,}000 optimiser steps, about
60\,M training crops.

\paragraph{Precision and parallelism} Training uses PyTorch Fully Sharded Data Parallel
through Accelerate: parameters, gradients and optimiser states are sharded across the GPUs, and computation,
parameters and gradient reduction use bfloat16, with checkpoints gathered into one full state dict. The model is compiled
with \texttt{torch.compile}.

\paragraph{Variants} The same recipe trains every model in \cref{sec:study}; only the component under study changes. The
smaller XLS-R models share the configuration up to the front-end, and the larger front-ends (XLS-R 1B and 2B) were capped
at 10 and 5 epochs. Exports to ONNX and TensorRT and the release are described in \cref{sec:release}.
\section{What Matters: A Controlled Study}
\label{sec:study}

\subsection{Experimental protocol}
\label{sec:study-protocol}
This section traces how AASIST4 was designed. Each experiment starts from a reference model, changes one factor, and
keeps everything else fixed: the training mixture (\cref{sec:data}), the preprocessing and augmentations
(\cref{sec:data-preproc}) and the optimisation recipe (\cref{sec:model-train}), unless the experiment itself varies
them. The reference follows the design path: once a choice is made, later experiments build on it.
\Cref{tab:study-references} lists the reference model of every experiment.

\begin{table}[!htbp]
  \centering
  \caption{Reference model of each experiment. Front-end: XLS-R~300M unless stated; last: last-layer features; weighted:
    weighted sum of all layers. Back-end: AASIST3 with KAN layers; AASIST with residual encoder and four branches of two
    HS-GAL layers ($4{\times}2$); AASIST4 back-end with ConvNeXt encoder and $8{\times}3$ branches.}
  \label{tab:study-references}
  \footnotesize
  \setlength{\tabcolsep}{4pt}
  \begin{tabular}{@{}l l l l@{}}
    \toprule
    \textbf{Experiment} & \textbf{Front-end} & \textbf{Back-end} & \textbf{Varied} \\
    \midrule
    Learning rate (\ref{sec:study-lr}) & last & AASIST3 & peak learning rate \\
    Classifier type (\ref{sec:study-classifier}) & last & --- & back-end family \\
    Encoder blocks (\ref{sec:study-encoder}) & weighted & AASIST $4{\times}2$ & encoder block \\
    Graph width and depth (\ref{sec:study-branches}) & weighted & AASIST, ConvNeXt & attention, fusion, depth, width \\
    Layer aggregation (\ref{sec:study-aggregation}) & both & AASIST $4{\times}2$ / AASIST4 & layer aggregation \\
    Front-end family and scale (\ref{sec:study-family}, \ref{sec:study-scale}) & --- & AASIST4 & front-end \\
    Amount of data (\ref{sec:study-fraction}) & last & AASIST4 & share of the mixture \\
    Same architecture, other data (\ref{sec:study-samearch}) & last / weighted & AASIST, AASIST3 & training data \\
    Cross-architecture transfer (\ref{sec:study-transfer}) & last & AASIST4 & generator classes in training \\
    Augmentations (\ref{sec:study-aug}) & last / weighted & AASIST4 / AASIST $4{\times}2$ & augmentation groups \\
    Multi-segment averaging (\ref{sec:study-multiseg}) & W2V-BERT, OmniASR & AASIST4 & windows at test time \\
    \bottomrule
  \end{tabular}
\end{table}

\paragraph{Model selection and evaluation} Every run keeps the checkpoint with the lowest EER pooled over the nine
development sets (\cref{sec:data-eval}). The selected checkpoint is then scored once on every development and test set,
with a single random crop of 64{,}600 samples (4.04\,s) per utterance; shorter utterances are padded by repetition. The
score is the bona fide logit, and the EER is taken at the threshold where the false-acceptance and false-rejection rates
are closest (the transfer study interpolates between tied scores, \cref{app:transfer}).

\paragraph{Reporting} Every result table follows the same layout. Development sets are shown only in aggregate; test sets
are shown individually, followed by two aggregates:
\begin{itemize}
  \item \emph{micro} EER: one EER over all trials of the group pooled together, which weights each set by its size and is
    dominated by the large sets (ASVspoof~5 and VoiceWukong among the test sets);
  \item \emph{macro} EER: the mean of the per-set EERs, which weights every set equally.
\end{itemize}
The two can disagree, and we report both. The best value in each column is highlighted. All numbers in this section are
recomputed from the stored per-utterance scores of each run.

\subsection{Learning rate}
\label{sec:study-lr}
Every later run inherits one learning rate, so we fix it first. The reference here is the starting point of the design
path: XLS-R~300M~\citep{wav2vec_xlsr}, last-layer features, the MLP bridge and the AASIST3 back-end with KAN layers, reimplemented
from scratch and trained on the full mixture with the recipe of \cref{sec:model-train}. Only the peak learning rate of
AdamW changes: $3\cdot10^{-4}$, $3\cdot10^{-5}$ or $10^{-5}$.

\begin{tcolorbox}[colback=tr-tint, colframe=tr-accent, boxrule=0pt, leftrule=2pt, arc=0pt, left=6pt, right=6pt,
  top=4pt, bottom=4pt]
\small\textsf{\textbf{\color{tr-accent}Authors' note.}}\enspace This search was the first experiment of the project. We
started from AASIST3~\citep{aasist3} because we believed that this architecture could achieve strong results once trained
on a large and diverse mixture. The later ablations changed that view: at this scale KAN layers no longer help
(\cref{sec:study-classifier}), and AASIST4 returned to the AASIST base (\cref{sec:model-path}).
\end{tcolorbox}

\begin{table}[!htbp]
  \centering
  \caption{Learning-rate search on the reference model (XLS-R~300M, last layer, AASIST3 back-end): EER (\%). Micro: one
    EER over all trials of the group pooled; macro: mean of the per-set EERs. Development sets are shown only in
    aggregate; test sets individually (codes as in \cref{tab:data-test}). Highlighted: best per column.}
  \label{tab:study-lr}
  \scriptsize
  \setlength{\tabcolsep}{2.3pt}
  \newcommand{\rot}[1]{\rotatebox{90}{#1}}
  \begin{tabular}{@{}l rr | r r r r r r r r r r r r r r r | rr@{}}
    \toprule
    & \multicolumn{2}{c|}{\textbf{Dev}} & \multicolumn{15}{c|}{\textbf{Test sets}} & \multicolumn{2}{c}{\textbf{Test}} \\
    \textbf{LR} & \rot{Micro} & \rot{Macro} & \rot{AD2R1} & \rot{AD2R2} & \rot{AD2EV} & \rot{AD3R1} & \rot{AD3R2} & \rot{AS19E} & \rot{AS24E} & \rot{CDTED} & \rot{DFDTS} & \rot{EMFTS} & \rot{RUHRD} & \rot{ITWLD} & \rot{LSVTS} & \rot{SONAR} & \rot{WUKNG} & \rot{Micro} & \rot{Macro} \\
    \midrule
    $3\cdot10^{-4}$ & 18.08 & 10.82 & 6.71 & 8.82 & 30.62 & 20.03 & 41.37 & 11.51 & 35.78 & 4.91 & 2.77 & 6.78 & 10.37 & 14.16 & 4.96 & 7.69 & 32.45 & 28.42 & 15.93 \\
    $3\cdot10^{-5}$ & \best{1.77} & \best{0.81} & 0.99 & 1.98 & \best{15.12} & 6.63 & \best{14.15} & \best{0.07} & \best{12.75} & \best{0.00} & \best{0.03} & \best{0.09} & \best{2.59} & 1.43 & \best{0.00} & \best{0.83} & 8.46 & \best{7.64} & \best{4.34} \\
    $10^{-5}$ & 2.00 & 0.94 & \best{0.73} & \best{1.81} & 15.19 & \best{6.50} & 14.48 & 0.72 & 13.82 & \best{0.00} & 0.12 & 0.29 & 3.61 & \best{0.96} & 0.04 & 1.47 & \best{7.43} & 7.70 & 4.48 \\
    \bottomrule
  \end{tabular}
\end{table}

A large learning rate ($3\cdot10^{-4}$) damages the pre-trained encoder and raises the EER on every test set
(\cref{tab:study-lr}). The two smaller rates perform almost the same, so we keep the more conservative $10^{-5}$, which
also has to stay stable for front-ends up to ten times larger (\cref{sec:study-scale}).

\takeaway{Fine-tuning tolerates a range of small learning rates; only a large one breaks the encoder.}

\subsection{The head}
\label{sec:study-head}
Throughout this subsection the front-end stays the same, XLS-R~300M; only the parts after it change.

\subsubsection{Classifier type}
\label{sec:study-classifier}
The first question after the learning rate was whether the back-end matters at all once the front-end is a large
pre-trained encoder, and in particular whether the KAN layers of AASIST3 earn their cost. The front-end (XLS-R~300M,
last layer) and the MLP bridge to 128 channels are fixed; only the back-end changes. We compare five back-ends:
\begin{itemize}
  \item \textbf{AASIST}~\citep{aasist}: the graph back-end with plain linear projections, in the layout of AASIST3
    (residual encoder, temporal and spectral position embeddings, four heterogeneous-graph branches), 0.43\,M parameters;
  \item \textbf{AASIST3}~\citep{aasist3}: the same back-end with KAN layers in place of the linear projections in graph
    attention and pooling, 3.46\,M;
  \item \textbf{AASIST+}: a size-matched control for AASIST3, with each linear projection replaced by a two-layer MLP
    (ReLU, dropout 0.1) whose hidden width is set so that the back-end has 3.37\,M parameters, close to AASIST3 but
    without KAN;
  \item \textbf{Conformer}~\citep{conformer}: 6 Conformer blocks of width 128 with 4 attention heads and convolution
    kernel 31, 3.06\,M;
  \item \textbf{ECAPA-TDNN}~\citep{ecapa}: the speaker-verification back-end with 128 channels, 2.75\,M.
\end{itemize}
AASIST+, Conformer and ECAPA-TDNN thus all sit within 25\% of AASIST3's size, so the comparison separates the effect of
the KAN layers from the effect of capacity.

\begin{tcolorbox}[colback=tr-tint, colframe=tr-accent, boxrule=0pt, leftrule=2pt, arc=0pt, left=6pt, right=6pt,
  top=4pt, bottom=4pt]
\small\textsf{\textbf{\color{tr-accent}Authors' note.}}\enspace Here we wanted to test whether AASIST3 is really effective
at scale. We believed it was, and used it as the reference in the learning-rate search (\cref{sec:study-lr}). The result
surprised us: the original AASIST, eight times smaller, works notably better on the test sets. That raised a second question:
perhaps on top of a large SSL encoder the back-end is just noise, and any reasonable classifier would do. So we also
tested a Transformer-based (Conformer) and a convolutional (ECAPA-TDNN) back-end. The second surprise: the back-end
matters, and it really matters.
\end{tcolorbox}

\begin{table}[!htbp]
  \centering
  \caption{Classifier type on a fixed front-end (XLS-R~300M, last layer, MLP bridge): EER (\%). Params: back-end only,
    in millions; the front-end and bridge add 316\,M. Micro: one EER over all trials of the group pooled; macro: mean of
    the per-set EERs. Highlighted: best per column.}
  \label{tab:study-classifier}
  \scriptsize
  \setlength{\tabcolsep}{2.1pt}
  \newcommand{\rot}[1]{\rotatebox{90}{#1}}
  \begin{tabular}{@{}l r | rr | r r r r r r r r r r r r r r r | rr@{}}
    \toprule
    & & \multicolumn{2}{c|}{\textbf{Dev}} & \multicolumn{15}{c|}{\textbf{Test sets}} & \multicolumn{2}{c}{\textbf{Test}} \\
    \textbf{Back-end} & \rot{Params (M)} & \rot{Micro} & \rot{Macro} & \rot{AD2R1} & \rot{AD2R2} & \rot{AD2EV} & \rot{AD3R1} & \rot{AD3R2} & \rot{AS19E} & \rot{AS24E} & \rot{CDTED} & \rot{DFDTS} & \rot{EMFTS} & \rot{RUHRD} & \rot{ITWLD} & \rot{LSVTS} & \rot{SONAR} & \rot{WUKNG} & \rot{Micro} & \rot{Macro} \\
    \midrule
    AASIST & 0.43 & 2.38 & 1.09 & 0.94 & 1.80 & 15.21 & \best{6.43} & 12.97 & 0.16 & 14.06 & \best{0.00} & 0.02 & 0.42 & 4.12 & 1.46 & 0.01 & 1.03 & \best{7.29} & 7.31 & 4.39 \\
    AASIST3 (KAN) & 3.46 & \best{2.00} & 0.94 & \best{0.73} & 1.81 & 15.19 & 6.50 & 14.48 & 0.72 & \best{13.82} & \best{0.00} & 0.12 & 0.29 & 3.61 & \best{0.96} & 0.04 & 1.47 & 7.43 & 7.70 & 4.48 \\
    AASIST+ & 3.37 & 2.09 & \best{0.87} & 0.86 & \best{1.71} & 15.30 & 6.50 & \best{10.35} & 0.13 & 14.01 & \best{0.00} & 0.05 & 0.09 & 3.50 & 1.05 & \best{0.00} & 1.06 & 7.85 & \best{7.07} & \best{4.17} \\
    Conformer & 3.06 & 2.91 & 1.22 & 0.94 & 1.90 & 16.82 & 6.85 & 15.01 & \best{0.12} & 14.48 & 0.01 & \best{0.00} & \best{0.04} & \best{2.52} & 1.35 & 0.04 & \best{1.01} & 9.10 & 8.62 & 4.68 \\
    ECAPA-TDNN & 2.75 & 3.59 & 1.66 & 1.58 & 2.37 & \best{14.72} & 6.54 & 15.15 & 0.18 & 14.43 & \best{0.00} & 0.02 & 0.20 & 3.23 & 1.02 & \best{0.00} & 3.24 & 12.57 & 11.29 & 5.02 \\
    \bottomrule
  \end{tabular}
\end{table}

\paragraph{KAN layers do not help} AASIST+ is better than AASIST3 on both test aggregates
and on 9 of the 15 test sets (\cref{tab:study-classifier}), with the largest gain on ADD~2023 round~2. Even plain AASIST,
with eight times fewer parameters than AASIST3, is better on the test aggregates. The extra capacity of AASIST3 is useful, since AASIST+
improves on AASIST; the KAN layers are not. AASIST3 has the lowest development micro EER, which makes this a
case where development and test disagree: the KAN back-end fits the development distributions slightly better but
does not transfer. One difference in setup: the AASIST3 run is taken from the learning-rate search (\cref{sec:study-lr})
and uses GELU instead of SELU in the bridge.

\paragraph{The graph back-end beats generic ones} At a similar size, Conformer and ECAPA-TDNN are both worse than every
AASIST variant (the Conformer is evaluated at its epoch-3 checkpoint). ECAPA-TDNN keeps up on the in-domain benchmarks but falls behind on the hardest out-of-domain sets,
SONAR and VoiceWukong. On top of SSL features, the spectro-temporal graph of AASIST is still a useful inductive bias.

\paragraph{The back-end family matters} Within the AASIST family the differences are modest, 0.31\,pp on
test macro EER and 0.63\,pp on test micro EER. Across families they are large: with the same front-end, bridge, data and
recipe, test micro EER ranges from 7.07\% (AASIST+) to 11.29\% (ECAPA-TDNN), a 60\% relative increase.
The macro mean hides most of this gap because the back-ends agree on the easy test sets, where EER is
near zero for all of them; they differ on the hard, out-of-domain ones, which is where a detector is actually tested.

\takeaway{The back-end matters: the graph back-end of AASIST is clearly better than generic ones, and within it extra
capacity helps a little while KAN layers do not.}

\subsubsection{Encoder blocks}
\label{sec:study-encoder}
With the AASIST graph back-end chosen, the next component is its encoder: the stack of six 2-D convolutional blocks
that turns the bridged SSL features into the spectro-temporal map from which the graph nodes are pooled
(\cref{sec:model-arch}). AASIST2~\citep{aasist2} replaced the residual blocks of this encoder with Res2Net
blocks~\citep{res2net}; we test that change and a ConvNeXt block~\citep{liu2022convnet}. The front-end is now
XLS-R~300M with weighted layers (\cref{sec:study-aggregation}); everything except the encoder blocks is fixed. All
three blocks keep the input and output shapes of the original residual block, so the rest of the back-end is unchanged:
\begin{itemize}
  \item \textbf{Residual} (AASIST): two $2{\times}3$ convolutions with batch normalisation and SELU, and a $1{\times}3$
    convolution on the skip path when the channel count changes;
  \item \textbf{Res2Net} (AASIST2): the first convolution is followed by a multi-scale stage that splits the channels
    into 4 groups and processes them with a hierarchy of $3{\times}3$ convolutions, each group also receiving the output
    of the previous one, so a single block sees several receptive-field sizes. Only the encoder change of AASIST2 is
    tested; its AM-Softmax loss is not;
  \item \textbf{ConvNeXt} (ours): the first convolution is followed by a ConvNeXt stage --- a $7{\times}7$ depthwise
    convolution and an inverted bottleneck of two $1{\times}1$ convolutions with $4\times$ expansion and GELU, with
    layer normalisation --- before the closing $2{\times}3$ convolution. The large depthwise kernel widens the receptive
    field over time and feature channels at a small cost in parameters.
\end{itemize}

\begin{table}[!htbp]
  \centering
  \caption{Encoder blocks in the back-end, front-end fixed (XLS-R~300M with weighted layers, MLP bridge): EER (\%).
    Enc.\ and Total: parameters of the encoder and of the whole back-end, in millions. Micro: one EER over all trials
    of the group pooled; macro: mean of the per-set EERs. Highlighted: best per column.}
  \label{tab:study-encoder}
  \scriptsize
  \setlength{\tabcolsep}{2.0pt}
  \newcommand{\rot}[1]{\rotatebox{90}{#1}}
  \begin{tabular}{@{}l r r | rr | r r r r r r r r r r r r r r r | rr@{}}
    \toprule
    & & & \multicolumn{2}{c|}{\textbf{Dev}} & \multicolumn{15}{c|}{\textbf{Test sets}} & \multicolumn{2}{c}{\textbf{Test}} \\
    \textbf{Encoder block} & \rot{Enc.\ (M)} & \rot{Total (M)} & \rot{Micro} & \rot{Macro} & \rot{AD2R1} & \rot{AD2R2} & \rot{AD2EV} & \rot{AD3R1} & \rot{AD3R2} & \rot{AS19E} & \rot{AS24E} & \rot{CDTED} & \rot{DFDTS} & \rot{EMFTS} & \rot{RUHRD} & \rot{ITWLD} & \rot{LSVTS} & \rot{SONAR} & \rot{WUKNG} & \rot{Micro} & \rot{Macro} \\
    \midrule
    Residual (AASIST) & 0.21 & 0.43 & \best{1.55} & \best{0.71} & \best{0.96} & \best{1.84} & \best{15.35} & 7.38 & 12.66 & 0.18 & 12.36 & \best{0.00} & \best{0.00} & \best{0.09} & \best{4.83} & 1.15 & \best{0.00} & 0.18 & 7.64 & 6.77 & \best{4.31} \\
    Res2Net (AASIST2) & 0.24 & 0.46 & 1.92 & 0.88 & 1.49 & 1.98 & 18.13 & \best{6.13} & \best{11.55} & 0.27 & 11.62 & \best{0.00} & \best{0.00} & 0.20 & 8.41 & 1.26 & \best{0.00} & \best{0.10} & 7.83 & 6.98 & 4.60 \\
    ConvNeXt (ours) & 0.38 & 0.59 & 1.60 & \best{0.71} & 1.29 & 2.22 & 15.89 & 6.26 & 14.07 & \best{0.17} & \best{11.48} & \best{0.00} & 0.02 & \best{0.09} & 5.54 & \best{1.12} & \best{0.00} & 0.30 & \best{7.35} & \best{6.47} & 4.39 \\
    \bottomrule
  \end{tabular}
\end{table}

\paragraph{ConvNeXt is best on the pooled test set} ConvNeXt gives the lowest test micro EER, 6.47\% against 6.77\%
for the residual encoder, for only 0.17\,M extra parameters. On the smaller sets the two encoders trade places, and on test macro EER and on
development data they are practically equal. We keep ConvNeXt because it helps where it matters most, and it becomes
the encoder of AASIST4 (\cref{sec:model-arch}).

\begin{tcolorbox}[colback=tr-tint, colframe=tr-accent, boxrule=0pt, leftrule=2pt, arc=0pt, left=6pt, right=6pt,
  top=4pt, bottom=4pt]
\small\textsf{\textbf{\color{tr-accent}Why ASVspoof~5 and VoiceWukong matter.}}\enspace These are among the largest and
hardest test sets: many recent generators, codecs, channels and post-processing. When two back-ends are otherwise
equal, a gain here decides, because this is what a deployed detector meets.
\end{tcolorbox}

\paragraph{Res2Net does not help} The AASIST2 encoder is the worst of the three on both test aggregates
(6.98\% micro, 4.60\% macro) and on development data. Its largest losses are on the Russian benchmark RUHRD (8.41 vs
4.83\%) and the ADD~2022 evaluation set (18.13 vs 15.35\%); it is best only on both ADD~2023 rounds and SONAR. Multi-scale
processing does not add much on top of SSL features, which already summarise a wide context.

\takeaway{With comparable results elsewhere, the ConvNeXt encoder wins on the hardest sets, ASVspoof~5 and VoiceWukong,
and is kept; the Res2Net encoder of AASIST2 does not help.}

\subsubsection{Graph back-end: width and depth}
\label{sec:study-branches}
The last part of the back-end is the graph itself: the heterogeneous stacking graph attention layers (HS-GAL) that
combine temporal and spectral nodes, organised into parallel branches whose outputs are merged before the classifier
(\cref{sec:model-arch}). Starting from the back-end selected so far (four branches of two HS-GAL layers, ConvNeXt
encoder, weighted XLS-R~300M; \emph{Baseline} in \cref{tab:study-branches}), we change one aspect of the graph at a time:
\begin{itemize}
  \item \textbf{Attention type.} \emph{+ MHSA} replaces the graph attention of every HS-GAL and of the first
    graph layers with standard multi-head self-attention (8 heads) over the nodes, with a cross-attention for the
    master node. This tests whether the hand-designed heterogeneous attention of AASIST is needed, or whether a generic
    Transformer attention can learn the same interactions.
  \item \textbf{Branch fusion.} The baseline merges branches by an element-wise maximum. \emph{+ Learnable fusion}
    replaces it with multi-head attention across the branch outputs (separately for temporal, spectral and master
    nodes) followed by layer normalisation, as proposed in our earlier work~\citep{viakhirev2025scalableaasistrefininggraph}.
  \item \textbf{Depth.} Each branch gets three or four HS-GAL layers instead of two. The third layer is added after
    graph pooling, the fourth before it; outputs of all layers after pooling are summed as residuals.
  \item \textbf{Width.} With three layers per branch, the number of parallel branches grows from 4 to 8 and 16.
\end{itemize}

\begin{table}[!htbp]
  \centering
  \caption{Changing the graph back-end: attention, fusion, depth and width, all with the weighted XLS-R~300M front-end and
    the ConvNeXt encoder. B${\times}$L: number of branches $\times$ HS-GAL layers per branch. Params: back-end size,
    millions. EER (\%); best per column highlighted.}
  \label{tab:study-branches}
  \scriptsize
  \setlength{\tabcolsep}{1.9pt}
  \newcommand{\rot}[1]{\rotatebox{90}{#1}}
  \begin{tabular}{@{}l c r | rr | r r r r r r r r r r r r r r r | rr@{}}
    \toprule
    & & & \multicolumn{2}{c|}{\textbf{Dev}} & \multicolumn{15}{c|}{\textbf{Test sets}} & \multicolumn{2}{c}{\textbf{Test}} \\
    \textbf{Variant} & \rot{B${\times}$L} & \rot{Params (M)} & \rot{Micro} & \rot{Macro} & \rot{AD2R1} & \rot{AD2R2} & \rot{AD2EV} & \rot{AD3R1} & \rot{AD3R2} & \rot{AS19E} & \rot{AS24E} & \rot{CDTED} & \rot{DFDTS} & \rot{EMFTS} & \rot{RUHRD} & \rot{ITWLD} & \rot{LSVTS} & \rot{SONAR} & \rot{WUKNG} & \rot{Micro} & \rot{Macro} \\
    \midrule
    Baseline & $4{\times}2$ & 0.59 & 1.60 & 0.71 & 1.29 & 2.22 & 15.89 & 6.26 & 14.07 & \best{0.17} & 11.48 & \best{0.00} & 0.02 & 0.09 & 5.54 & 1.12 & \best{0.00} & 0.30 & 7.35 & 6.47 & 4.39 \\
    + MHSA & $4{\times}2$ & 0.76 & 2.21 & 0.95 & 1.15 & 2.16 & 16.92 & 7.79 & 16.55 & 0.41 & 11.28 & \best{0.00} & \best{0.00} & 0.38 & 13.29 & 1.15 & \best{0.00} & 0.21 & 7.21 & 6.90 & 5.23 \\
    + Learnable fusion & $4{\times}2$ & 0.61 & 2.60 & 1.07 & 1.19 & 1.89 & 16.96 & 6.12 & \best{10.40} & 0.41 & 15.22 & \best{0.00} & \best{0.00} & 0.20 & \best{2.65} & 1.29 & 0.03 & 0.38 & 8.59 & 7.96 & 4.36 \\
    \midrule
    Deeper & $4{\times}3$ & 0.63 & \best{1.22} & \best{0.54} & \best{0.93} & 1.70 & 15.92 & 7.12 & 12.70 & 0.20 & 12.14 & \best{0.00} & \best{0.00} & \best{0.04} & 4.54 & 1.12 & \best{0.00} & 0.18 & 6.74 & 6.27 & 4.22 \\
    Deeper & $4{\times}4$ & 0.76 & 1.52 & 0.71 & 1.06 & 2.06 & 16.02 & 5.51 & 11.23 & 0.31 & 12.64 & \best{0.00} & \best{0.00} & 0.09 & 3.67 & \best{1.03} & \best{0.00} & 0.24 & 7.20 & 6.63 & \best{4.07} \\
    \midrule
    \begin{tabular}[c]{@{}l@{}}Deeper + wider\\(AASIST4)\end{tabular} & $8{\times}3$ & 0.78 & 1.66 & 0.70 & 0.97 & \best{1.26} & 17.34 & \best{5.05} & 13.31 & 0.27 & \best{10.70} & \best{0.00} & \best{0.00} & 0.35 & 6.16 & 1.20 & 0.03 & \best{0.16} & \best{6.73} & \best{6.09} & 4.24 \\
    Deeper + wider & $16{\times}3$ & 1.09 & 1.74 & 0.71 & 1.56 & 2.33 & \best{15.81} & 7.11 & 12.34 & 0.18 & 12.94 & \best{0.00} & \best{0.00} & 0.06 & 4.95 & 1.08 & \best{0.00} & 0.28 & 7.59 & 7.16 & 4.42 \\
    \bottomrule
  \end{tabular}
\end{table}

\paragraph{Depth and width help, up to a point} Adding a third HS-GAL layer to each branch improves all the aggregates
at almost no extra cost, and gives the best development EER in this study. A fourth layer does not help further. Doubling
the branches from four to eight then gives the best pooled test EER, 6.09\% against 6.47\% for the baseline, and the best
results on ASVspoof~5 and VoiceWukong, the same pattern that decided the encoder (\cref{sec:study-encoder}). Sixteen
branches are too many: the model becomes worse than the baseline. We keep 8 branches of 3 layers, which is the back-end of
AASIST4.

\paragraph{Generic attention and learned fusion hurt} Replacing the heterogeneous graph attention with standard
multi-head self-attention makes every aggregate worse, mostly because of a large loss on the Russian set RUHRD. Learnable
fusion of the branches wins on a couple of sets but loses clearly on ASVspoof~5 and on the pooled test set. The simple
maximum over branches generalises better.

\paragraph{Caveats} Several differences between neighbouring rows are small; we read the table as a trend (deeper and somewhat wider helps, generic replacements do not) rather
than as a ranking of every row. The study uses XLS-R~300M; AASIST4 moves the selected back-end to W2V-BERT~2.0
(\cref{sec:study-family}).

\takeaway{Make the graph deeper (3 HS-GAL layers) and wider (8 branches), but not wider still; keep the heterogeneous
graph attention and the maximum fusion of AASIST.}

\subsection{The front-end}
\label{sec:study-frontend}

\subsubsection{Layer aggregation}
\label{sec:study-aggregation}
A self-supervised encoder produces one representation per layer. Earlier layers keep more of the acoustic
signal, while later layers, up to the last one, are more contextual and closer to the pre-training objective, and spoofing artefacts need not live
in the last one. Prior work on SSL-based detectors therefore combines several layers~\citep{xlsr_sls,stourbe24_asvspoof}.
We compare three ways of turning the 25 hidden states (the input embedding and the 24 encoder layers, for both XLS-R and
W2V-BERT) into the input of the bridge:
\begin{itemize}
  \item \textbf{Last layer}: only the output of the final layer, as in SSL-AASIST;
  \item \textbf{Weighted}: a softmax-normalised weighted sum of all 25 hidden states, with one trainable logit per layer
    (25 parameters, initialised to zero, so training starts from a plain average);
  \item \textbf{Gated}: utterance-dependent weights. The mean and standard deviation over time of each layer are projected
    to 256 dimensions with ReLU, averaged over layers into an utterance embedding, and mapped to a softmax over the 25
    layers (0.53\,M parameters). Each utterance thus gets its own mixture of layers.
\end{itemize}
The main comparison uses XLS-R~300M with the AASIST back-end of \cref{sec:study-classifier}. We repeat the last-layer
versus weighted comparison on the final configuration, W2V-BERT~2.0 with the AASIST4 back-end, to check that the choice
still holds there.

\begin{table}[!htbp]
  \centering
  \caption{Layer aggregation of the SSL front-end, on two front-end and back-end pairs. EER (\%); micro: one EER over all
    trials of the group pooled; macro: mean of the per-set EERs. Highlighted: best per column within each block.}
  \label{tab:study-aggregation}
  \scriptsize
  \setlength{\tabcolsep}{2.1pt}
  \newcommand{\rot}[1]{\rotatebox{90}{#1}}
  \begin{tabular}{@{}l | rr | r r r r r r r r r r r r r r r | rr@{}}
    \toprule
    & \multicolumn{2}{c|}{\textbf{Dev}} & \multicolumn{15}{c|}{\textbf{Test sets}} & \multicolumn{2}{c}{\textbf{Test}} \\
    \textbf{Aggregation} & \rot{Micro} & \rot{Macro} & \rot{AD2R1} & \rot{AD2R2} & \rot{AD2EV} & \rot{AD3R1} & \rot{AD3R2} & \rot{AS19E} & \rot{AS24E} & \rot{CDTED} & \rot{DFDTS} & \rot{EMFTS} & \rot{RUHRD} & \rot{ITWLD} & \rot{LSVTS} & \rot{SONAR} & \rot{WUKNG} & \rot{Micro} & \rot{Macro} \\
    \midrule
    \multicolumn{20}{@{}l}{\textit{XLS-R~300M, AASIST back-end ($4{\times}2$, residual encoder)}} \\
    Last layer & 2.38 & 1.09 & 0.94 & 1.80 & \best{15.21} & 6.43 & 12.97 & \best{0.16} & 14.06 & \best{0.00} & 0.02 & 0.42 & \best{4.12} & 1.46 & 0.01 & 1.03 & \best{7.29} & 7.31 & 4.39 \\
    Weighted & \best{1.55} & \best{0.71} & 0.96 & 1.84 & 15.35 & 7.38 & \best{12.66} & 0.18 & \best{12.36} & \best{0.00} & \best{0.00} & 0.09 & 4.83 & 1.15 & \best{0.00} & 0.18 & 7.64 & \best{6.77} & \best{4.31} \\
    Gated & 1.75 & 0.74 & \best{0.73} & \best{1.50} & 16.87 & \best{5.34} & 12.90 & 0.21 & 13.47 & \best{0.00} & \best{0.00} & \best{0.07} & 4.58 & \best{1.13} & \best{0.00} & \best{0.16} & 8.11 & 7.34 & 4.34 \\
    \midrule
    \multicolumn{20}{@{}l}{\textit{W2V-BERT~2.0, AASIST4 back-end ($8{\times}3$, ConvNeXt encoder)}} \\
    Last layer & \best{1.04} & \best{0.51} & 0.61 & 0.67 & 8.85 & 1.67 & \best{3.77} & 0.06 & 10.82 & \best{0.00} & \best{0.00} & \best{0.00} & \best{0.97} & 1.06 & \best{0.00} & 1.28 & \best{4.49} & 4.06 & 2.28 \\
    Weighted (AASIST4) & 1.07 & 0.57 & \best{0.54} & \best{0.55} & \best{8.09} & \best{0.97} & 3.96 & \best{0.05} & \best{10.34} & \best{0.00} & \best{0.00} & 0.01 & 0.98 & \best{0.98} & 0.08 & \best{1.14} & 4.51 & \best{4.05} & \best{2.15} \\
    \bottomrule
  \end{tabular}
\end{table}

\paragraph{Weighting helps on XLS-R} Combining all layers beats the last layer on development data and on the pooled
test set, 6.77\% against 7.31\%, for only 25 extra parameters. As in the back-end study, most of the gain is on
ASVspoof~5. Gated aggregation fits the development data better than the last layer but does not generalise: on test it
is no better, while adding 0.53\,M parameters.

\paragraph{On W2V-BERT the effect is smaller} With the stronger front-end and the AASIST4 back-end, weighted and
last-layer features are tied on the pooled test set and on development data. The weighted variant is slightly better on
test macro EER and on several hard sets, including ASVspoof~5, so we keep it in AASIST4.

\paragraph{The learned weights stay uniform} In both trained models the layer weights barely move from their
initialisation: they range from 0.039 to 0.041 for XLS-R and from 0.038 to
0.041 for W2V-BERT, against 0.040 for a uniform average. The slight maximum is in the middle of the network (layer~14 in
both).

\paragraph{Caveats} The XLS-R and W2V-BERT blocks use different back-ends and are not
compared with each other here; the front-end comparison is in \cref{sec:study-family}.

\takeaway{Use all SSL layers, not only the last one: an (effectively uniform) average helps on XLS-R and on the hard
sets, while utterance-dependent gating does not generalise.}

\subsubsection{Front-end family}
\label{sec:study-family}
With the back-end fixed, we ask which pre-trained encoder gives the best features for spoofing detection. Most SSL-based
detectors use XLS-R~\citep{wav2vec_xlsr}, but newer speech encoders are trained on more data, more languages and with
different objectives. We keep the final back-end (8 branches of 3 HS-GAL layers, ConvNeXt encoder) and the MLP bridge to
128 channels, fine-tune the whole model with the recipe of \cref{sec:model-train}, and change only the front-end. The
candidates fall into three groups:
\begin{itemize}
  \item \textbf{Self-supervised and ASR speech encoders.} XLS-R~300M (wav2vec~2.0, 128 languages) with weighted layers,
    the reference from \cref{sec:study-branches}; the 300M wav2vec~2.0 encoder of Omnilingual ASR~\citep{omnilingualasr},
    pre-trained on over 1{,}600 languages; and W2V-BERT~2.0~\citep{seamless}, the Conformer encoder of
    SeamlessM4T, pre-trained on 4.5\,M hours in 143 languages with contrastive and masked-prediction objectives, used both
    with its last layer and with weighted layers.
  \item \textbf{Encoders from multimodal models.} The USM audio encoder~\citep{usm} as released with Gemma~3n, a
    Conformer trained for speech recognition and understanding; and the audio encoder (AuT) of Qwen3-Omni~\citep{qwen3omni},
    trained as the listening part of a multimodal language model.
  \item \textbf{Speaker-verification encoders.} ReDimNet-B6~\citep{redimnet}, trained on VoxCeleb2, and
    SimAM-ResNet-100 trained on VoxBlink2~\citep{voxblink2}. These are small (13\,M parameters) and trained to model the
    speaker, which may also capture voice-quality artefacts of synthesis. Their frame-level feature maps are flattened
    and passed to the same bridge. Both use the AASIST+ variant of the back-end.
\end{itemize}

\begin{table}[!htbp]
  \centering
  \caption{Front-end family, with the AASIST4 back-end ($8{\times}3$ branches, ConvNeXt encoder) and the MLP bridge.
    Size: front-end parameters, in billions; wtd.: weighted layers. EER (\%); micro: one EER over all trials of the group pooled; macro: mean of
    the per-set EERs. $^\dagger$\,Back-end with size-matched MLP projections (AASIST+ style, \cref{sec:study-classifier}).
    Highlighted: best per column.}
  \label{tab:study-family}
  \scriptsize
  \setlength{\tabcolsep}{1.9pt}
  \newcommand{\rot}[1]{\rotatebox{90}{#1}}
  \begin{tabular}{@{}l r | rr | r r r r r r r r r r r r r r r | rr@{}}
    \toprule
    & & \multicolumn{2}{c|}{\textbf{Dev}} & \multicolumn{15}{c|}{\textbf{Test sets}} & \multicolumn{2}{c}{\textbf{Test}} \\
    \textbf{Front-end} & \rot{Size (B)} & \rot{Micro} & \rot{Macro} & \rot{AD2R1} & \rot{AD2R2} & \rot{AD2EV} & \rot{AD3R1} & \rot{AD3R2} & \rot{AS19E} & \rot{AS24E} & \rot{CDTED} & \rot{DFDTS} & \rot{EMFTS} & \rot{RUHRD} & \rot{ITWLD} & \rot{LSVTS} & \rot{SONAR} & \rot{WUKNG} & \rot{Micro} & \rot{Macro} \\
    \midrule
    \multicolumn{21}{@{}l}{\textit{Self-supervised and ASR speech encoders}} \\
    XLS-R 300M (wtd.) & 0.32 & 1.66 & 0.70 & 0.97 & 1.26 & 17.34 & 5.05 & 13.31 & 0.27 & 10.70 & \best{0.00} & \best{0.00} & 0.35 & 6.16 & 1.20 & 0.03 & \best{0.16} & 6.73 & 6.09 & 4.24 \\
    OmniASR 300M & 0.32 & 3.76 & 1.54 & 1.13 & 1.57 & 14.52 & 4.37 & 14.92 & 1.10 & 15.67 & \best{0.00} & 0.13 & 0.93 & 5.50 & 1.56 & 0.06 & 1.44 & 9.75 & 8.68 & 4.84 \\
    W2V-BERT 2.0 & 0.58 & \best{1.04} & \best{0.51} & 0.61 & 0.67 & 8.85 & 1.67 & 3.77 & 0.06 & 10.82 & \best{0.00} & \best{0.00} & \best{0.00} & 0.97 & 1.06 & \best{0.00} & 1.28 & \best{4.49} & 4.06 & 2.28 \\
    \begin{tabular}[c]{@{}l@{}}W2V-BERT 2.0\\(wtd., AASIST4)\end{tabular} & 0.58 & 1.07 & 0.57 & 0.54 & \best{0.55} & \best{8.09} & \best{0.97} & 3.96 & \best{0.05} & \best{10.34} & \best{0.00} & \best{0.00} & 0.01 & 0.98 & \best{0.98} & 0.08 & 1.14 & 4.51 & \best{4.05} & \best{2.15} \\
    \midrule
    \multicolumn{21}{@{}l}{\textit{Encoders from multimodal models}} \\
    USM (Gemma~3n) & 0.68 & 2.14 & 0.99 & 0.69 & 0.90 & 10.64 & 2.12 & 5.74 & 0.08 & 12.91 & 0.05 & \best{0.00} & \best{0.00} & 1.95 & 9.15 & 0.04 & 12.74 & 5.58 & 5.22 & 4.17 \\
    Qwen3-Omni AuT & 0.6 & 4.20 & 1.50 & \best{0.53} & 1.26 & 14.16 & 2.48 & 4.53 & 1.06 & 18.98 & \best{0.00} & \best{0.00} & 0.06 & \best{0.01} & 4.14 & 0.19 & 0.41 & 6.16 & 7.22 & 3.60 \\
    \midrule
    \multicolumn{21}{@{}l}{\textit{Speaker-verification encoders}} \\
    ReDimNet-B6$^\dagger$ & 0.013 & 3.10 & 1.53 & 0.91 & 1.06 & 10.11 & 0.98 & \best{3.72} & 0.27 & 14.50 & 0.01 & 0.12 & 0.08 & 0.98 & 4.37 & 0.19 & 5.42 & 6.61 & 6.53 & 3.29 \\
    SimAM-ResNet-100$^\dagger$ & 0.013 & 25.67 & 11.77 & 14.51 & 17.11 & 38.55 & 19.62 & 40.93 & 7.38 & 38.52 & 13.35 & 2.44 & 6.48 & 17.46 & 43.51 & 16.33 & 23.23 & 37.50 & 34.21 & 22.46 \\
    \bottomrule
  \end{tabular}
\end{table}

\paragraph{W2V-BERT~2.0 is the best front-end} Both W2V-BERT variants lead by a wide margin: the weighted one reaches
4.05\% test micro EER against 6.09\% for XLS-R~300M with the same back-end, a third fewer errors. They are also best on
test macro EER and on development data. The gain is broad rather than concentrated on one benchmark: W2V-BERT improves on
XLS-R on almost every hard set, including ADD~2022, ADD~2023, ASVspoof~5 and VoiceWukong. This is the largest effect in
the whole study: changing the front-end moves the pooled test EER far more than any change inside the back-end
(\cref{tab:study-branches}).

\paragraph{Scale and data alone do not decide} The ranking does not follow encoder size. USM is the largest front-end
(0.68\,B) and is second on the pooled test set, but it collapses on In-the-Wild (9.15\%) and SONAR (12.74\%). OmniASR
has the same architecture and size as XLS-R~300M and far broader language coverage, yet it is worse on almost every set
(8.68\% test micro). The Qwen3-Omni encoder is excellent on RUHRD (0.01\%) and the ADD sets but the worst usable model on
ASVspoof~5 (18.98\%). Each of these encoders has a blind spot; W2V-BERT has no such failure. Size within one family is tested directly in \cref{sec:study-scale}: even at
2--3\,B parameters, XLS-R and OmniASR do not reach W2V-BERT.

\paragraph{Speaker encoders are uneven} ReDimNet-B6 is surprisingly good for its size (13\,M parameters): it is strong
on the ADD sets but weak on ASVspoof~5, In-the-Wild and SONAR. Speaker features therefore carry useful spoofing
information, but they do not generalise as well as large speech encoders. SimAM-ResNet-100 did not train successfully in
our setup, and we draw no conclusions from it.

\paragraph{Caveats} XLS-R uses weighted layers, while OmniASR, USM, Qwen3-Omni and the plain W2V-BERT use their last
layer; \cref{sec:study-aggregation} shows that this choice moves results by much less than the differences here. The
speaker encoders use a larger back-end (3.4 and 7.6\,M parameters). The Qwen3-Omni checkpoint was not kept, so its
size is taken from the released encoder.

\takeaway{The front-end matters most: W2V-BERT~2.0 is the best encoder on almost every test set, and size or language
coverage alone does not predict which encoder will generalise.}

\subsubsection{Front-end scale}
\label{sec:study-scale}
\Cref{sec:study-family} compares encoder families at similar sizes. Here we ask the complementary question: within one
family, does a larger encoder give a better detector? Two families are released in several sizes with the same
architecture and pre-training data. For XLS-R~\citep{wav2vec_xlsr} we compare 300M, 1B and 2B parameters; for the
wav2vec~2.0 encoders of Omnilingual ASR~\citep{omnilingualasr}, 300M, 1B and 3B. All models use the AASIST4 back-end, the
same bridge, data and recipe. The largest encoders are expensive to train, so the XLS-R 1B and 2B runs were limited to 10
and 5 epochs. W2V-BERT~2.0, the front-end of AASIST4, is
given for reference.

\begin{table}[!htbp]
  \centering
  \caption{Front-end scale, with the AASIST4 back-end. Size: front-end parameters, in billions; Layers: last layer or
    weighted layers (wtd.). EER (\%); micro: one EER over all trials of the group pooled; macro: mean of the per-set EERs.
    Highlighted: best per column.}
  \label{tab:study-scale}
  \scriptsize
  \setlength{\tabcolsep}{1.9pt}
  \newcommand{\rot}[1]{\rotatebox{90}{#1}}
  \begin{tabular}{@{}l r c | rr | r r r r r r r r r r r r r r r | rr@{}}
    \toprule
    & & & \multicolumn{2}{c|}{\textbf{Dev}} & \multicolumn{15}{c|}{\textbf{Test sets}} & \multicolumn{2}{c}{\textbf{Test}} \\
    \textbf{Front-end} & \rot{Size (B)} & \rot{Layers} & \rot{Micro} & \rot{Macro} & \rot{AD2R1} & \rot{AD2R2} & \rot{AD2EV} & \rot{AD3R1} & \rot{AD3R2} & \rot{AS19E} & \rot{AS24E} & \rot{CDTED} & \rot{DFDTS} & \rot{EMFTS} & \rot{RUHRD} & \rot{ITWLD} & \rot{LSVTS} & \rot{SONAR} & \rot{WUKNG} & \rot{Micro} & \rot{Macro} \\
    \midrule
    XLS-R 300M & 0.3 & wtd. & 1.66 & 0.70 & 0.97 & 1.26 & 17.34 & 5.05 & 13.31 & 0.27 & 10.70 & \best{0.00} & \best{0.00} & 0.35 & 6.16 & 1.20 & 0.03 & \best{0.16} & 6.73 & 6.09 & 4.24 \\
    XLS-R 1B & 1.0 & last & 1.82 & 0.84 & 0.97 & 2.39 & 14.39 & 7.17 & 14.08 & 0.14 & 9.83 & 0.01 & 0.08 & 0.06 & 7.12 & 2.11 & 0.05 & 0.66 & 6.53 & 5.89 & 4.37 \\
    XLS-R 2B & 2.2 & last & 1.76 & 0.75 & 0.85 & 1.58 & 11.81 & 5.67 & 14.08 & 0.11 & 9.98 & \best{0.00} & \best{0.00} & 0.05 & 1.94 & 1.51 & 0.01 & 0.96 & 6.04 & 5.95 & 3.64 \\
    \midrule
    OmniASR 300M & 0.3 & last & 3.76 & 1.54 & 1.13 & 1.57 & 14.52 & 4.37 & 14.92 & 1.10 & 15.67 & \best{0.00} & 0.13 & 0.93 & 5.50 & 1.56 & 0.06 & 1.44 & 9.75 & 8.68 & 4.84 \\
    OmniASR 1B & 1.0 & wtd. & 1.19 & 0.52 & 0.98 & 1.21 & 12.50 & 2.66 & 8.16 & 0.32 & \best{9.02} & \best{0.00} & \best{0.00} & 0.26 & 5.16 & \best{0.97} & \best{0.00} & 0.18 & 7.64 & 5.71 & 3.27 \\
    OmniASR 3B & 3.0 & wtd. & 1.30 & \best{0.47} & 0.64 & 1.00 & 12.60 & 1.68 & 6.03 & 0.17 & 9.45 & 0.01 & 0.10 & 0.48 & 4.49 & 1.14 & \best{0.00} & 0.25 & 8.89 & 6.10 & 3.13 \\
    \midrule
    W2V-BERT 2.0 (AASIST4) & 0.6 & wtd. & \best{1.07} & 0.57 & \best{0.54} & \best{0.55} & \best{8.09} & \best{0.97} & \best{3.96} & \best{0.05} & 10.34 & \best{0.00} & \best{0.00} & \best{0.01} & \best{0.98} & \best{0.98} & 0.08 & 1.14 & \best{4.51} & \best{4.05} & \best{2.15} \\
    \bottomrule
  \end{tabular}
\end{table}

\paragraph{Scaling XLS-R gives little} From 300M to 2B parameters, a sevenfold increase, test micro EER improves only
from 6.09 to 5.95\%, and the 1B model (5.89\%) is as good as the 2B one. Development EER does not improve
at all (1.66, 1.82 and 1.76\%). The 2B model does reach a clearly lower test macro EER (3.64 vs 4.24\%), mostly from
ADD~2022 (11.81 vs 17.34\%) and RUHRD (1.94 vs 6.16\%), but ASVspoof~5 and VoiceWukong improve only by about 0.7\,pp.

\paragraph{OmniASR gains from 300M to 1B, then saturates} The 1B OmniASR encoder is much better than the 300M one
(5.71 vs 8.68\% test micro), but this step also switches from the last layer to weighted layers. From 1B to 3B, with the
aggregation fixed, test macro EER improves slightly (3.27 to 3.13\%) while test micro EER gets worse (5.71 to 6.10\%),
with VoiceWukong rising from 7.64 to 8.89\%. Tripling the encoder does not pay off.

\paragraph{The family matters more than the size} W2V-BERT~2.0, at 0.6\,B parameters, beats every larger encoder: 4.05\%
test micro EER against 5.71\% for the best scaled model. The only exception is ASVspoof~5, where the 1--3\,B encoders do
slightly better. What an encoder was trained on, and how, matters more than how large it is.

\paragraph{Caveats} The XLS-R 1B and 2B and OmniASR 300M models use the last layer, the others weighted layers; the
aggregation study (\cref{sec:study-aggregation}) suggests this explains part of the OmniASR 300M-to-1B gain but not the
gap to W2V-BERT. The epoch limits of the largest XLS-R models may understate them slightly.

\takeaway{Larger encoders of the same family give small and inconsistent gains; a better-trained 0.6\,B encoder beats
2--3\,B encoders of other families.}

\subsection{Data}
\label{sec:study-data}

\subsubsection{Amount of training data}
\label{sec:study-fraction}
Our mixture is far larger than the training sets of most published detectors (\cref{sec:data}). We ask how much of this
size is actually needed. We train the model with the AASIST4 back-end on XLS-R~300M with 1, 5, 10, 25 and 50\% of the
mixture and compare it with the full-data model. Each fraction is drawn separately from every source dataset with a fixed
seed, so all sources keep their relative share, and the smaller subsets are contained in the larger ones. The 1\% subset
holds about 260 hours, the 10\% subset about 2{,}600 hours. Everything else follows the recipe of
\cref{sec:model-train}, including validation on the full development sets and early stopping, which ended the 1\% and 5\%
runs after about 28k and 40k steps.

\begin{figure}[!htbp]
  \centering
  \includegraphics[width=\linewidth]{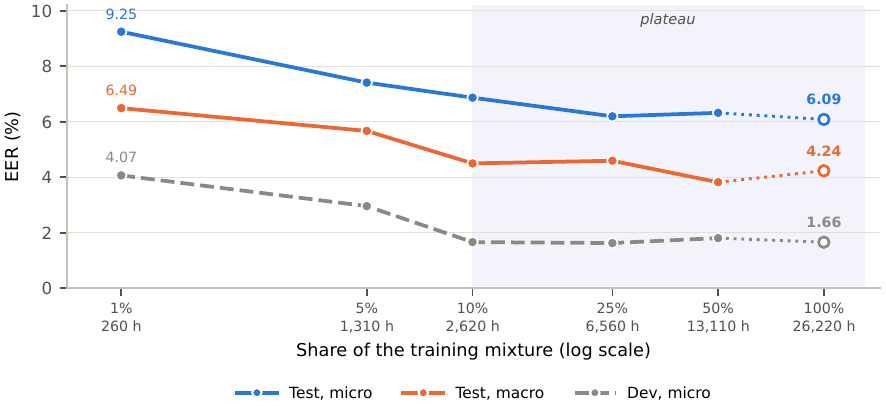}
  \caption{EER against the share of the training mixture used (100\% = 26{,}222\,h): pooled (micro) and
    mean (macro) test EER and pooled development EER. Hollow markers and dotted segments: the 100\% model uses weighted
    layers, the other runs the last layer. Per-set results are in \cref{tab:study-fraction}.}
  \label{fig:data-fraction}
\end{figure}

\begin{table}[!htbp]
  \centering
  \caption{EER (\%) for each share of the training mixture (XLS-R~300M, AASIST4 back-end). Hours: approximate amount of
    training audio. Micro: one EER over all trials of the group pooled; macro: mean of the per-set EERs. Highlighted: best
    per column. $^\ast$\,The 100\% model uses weighted layers, the other runs the last layer.}
  \label{tab:study-fraction}
  \scriptsize
  \setlength{\tabcolsep}{2.0pt}
  \newcommand{\rot}[1]{\rotatebox{90}{#1}}
  \begin{tabular}{@{}l r | rr | r r r r r r r r r r r r r r r | rr@{}}
    \toprule
    & & \multicolumn{2}{c|}{\textbf{Dev}} & \multicolumn{15}{c|}{\textbf{Test sets}} & \multicolumn{2}{c}{\textbf{Test}} \\
    \textbf{Share} & \rot{Hours} & \rot{Micro} & \rot{Macro} & \rot{AD2R1} & \rot{AD2R2} & \rot{AD2EV} & \rot{AD3R1} & \rot{AD3R2} & \rot{AS19E} & \rot{AS24E} & \rot{CDTED} & \rot{DFDTS} & \rot{EMFTS} & \rot{RUHRD} & \rot{ITWLD} & \rot{LSVTS} & \rot{SONAR} & \rot{WUKNG} & \rot{Micro} & \rot{Macro} \\
    \midrule
    1\% & 260 & 4.07 & 2.54 & 1.24 & 2.62 & 19.76 & 6.76 & 19.54 & 3.32 & 15.63 & 0.06 & 0.13 & 1.42 & 8.22 & 2.87 & 0.27 & 5.53 & 10.01 & 9.25 & 6.49 \\
    5\% & 1{,}310 & 2.96 & 1.55 & 0.88 & 2.52 & 19.47 & 8.77 & 17.22 & 1.38 & 12.79 & 0.06 & 0.02 & 0.53 & 8.30 & 1.90 & 0.24 & 2.99 & 8.03 & 7.41 & 5.67 \\
    10\% & 2{,}620 & 1.66 & 0.80 & 0.72 & 1.94 & 16.41 & 6.53 & 14.15 & 0.35 & 14.00 & \best{0.00} & \best{0.00} & 0.04 & \best{3.21} & 1.26 & 0.07 & 1.49 & 7.34 & 6.87 & 4.50 \\
    25\% & 6{,}560 & \best{1.63} & 0.83 & 0.48 & 1.97 & 16.06 & 8.33 & 16.25 & 0.38 & 11.99 & \best{0.00} & 0.02 & 0.06 & 5.51 & \best{1.17} & \best{0.00} & 0.46 & \best{6.25} & 6.20 & 4.60 \\
    50\% & 13{,}110 & 1.81 & 0.87 & \best{0.47} & 1.47 & \best{13.62} & 5.80 & \best{10.40} & \best{0.26} & 12.20 & \best{0.00} & \best{0.00} & \best{0.03} & 4.21 & 1.33 & \best{0.00} & 0.75 & 6.80 & 6.32 & \best{3.82} \\
    100\%$^\ast$ & 26{,}220 & 1.66 & \best{0.70} & 0.97 & \best{1.26} & 17.34 & \best{5.05} & 13.31 & 0.27 & \best{10.70} & \best{0.00} & \best{0.00} & 0.35 & 6.16 & 1.20 & 0.03 & \best{0.16} & 6.73 & \best{6.09} & 4.24 \\
    \bottomrule
  \end{tabular}
\end{table}

\paragraph{Most of the gain comes from the first 10\%} Going from 1\% to 10\% of the data, a tenfold increase, lowers the
pooled test EER from 9.25 to 6.87\% and the pooled development EER from 4.07 to 1.66\%
(\cref{fig:data-fraction}). The next tenfold increase, from 10\% to 100\%, adds only 0.8\,pp on test (6.87 to 6.09\%)
and nothing on development data. On aggregate numbers, the model is close to saturation at about 2{,}600 hours, a tenth
of the mixture.

\paragraph{The hard sets keep improving} The aggregates hide a split between test sets (\cref{tab:study-fraction}). The
easy sets --- LibriSeVoc, DFADD, CD-ADD, EmoFake and ASVspoof~2019 --- are solved with 5--10\% of the data. The ADD sets
and RUHRD do not follow a clear trend: their best results come from different fractions, and ADD~2022 evaluation is
better at 50\% (13.6\%) than at 100\% (17.3\%). In contrast, the sets with the most varied attacks and channel conditions
improve steadily with more data: ASVspoof~5 from 14.0\% at 10\% to 10.7\% at 100\%, SONAR from 1.5 to 0.16\%, and
VoiceWukong from 7.3 to 6.2--6.7\%. On ASVspoof~5 and SONAR the full mixture gives the best result of all runs. The
amount of data matters little for benchmarks close to the training distribution and most for the hardest, most diverse
ones --- the same sets that decided the architecture choices in \cref{sec:study-head}.

\paragraph{Caveats} The fraction runs use the last layer of XLS-R, while the 100\% model uses weighted layers; on XLS-R
this choice alone moves test micro EER by about 0.5\,pp (\cref{sec:study-aggregation}), so part of the last step in
\cref{fig:data-fraction} comes from aggregation rather than data. The study uses XLS-R~300M; we did not repeat it with
W2V-BERT.

\takeaway{A tenth of the mixture gives most of the aggregate gain, but the hardest benchmarks, ASVspoof~5 and SONAR,
keep improving up to the full data.}

\subsubsection{Same architecture, different data}
\label{sec:study-samearch}
Released SSL-based detectors often perform poorly outside their training corpora (\cref{sec:arena}). Is that a
limitation of their architectures, or of the data they were trained on? Several public checkpoints share their
architecture with models we trained in this study, which isolates the effect of the training data. We compare three
pairs, all scored with the same protocol on the same test sets:
\begin{itemize}
  \item \textbf{XLS-R~300M + AASIST}: Wav2Vec2-AASIST~\citep{Tak2022wav2vec}, trained on ASVspoof~2019 LA with RawBoost,
    against our model of \cref{sec:study-classifier};
  \item \textbf{XLS-R~300M + AASIST3}: the released AASIST3 checkpoint~\citep{aasist3} against our AASIST3 model of
    \cref{sec:study-lr};
  \item \textbf{XLS-R~300M with all layers}, a looser match: XLSR+SLS~\citep{xlsr_sls}, trained on ASVspoof~2019 LA,
    and AI4TRUST-300M~\citep{ai4trust} both combine all XLS-R layers, but with back-ends other than AASIST; we compare
    them with our weighted XLS-R~300M + AASIST model (\cref{sec:study-aggregation}).
\end{itemize}

\begin{table}[!htbp]
  \centering
  \caption{Same architecture, different training data: released checkpoints against our models of the same design.
    EER (\%); micro: one EER over all trials of the group pooled; macro: mean of the per-set EERs. Highlighted: best per
    column within each block. Development sets are in-domain for our models only, so the test columns are the fair
    comparison. $^\dagger$\,Looser match: same front-end and all-layer features, different back-ends. Data: 19LA = ASVspoof~2019 LA, AS5 = ASVspoof~5, A3mix = ASVspoof~2019 LA, ASVspoof~5, MLAAD and M-AILABS, AI4T = AI4TRUST data,
    ours = our mixture.}
  \label{tab:study-samearch}
  \scriptsize
  \setlength{\tabcolsep}{1.5pt}
  \newcommand{\rot}[1]{\rotatebox{90}{#1}}
  \begin{tabular}{@{}l l | rr | r r r r r r r r r r r r r r r | rr@{}}
    \toprule
    & & \multicolumn{2}{c|}{\textbf{Dev}} & \multicolumn{15}{c|}{\textbf{Test sets}} & \multicolumn{2}{c}{\textbf{Test}} \\
    \textbf{Model} & \textbf{Data} & \rot{Micro} & \rot{Macro} & \rot{AD2R1} & \rot{AD2R2} & \rot{AD2EV} & \rot{AD3R1} & \rot{AD3R2} & \rot{AS19E} & \rot{AS24E} & \rot{CDTED} & \rot{DFDTS} & \rot{EMFTS} & \rot{RUHRD} & \rot{ITWLD} & \rot{LSVTS} & \rot{SONAR} & \rot{WUKNG} & \rot{Micro} & \rot{Macro} \\
    \midrule
    \multicolumn{21}{@{}l}{\textit{XLS-R~300M + AASIST}} \\
    Wav2Vec2-AASIST & 19LA & 6.06 & 11.50 & 20.63 & 21.47 & 38.45 & 19.94 & 23.49 & \best{0.15} & 20.00 & 3.58 & 12.29 & 4.65 & 34.96 & 8.31 & 2.68 & 28.37 & 18.18 & 18.93 & 17.14 \\
    Ours & ours & \best{2.38} & \best{1.09} & \best{0.94} & \best{1.80} & \best{15.21} & \best{6.43} & \best{12.97} & 0.16 & \best{14.06} & \best{0.00} & \best{0.02} & \best{0.42} & \best{4.12} & \best{1.46} & \best{0.01} & \best{1.03} & \best{7.29} & \best{7.31} & \best{4.39} \\
    \midrule
    \multicolumn{21}{@{}l}{\textit{XLS-R~300M + AASIST3}} \\
    AASIST3 & A3mix & 28.69 & 31.84 & 36.58 & 37.35 & 47.19 & 41.33 & 55.72 & 27.58 & 41.00 & 37.09 & 17.97 & 25.42 & 10.97 & 39.63 & 40.09 & 35.84 & 38.80 & 42.32 & 35.51 \\
    Ours & ours & \best{2.00} & \best{0.94} & \best{0.73} & \best{1.81} & \best{15.19} & \best{6.50} & \best{14.48} & \best{0.72} & \best{13.82} & \best{0.00} & \best{0.12} & \best{0.29} & \best{3.61} & \best{0.96} & \best{0.04} & \best{1.47} & \best{7.43} & \best{7.70} & \best{4.48} \\
    \midrule
    \multicolumn{21}{@{}l}{\textit{XLS-R~300M, all layers$^\dagger$}} \\
    XLSR+SLS & 19LA & 4.99 & 8.00 & 14.39 & 15.74 & 33.95 & 19.37 & 21.10 & 0.23 & 17.69 & 3.85 & 7.44 & 0.60 & 38.85 & 7.45 & 1.86 & 24.14 & 16.96 & 16.29 & 14.91 \\
    AI4TRUST 300M & AI4T & 13.69 & 12.40 & 15.37 & 16.30 & 42.48 & 14.52 & 24.24 & 5.43 & 39.38 & 4.95 & 10.65 & 10.06 & 14.88 & 4.35 & 11.16 & 17.91 & 38.83 & 30.81 & 18.03 \\
    Ours (wtd.) & ours & \best{1.55} & \best{0.71} & \best{0.96} & \best{1.84} & \best{15.35} & \best{7.38} & \best{12.66} & \best{0.18} & \best{12.36} & \best{0.00} & \best{0.00} & \best{0.09} & \best{4.83} & \best{1.15} & \best{0.00} & \best{0.18} & \best{7.64} & \best{6.77} & \best{4.31} \\
    \bottomrule
  \end{tabular}
\end{table}

\paragraph{The same architecture, trained on our data, is two to five times better}
In every pair, our model has a much lower test EER (\cref{tab:study-samearch}). With XLS-R~300M and AASIST, the pooled
test EER falls from 18.93\% to 7.31\%. The released models do well on ASVspoof~2019, the data they were trained on, but
fail on new corpora such as the Russian set RUHRD, ASVspoof~5 and SONAR. Our models of the same design stay below 16\%
on every test set. The released AASIST3 is close to chance in our run, even on ASVspoof~2019, which it was trained
on; this more likely reflects a preprocessing mismatch than the model (\cref{sec:results-comparison}), so we leave
this pair out of the ratio. The other three pairs give 2.4 to 4.6 times lower pooled test EER.

\paragraph{What this means} Within one architecture, changing the training data moves test EER by 10\,pp or more, while
the variants of the AASIST back-end in \cref{sec:study-head} move it by at most about 2\,pp. The gap between released
detectors and AASIST4 is therefore mostly a data effect. This is also visible in the Arena, where the same
W2V2-AASIST architecture ranges from 24.6\% (trained on ASVspoof~2019) to 9.4\% (trained on CodecFake together with
ASVspoof~2019;
\cref{sec:model-family}).

\takeaway{Data, not architecture, explains most of the gap to released systems: the same XLS-R + AASIST design trained on
our mixture is two to five times better on unseen test sets.}

\subsection{Cross-architecture transfer}
\label{sec:study-transfer}

\subsubsection{Setup}
\label{sec:study-transfer-setup}
The public benchmarks used so far mix many generators, and the same generator families often appear in both training and
test data. They therefore cannot tell whether a detector recognises a generator it has never seen. For this study we
regroup the spoofed speech of our mixture by how it was generated and train detectors on controlled subsets of these
groups.

\paragraph{Taxonomy} Every spoofed utterance is assigned to one of four families according to the system that produced
the waveform (\cref{tab:transfer-taxonomy}). \emph{TTS} covers text-to-speech systems, split into six classes by the
generation paradigm of the acoustic model or end-to-end system: autoregressive RNN, autoregressive LLM-based,
non-autoregressive Transformer, diffusion, flow matching and normalizing flow. \emph{Vocoder} covers copy-synthesis,
where natural speech is re-synthesised by a vocoder alone, split into classical signal-processing vocoders and four
neural classes (autoregressive, GAN, diffusion, flow). A TTS system with a separate vocoder counts as TTS, so the vocoder
family isolates the vocoder artefacts. \emph{Voice conversion} is split into GAN-based, diffusion-based and other
systems. \emph{Codec} contains speech re-synthesised by neural audio codecs (CodecFake) and is not subdivided. A
GAN-based TTS class is defined but has no utterances in our data and is omitted.

\begin{table}[!htbp]
  \centering
  \caption{Generator taxonomy of the transfer study. Train: spoofed utterances used when a class is the only training
    class; Test: spoofed utterances in its test subset. Every test subset is mixed with the same 9{,}302 bona fide
    utterances.}
  \label{tab:transfer-taxonomy}
  \footnotesize
  \setlength{\tabcolsep}{4pt}
  \begin{tabular}{@{}l l p{0.47\linewidth} r r@{}}
    \toprule
    \textbf{Family} & \textbf{Class} & \textbf{Main generators} & \textbf{Train} & \textbf{Test} \\
    \midrule
    TTS & AR RNN & Tacotron~2, TIMIT-TTS, MLAAD and XMAD systems & 50{,}000 & 7{,}176 \\
        & AR LLM & CosyVoice, Fish-Speech, Parler-TTS, XTTS, Bark & 50{,}000 & 7{,}452 \\
        & NAR Transformer & FastSpeech~2, FastPitch & 50{,}000 & 9{,}959 \\
        & Diffusion & Tortoise, Grad-TTS, ProDiff, DiffGAN-TTS & 50{,}000 & 9{,}350 \\
        & Flow matching & Matcha-TTS, F5-TTS & 50{,}000 & 5{,}093 \\
        & Normalizing flow & VITS, Glow-TTS, MMS-TTS & 50{,}000 & 6{,}161 \\
    \midrule
    Vocoder & Classical & Griffin-Lim, WORLD, STRAIGHT (CFAD, CVoiceFake) & 50{,}000 & 10{,}000 \\
            & Neural AR & WaveNet, WaveRNN & 50{,}000 & 9{,}284 \\
            & Neural GAN & HiFi-GAN, MelGAN, Parallel WaveGAN, StyleMelGAN, BigVGAN & 50{,}000 & 10{,}000 \\
            & Neural diffusion & FastDiff, WaveGrad, DiffWave & 50{,}000 & 10{,}000 \\
            & Neural flow & WaveGlow & 40{,}335 & 5{,}051 \\
    \midrule
    Voice conversion & GAN & StarGAN-VC, CycleGAN-VC, EmoFake systems & 50{,}000 & 10{,}000 \\
            & Diffusion & Seed-VC & 50{,}000 & 10{,}000 \\
            & Other & OpenVoice and other VC systems & 50{,}000 & 10{,}000 \\
    \midrule
    Codec & --- & CodecFake codecs & 50{,}000 & 10{,}000 \\
    \bottomrule
  \end{tabular}
\end{table}

\paragraph{Data protocol} Each class is split once into training, validation and test parts (80/10/10) by a hash of the
audio path, so an utterance that belongs to several groupings always falls into the same split. Validation and test
subsets are capped at 10{,}000 spoofed utterances. All runs share the same bona fide data: 200{,}000 utterances for
training and fixed validation and test sets of about 9{,}300 each, drawn from the bona fide part of the mixture.
Differences between runs are therefore caused only by the spoofed training data. When a run trains on several classes,
a budget of 200{,}000 spoofed utterances is divided equally between them (for example $5 \times 40{,}000$ when one of
six TTS classes is held out); if a class is smaller than its share, all shares shrink to its size, so every training
class contributes equally. A run with a single training class uses up to 50{,}000 spoofed utterances.

\paragraph{Detector and evaluation} All runs use the same detector: the AASIST4 back-end on the last layer of
XLS-R~300M, trained with the recipe of \cref{sec:model-train} and the preprocessing of \cref{sec:data-preproc}. The
checkpoint with the lowest EER on all validation subsets pooled is kept. Each test subset (one class, or one full family)
is scored separately against the shared bona fide test set, so every EER in this section measures how well the detector
separates that class from the same bona fide speech. We run two experiments: \emph{leave one out}
(\cref{sec:study-transfer-loo}, 18 runs) and \emph{one versus rest} (\cref{sec:study-transfer-ovr}, 18 runs).

\subsubsection{Leave one out: detecting an unseen architecture}
\label{sec:study-transfer-loo}
\begin{figure}[!htbp]
  \centering
  \includegraphics[width=\linewidth]{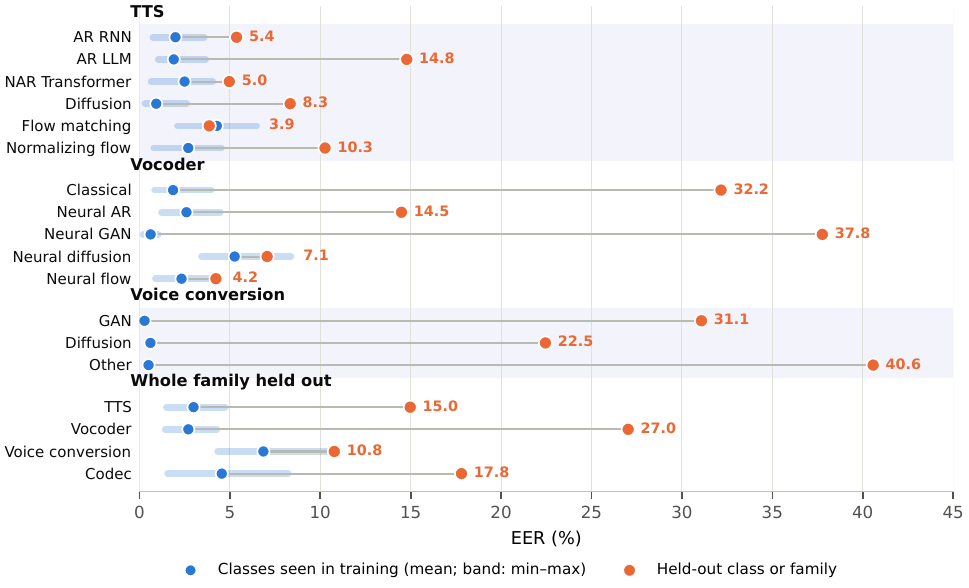}
  \caption{Leave one out. Each row is one training run: blue, EER on the classes (or families) seen in training, mean and
    min--max band; orange, EER on the held-out class (or family). The length of the grey line is the cost of not having
    seen the architecture.}
  \label{fig:transfer-loo}
\end{figure}

The first experiment asks whether training on many known architectures lets a detector catch one it has never seen. In
the \emph{within-family} runs, one class is removed from training and the detector is trained on an equal mix of the
remaining classes of the same family: 6 runs for TTS, 5 for vocoders and 3 for voice conversion. In the
\emph{cross-family} runs, a whole family is removed and the detector is trained on the other three (4 runs). Each run is
evaluated on the held-out class or family and, for comparison, on the classes it was trained on.
\Cref{fig:transfer-loo} shows both numbers for every run; complete results are in \cref{app:transfer}.

\paragraph{Seen architectures are easy} Every run detects the classes it was trained on well: the mean EER on seen classes
is below 5.3\% in all 14 within-family runs and at most 0.7\% for voice conversion. The
held-out class is therefore the only source of difficulty, and the distance between the blue and orange markers measures
how far each architecture is from the others.

\paragraph{Unseen TTS remains detectable} Within TTS the held-out class costs little. Flow matching (3.9\%), NAR
Transformer (5.0\%) and AR RNN (5.4\%) are detected almost as well as the seen classes; diffusion (8.3\%) and normalizing
flow (10.3\%) are harder. The exception is the autoregressive LLM-based class (14.8\%): CosyVoice, Fish-Speech, XTTS
and Bark generate discrete speech tokens and decode them with a neural codec or vocoder, which none of the other TTS
classes do, and this is the class that transfers worst.

\paragraph{Unseen vocoders are hit or miss} Within vocoders the outcome depends on the class. Neural flow (4.2\%) and
neural diffusion (7.1\%) are caught by a detector trained on the other vocoders, and neural AR is borderline (14.5\%).
Classical vocoders (32.2\%) and GAN vocoders (37.8\%) are not: their artefacts are not covered by any other vocoder
class, although the same runs detect the seen vocoders at 0.2--4.0\%. GAN vocoders are also the most common vocoders in
modern TTS pipelines, so this is the case that matters most in practice.

\paragraph{Unseen voice conversion is missed} All three VC classes fail when held out (22.5--40.6\%), while the seen VC
classes stay at or below 0.7\%. Each VC class comes from few systems (diffusion VC from Seed-VC alone), so a VC detector
learns the specific systems rather than voice conversion in general.

\paragraph{A missing family is the largest gap} Holding out a whole family hurts more than holding out one class: the EER
on the missing family rises to 11--27\%, several times higher than when it is in training. The other families still
help partly. Even without any voice conversion data, VC is detected far better than in the within-VC runs, and removing
VC or codec data also makes vocoders harder to detect. Families share some artefacts, so breadth across families helps
all of them.

\subsubsection{One versus rest: which architectures transfer}
\label{sec:study-transfer-ovr}
\begin{figure}[!htbp]
  \centering
  \includegraphics[width=\linewidth]{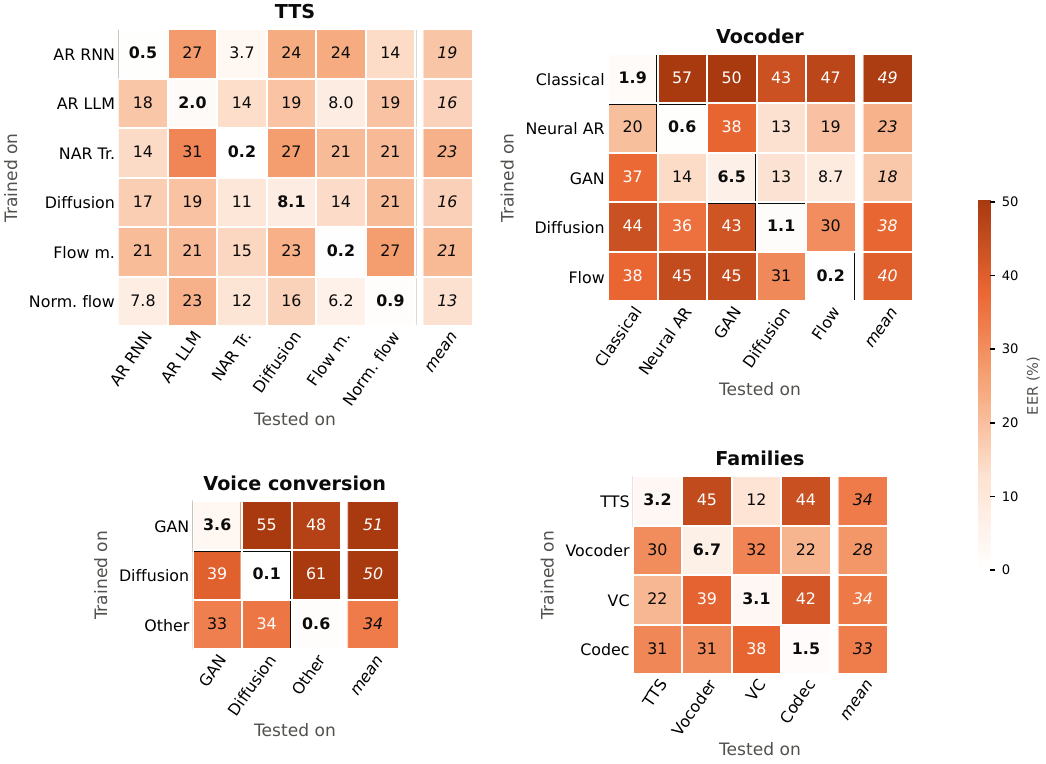}
  \caption{One versus rest: EER (\%) of a detector trained on one class (rows) and tested on each class of the same
    family (columns), and of detectors trained on one whole family (\emph{Families}). Framed diagonal: in-domain test;
    \emph{mean}: mean EER over the other classes of the row. Values above 50\% mean that the detector ranks the unseen
    spoofed class as more genuine than bona fide speech.}
  \label{fig:transfer-ovr}
\end{figure}

The second experiment reverses the question: which architectures teach cues that carry over to others? A detector is
trained on a single class and tested on every class of the same family: 6 runs for TTS, 5 for vocoders and 3 for voice
conversion. A cross-family variant trains on one whole family and tests on all four (4 runs). We report each target
separately rather than the union of all other classes, because a large target class would hide failure on a small one,
and transfer is directional: training on $A$ and testing on $B$ is a different result from the reverse.
\Cref{fig:transfer-ovr} shows the four resulting transfer matrices.

\paragraph{In-domain detection is easy, transfer is not} Every single-class detector finds its own class easily, but
transfer to other classes is much weaker, and weakest within voice conversion. A detector trained on a single
architecture is mostly a detector of that architecture.

\paragraph{Within TTS, transfer is partial and asymmetric} The best source class is normalizing flow (13\% mean
transfer), the worst NAR Transformer (23\%). Some pairs transfer well in one direction only: a detector trained on AR RNN
detects NAR Transformer at 3.7\%, while the reverse gives 14\%; normalizing flow detects flow matching at 6.2\%, the
reverse 27\%. As a target, AR LLM is the hardest class (24\% on average over the other five sources),
consistent with the leave-one-out result (\cref{sec:study-transfer-loo}).

\paragraph{Within vocoders, GAN artefacts are the most general} A detector trained on GAN vocoders transfers best
(18\% mean): it detects flow vocoders at 8.7\%, diffusion vocoders at 13\% and AR vocoders at 14\%. Neural AR
vocoders come second (23\%). Detectors trained on diffusion or flow vocoders transfer poorly (38 and 40\%), and a
detector trained on classical vocoders does not transfer at all (49\%, chance). The asymmetry is strong: GAN to flow
gives 8.7\%, flow to GAN 45\%. This matches the leave-one-out runs, where unseen flow and diffusion vocoders were caught
by the other vocoders but unseen GAN vocoders were not.

\paragraph{Within voice conversion, nothing transfers} Detectors trained on GAN or diffusion VC are at or beyond chance on
the other VC classes (mean 51 and 50\%), and the detector trained on other VC systems reaches 33--34\%. Each VC class is
learned as a set of specific systems.

\paragraph{Across families, TTS helps VC and vocoders help codecs} The family matrix shows two useful directions: a
TTS-trained detector detects voice conversion at 12\%, and a vocoder-trained detector detects codec speech at 22\%. All
other cross-family transfers are 22--45\%. Most modern VC systems share their synthesis back-ends with TTS, and neural
codecs share decoders with neural vocoders, which may explain these two directions.

\subsubsection{Implications}
\label{sec:study-transfer-implications}
\paragraph{Coverage matters more than volume} A detector is reliable on the architectures it has seen and unreliable on
most of those it has not. More utterances of the same architectures cannot close this gap; adding the missing
architecture can. This explains the data results of \cref{sec:study-data}: the test sets that kept improving with more
data, ASVspoof~5 and SONAR, are those with the most varied generators.

\paragraph{Some sources are worth more} Transfer is asymmetric. GAN vocoders, normalizing-flow TTS, and TTS for voice
conversion teach cues that carry over to other classes; classical vocoders and voice conversion do not and must be
covered directly. Voice conversion, vocoders and LLM-based TTS are therefore the first candidates for extending the
training mixture, and the first cases to test before trusting a detector on a new generator.

\paragraph{Caveats} The study uses XLS-R~300M with the last layer, so we expect the patterns, not the absolute EERs, to
carry over to AASIST4. Speaker and content overlap between the training and test parts was not checked, which may make
in-domain results optimistic.

\takeaway{A detector generalises to the architectures it was trained on, and only partly beyond them: cover as many
generator families as possible, prioritise sources that transfer, and test on architectures that were never seen.}

\subsection{Augmentations}
\label{sec:study-aug}

\subsubsection{With and without augmentation}
\label{sec:study-aug-onoff}
Our training pipeline degrades a share of the training audio before it reaches the model (\cref{sec:data-preproc}):
each utterance is kept clean with probability 0.7, and otherwise passes through codec simulation and waveform
augmentations. Does this help, given that the mixture already contains many recording and channel conditions? We train
the same model --- XLS-R~300M with weighted layers and the AASIST back-end of \cref{sec:study-aggregation} --- twice: with
the full augmentation pipeline and with all augmentations switched off. Pre-emphasis and random cropping are kept in both
runs, so the two models see the same utterances and differ only in their degradation.

\begin{table}[!htbp]
  \centering
  \caption{Training with and without augmentation (XLS-R~300M with weighted layers, AASIST back-end). EER (\%); micro: one
    EER over all trials of the group pooled; macro: mean of the per-set EERs. Highlighted: better of the two per column.}
  \label{tab:study-aug-onoff}
  \scriptsize
  \setlength{\tabcolsep}{2.0pt}
  \newcommand{\rot}[1]{\rotatebox{90}{#1}}
  \begin{tabular}{@{}l | rr | r r r r r r r r r r r r r r r | rr@{}}
    \toprule
    & \multicolumn{2}{c|}{\textbf{Dev}} & \multicolumn{15}{c|}{\textbf{Test sets}} & \multicolumn{2}{c}{\textbf{Test}} \\
    \textbf{Training} & \rot{Micro} & \rot{Macro} & \rot{AD2R1} & \rot{AD2R2} & \rot{AD2EV} & \rot{AD3R1} & \rot{AD3R2} & \rot{AS19E} & \rot{AS24E} & \rot{CDTED} & \rot{DFDTS} & \rot{EMFTS} & \rot{RUHRD} & \rot{ITWLD} & \rot{LSVTS} & \rot{SONAR} & \rot{WUKNG} & \rot{Micro} & \rot{Macro} \\
    \midrule
    Without augmentation & 3.05 & 1.21 & \best{0.66} & 1.99 & 21.46 & \best{5.60} & 15.65 & 0.24 & 20.47 & 0.00 & 0.00 & 0.51 & \best{4.56} & 1.71 & 0.01 & 0.33 & 11.50 & 10.77 & 5.65 \\
    With augmentation & \best{1.55} & \best{0.71} & 0.96 & \best{1.84} & \best{15.35} & 7.38 & \best{12.66} & \best{0.18} & \best{12.36} & 0.00 & 0.00 & \best{0.09} & 4.83 & \best{1.15} & \best{0.00} & \best{0.18} & \best{7.64} & \best{6.77} & \best{4.31} \\
    \bottomrule
  \end{tabular}
\end{table}

\paragraph{Augmentation is one of the largest effects in the study} Without augmentation the pooled test EER rises from
6.77 to 10.77\%, by 59\% relative, and the macro EER from 4.31 to 5.65\% (\cref{tab:study-aug-onoff}). The
development EER doubles as well (1.55 vs 3.05\% micro), so the gain is not a test-only effect. For comparison, the
variants of the AASIST back-end in \cref{sec:study-head} moved the pooled test EER by at most about 2\,pp at a fixed
front-end.

\paragraph{The gain comes from the hardest, most degraded sets} Augmentation helps most where the test audio is degraded
or comes from many generators, such as ASVspoof~5 and VoiceWukong. On clean sets close to the training data the effect
is small, and the model without augmentation is sometimes slightly better. Augmentation trades a little accuracy on
clean audio for much better robustness to degraded audio, which is what matters in deployment.

\takeaway{Augmentation is essential: switching it off makes the pooled test EER 59\% worse, with the largest losses on
degraded benchmarks such as ASVspoof~5 and VoiceWukong.}

\subsubsection{One group at a time}
\label{sec:study-aug-groups}
The augmentation pipeline of \cref{sec:data-preproc} combines three groups of transformations: codec simulation,
waveform augmentations and RawBoost. We also test a fourth candidate, SpecAugment-style masking, which is not part of the
final pipeline. To see what each group contributes, we train the model with no augmentation and with each group alone, everything else fixed (XLS-R~300M with the last layer and the AASIST4
back-end). As in the full pipeline, an utterance is kept clean with probability 0.7, so a group acts on about 30\% of the
training samples:
\begin{itemize}
  \item \textbf{Codec}: the utterance is passed through one of nine codec and transmission simulations
    (\cref{sec:data-preproc});
  \item \textbf{Waveform}: SpliceOut, additive noise, room impulse responses, pitch shift, speed change, time masking,
    band filters and gain, each applied with probability 0.2;
  \item \textbf{RawBoost}~\citep{tak2022rawboostrawdataboosting}: algorithm~5 (linear and non-linear convolutive and
    impulsive signal-dependent noise), with probability 0.2;
  \item \textbf{SpecAugment}: masks of up to 10\% of the time frames and of the feature channels of the SSL output, before
    the bridge, each with probability 0.2. The model has no spectrogram input, so the masks are applied to the SSL
    features instead.
\end{itemize}

\begin{table}[!htbp]
  \centering
  \caption{One augmentation group at a time (XLS-R~300M, last layer, AASIST4 back-end). EER (\%); micro: one EER over all
    trials of the group pooled; macro: mean of the per-set EERs. RUHRD was not scored for these runs, so the test
    aggregates cover 14 sets and are not comparable with the other tables. Highlighted: best per column.}
  \label{tab:study-aug-groups}
  \scriptsize
  \setlength{\tabcolsep}{2.2pt}
  \newcommand{\rot}[1]{\rotatebox{90}{#1}}
  \begin{tabular}{@{}l | rr | r r r r r r r r r r r r r r | rr@{}}
    \toprule
    & \multicolumn{2}{c|}{\textbf{Dev}} & \multicolumn{14}{c|}{\textbf{Test sets}} & \multicolumn{2}{c}{\textbf{Test}} \\
    \textbf{Augmentation} & \rot{Micro} & \rot{Macro} & \rot{AD2R1} & \rot{AD2R2} & \rot{AD2EV} & \rot{AD3R1} & \rot{AD3R2} & \rot{AS19E} & \rot{AS24E} & \rot{CDTED} & \rot{DFDTS} & \rot{EMFTS} & \rot{ITWLD} & \rot{LSVTS} & \rot{SONAR} & \rot{WUKNG} & \rot{Micro} & \rot{Macro} \\
    \midrule
    None & 2.59 & 1.04 & 0.85 & 2.01 & 21.95 & 6.57 & 17.51 & \best{0.15} & 20.62 & 0.04 & 0.12 & 0.41 & 2.12 & 0.04 & \best{0.84} & 11.85 & 11.05 & 6.08 \\
    \midrule
    Codec only & \best{1.90} & \best{0.85} & \best{0.79} & \best{2.00} & 21.04 & \best{5.02} & 17.60 & 0.29 & \best{14.40} & 0.08 & \best{0.00} & \best{0.15} & 2.34 & 0.16 & 1.67 & \best{10.33} & 9.75 & \best{5.42} \\
    Waveform only & 2.78 & 1.35 & 1.08 & 2.36 & \best{18.41} & 7.32 & 18.93 & 0.52 & 14.82 & 0.03 & 0.10 & 0.46 & 1.62 & 0.12 & 2.05 & 10.35 & \best{9.22} & 5.58 \\
    RawBoost only & 2.44 & 1.08 & 1.01 & 2.45 & 22.11 & 5.43 & \best{15.47} & 0.43 & 18.65 & \best{0.00} & 0.03 & 0.40 & 1.91 & 0.09 & 1.60 & 11.56 & 10.58 & 5.80 \\
    SpecAugment only & 2.47 & 1.06 & 0.83 & 2.14 & 20.26 & 6.85 & 17.77 & 0.24 & 19.25 & \best{0.00} & 0.15 & 0.28 & \best{1.59} & \best{0.01} & 1.24 & 11.05 & 10.32 & 5.83 \\
    \bottomrule
  \end{tabular}
\end{table}

\paragraph{Every group helps on test, but differently} Each group alone lowers the pooled test EER compared with no
augmentation, waveform augmentation and codec simulation the most (\cref{tab:study-aug-groups}). But no single group
comes close to the full pipeline: the groups are complementary, and each covers a different kind of degradation.

\paragraph{Codec simulation targets channel degradation} Codec simulation gives by far the largest gain on ASVspoof~5,
whose attacks are transmitted through codecs and channels (20.62 to 14.40\%), and it is the only group that clearly
improves the development EER (2.59 to 1.90\% micro). It also helps VoiceWukong (11.85 to 10.33\%) and ADD~2023 round~1.

\paragraph{Waveform augmentation targets acoustic variability} Waveform augmentation gives the best pooled test EER and
the largest gain on ADD~2022 evaluation (21.95 to 18.41\%), a clear gain on In-the-Wild (2.12 to 1.62\%), and almost the same gain as
codec simulation on ASVspoof~5 (14.82\%) and VoiceWukong (10.35\%). It is, however, the worst variant on the development
sets (2.78\% micro, above the no-augmentation run): noise, reverberation and pitch changes move the training audio away
from the development data, while they match the degraded test sets better.

\paragraph{RawBoost and SpecAugment add less} RawBoost improves the pooled test EER by only 0.5\,pp; its best effect is on
ADD~2023 round~2 (17.51 to 15.47\%), and it is the worst group on the ADD~2022 evaluation set and round~2. SpecAugment on the SSL
features helps a little across the board (10.32\%, best on In-the-Wild and LibriSeVoc) without a clear target.

\takeaway{Codec simulation and waveform augmentation are the most useful groups, against channel and acoustic degradation
respectively; no single group replaces the full pipeline.}

\subsubsection{Combinations}
\label{sec:study-aug-combos}
Single groups help in different places, so the question is how they combine. We train seven further profiles with the same
model: three pairs with codec simulation (C+W, C+R, C+S) and the four ``all but one'' profiles that drop one of the four
groups (W+R+S, C+W+S, C+W+R, C+R+S). Together with the five runs of \cref{sec:study-aug-groups} this gives twelve
profiles (\cref{tab:study-aug-combos}).

\begin{table}[!htbp]
  \centering
  \caption{All twelve augmentation profiles (XLS-R~300M, last layer, AASIST4 back-end). C: codec simulation; W: waveform
    augmentations; R: RawBoost; S: SpecAugment on SSL features. EER (\%); micro: one EER over all trials of the group
    pooled; macro: mean of the per-set EERs. RUHRD is left out so that all profiles are compared on the same 14 test
    sets. $^\ast$\,The groups of the final pipeline. Highlighted: best per column.}
  \label{tab:study-aug-combos}
  \scriptsize
  \setlength{\tabcolsep}{1.7pt}
  \newcommand{\rot}[1]{\rotatebox{90}{#1}}
  \providecommand{\ck}{\checkmark}
  \begin{tabular}{@{}l cccc | rr | r r r r r r r r r r r r r r | rr@{}}
    \toprule
    & & & & & \multicolumn{2}{c|}{\textbf{Dev}} & \multicolumn{14}{c|}{\textbf{Test sets}} & \multicolumn{2}{c}{\textbf{Test}} \\
    \textbf{Profile} & C & W & R & S & \rot{Micro} & \rot{Macro} & \rot{AD2R1} & \rot{AD2R2} & \rot{AD2EV} & \rot{AD3R1} & \rot{AD3R2} & \rot{AS19E} & \rot{AS24E} & \rot{CDTED} & \rot{DFDTS} & \rot{EMFTS} & \rot{ITWLD} & \rot{LSVTS} & \rot{SONAR} & \rot{WUKNG} & \rot{Micro} & \rot{Macro} \\
    \midrule
    None &  &  &  &  & 2.59 & 1.04 & 0.85 & 2.01 & 21.95 & 6.57 & 17.51 & \best{0.15} & 20.62 & 0.04 & 0.12 & 0.41 & 2.12 & 0.04 & 0.84 & 11.85 & 11.05 & 6.08 \\
    \midrule
    C & \ck &  &  &  & \best{1.90} & \best{0.85} & 0.79 & 2.00 & 21.04 & 5.02 & 17.60 & 0.29 & 14.40 & 0.08 & \best{0.00} & 0.15 & 2.34 & 0.16 & 1.67 & 10.33 & 9.75 & 5.42 \\
    W &  & \ck &  &  & 2.78 & 1.35 & 1.08 & 2.36 & 18.41 & 7.32 & 18.93 & 0.52 & 14.82 & 0.03 & 0.10 & 0.46 & 1.62 & 0.12 & 2.05 & 10.35 & 9.22 & 5.58 \\
    R &  &  & \ck &  & 2.44 & 1.08 & 1.01 & 2.45 & 22.11 & 5.43 & 15.47 & 0.43 & 18.65 & \best{0.00} & 0.03 & 0.40 & 1.91 & 0.09 & 1.60 & 11.56 & 10.58 & 5.80 \\
    S &  &  &  & \ck & 2.47 & 1.06 & 0.83 & 2.14 & 20.26 & 6.85 & 17.77 & 0.24 & 19.25 & \best{0.00} & 0.15 & 0.28 & 1.59 & 0.01 & 1.24 & 11.05 & 10.32 & 5.83 \\
    \midrule
    C+W & \ck & \ck &  &  & 3.26 & 1.68 & 0.96 & 2.87 & 21.36 & 9.98 & 17.99 & 1.38 & 13.10 & 0.12 & \best{0.00} & 0.55 & 2.47 & 0.11 & 2.69 & 8.49 & 8.27 & 5.86 \\
    C+R & \ck &  & \ck &  & 2.40 & 1.17 & 0.61 & \best{1.74} & 20.41 & 5.24 & 13.15 & 0.44 & 17.00 & \best{0.00} & \best{0.00} & 0.17 & 2.14 & 0.08 & 0.84 & 10.16 & 10.46 & 5.14 \\
    C+S & \ck &  &  & \ck & 2.17 & 0.97 & 1.01 & 2.12 & 19.46 & 4.36 & 11.54 & 0.23 & 15.13 & 0.09 & 0.08 & 0.60 & 1.86 & 0.12 & 1.04 & 9.87 & 9.30 & 4.82 \\
    \midrule
    W+R+S &  & \ck & \ck & \ck & 2.10 & 0.95 & 0.83 & 1.95 & 16.35 & 7.27 & 13.70 & 0.29 & 15.96 & \best{0.00} & 0.02 & \best{0.09} & \best{1.16} & \best{0.00} & 1.27 & 8.64 & 8.10 & 4.82 \\
    C+W+S & \ck & \ck &  & \ck & 2.49 & 1.29 & 0.90 & 2.16 & \best{14.60} & 7.86 & 15.40 & 0.45 & \best{11.98} & \best{0.00} & \best{0.00} & 0.26 & 1.69 & 0.11 & \best{0.78} & 9.22 & 7.98 & 4.67 \\
    C+W+R$^\ast$ & \ck & \ck & \ck &  & 2.11 & 0.90 & \best{0.49} & 1.80 & 18.05 & 7.11 & \best{11.13} & 0.35 & 13.36 & \best{0.00} & 0.02 & 0.24 & 1.20 & \best{0.00} & 1.04 & \best{8.02} & \best{7.62} & \best{4.49} \\
    C+R+S & \ck &  & \ck & \ck & 2.64 & 1.24 & 0.79 & 1.77 & 21.07 & \best{3.65} & 14.93 & 0.99 & 13.82 & 0.32 & 0.22 & 0.97 & 1.91 & 0.22 & 3.90 & 12.47 & 10.39 & 5.50 \\
    \bottomrule
  \end{tabular}
\end{table}

\begin{figure}[!htbp]
  \centering
  \includegraphics[width=0.85\linewidth]{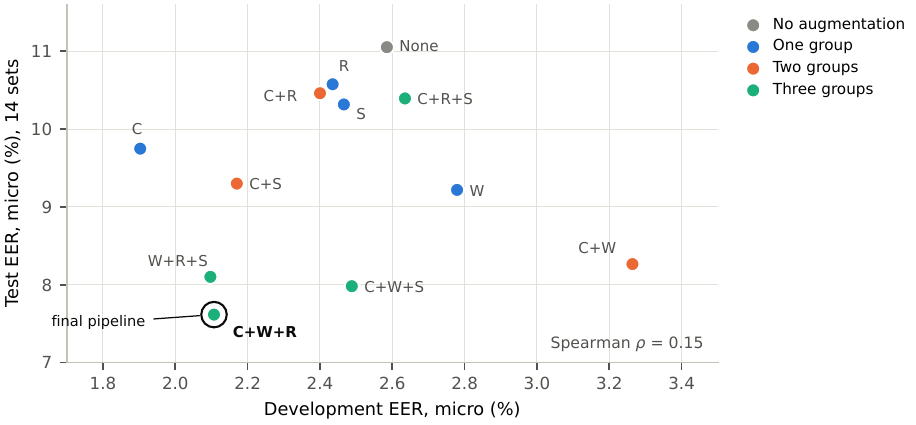}
  \caption{Development against test EER (pooled) for the twelve augmentation profiles of \cref{tab:study-aug-combos}. The
    two rankings are nearly unrelated; the final pipeline (codec, waveform and RawBoost) is third on development data
    and first on test.}
  \label{fig:aug-dev-test}
\end{figure}

\paragraph{The final pipeline is the best profile} Codec simulation, waveform augmentation and RawBoost together (C+W+R)
give the lowest pooled test EER of all twelve profiles, 7.62\%, against 11.05\% without augmentation, and the lowest
test macro EER (4.49\%). This is the combination used for AASIST4 (\cref{sec:data-preproc}).

\paragraph{Waveform augmentation is the backbone} Every profile that contains waveform augmentation reaches a pooled test
EER of 9.22\% or lower, and every profile without it stays at 9.30\% or higher. Removing waveform augmentation from the
full set (C+R+S) costs the most of the four ``all but one'' profiles: 10.39\% against 7.62--8.10\% for the other three.
Codec simulation is the second most useful group, and the best partner of waveform augmentation on ASVspoof~5: the three
profiles with both groups reach 11.98--13.36\% there, against 14.82\% for waveform alone.

\paragraph{SpecAugment does not replace any group} Replacing one group of the final pipeline with SpecAugment always
makes the pooled test EER worse: 7.98\% when it replaces RawBoost (C+W+S), 8.10\% when it replaces codec simulation
(W+R+S) and 10.39\% when it replaces waveform augmentation (C+R+S), against 7.62\% for C+W+R. Masking the SSL features
adds little that the waveform-level groups do not already provide, and we leave it out of the final pipeline; a profile
with all four groups was not trained.

\paragraph{Development data would have chosen differently} The ranking of the twelve profiles on development data is
nearly unrelated to their ranking on test data (Spearman $\rho = 0.15$, \cref{fig:aug-dev-test}). Codec simulation alone
has the best development EER (1.90\%) but is only seventh on test; the C+W pair has the worst development EER (3.26\%) but
is fourth on test. The final pipeline is third on development data and first on test. The development sets appear to be close to
the training distribution and to reward profiles that change the audio little; the test sets reward robustness to
degradation. This is why every design choice in this report is judged on test sets that are never used for checkpoint
selection, and why development EER alone is not a safe criterion for choosing augmentations.

\takeaway{Use codec simulation, waveform augmentation and RawBoost together; waveform augmentation is the most important
group, SpecAugment does not help, and development EER is a poor guide to augmentation choices.}

\subsection{Inference: multi-segment averaging}
\label{sec:study-multiseg}
The model sees a fixed window of 64{,}600 samples (4.04\,s). At test time, a single random window covers only part of a
long utterance, so we ask whether averaging the outputs of several windows helps. For every test utterance, 32 windows
are drawn at random positions with a fixed seed, so all models see the same windows; the logits of the first
$N \in \{1, 2, 4, 8, 16, 32\}$ windows are averaged before the EER is computed. Utterances shorter than one window are
padded by repetition, so all their windows are identical and averaging cannot change their score. We evaluate the
W2V-BERT model of AASIST4 and the two large OmniASR models of \cref{sec:study-scale}.

\begin{figure}[!htbp]
  \centering
  \includegraphics[width=\linewidth]{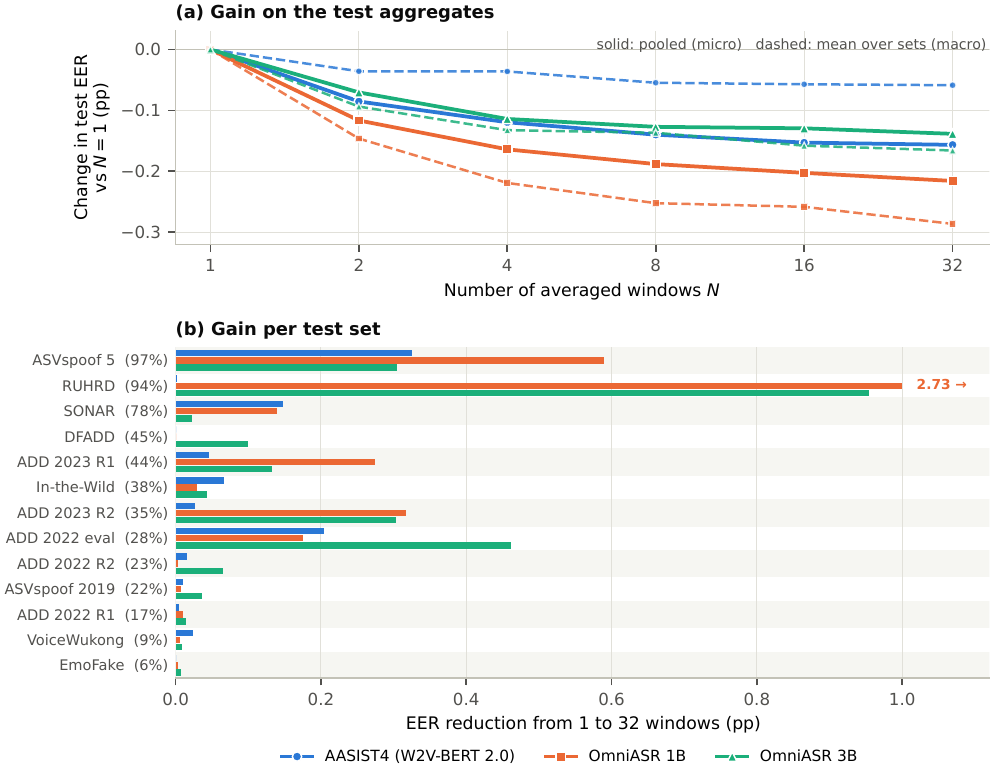}
  \caption{Test-time averaging over $N$ windows. (a) Change of the pooled (solid) and mean (dashed) test EER relative
    to a single window. (b) EER reduction from one to 32 windows on each test set, for each model; sets are sorted by
    the share of their utterances that are longer than one window (4.04\,s), given in brackets. LibriSeVoc and CD-ADD TED,
    where every model is below 0.05\%, are omitted. Full results in \cref{tab:study-multiseg}.}
  \label{fig:multiseg}
\end{figure}

\paragraph{Small, consistent gains that saturate quickly} Averaging lowers the test EER of every model, but only a
little: for AASIST4 the pooled test EER goes from 4.03\% with one window to 3.88\% with 32 (\cref{fig:multiseg}a; full
results in \cref{tab:study-multiseg}). Most of the gain comes from the first four to eight windows; more windows change
almost nothing.

\paragraph{The gain depends on utterance length} Averaging can only help when an utterance is longer than one window
(\cref{fig:multiseg}b). On sets of short clips, such as VoiceWukong, nothing changes. On sets of long utterances, such as
ASVspoof~5 and RUHRD, every model gains, and the OmniASR models gain the most. AASIST4 is already strong on long
utterances with a single window, which suggests that its decision depends less on which part of the utterance it sees.

\paragraph{Cost} Averaging $N$ windows multiplies the inference cost by $N$. With most of the gain at $N=4$, a small number
of windows is a reasonable option where latency allows. All other results in this report use a single crop per
utterance, except \cref{fig:results-radar}, which shows AASIST4 with 32 windows.

\takeaway{Averaging a few windows gives a small, reliable gain on long utterances, largest on RUHRD and ASVspoof~5, and
nothing on short clips; four windows capture most of it.}

\subsection{Key findings}
\label{sec:study-findings}
The controlled study gives a consistent picture of what makes a speech deepfake detector generalise. We summarise it in
seven findings, from the most to the least important for the final model.

\begin{keyfindings}
\begin{enumerate}[leftmargin=1.4em, itemsep=3pt]
  \item \textbf{The front-end matters most.} With the same back-end, data and recipe, W2V-BERT~2.0 lowers the pooled test
    EER by a third compared with XLS-R~300M (6.09 to 4.05\%), and the usable front-ends span 4.6\,pp
    (\cref{sec:study-family}). Size alone does not help: XLS-R and OmniASR encoders of 1--3\,B parameters stay at
    5.7\% or above, behind the 0.6\,B W2V-BERT (\cref{sec:study-scale}).
  \item \textbf{Data, not architecture, explains the gap to released detectors.} The same XLS-R + AASIST design is two to
    five times better on unseen test sets when trained on our mixture instead of a single corpus
    (\cref{sec:study-samearch}). A tenth of the mixture gives most of the aggregate gain, but the hardest benchmarks,
    ASVspoof~5 and SONAR, keep improving up to the full data (\cref{sec:study-fraction}).
  \item \textbf{Coverage of generator architectures matters more than volume.} Detectors are reliable on the architectures
    they have seen and unreliable on most others: holding out a class costs up to 40\,pp, transfer is asymmetric, and
    unseen vocoders and voice conversion are the weak spots (\cref{sec:study-transfer}).
  \item \textbf{Augmentation is essential.} Switching it off makes the pooled test EER 59\% worse
    (\cref{sec:study-aug-onoff}). Codec simulation, waveform augmentation and RawBoost together form the best of twelve
    profiles; waveform augmentation is the most important group, and SpecAugment on SSL features does not help
    (\cref{sec:study-aug-groups,sec:study-aug-combos}).
  \item \textbf{The back-end family matters; KAN layers do not.} The graph back-end of AASIST is clearly better than
    Conformer and ECAPA-TDNN back-ends of similar size, and a size-matched AASIST without KAN layers beats AASIST3
    (\cref{sec:study-classifier}). Within AASIST, a ConvNeXt encoder and deeper, wider graphs (8 branches of 3 HS-GAL
    layers) give smaller gains, concentrated on ASVspoof~5 and VoiceWukong (\cref{sec:study-encoder,sec:study-branches}).
  \item \textbf{Use all SSL layers.} Averaging all layers is better than the last layer alone; the learned layer weights
    stay close to uniform, and utterance-dependent gating does not generalise (\cref{sec:study-aggregation}).
  \item \textbf{Inference and optimisation details matter little.} Averaging several windows at test time gives a small
    gain on long utterances only, with four windows capturing most of it (\cref{sec:study-multiseg}), and learning rates
    between $10^{-5}$ and $3\cdot10^{-5}$ are equivalent (\cref{sec:study-lr}).
\end{enumerate}
\end{keyfindings}

Two lessons cut across all experiments. First, \emph{development and test data often disagree}: the ranking of
augmentation profiles on development data is nearly unrelated to their ranking on test data (Spearman $\rho = 0.15$),
and several choices that look neutral or harmful on development data help on test. Second, \emph{the hardest benchmarks decide}:
most differences between design choices appear on ASVspoof~5, VoiceWukong, SONAR and the ADD evaluation sets, which
combine many generators with degraded audio, while the easier benchmarks are close to saturated for every variant.
\section{Results}
\label{sec:results}

\subsection{Comparison with released systems}
\label{sec:results-comparison}
We compare AASIST4 with fifteen released detectors. Nine of them --- Res2TCNGuard, ResCapsGuard, the released AASIST3,
Wav2Vec2-AASIST, Nes2Net, XLSR-SLS, XLSR-TCM and the AI4TRUST models with 300M and 1B XLS-R front-ends --- we run
ourselves on exactly the same trials as AASIST4, with one 4.04\,s crop per utterance. The other six --- DF Arena 500M
and 1B~\citep{raptor} and four AntiDeepfake models~\citep{antideepfake} with XLS-R 1B and 2B front-ends, each with and
without data augmentation (NDA) --- are scored by the pipeline of the Speech Anti-Spoofing Arena (\cref{sec:arena}) on
the same trials.

\begin{figure}[!htbp]
  \centering
  \includegraphics[width=0.92\linewidth]{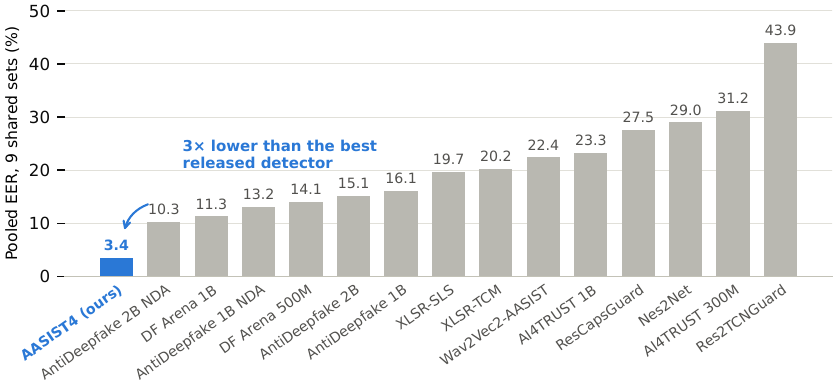}
  \caption{Pooled EER on the nine test sets that every system was scored on and none was trained on: AASIST4 against
    fourteen released detectors (\cref{sec:results-comparison}; the released AASIST3, whose scores in our run disagree
    with the Arena, is not shown).}
  \label{fig:teaser}
\end{figure}

Some of these six were trained on our test sets: DF Arena on ASVspoof~2019, ASVspoof~5, DFADD and LibriSeVoc, and
AntiDeepfake on the evaluation data of ASVspoof~2019, ASVspoof~5 and DFADD. These cells are n/a, so their pooled EER
over all fifteen sets cannot be computed. To compare every system on equal terms, we also pool the nine test sets that
all systems were scored on and none was trained on (\emph{shared}). \Cref{tab:results-comparison} gives the full
results, \cref{fig:teaser} the pooled EER on the shared sets, and \cref{fig:results-radar} compares AASIST4 with eight released systems on all fifteen test sets and the additional benchmarks.

\begin{table}[!htbp]
  \centering
  \caption{AASIST4 against released detectors on the 15 test sets, EER (\%). Micro: one EER over all trials pooled;
    macro: mean of the per-set EERs. All~15: every test set; shared~9: the nine sets scored for every system and outside
    the training data of all of them. $^\dagger$\,Scored by the Arena pipeline on the same trials. n/a: the model was
    trained on this set, or no result is available. Values above 50\% mean the detector ranks spoofed speech above bona fide.
    Sorted by shared micro EER; highlighted: best per column.}
  \label{tab:results-comparison}
  \scriptsize
  \setlength{\tabcolsep}{1.2pt}
  \newcommand{\rot}[1]{\rotatebox{90}{#1}}
  \begin{tabular}{@{}l | r r r r r r r r r r r r r r r | rr | rr@{}}
    \toprule
    & \multicolumn{15}{c|}{\textbf{Test sets}} & \multicolumn{2}{c|}{\textbf{All 15}} & \multicolumn{2}{c}{\textbf{Shared 9}} \\
    \textbf{System} & \rot{AD2R1} & \rot{AD2R2} & \rot{AD2EV} & \rot{AD3R1} & \rot{AD3R2} & \rot{AS19E} & \rot{AS24E} & \rot{CDTED} & \rot{DFDTS} & \rot{EMFTS} & \rot{RUHRD} & \rot{ITWLD} & \rot{LSVTS} & \rot{SONAR} & \rot{WUKNG} & \rot{Micro} & \rot{Macro} & \rot{Micro} & \rot{Macro} \\
    \midrule
    Res2TCNGuard~\citep{Borodin_Kudryavtsev_Mkrtchian_Gorodnichev_2024} & 34.68 & 35.34 & 50.46 & 48.05 & 39.56 & 7.49 & 37.62 & 68.97 & 34.14 & 18.41 & 40.79 & 49.25 & 39.89 & 49.21 & 42.73 & 38.74 & 39.77 & 43.95 & 39.92 \\
    AASIST3~\citep{aasist3} & 36.58 & 37.35 & 47.19 & 41.33 & 55.72 & 27.59 & 41.00 & 37.09 & 17.97 & 25.42 & 10.97 & 39.63 & 40.09 & 35.84 & 38.80 & 42.32 & 35.51 & 40.12 & 37.00 \\
    AI4TRUST 300M~\citep{ai4trust} & 15.37 & 16.30 & 42.48 & 14.52 & 24.24 & 5.43 & 39.38 & 4.95 & 10.65 & 10.06 & 14.88 & 4.35 & 11.16 & 17.91 & 38.83 & 30.81 & 18.03 & 31.19 & 20.11 \\
    Nes2Net~\citep{nes2net} & 19.77 & 19.37 & 30.24 & 38.34 & 43.89 & 18.60 & \best{7.47} & 1.79 & 23.84 & 0.50 & 45.74 & 23.93 & 7.21 & 28.73 & 34.08 & 22.70 & 22.90 & 28.98 & 28.43 \\
    ResCapsGuard~\citep{Borodin_Kudryavtsev_Mkrtchian_Gorodnichev_2024} & 34.10 & 35.51 & 41.32 & 34.35 & 40.77 & 13.34 & 50.25 & 54.72 & 33.54 & 36.31 & 27.84 & 49.02 & 50.99 & 47.29 & 22.70 & 30.55 & 38.14 & 27.53 & 35.77 \\
    AI4TRUST 1B~\citep{ai4trust} & 10.58 & 10.53 & 40.93 & 32.59 & 29.39 & 0.41 & 26.51 & 1.94 & 6.51 & 1.36 & 7.12 & 4.29 & 1.21 & 13.02 & 29.21 & 19.52 & 14.37 & 23.31 & 18.45 \\
    Wav2Vec2-AASIST~\citep{Tak2022wav2vec} & 20.63 & 21.47 & 38.45 & 19.94 & 23.49 & 0.15 & 20.00 & 3.58 & 12.29 & 4.65 & 34.96 & 8.31 & 2.68 & 28.37 & 18.18 & 18.93 & 17.14 & 22.43 & 21.12 \\
    XLSR-TCM~\citep{TCM} & 16.95 & 17.69 & 35.25 & 21.91 & 18.63 & 0.15 & 19.51 & 7.12 & 9.83 & 1.09 & 43.72 & 7.77 & 2.55 & 29.12 & 15.86 & 17.19 & 16.48 & 20.23 & 19.87 \\
    XLSR-SLS~\citep{xlsr_sls} & 14.39 & 15.74 & 33.95 & 19.37 & 21.10 & 0.23 & 17.69 & 3.85 & 7.44 & 0.60 & 38.85 & 7.45 & 1.86 & 24.14 & 16.97 & 16.29 & 14.91 & 19.69 & 18.71 \\
    AntiDeepfake 1B$^\dagger$~\citep{antideepfake} & 2.16 & 2.12 & 22.83 & 4.88 & 8.20 & n/a & n/a & n/a & n/a & 1.11 & 2.66 & 4.24 & n/a & n/a & 21.84 & n/a & n/a & 16.12 & 7.78 \\
    AntiDeepfake 2B$^\dagger$~\citep{antideepfake} & 2.38 & 2.21 & 22.50 & 4.03 & 7.27 & n/a & n/a & n/a & n/a & 1.95 & 2.58 & 2.81 & n/a & n/a & 20.49 & n/a & n/a & 15.12 & 7.36 \\
    DF Arena 500M$^\dagger$~\citep{raptor} & 1.97 & 2.77 & 24.16 & 7.44 & 12.32 & n/a & n/a & n/a & n/a & 2.61 & 5.47 & 1.87 & n/a & 2.13 & 18.79 & n/a & n/a & 14.08 & 8.60 \\
    AntiDeepfake 1B NDA$^\dagger$~\citep{antideepfake} & 2.16 & 2.21 & 22.61 & 5.09 & 8.72 & n/a & n/a & n/a & n/a & 1.77 & 4.21 & 3.95 & n/a & n/a & 17.10 & n/a & n/a & 13.15 & 7.54 \\
    DF Arena 1B$^\dagger$~\citep{raptor} & 1.12 & 2.20 & 22.21 & 5.09 & 11.56 & n/a & n/a & n/a & n/a & 1.89 & 2.27 & \best{0.90} & n/a & \best{1.07} & 14.69 & n/a & n/a & 11.32 & 6.88 \\
    AntiDeepfake 2B NDA$^\dagger$~\citep{antideepfake} & 1.69 & 1.64 & 19.88 & 3.43 & 8.02 & n/a & n/a & n/a & n/a & 1.83 & 1.59 & 2.99 & n/a & n/a & 13.59 & n/a & n/a & 10.34 & 6.07 \\
    \midrule
    \textbf{AASIST4 (ours)} & \best{0.54} & \best{0.55} & \best{8.09} & \best{0.97} & \best{3.96} & \best{0.05} & 10.34 & \best{0.00} & \best{0.00} & \best{0.01} & \best{0.98} & 0.98 & \best{0.08} & 1.14 & \best{4.51} & \best{4.05} & \best{2.15} & \best{3.44} & \best{2.29} \\

    \bottomrule
  \end{tabular}
\end{table}

\paragraph{AASIST4 is three times better on the shared test sets} On the nine shared sets AASIST4 reaches a pooled EER
of 3.44\%. The best released system, AntiDeepfake 2B NDA, reaches 10.34\%, three times higher, and DF Arena 1B
11.32\%. Among the systems scored on all fifteen sets, the best, XLSR-SLS, reaches 16.29\% against 4.05\% for AASIST4.

\paragraph{AASIST4 is best on 12 of 15 test sets} The exceptions are ASVspoof~5, where Nes2Net reaches 7.47\% against
10.34\%, and In-the-Wild and SONAR, where DF Arena 1B is slightly better (0.90 vs 0.98\% and 1.07 vs 1.14\%). The margin is
largest on the hardest sets: ADD~2022 evaluation and VoiceWukong, where AASIST4 is two to three times lower than the
best released system.

\paragraph{Training data explains most of the gap} The detectors trained on ASVspoof~2019 LA alone are close to AASIST4
on ASVspoof~2019 and degrade sharply on every set from another source. The six detectors trained on many corpora are much
stronger, but still well behind AASIST4. This is the pattern of \cref{sec:study-samearch}: the gap between AASIST4 and
released detectors is mostly a gap in training data, not in architecture.

\paragraph{Protocol} The nine systems we run ourselves see one random 4.04\,s crop per utterance, like AASIST4; the
Arena pipeline uses the first 4\,s. On the test sets shared with the Arena, our numbers for XLSR-SLS and XLSR-TCM
agree with the Arena within 1\,pp. Res2TCNGuard, ResCapsGuard and the released AASIST3 are close to chance on most sets
in our setup, which may partly reflect a mismatch in preprocessing rather than the models themselves.

\subsection{Additional benchmarks: Arabic, Russian and dysarthric speech}
\label{sec:results-new}
The five additional benchmarks (\cref{sec:data-eval}) test conditions that the fifteen main test sets barely cover:
Russian speech with and without realistic channel degradation (RuASD and RuASD-Hard), real dysarthric speech
(EchoOfDysarthria) and Arabic dialects and channels (the two ArA-DF-2026 tracks). We add LRLspoof
(\cref{sec:lrlspoof}), synthetic speech in 66 languages, scored as on the Arena. Here we compare AASIST4 with every
published system of the Speech Anti-Spoofing Arena (\cref{sec:arena}): 62 detectors with a paper, all scored by the Arena
pipeline on the same trials; proprietary systems are left out. AASIST4 is scored with the same labels and one 4.04\,s window per utterance, as in the rest of this section;
\cref{tab:results-new} also gives its result with 32 windows (\cref{sec:study-multiseg}).

\begin{table}[!htbp]
  \centering
  \caption{EER (\%) on the five additional benchmarks, which are not part of the pooled test EER. Top: the systems of
    \cref{tab:results-comparison} that are on the Arena; middle: the five best of the other published Arena systems by
    mean EER; bottom: AASIST4 with one window and, for reference, with 32. LRL: share of LRLspoof fakes accepted
    (1\,$-$\,SRR, \%) at each system's EER threshold on DeepVoice, the Arena metric, not included in the mean; n/a: no
    Arena result. Highlighted: best per column among single-window results.}
  \label{tab:results-new}
  \footnotesize
  \setlength{\tabcolsep}{4pt}
  \begin{tabular}{@{}l r r r r r r | r@{}}
    \toprule
    \textbf{System} & \textbf{RUASD} & \textbf{RUAHD} & \textbf{EODYS} & \textbf{ARDF1} & \textbf{ARDF2} & \textbf{Mean} & \textbf{LRL} \\
    \midrule
    \multicolumn{8}{@{}l}{\textit{Systems of \cref{tab:results-comparison}}} \\
    AntiDeepfake 2B~\citep{antideepfake} & 2.17 & 19.75 & 8.98 & 5.97 & 10.94 & 9.56 & 0.47 \\
    AntiDeepfake 2B NDA~\citep{antideepfake} & 2.69 & 19.13 & 11.83 & 5.57 & 10.34 & 9.91 & 0.32 \\
    AntiDeepfake 1B~\citep{antideepfake} & 2.37 & 19.92 & 13.31 & 6.31 & 11.07 & 10.59 & 0.42 \\
    AntiDeepfake 1B NDA~\citep{antideepfake} & 2.89 & 20.90 & 14.70 & 6.16 & 11.89 & 11.31 & 0.45 \\
    DF Arena 1B~\citep{raptor} & 6.27 & 23.96 & 15.96 & \best{4.00} & 13.48 & 12.73 & 0.45 \\
    DF Arena 500M~\citep{raptor} & 6.49 & 24.09 & 24.82 & 8.70 & 17.99 & 16.42 & 1.61 \\
    XLSR-TCM (DF)~\citep{TCM} & 17.94 & 37.50 & 32.68 & 30.15 & 34.10 & 30.47 & 24.36 \\
    XLSR-SLS~\citep{xlsr_sls} & 15.50 & 28.57 & 36.29 & 39.19 & 36.74 & 31.26 & 19.68 \\
    Nes2Net~\citep{nes2net} & 19.93 & 33.91 & 38.59 & 34.50 & 40.38 & 33.46 & 25.27 \\
    AASIST3~\citep{aasist3} & 24.67 & 40.64 & 37.29 & 45.85 & 36.79 & 37.05 & 2.96 \\
    Wav2Vec2-AASIST~\citep{Tak2022wav2vec} & 24.04 & 32.12 & 37.51 & 49.40 & 64.39 & 41.49 & 28.06 \\
    Res2TCNGuard~\citep{Borodin_Kudryavtsev_Mkrtchian_Gorodnichev_2024} & 32.13 & 34.72 & 44.01 & 68.74 & 65.17 & 48.96 & 43.08 \\
    ResCapsGuard~\citep{Borodin_Kudryavtsev_Mkrtchian_Gorodnichev_2024} & 32.01 & 34.66 & 44.52 & 67.50 & 67.85 & 49.31 & 27.26 \\
    \midrule
    \multicolumn{8}{@{}l}{\textit{Best other published Arena systems}} \\
    MMS-1B-AntiDeepfake-NDA & 2.76 & 19.49 & 13.10 & 7.83 & 12.67 & 11.17 & 0.34 \\
    MMS-1B-AntiDeepfake & 2.56 & 20.23 & 14.24 & 8.41 & 14.04 & 11.90 & 1.72 \\
    MMS-300M-AntiDeepfake-NDA & 3.85 & 22.76 & 14.70 & 9.12 & 14.60 & 13.00 & 1.26 \\
    MMS-300M-AntiDeepfake & 3.87 & 23.17 & 14.93 & 9.00 & 15.89 & 13.37 & 2.27 \\
    Wav2Vec2-Large-AntiDeepfake-NDA & 3.38 & 24.44 & 20.92 & 12.81 & 17.58 & 15.83 & 0.17 \\
    \midrule
    \textbf{AASIST4 (ours)} & \best{1.26} & \best{6.94} & \best{1.56} & 4.72 & \best{5.45} & \best{3.98} & 0.20 \\
    \quad with 32 windows (\cref{sec:study-multiseg}) & 1.22 & 5.61 & 1.24 & 3.75 & 4.48 & 3.26 & 0.04 \\
    \bottomrule
  \end{tabular}
\end{table}

\begin{figure}[!htbp]
  \centering
  \includegraphics[width=\linewidth]{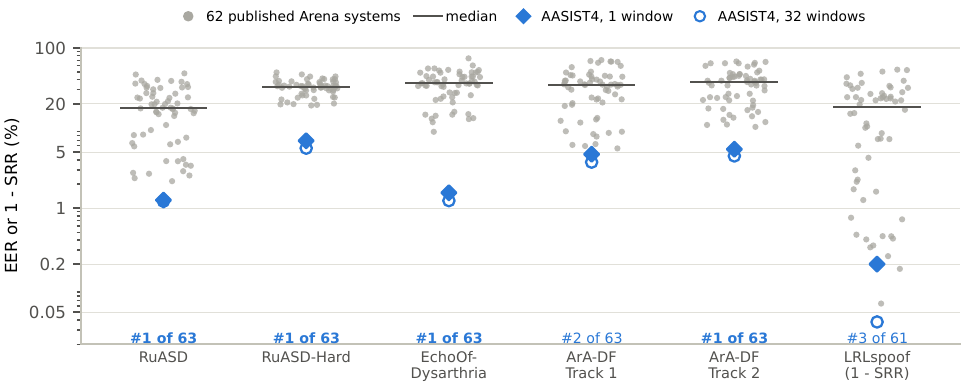}
  \caption{AASIST4 among the 62 published Arena systems on the five additional benchmarks and LRLspoof: EER, or for
    LRLspoof the share of fakes accepted (1\,$-$\,SRR), of every system (grey, log scale), the median, and the rank of
    AASIST4 with one window.}
  \label{fig:results-new}
\end{figure}

\paragraph{AASIST4 is best on four of the five} With a single window AASIST4 has the lowest EER of all 63 systems on
RuASD, RuASD-Hard, EchoOfDysarthria and ArA-DF Track~2 (\cref{fig:results-new}), and the lowest mean EER, 3.98\% against
9.56\% for the next system, AntiDeepfake~2B. On ArA-DF Track~1 it is second: DF Arena~1B reaches 4.00\% against
4.72\%.

\paragraph{These benchmarks are hard for most detectors} The median Arena system is at 18\% EER on RuASD and above 30\%
on the other four, and on EchoOfDysarthria a third of the systems are at 40\% or worse; only one is below 10\%. Real dysarthric speech confuses
many detectors, while AASIST4 stays at 1.56\%.

\paragraph{LRLspoof} On the 66 languages of LRLspoof, AASIST4 accepts 0.20\% of the fakes at its DeepVoice threshold,
against 18\% for the median system. It is third of 61 systems: two Wav2Vec2-Large AntiDeepfake models accept fewer
(0.06 and 0.17\%).

\paragraph{Channel degradation is the hardest condition} RuASD-Hard contains RuASD speech after reverberation, noise and
codecs. The median Arena system rises from 18\% EER on RuASD to 33\%, and none of the 62 stays below 10\%: the best
reaches 19.13\%. AASIST4 moves from 1.26 to 6.94\%, which we attribute to the codec and waveform augmentations
of its training pipeline (\cref{sec:study-aug}).

\paragraph{More windows help here} Averaging 32 windows lowers the error of AASIST4 on all six benchmarks, by about
1\,pp on RuASD-Hard and both ArA-DF tracks, more than on the main test sets (\cref{sec:study-multiseg}). With 32 windows
AASIST4 reaches 3.75\% on ArA-DF Track~1 and becomes the best system there as well.

\subsection{Where AASIST4 fails}
\label{sec:results-failures}
AASIST4 is below 1\% EER on ten of the fifteen test sets; most of its remaining errors are on four: ASVspoof~5 (10.34\%),
ADD~2022 evaluation (8.09\%), VoiceWukong (4.51\%) and ADD~2023 round~2 (3.96\%). ASVspoof~5 is the largest and hardest of
them, and one of three sets where a released system is better (\cref{sec:results-comparison}). Its evaluation set is built from
16 known attacks, which lets us see where the errors come from.

\paragraph{The ASVspoof~5 attacks} \Cref{tab:results-asv5-attacks} summarises the 16 evaluation attacks as described by the
organisers~\citep{asvspoof5}. Nine are TTS or VC systems, most of them zero-shot. The other seven are adversarial: they take
the output of another attack and pass it through a filter optimised to fool a target system --- Malafide, optimised
against an AASIST countermeasure, or Malacopula, optimised against a speaker-verification model (CAM++).

\begin{table}[!htbp]
  \centering
  \caption{The 16 ASVspoof~5 evaluation attacks~\citep{asvspoof5}. MF: Malafide filter, optimised against an AASIST
    countermeasure; MC: Malacopula filter, optimised against the CAM++ speaker-verification model; the base attack is
    given in brackets (A09 and A12 are development-set attacks).}
  \label{tab:results-asv5-attacks}
  \footnotesize
  \setlength{\tabcolsep}{4pt}
  \begin{tabular}{@{}l l l @{\hspace{2em}} l l@{}}
    \toprule
    \multicolumn{3}{@{}l}{\textbf{TTS and VC attacks}} & \multicolumn{2}{l@{}}{\textbf{Adversarial attacks}} \\
    \midrule
    A17 & ZMM-TTS & zero-shot TTS & A18 & MF on A17 \\
    A19 & MaryTTS, unit selection & few-shot TTS & A20 & MF on A12 \\
    A21 & ToucanTTS with BigVGAN & zero-shot TTS & A23 & MF on A09 \\
    A22 & ToucanTTS with BigVGAN & zero-shot TTS & A27 & MC on A26 \\
    A24 & PPG-based VC & zero-shot VC & A30 & MF and MC on A17 \\
    A25 & DiffVC & zero-shot VC & A31 & MC on A22 \\
    A26 & VC with denoiser & zero-shot VC & A32 & MC on A25 \\
    A28 & YourTTS & zero-shot TTS & & \\
    A29 & XTTS & zero-shot TTS & & \\
    \bottomrule
  \end{tabular}
\end{table}

\begin{figure}[!htbp]
  \centering
  \includegraphics[width=\linewidth]{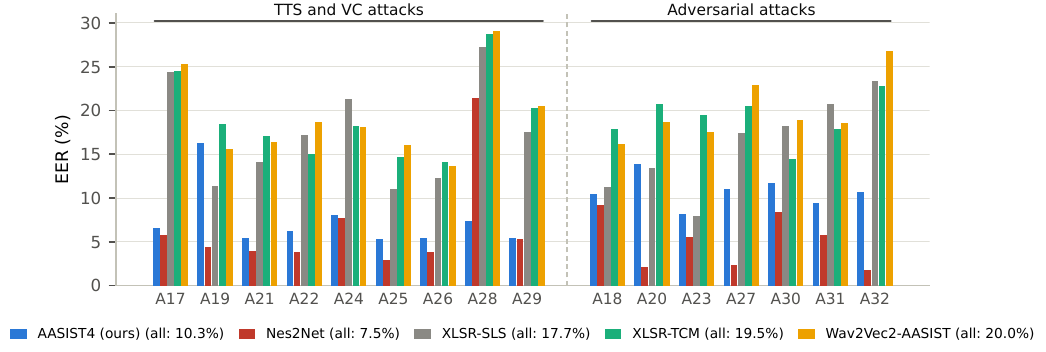}
  \caption{EER on each ASVspoof~5 evaluation attack (each attack against all bona fide utterances of the set) for AASIST4
    and the four released systems that are strongest on ASVspoof~5. Attacks are described in
    \cref{tab:results-asv5-attacks}; the legend gives the EER on the whole set.}
  \label{fig:results-failures}
\end{figure}

\paragraph{Adversarial attacks are AASIST4's main weakness} AASIST4 detects the TTS and VC attacks at 5.4--8.1\% EER,
with one exception, and the adversarial attacks at 8.2--13.9\% (\cref{fig:results-failures}); its mean EER is
10.8\% on the adversarial attacks against 7.4\% on the others. The Malafide attacks were optimised against an AASIST
countermeasure, the same back-end family as ours, and the worst of them, A20, reaches 13.9\%. Adversarial filtering is a
weakness that our augmentations do not cover.

\paragraph{Unit selection is the hardest single attack} The exception among the TTS attacks is A19, MaryTTS with unit
selection, at 16.3\%, the worst attack overall for AASIST4. Unit selection concatenates segments of natural speech instead
of generating a waveform with a neural vocoder, so it lacks the vocoder artefacts that a detector trained mostly on neural
TTS and VC learns to rely on. The same pattern appeared in the transfer study, where classical vocoders were among the
architectures that transfer worst (\cref{sec:study-transfer}). Three released systems, Nes2Net (4.4\%), XLSR-SLS
(11.3\%) and Wav2Vec2-AASIST (15.6\%), are better than AASIST4 on this attack.

\paragraph{Nes2Net is better on almost every attack} Nes2Net is the only system that beats AASIST4 on ASVspoof~5 as a
whole (7.47 vs 10.34\%), and it is better on 15 of the 16 attacks, most clearly on the adversarial ones (1.8--9.2\%); the
exception is YourTTS (A28), where it fails (21.4\% vs 7.4\%). Its strength is specific to this set: on the other fourteen
test sets its EER is 0.5--45.7\%, and its pooled test EER is 22.7\% (\cref{tab:results-comparison}). The other released
systems are worse than AASIST4 on every attack except A19 and, for XLSR-SLS, A20 and A23, typically at 8--29\%.

\paragraph{VoiceWukong: commercial generators are the hardest} On VoiceWukong, AASIST4 is better on Chinese
(2.39\%) than on English (5.66\%). The English part lets us separate the 34 generators; the Chinese generator labels
are not available in our metadata. The hardest English generators are commercial services: OpenAI (13.8\%), Voicemaker
(11.9\%), ElevenLabs (9.5\%) and SpeechGen (8.7\%), followed by a group of other online services at 5--7\%. Research
systems are detected best: StarGAN-VC (1.5\%), DiffGAN-TTS (1.5\%), DDM-VC (1.6\%), DiffHierVC (1.8\%) and VALL-E~X
(2.0\%). Commercial systems are under-represented in public training corpora, and their output is often
post-processed; they are the second area, after adversarial attacks, where more training data would help.

\subsection{Robustness to degradation}
\label{sec:results-robustness}
\begin{figure}[!htbp]
  \centering
  \includegraphics[width=\linewidth]{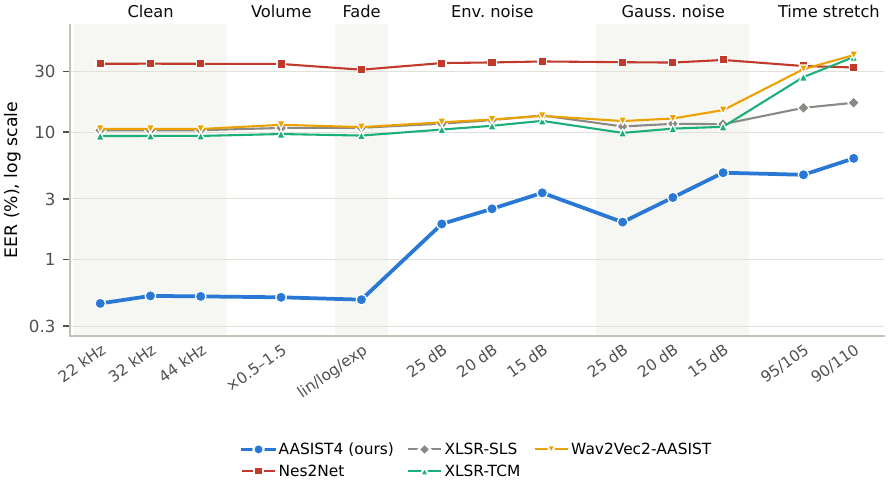}
  \caption{EER under the VoiceWukong degradations (log scale). Each point is the mean EER over the conditions of one
    family and level (e.g.\ the five noise types at 20\,dB); within each family, severity increases from left to right.}
  \label{fig:results-robustness}
\end{figure}

VoiceWukong~\citep{wukong} is built as a robustness benchmark: a standardised set of bona fide and spoofed speech
(22.05\,kHz, mono, normalised) is released together with degraded copies of the same utterances. We use five families of
degradations: resampling to 32 and 44.1\,kHz; volume scaling by 0.5--1.5; linear, logarithmic and exponential
fades; environmental noise from five ESC-50 categories (animal, natural, human, interior, exterior) and Gaussian noise,
each at 25, 20 and 15\,dB SNR; and time stretching without pitch change at four rates. Because every condition contains
the same utterances, the EER on each copy isolates the effect of the degradation. \Cref{fig:results-robustness} shows
AASIST4 and the four released systems that are strongest on the other benchmarks.

\paragraph{Benign changes do not matter} On the clean set AASIST4 reaches 0.45\%. Resampling (0.51--0.52\%), volume scaling
(0.51\% on average) and fades (0.48\%) leave it unchanged. The released systems are also stable under these changes, but
at a much higher level: 9.3--10.6\% on clean audio for XLSR-TCM, XLSR-SLS and Wav2Vec2-AASIST, and 34\% for Nes2Net.

\paragraph{Noise and time stretching degrade AASIST4 gradually} Environmental noise raises the EER of AASIST4 to 1.9\%
at 25\,dB, 2.5\% at 20\,dB and 3.3\% at 15\,dB SNR; Gaussian noise is slightly harder (2.0, 3.1 and 4.8\%). Time
stretching costs more: 4.6\% for the mild rates and 6.2\% for the strong ones. The degradation is monotonic in severity,
and even the strongest noise or stretching leaves AASIST4 below the clean-audio EER of every released system. In relative terms AASIST4 degrades more than the released systems, but from a far lower starting point: their
EERs on clean audio are already of the order of the strongest degradations.

\subsection{Threshold transfer}
\label{sec:results-threshold}
\begin{figure}[!htbp]
  \centering
  \includegraphics[width=0.85\linewidth]{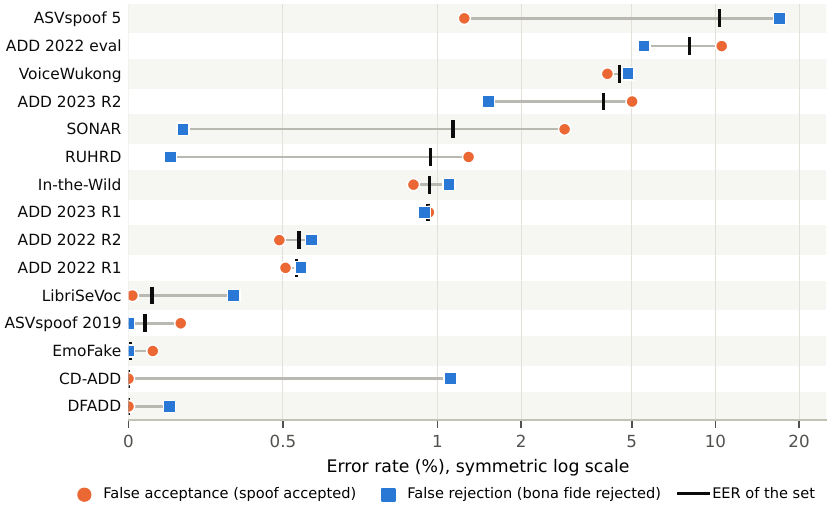}
  \caption{AASIST4 at a single threshold fixed on the pooled development data: false-acceptance and false-rejection rates
    on each test set, against the EER of the set (black tick), which uses a threshold tuned on the set itself. Sets are
    sorted by EER.}
  \label{fig:results-threshold}
\end{figure}

The EER is measured at a threshold chosen separately for each test set, with knowledge of its labels. A deployed
detector has a single threshold, fixed in advance. We fix it at the EER point of the pooled development data
(1.07\%, a bona fide logit of $-0.80$) and apply it unchanged to every test set, measuring the false-acceptance
rate (spoofed speech accepted as bona fide) and the false-rejection rate (bona fide speech rejected) on each
(\cref{fig:results-threshold}).

\paragraph{The average error transfers} On most test sets the mean of the two error rates at the fixed threshold is
close to the set's own EER: within 0.1\,pp on ten of the fifteen sets and within 0.7\,pp on all but ASVspoof~5. The
score scale of AASIST4 is therefore consistent across corpora, languages and generators to a degree that a threshold
chosen once is a usable starting point.

\paragraph{The balance between the errors does not} Where AASIST4 makes errors, the fixed threshold splits them unevenly,
and in different directions on different sets. On ASVspoof~5 almost all errors are rejections of bona fide speech: one
bona fide utterance in six is rejected (17.0\%) while only 1.3\% of the spoofs pass. On ADD~2022 evaluation, ADD~2023
round~2 and SONAR the opposite happens: 10.5\%, 5.0\% and 2.9\% of the spoofs are accepted, against 5.5\%, 1.5\% and 0.2\% of the
bona fide speech rejected. A detector deployed on one of these sources would need its threshold re-tuned on
local bona fide data, or its scores calibrated; the EER alone hides this.

\paragraph{The default decision is conservative} Taking the larger of the two logits, the default decision of the
classifier, gives fewer false acceptances and more false rejections on almost every set than the development
threshold: for example, 23.8\% of the bona fide speech of ASVspoof~5 and 15.7\% of ADD~2022 evaluation is rejected. For
applications that must not miss a deepfake this direction is preferable; for those that must not flag genuine
speakers, the development threshold is the better default.

\subsection{Key findings}
\label{sec:results-findings}
\begin{keyfindings}
\begin{enumerate}[leftmargin=1.4em, itemsep=3pt]
  \item \textbf{AASIST4 is three to four times better than the best released detectors.} Its pooled test EER, 4.05\%,
    is four times lower than that of the best released system scored on all fifteen test sets (16.29\%), and on the nine
    test sets that every system shares it is three times lower (3.44 vs 10.34\%). It is the best system on 16 of 20 test
    sets, including four of the five additional benchmarks (\cref{sec:results-comparison,sec:results-new}).
  \item \textbf{Its main weaknesses are adversarial attacks, unit selection and commercial generators.} On ASVspoof~5,
    adversarially filtered attacks reach 10.8\% EER on average against 7.4\% for TTS and VC, and unit-selection TTS is the
    single hardest attack (16.3\%); on VoiceWukong, commercial services such as OpenAI, Voicemaker and ElevenLabs are
    the hardest generators (\cref{sec:results-failures}).
  \item \textbf{It is robust to common degradations.} Resampling, volume changes and fades leave its EER at about
    0.5\%; noise and time stretching raise it gradually, to at most 6.2\%, which is still below the clean-audio EER of
    every released system (\cref{sec:results-robustness}).
  \item \textbf{A single threshold transfers on average, but not in balance.} A threshold fixed on development data
    gives an average error close to the EER on most test sets, but splits the errors unevenly: on ASVspoof~5 it rejects
    17\% of the bona fide speech, on ADD~2022 evaluation it accepts 10.5\% of the spoofs
    (\cref{sec:results-threshold}).
\end{enumerate}
\end{keyfindings}
\section{Released Datasets}
\label{sec:released-data}

The benchmarks in \cref{sec:data-eval} share three blind spots. They cover a few high-resource languages, mostly
English and Mandarin; their bona fide speech is almost always typical, healthy speech; and Russian, despite a large
ecosystem of TTS and voice-cloning systems, is represented only by small sets. Detectors that look strong on public
benchmarks can therefore fail on exactly the speech they will meet in deployment. Alongside AASIST4 we release three
benchmarks, each built to test one of these gaps (\cref{tab:released-overview}):
\begin{itemize}
  \item \textbf{LRLspoof} (\cref{sec:lrlspoof}) tests \emph{language}: synthetic speech in 66 languages, most of them
    low-resource, to measure whether a detector has learned synthesis artefacts or cues tied to the languages it was
    trained on;
  \item \textbf{EchoOfDysarthria} (\cref{sec:dysarthric}) tests \emph{atypical speech}: real speech of speakers
    with dysarthria in three languages, paired with fakes cloned from the same speakers, to measure whether a detector
    confuses a speech disorder with synthesis;
  \item \textbf{RuASD} (\cref{sec:ruasd}) tests \emph{Russian under realistic channels}: a large set of Russian TTS and
    voice-cloning systems, including commercial services, with heterogeneous real speech and simulated reverberation,
    noise and codecs.
\end{itemize}
For each benchmark we describe its construction and statistics and report the detectors evaluated on it, including
AASIST4. AASIST4 is not trained on LRLspoof or EchoOfDysarthria; RuASD shares one bona fide source with its training
data, M-AILABS (\cref{sec:ruasd}). Release formats and licences are given in \cref{sec:release}.

\begin{table}[!htbp]
  \centering
  \caption{The three released benchmarks. Hours and utterances of spoofed speech; bona fide: source of the real
    speech. LRLspoof contains only spoofed speech and is evaluated by the spoof rejection rate.}
  \label{tab:released-overview}
  \footnotesize
  \setlength{\tabcolsep}{4pt}
  \begin{tabular}{@{}l l r r r l@{}}
    \toprule
    \textbf{Benchmark} & \textbf{Tests} & \textbf{Languages} & \textbf{Generators} & \textbf{Spoofed} & \textbf{Bona fide} \\
    \midrule
    LRLspoof & language coverage & 66 & 24 & 1.30\,M utt., 2{,}732\,h & none \\
    EchoOfDysarthria & atypical speech & 3 & 18 & 105.6\,k utt., 272\,h & 3 dysarthric corpora, 30.6\,k utt. \\
    RuASD & Russian, channels & 1 & 37 & 228\,k utt., 692\,h & 8 Russian corpora, 147\,k utt. \\
    \bottomrule
  \end{tabular}
\end{table}

\subsection{LRLspoof: 66 languages}
\label{sec:lrlspoof}
Most spoofing corpora cover a few high-resource languages, so a detector can learn cues tied to the
language rather than to the synthesis. LRLspoof~\citep{lrlspoof} tests this directly: it contains
2{,}732\,h of synthetic speech in 66 languages, 45 of them low-resource, generated with 24 open-source
TTS systems. We call a language low-resource when Common Voice~24.0~\citep{commonvoice} has less than
100\,h of scripted speech for it. Release details are in \cref{sec:release}.

\paragraph{Construction} The corpus has 1{,}304{,}455 utterances, all spoofed. They come from 24 TTS
systems in four groups:
\begin{itemize}
  \item \textbf{classical parametric:} eSpeak NG~\citep{espeakng}, RHVoice~\citep{rhvoice}, AhoTTS~\citep{ahotts};
  \item \textbf{neural, fixed voices:} Silero~\citep{silero}, SpeechT5~\citep{speecht5}, FastPitch~\citep{fastpitch},
    Matcha-TTS~\citep{matchatts}, Parler-TTS~\citep{parlertts}, Piper~\citep{piper}, MeloTTS~\citep{melotts};
  \item \textbf{low-resource initiatives:} MMS-TTS~\citep{mms}, Indic-TTS~\citep{indictts}, TurkicTTS~\citep{turkictts},
    IMS Toucan~\citep{imstoucan}, QirimtatarTTS~\citep{qirimtatartts};
  \item \textbf{zero-shot TTS and voice cloning:} XTTS~\citep{xtts}, XTTS-v2~\citep{xtts2}, OuteTTS~\citep{outetts},
    Chatterbox~\citep{chatterbox}, F5-TTS~\citep{f5tts}, CosyVoice~\citep{cosyvoice}, Zonos~\citep{zonos},
    Fish-Speech~\citep{fishspeech}, Kokoro~\citep{kokoro}.
\end{itemize}
Every system runs from its upstream code and released weights, with the default voice for each language,
on short sentences taken from public texts in that language. The 66 languages belong to 20 language
families; Turkic is the largest group with 14 languages, followed by Slavic, Germanic and Indo-Aryan with
seven each. Since most systems cover many languages, the corpus allows comparisons in which the system is
fixed and only the language changes. \Cref{tab:lrl-compare} compares LRLspoof with other multilingual
corpora.

\begin{table}[!htbp]
  \centering
  \caption{LRLspoof and other multilingual spoofing corpora. LRL: low-resource languages (less than 100\,h
    in Common Voice~24.0); systems: speech generators. From~\citet{lrlspoof}.}
  \label{tab:lrl-compare}
  \footnotesize
  \begin{tabular}{@{}l r r r r@{}}
    \toprule
    \textbf{Corpus} & \textbf{Languages} & \textbf{LRL} & \textbf{Systems} & \textbf{Hours} \\
    \midrule
    MLAAD~\citep{mlaad} & 51 & 29 & 140 & 687 \\
    SpeechFake~\citep{speechfake} & 46 & 21 & 40 & 4{,}855 \\
    IndicSynth~\citep{indicsynth} & 12 & 9 & 3 & 4{,}000 \\
    CVoiceFake~\citep{cvoicefake} & 5 & 0 & 6 & 215 \\
    \midrule
    \textbf{LRLspoof} (ours) & \textbf{66} & \textbf{45} & 24 & 2{,}732 \\
    \bottomrule
  \end{tabular}
\end{table}

\paragraph{Statistics} Coverage is uneven across languages: 20 languages have at
least 50\,h, led by Sakha (175\,h), Polish (140\,h) and Chuvash (130\,h), and the smallest, Tuvan, has
11.5\,h. Most languages, 45 of 66, are covered by a single system; the other 21 have two to five systems each.
The systems differ just as much in reach: Silero and Piper cover 12 and 13
languages and together give a quarter of all utterances, while nine systems cover one language each.

\paragraph{Protocol} LRLspoof contains no bona fide speech. Adding real speech from another corpus would
let a detector separate the two corpora instead of real from fake, and recording matched real speech in 66
languages is not feasible. We therefore fix each detector's threshold $\tau$ at its EER on a pool of six
external benchmarks with both classes, namely ASVspoof~5~\citep{asvspoof5}, ASVspoof~2021 LA and
DF~\citep{asvspoof2021}, In-the-Wild~\citep{in_the_wild}, DFADD~\citep{dfaad} and ADD~2022~\citep{add22},
and report the spoof rejection rate on LRLspoof,
\begin{equation}
  \mathrm{SRR}(\tau) = \frac{1}{N}\sum_{i=1}^{N} \mathbf{1}\bigl[s(x_i) < \tau\bigr],
\end{equation}
where $s(x_i)$ is the score of spoofed utterance $x_i$ and higher scores mean bona fide. One threshold per
detector is used for all languages; a threshold per language would need labelled data in that language.
SRR alone rewards a threshold that rejects everything, so we always report it together with the EER on
the calibration pool.

\begin{figure}[!htbp]
  \centering
  \includegraphics[width=\linewidth]{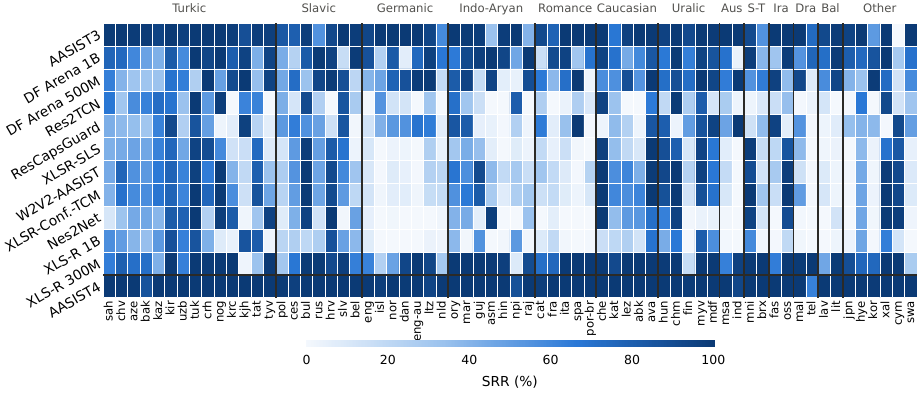}
  \caption{SRR (\%) on LRLspoof for every language (ISO 639-3 codes), at each detector's transferred threshold. Languages are
    grouped by family and sorted by hours within a family. Aus: Austronesian; S-T: Sino-Tibetan; Ira: Iranian;
    Dra: Dravidian; Bal: Baltic; Caucasian joins Northeast and Northwest Caucasian and Kartvelian.
    Released detectors from~\citet{lrlspoof}; bottom row: AASIST4.}
  \label{fig:lrl-families}
\end{figure}

\paragraph{Results} \Cref{tab:lrl-results} adds AASIST4 to the 11
public detectors of~\citet{lrlspoof}, calibrated on the same pool. The released detectors differ strongly across languages, and the differences remain when the generator is fixed:
with the same Piper~\citep{piper} voices, AASIST3 rejects 99.9\% of Danish
fakes but 0.2\% of Welsh ones. Language is therefore a source of domain shift
of its own. Across languages (\cref{fig:lrl-families}), Turkic and Uralic fakes are rejected by most
detectors, while Germanic, Baltic and Dravidian fakes pass most of them; even the strongest detectors,
AASIST3 and XLS-R 300M, fail on a few languages such as Welsh and Khakas. A high SRR also needs a low calibration EER to mean anything: AASIST3 has the highest SRR among the released
detectors, but its threshold comes from a 41\% EER and rejects much real speech as well.

\paragraph{AASIST4} AASIST4 is the only detector that combines a low calibration EER with a high SRR. Its threshold
comes from a 6.9\% EER on the calibration pool, and at this threshold it rejects 98.7\% of all LRLspoof utterances,
more than any released detector. The rate stays above 86\% in every language except Telugu (62.6\%), and Germanic and Baltic fakes,
which pass most released detectors, are rejected at 98.6 and 100\% (\cref{fig:lrl-families}, bottom row). The one
weak spot is Dravidian, through Telugu. LRLspoof is not part of the training data of AASIST4. LRLspoof is part of the Arena Core Set, where 73
systems are scored on it (\cref{sec:arena}).

\begin{table}[!htbp]
  \centering
  \caption{Detectors on LRLspoof. EER: on the calibration pool, where the threshold is set. Mean SRR: average
    over languages; pooled SRR: over all utterances; LRL: low-resource languages only. Detectors other than
    AASIST4 from~\citet{lrlspoof}.}
  \label{tab:lrl-results}
  \footnotesize
  \begin{tabular}{@{}l r r r r r@{}}
    \toprule
    & \textbf{EER} $\downarrow$ & \multicolumn{2}{c}{\textbf{SRR, all} $\uparrow$} & \multicolumn{2}{c}{\textbf{SRR, LRL} $\uparrow$} \\
    \cmidrule(lr){3-4}\cmidrule(l){5-6}
    \textbf{Detector} & \textbf{(\%)} & \textbf{Mean} & \textbf{Pooled} & \textbf{Mean} & \textbf{Pooled} \\
    \midrule
    AASIST3~\citep{aasist3} & 41.1 & 90.4 & 91.4 & 93.3 & 94.3 \\
    DF Arena 1B~\citep{raptor} & 37.0 & 71.1 & 70.5 & 73.6 & 74.9 \\
    DF Arena 500M~\citep{raptor} & 33.4 & 63.5 & 58.5 & 67.3 & 62.5 \\
    Res2TCN~\citep{Borodin_Kudryavtsev_Mkrtchian_Gorodnichev_2024} & 38.8 & 33.1 & 35.4 & 37.4 & 42.9 \\
    ResCapsGuard~\citep{Borodin_Kudryavtsev_Mkrtchian_Gorodnichev_2024} & 45.1 & 41.3 & 40.6 & 40.8 & 40.7 \\
    XLSR-SLS~\citep{xlsr_sls} & 16.3 & 36.0 & 34.9 & 39.7 & 40.0 \\
    W2V2-AASIST~\citep{Tak2022wav2vec} & 17.4 & 45.6 & 43.5 & 50.1 & 49.3 \\
    XLSR-Conformer-TCM~\citep{TCM} & 6.0 & 45.9 & 43.2 & 51.3 & 49.7 \\
    Nes2Net~\citep{nes2net} & 16.5 & 34.2 & 30.9 & 38.3 & 35.6 \\
    W2V2 XLS-R 1B~\citep{ai4trust} & 24.9 & 26.8 & 26.1 & 30.3 & 30.1 \\
    W2V2 XLS-R 300M~\citep{ai4trust} & 33.0 & 80.5 & 78.3 & 83.9 & 81.3 \\
    \midrule
    \textbf{AASIST4} (ours) & 6.9 & \textbf{98.6} & \textbf{98.7} & \textbf{98.4} & \textbf{98.8} \\
    \bottomrule
  \end{tabular}
\end{table}

\FloatBarrier

\subsection{EchoOfDysarthria: dysarthric speech}
\label{sec:dysarthric}
Detectors are trained and tested almost only on typical speech. Dysarthria, a motor speech disorder of
neurological origin, produces irregular timing, imprecise consonants and breathy or tremulous voice, which
resemble the cues detectors associate with synthesis. Two failures follow: real speech of dysarthric
speakers is rejected as fake, and fakes that copy dysarthric traits are accepted as real. To our knowledge,
no public benchmark pairs bona fide dysarthric speech with spoofs made from it; EchoOfDysarthria is built to fill
this gap. Release details are in
\cref{sec:release}.

\paragraph{Construction} Bona fide speech comes from three public dysarthric corpora in typologically
different languages (\cref{tab:dys-corpora}). Spoofed speech comes from 18 generators, each conditioned on
dysarthric reference clips of the same language. Nine are used zero-shot with their released weights:
Qwen3-TTS~\citep{qwen3tts}, CosyVoice~3~\citep{cosyvoice3}, XTTS-v2~\citep{xtts2}, OmniVoice~\citep{omnivoice},
FishAudio S2 Pro~\citep{fishs2}, VibeVoice~\citep{vibevoice}, MegaTTS3~\citep{megatts3},
IndexTTS-2~\citep{indextts2} and Echo-TTS~\citep{echotts}. The other nine are adapted to the dysarthric speakers
with LoRA~\citep{lora}, so that the fakes reproduce the disorder rather than only the speaker's timbre; they
are F5-TTS~\citep{f5tts} and every zero-shot system except OmniVoice. The synthetic release
has 105{,}600 utterances (272.3\,h), 2{,}200 per system and language. Detection is evaluated on all
136{,}227 trials (30{,}627 bona fide, 105{,}600 spoofed), as in the Arena.

\begin{table}[!htbp]
  \centering
  \caption{Source corpora of EchoOfDysarthria, used as the bona fide class. RAWDysPeech combines TORGO~\citep{torgo},
    UASpeech~\citep{uaspeech} and two smaller corpora.}
  \label{tab:dys-corpora}
  \footnotesize
  \begin{tabular}{@{}l l l r l r r@{}}
    \toprule
    \textbf{Corpus} & \textbf{Lang.} & \textbf{Dysarthria} & \textbf{Speakers} & \textbf{Severity} & \textbf{Utterances} & \textbf{Hours} \\
    \midrule
    RAWDysPeech~\citep{rawdyspeech} & en & mixed & 23 & very low--mild & 20{,}123 & 27.6 \\
    MDSC~\citep{mdsc} & zh & mixed & 21 & mild--severe & 8{,}505 & 9.4 \\
    HDS~\citep{hds,hds_paper} & ru & hyperkinetic & 10 & moderate--severe & 2{,}000 & 2.8 \\
    \bottomrule
  \end{tabular}
\end{table}

\begin{figure}[!htbp]
  \centering
  \includegraphics[width=0.88\linewidth]{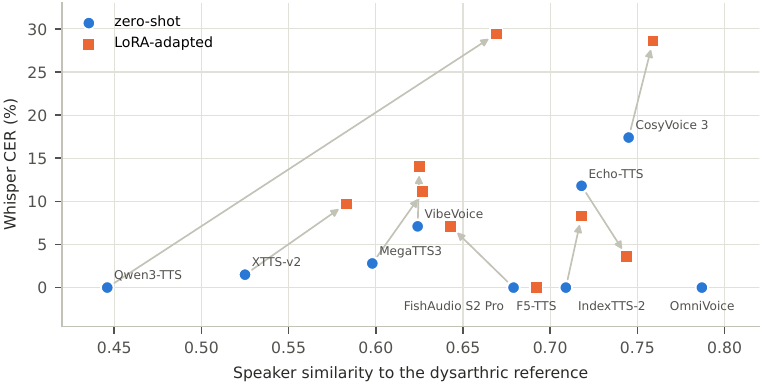}
  \caption{Speaker similarity and intelligibility of the 18 generators (medians pooled over languages).
    Arrows go from a zero-shot system to its LoRA-adapted version; F5-TTS is used only with LoRA.}
  \label{fig:dys-stats}
\end{figure}

\paragraph{Statistics} \Cref{tab:dys-lang} summarises the release by language. The synthetic speech is
balanced across systems, but the detection release is not balanced across classes, because bona fide speech is
limited by the source corpora: Russian has 15 spoofed trials per bona fide one. In every language, the fakes
have a higher predicted MOS~\citep{distillmos} than the real dysarthric speech, most of all in English (3.69
against 2.44): a quality predictor trained on typical speech rates the impaired real speech as worse. The fakes
are mostly intelligible, with a median Whisper~\citep{whisper} CER of 0\% in English, 3.8\% in Russian and
12.5\% in Mandarin. \Cref{fig:dys-stats} shows what LoRA adaptation changes. It raises speaker similarity for
seven of eight backbones, most for Qwen3-TTS (0.45 to 0.67), and raises CER for seven, for Qwen3-TTS from 0\%
to 29\%; only Echo-TTS becomes more intelligible. Adapted systems also speak more slowly: Qwen3-TTS
utterances in English grow from 4.6 to 14.0\,s for the same sentences. Both effects match what dysarthria
does to speech, although objective metrics cannot prove that the transferred traits are dysarthric rather than
generic degradation. Overall, 11.0\% of the LoRA utterances and 5.3\% of the zero-shot ones have CER above
50\%; they are kept, because they are valid outputs of the attacking systems.

\begin{table}[!htbp]
  \centering
  \caption{EchoOfDysarthria by language. Synthetic: full release of 18 systems. Detection: release used
    for the results. MOS: median predicted MOS of bona fide (BF) and spoofed speech; CER and SIM (speaker
    similarity to the reference): medians over spoofed speech.}
  \label{tab:dys-lang}
  \footnotesize
  \setlength{\tabcolsep}{4.5pt}
  \begin{tabular}{@{}l r r r r r r r r@{}}
    \toprule
    & \multicolumn{2}{c}{\textbf{Synthetic}} & \multicolumn{2}{c}{\textbf{Detection}} & \multicolumn{2}{c}{\textbf{MOS}} & & \\
    \cmidrule(lr){2-3}\cmidrule(lr){4-5}\cmidrule(lr){6-7}
    \textbf{Lang.} & \textbf{Utt.} & \textbf{Hours} & \textbf{BF} & \textbf{Spoof} & \textbf{BF} & \textbf{Spoof} & \textbf{CER (\%)} & \textbf{SIM} \\
    \midrule
    en & 39{,}600 & 110.9 & 20{,}123 & 39{,}600 & 2.44 & 3.69 & 0.0 & 0.670 \\
    ru & 30{,}800 & 79.8 & 2{,}000 & 30{,}800 & 3.12 & 3.81 & 3.8 & 0.766 \\
    zh & 35{,}200 & 81.6 & 8{,}505 & 35{,}200 & 3.28 & 3.61 & 12.5 & 0.604 \\
    \midrule
    Total & 105{,}600 & 272.3 & 30{,}627 & 105{,}600 & & & & \\
    \bottomrule
  \end{tabular}
\end{table}

\paragraph{Protocol} EchoOfDysarthria is part of the Arena Core Set (\cref{sec:arena}), so every published Arena
system is scored on it with the Arena pipeline, as released and without adaptation. We use the 2026-12-14 snapshot: 62
published systems, the pooled EER over all trials, and, to test whether a threshold from typical speech still works,
the false acceptance and rejection at each system's EER threshold on DeepVoice, the Arena's fixed operating point.

\begin{figure}[!htbp]
  \centering
  \includegraphics[width=0.92\linewidth]{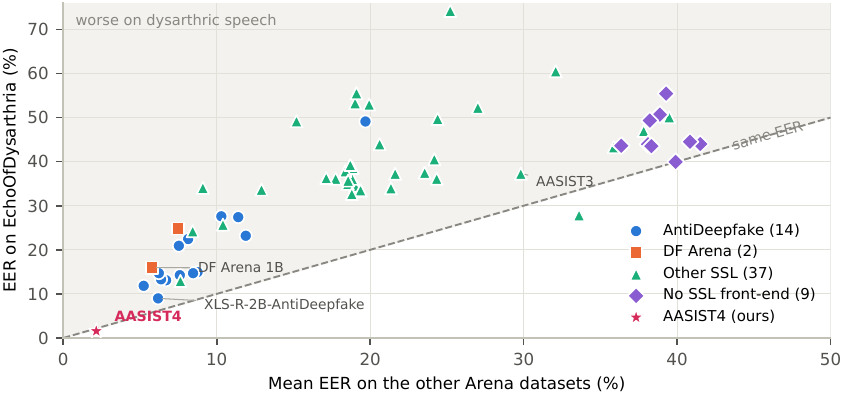}
  \caption{Mean EER over the other Arena datasets against EER on EchoOfDysarthria, one point per published Arena
    system (snapshot of 2026-12-14). All but one lie above the diagonal. For AASIST4 the horizontal value is its mean
    EER over its fifteen test sets (\cref{sec:results-comparison}), as it is not on the Arena.}
  \label{fig:dys-scatter}
\end{figure}

\paragraph{Results} Over the 62 systems, EER ranges from 9.0\% to 74.2\%, with a median of 36.1\%; 52 exceed 20\% and
only one, AntiDeepfake~2B, is below 10\%. Of the 62, 61 are worse on dysarthric speech than on average over the other
Arena datasets they are scored on (\cref{fig:dys-scatter}); the exception, NII-SLT26-Whisper-FC, is above 27\% on both.
Public accuracy predicts little: the AntiDeepfake models~\citep{antideepfake} have 5--20\% mean EER on the other
datasets but 9--49\% here. No public threshold transfers: at the DeepVoice threshold the median system accepts half of
the fakes and rejects 22\% of the real speech, and 41 of the 62 either accept or reject more than half of one class.

\paragraph{AASIST4} AASIST4 reaches 1.56\% EER with one 4.04\,s window per utterance (1.24\% with 32 windows),
almost six times lower than the best published Arena system (8.98\%, \cref{sec:results-new}). It is, with the near-chance
exception above, the only detector that is better on dysarthric speech than on its public test sets (\cref{fig:dys-scatter}). Its threshold
transfers better as well: at its DeepVoice threshold (32 windows), it accepts 0.5\% of the fakes and rejects 12.6\% of
the real dysarthric speech. None of the three dysarthric corpora is in its training data, which instead includes many
real-speech corpora with varied speakers and recording conditions (\cref{sec:data}).

\paragraph{Caveats} The bona fide class differs from the spoofed one in more than dysarthria. English bona
fide speech is mostly isolated words recorded on several microphones with noise reduction, while the fakes
are full sentences; Russian has 15 spoofed trials per bona
fide one. Part of the gap may therefore come from corpus and channel rather than from dysarthria itself.

\FloatBarrier
\subsection{RuASD: Russian with channel simulation}
\label{sec:ruasd}
Russian has many TTS and voice-cloning systems, from open checkpoints to commercial services, but no
benchmark that covers them under the conditions in which fakes actually spread. RuASD~\citep{ruasd}
combines a large spoofed set from modern Russian-capable generators with heterogeneous real speech and with
reproducible simulations of reverberation, noise and codecs. Release details are in \cref{sec:release}.

\paragraph{Construction} The spoofed part has 228{,}266 utterances (692\,h) from 37 TTS and voice-cloning
systems. They include Russian fine-tunes of F5-TTS~\citep{f5tts}, VITS~\citep{vits} and
XTTS-v2~\citep{xtts2}, three FastPitch~\citep{fastpitch} pipelines, MMS~\citep{mms}, Bark~\citep{bark},
Grad-TTS~\citep{gradtts}, Fish-Speech~\citep{fishspeech}, Silero~\citep{silero}, SpeechT5~\citep{speecht5},
the parametric RHVoice~\citep{rhvoice}, and four commercial services: Microsoft Edge TTS, VK Cloud Voice,
SaluteSpeech and ElevenLabs. Each system contributes about 5{,}000 utterances, so no generator dominates;
Grad-TTS is run at ten numbers of diffusion steps. The texts come from the Russian side of the United Nations
Parallel Corpus, and every utterance is kept in the format and sampling rate its generator produced.

The bona fide part has 147{,}097 utterances (234\,h) from eight open Russian corpora, including
GOLOS~\citep{golos}, OpenSTT~\citep{openstt} as annotated with Balalaika~\citep{balalaika}, Common Voice~\citep{commonvoice}, SOVA~\citep{sova} and
M-AILABS~\citep{mailabs}. They mix read, crowdsourced, far-field and YouTube speech, so the real class is
not one clean recording setup. Utterances are selected deterministically, balanced over corpora, splits,
speakers and durations. Predicted MOS~\citep{nisqa} shows that many generators, especially the commercial
ones, sound better than much of the real speech.

\begin{figure}[!htbp]
  \centering
  \includegraphics[width=\linewidth]{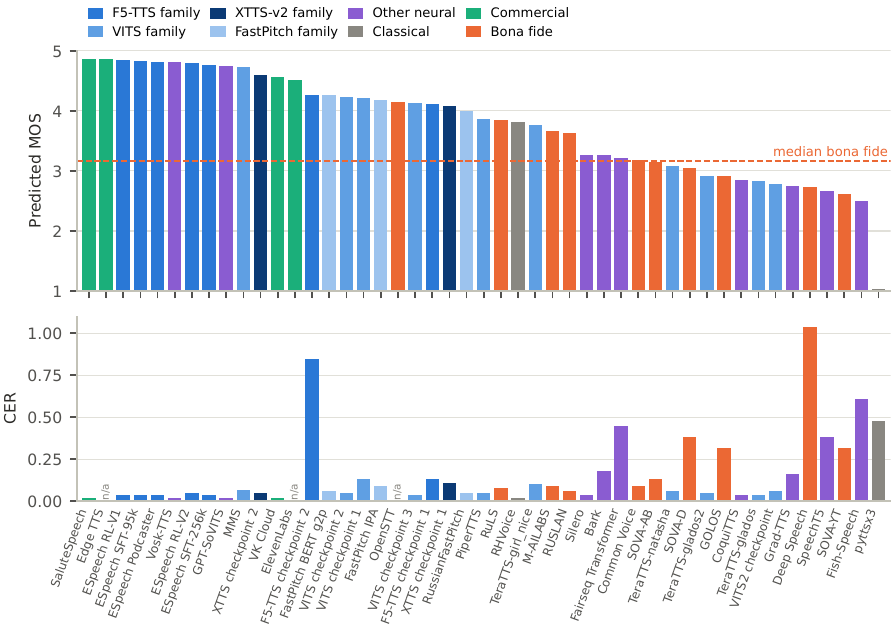}
  \caption{RuASD sources sorted by predicted MOS (NISQA): 37 generators, coloured by family, and 10 bona fide
    subsets (orange). Bottom: Whisper CER; n/a: no reference transcript.}
  \label{fig:ruasd-stats}
\end{figure}

\paragraph{Statistics} Most systems give 5{,}000 utterances, about 14\,h each. The exceptions are Grad-TTS
(50{,}108 over its ten step settings, 124\,h), Vosk-TTS and CoquiTTS (7{,}844 and 7{,}291), and two
commercial services with fewer outputs, Edge TTS (2{,}024) and ElevenLabs (306). On the bona fide side,
GOLOS (72\,h), OpenSTT (57\,h) and Common Voice (48\,h) are the largest sources; SOVA enters as three
subsets of audiobooks, device recordings and YouTube. Spoofed utterances are about twice as long as bona fide
ones (10.9 against 5.7\,s on average), a difference a detector could exploit. \Cref{fig:ruasd-stats} compares
the predicted quality~\citep{nisqa} and intelligibility of all sources. The median generator scores 4.13 MOS
against 3.17 for the median bona fide corpus, and 18 of 37 generators exceed the best bona fide corpus
(OpenSTT, 4.15); the top places go to the commercial services and the ESpeech F5-TTS fine-tunes (4.8--4.9),
the last to pyttsx3 (1.04). Most generators are intelligible (median CER 0.05), with clear failures for one
F5-TTS checkpoint (0.85), Fish-Speech (0.61) and pyttsx3 (0.48); among bona fide sources, the YouTube-based
Deep Speech has the highest CER because its subtitles are noisy.

\paragraph{Channel simulation} Each condition applies room reverberation (R), MUSAN
noise~\citep{snyder2015musanmusicspeechnoise} at 0--20\,dB SNR (N), both (RN), or none, optionally
followed by one of eight codecs: MP3, Opus at 16 and 8\,kHz, G.722, A-law, $\mu$-law, Speex and AMR, with
random bitrates. This gives 35 conditions of about 6{,}000 utterances each (209{,}990 in total), half bona fide and half spoofed, with the
same generator mix as the clean set.

\paragraph{Results} \Cref{tab:ruasd-results} reports EER on the clean set and the mean EER over each group of
conditions. RuASD and RuASD-Hard are part of the Arena Core Set, so all detectors are scored by the Arena pipeline, as
released and without adaptation to Russian (snapshot of 2026-12-14). On clean audio the best published Arena system,
AntiDeepfake~2B, has 2.2\% EER, but the median of the 62 published systems is 17.8\%; among the nine detectors evaluated
in the RuASD paper, the best, DF Arena~1B, is at 6.3\% and four are above 20\%. Clean results do not predict
robustness. Under combined reverberation and noise, DF Arena~1B rises to 35.7\% and the AntiDeepfake models to 31\%,
and no published system stays below 19\% on RuASD-Hard as a whole (\cref{sec:results-new}).

\paragraph{AASIST4} AASIST4 reaches 1.3\% EER on clean RuASD and is the best detector in every group of conditions
(\cref{tab:ruasd-results}). Channel effects still cost it accuracy: codecs alone raise its EER to 2.1\%, noise to
4.3\%, reverberation to 6.9\% and both together to 12.9\%; the hardest single condition is reverberation and noise
followed by the 8\,kHz Speex codec (18.5\%). AASIST4 is trained on M-AILABS, one of the eight bona fide sources of
RuASD (3{,}996 of its 147{,}097 real utterances); without them, its clean EER changes from 1.26 to 1.29\%.

\begin{table}[H]
  \centering
  \caption{EER (\%) on RuASD. Clean: the full clean set. Other columns: mean over the conditions of each group,
    each with and without codecs (8 codec-only, 9 for N, R and RN). All systems are scored by the Arena pipeline on
    the same trials (snapshot of 2026-12-14); AASIST4, which is not on the Arena, with one 4.04\,s window per
    utterance. Top: the two best published Arena systems on RuASD-Hard; middle: the detectors evaluated
    in~\citet{ruasd}. Bold: best per column.}
  \label{tab:ruasd-results}
  \footnotesize
  \begin{tabular}{@{}l r r r r r@{}}
    \toprule
    \textbf{Detector} & \textbf{Clean} & \textbf{Codec} & \textbf{Noise (N)} & \textbf{Reverb (R)} & \textbf{R + N} \\
    \midrule
    AntiDeepfake 2B~\citep{antideepfake} & 2.2 & 5.6 & 10.6 & 23.6 & 31.1 \\
    AntiDeepfake 2B NDA~\citep{antideepfake} & 2.7 & 5.8 & 10.4 & 23.0 & 30.8 \\
    \midrule
    AASIST3~\citep{aasist3} & 24.7 & 32.8 & 42.2 & 39.0 & 44.0 \\
    DF Arena 1B~\citep{raptor} & 6.3 & 8.5 & 15.7 & 27.8 & 35.7 \\
    DF Arena 500M~\citep{raptor} & 6.5 & 10.2 & 17.9 & 27.1 & 33.8 \\
    Nes2Net~\citep{nes2net} & 19.9 & 23.9 & 28.1 & 38.9 & 41.0 \\
    Res2TCNGuard~\citep{Borodin_Kudryavtsev_Mkrtchian_Gorodnichev_2024} & 32.1 & 31.1 & 32.6 & 34.6 & 32.8 \\
    ResCapsGuard~\citep{Borodin_Kudryavtsev_Mkrtchian_Gorodnichev_2024} & 32.0 & 31.3 & 31.9 & 34.9 & 38.5 \\
    XLSR-SLS~\citep{xlsr_sls} & 15.5 & 17.2 & 22.5 & 31.9 & 34.3 \\
    W2V2-AASIST~\citep{Tak2022wav2vec} & 24.0 & 23.2 & 27.6 & 32.2 & 36.7 \\
    XLSR-Conformer-TCM~\citep{TCM} & 17.9 & 23.4 & 29.9 & 45.5 & 49.0 \\
    \midrule
    \textbf{AASIST4} (ours) & \textbf{1.3} & \textbf{2.1} & \textbf{4.3} & \textbf{6.9} & \textbf{12.9} \\
    \bottomrule
  \end{tabular}
\end{table}
\section{Speech Anti-Spoofing Arena}
\label{sec:arena}

\subsection{Philosophy}
\label{sec:arena-philosophy}
Speech anti-spoofing has many datasets, but many are already solved. On ASVspoof~2019~LA~\citep{asvspoof2019}
the median system reaches about 1\% EER,
and models trained only on it~\citep{Tak2022wav2vec,xlsr_sls,TCM,ssl_mamba} score
0.15--0.27\%
there but 18--25\%
on average elsewhere, so a low EER on one old benchmark says little. The Arena therefore tests every
system on every dataset, so the same results rank the models and show which datasets are solved,
redundant or flawed. It follows three rules: test on many realistic datasets
(34 in 76
languages), never credit a model for data it was trained on, and retire datasets that no longer
measure anything, as we did with J-SPAW~\citep{j_spaw}, PyAra~\citep{pyara} and XMAD~\citep{xmad}.

\subsection{Core Set}
\label{sec:arena-core}
The Core Set (\cref{tab:arena-core}) contains 6.31\,M
trials, grouped by what each dataset tests. Every dataset has a public, labelled evaluation split, is
pinned to a commit and is decoded to 16\,kHz mono before reaching a model; problems found while
packaging them are listed in \cref{tab:arena-issues}.

\begin{table}[!htbp]
  \centering
  \caption{The Core Set (snapshot of \protect2026-12-14). Year: first public release. Status: active
    datasets count towards the mean; candidate datasets (a label used only in this report, not on the board) still count but
    already meet the saturation rule and are up for the next review; frozen ones are saturated and shown only for
    reference.}
  \label{tab:arena-core}
  \footnotesize
  \setlength{\tabcolsep}{4pt}
  \begin{tabularx}{\linewidth}{@{}l c l r X c c@{}}
    \toprule
    \textbf{Dataset} & \textbf{Year} & \textbf{Lang.} & \textbf{Trials} & \textbf{Spoofing source} & \textbf{Metric} & \textbf{Status} \\
    \midrule
    \tablegroup{7}{Challenge benchmarks}
    ASVspoof 2019 LA~\citep{asvspoof2019} & 2019 & en & 71{,}237 & 13 TTS / VC attacks (A07--A19) & EER & candidate \\
    ASVspoof 2021 DF~\citep{asvspoof2021} & 2021 & en & 611{,}829 & 2019 attacks and VCC sources through $\sim$100 codecs & EER & active \\
    ASVspoof 2021 LA~\citep{asvspoof2021} & 2021 & en & 181{,}566 & 2019 attacks over telephony channels & EER & active \\
    ASVspoof 5~\citep{asvspoof5} & 2024 & en & 680{,}774 & 16+ TTS / VC incl.\ adversarial, codecs & EER & active \\
    ADD 2022 (Track 3, R1)~\citep{add22} & 2022 & zh & 112{,}861 & Fake-game round 1 & EER & active \\
    ADD 2022 (Track 3, R2)~\citep{add22} & 2022 & zh & 126{,}861 & Fake-game round 2 & EER & active \\
    ADD 2022 (Track 1, LF)~\citep{add22} & 2022 & zh & 109{,}199 & TTS / VC with real noise and music & EER & active \\
    ADD 2023 (Track 1.2, R1)~\citep{add23} & 2023 & zh & 111{,}976 & Fake-game round 1 & EER & active \\
    ADD 2023 (Track 1.2, R2)~\citep{add23} & 2023 & zh & 118{,}477 & Fake-game round 2 & EER & active \\
    \midrule
    \tablegroup{7}{Real-world audio}
    In-the-Wild~\citep{in_the_wild} & 2022 & en & 31{,}779 & Online deepfakes of public figures & EER & active \\
    DeepVoice~\citep{DeepVoice} & 2023 & en & 5{,}053 & RVC conversion between 8 public figures & EER & active \\
    \midrule
    \tablegroup{7}{Modern zero-shot and diffusion TTS}
    SONAR~\citep{sonar} & 2024 & en, zh & 3{,}948 & 8 modern generators (Seed-TTS excluded) & EER & active \\
    CD-ADD~\citep{cd_add} & 2024 & en & 20{,}786 & 5 zero-shot TTS & EER & candidate \\
    DFADD~\citep{dfaad} & 2024 & en & 3{,}755 & 5 diffusion / flow-matching TTS & EER & candidate \\
    \midrule
    \tablegroup{7}{Vocoder re-synthesis}
    LibriSeVoc~\citep{librisevoc} & 2023 & en & 18{,}487 & 6 neural vocoders & EER & candidate \\
    CVoiceFake~\citep{cvoicefake} & 2024 & de, en, fr, it, zh & 138{,}136 & 5 vocoders & EER & active \\
    ODSS~\citep{odss} & 2023 & en, de, es & 26{,}954 & VITS, FastPitch + HiFi-GAN & EER & active \\
    \midrule
    \tablegroup{7}{Non-English and multilingual}
    CFAD~\citep{cfad} & 2022 & zh & 62{,}999 & 12 vocoders / TTS & EER & active \\
    ArAD~\citep{ArabicAudioDeepfakes} & 2024 & ar & 3{,}570 & RVC v2 voice conversion & EER & active \\
    HABLA~\citep{habla} & 2023 & es & 80{,}816 & VC, TTS and TTS$\rightarrow$VC cascades & EER & candidate \\
    DECRO~\citep{decro} & 2023 & en, zh & 37{,}314 & Same algorithms in both languages & EER & active \\
    J-SPAW (LA)~\citep{j_spaw} & 2025 & ja & 2{,}397 & In-the-wild spoofing attacks & EER & frozen \\
    PyAra~\citep{pyara} & 2025 & ru & 201{,}778 & 5 generation algorithms & EER & frozen \\
    XMAD~\citep{xmad} & 2025 & 7 langs & 368{,}085 & Multilingual TTS & EER & frozen \\
    LRLspoof~\citep{lrlspoof} & 2026 & 66 langs & 1{,}304{,}455 & 24 open-source TTS, spoof only & 1$-$SRR & candidate \\
    RuASD~\citep{ruasd} & 2026 & ru & 375{,}363 & 37 TTS / VC systems incl.\ commercial & EER & active \\
    ArA-DF-2026 (Track 1)~\citep{aradf2026} & 2026 & ar & 144{,}210 & Generalisation across Arabic dialects & EER & active \\
    ArA-DF-2026 (Track 2)~\citep{aradf2026} & 2026 & ar & 127{,}746 & Held-out acoustic and channel conditions & EER & active \\
    \midrule
    \tablegroup{7}{Channel degradation}
    RuASD-Hard~\citep{ruasd} & 2026 & ru & 209{,}990 & RuASD through reverberation, noise and 8 codecs & EER & active \\
    VoiceWukong~\citep{wukong} & 2024 & en, zh & 21{,}200 & 34 commercial and open-source TTS / VC & EER & active \\
    VoiceWukong-Hard~\citep{wukong} & 2024 & en, zh & 805{,}600 & VoiceWukong under 38 manipulations & EER & active \\
    \midrule
    \tablegroup{7}{Emotional and atypical speech}
    EmoFake~\citep{emofake} & 2022 & en & 17{,}500 & Emotion conversion & EER & candidate \\
    EmoSpoofTTS~\citep{emospoof} & 2025 & en & 36{,}000 & 3 emotional TTS, spoof only & 1$-$SRR & active \\
    EchoOfDysarthria (\cref{sec:dysarthric}) & 2026 & en, ru, zh & 136{,}227 & 18 TTS variants on dysarthric speakers & EER & active \\
    \bottomrule
  \end{tabularx}
\end{table}

\paragraph{Metrics} Systems output a score per utterance, higher meaning bona fide. For a threshold
$\tau$, $\mathrm{FAR}(\tau)$ is the share of spoofed utterances accepted and $\mathrm{FRR}(\tau)$ the
share of bona fide utterances rejected. The equal error rate is taken where the two meet. LRLspoof
and EmoSpoofTTS contain only spoofed speech, so for them we report 1$-$SRR, the share of spoofs
accepted at the system's EER threshold on DeepVoice, $\tau^{*}_{\mathrm{DV}}$:
\begin{equation}
  \mathrm{EER} = \mathrm{FAR}(\tau^{*}) = \mathrm{FRR}(\tau^{*}),
  \qquad
  1-\mathrm{SRR} = \mathrm{FAR}\bigl(\tau^{*}_{\mathrm{DV}}\bigr).
\end{equation}
Both are in percent and lower is better. Because 1$-$SRR uses a transferred threshold, it also tests
calibration (\cref{sec:arena-threshold}).

\paragraph{Active and saturated datasets}
A dataset is \emph{active} while it still separates systems. We call it \emph{solved} when at
least 10 systems reach an EER (or 1$-$SRR) below
1\% on it, not counting systems trained on it. Saturation
is reviewed periodically, and a solved dataset is then marked \emph{saturated} and frozen: it
stays visible on the board but leaves the mean, the coverage and the tier denominator. J-SPAW,
PyAra and XMAD met the rule and were frozen in June~2026 (on 2026-06-20 and 2026-06-21), which
leaves 31 active datasets with
5.74\,M trials. As the board grew,
seven more active datasets
have met the rule and are candidates for the next review (\cref{sec:arena-benchmarks}).

\subsection{Submission and verification}
\label{sec:arena-submission}
\begin{figure}[!htbp]
  \begin{figpanel}
    \begin{tikzpicture}[
        lane/.style={fill=white, fill opacity=0.6, rounded corners=4pt},
        lanelab/.style={font=\sffamily\scriptsize\bfseries, anchor=west, text=black!70},
        ico/.style={circle, fill=tr-accent, text=white, minimum size=0.78cm, inner sep=0pt,
                    font=\small},
        icod/.style={ico, fill=black!75},
        txt/.style={font=\sffamily\tiny, align=center, text width=2.1cm, below=1pt, execute at begin node={\hyphenpenalty=10000\relax}},
        arr/.style={-latex, line width=0.7pt, draw=black!45, rounded corners=4pt}]
      \def\lh{1.35}
      \foreach \y/\n/\c in {3/Contributor/tr-accent, 2/Automation/black!70, 1/Maintainer/black!70, 0/Arena/tr-accent} {
        \fill[lane] (0,\y*\lh-0.62) rectangle (15.2,\y*\lh+0.62);
        \node[lanelab, text=\c] at (0.1,\y*\lh) {\n};
      }
      \node[ico]  (s1) at (2.75,3*\lh) {\faTerminal};
      \node[txt] at (s1.south) {\textbf{1 Run}\\the model on a\\pinned dataset};
      \node[ico]  (s2) at (4.65,3*\lh) {\faIcon{cloud-upload-alt}};
      \node[txt] at (s2.south) {\textbf{2 Upload}\\scores to the\\model repository};
      \node[ico]  (s3) at (6.55,3*\lh) {\faCodeBranch};
      \node[txt] at (s3.south) {\textbf{3 Submit}\\a pull request};
      \node[icod] (s4) at (8.45,2*\lh) {\faIcon{shield-alt}};
      \node[txt] at (s4.south) {\textbf{4 Verify}\\automatically};
      \node[icod] (s5) at (10.35,1*\lh) {\faUserCheck};
      \node[txt] at (s5.south) {\textbf{5 Merge}\\after review};
      \node[ico]  (s6) at (12.25,0) {\faTrophy};
      \node[txt] at (s6.south) {\textbf{6 Rank}\\tiers and badges};
      \node[icod] (s7) at (14.15,2*\lh) {\faSync};
      \node[txt] at (s7.south) {\textbf{7 Re-check}\\every night};
      \draw[arr] (s1) -- (s2);
      \draw[arr] (s2) -- (s3);
      \draw[arr] (s3.east) -| (s4.north);
      \draw[arr] (s4.east) -| (s5.north);
      \draw[arr] (s5.east) -| (s6.north);
      \draw[arr, dashed] (s6.east) -- (14.95,0) |- node[pos=0.25, left=1pt, font=\sffamily\tiny, text=black!60] {nightly} (s7.east);
      \draw[arr, dashed] ([yshift=0.2cm]s7.west) -- node[above=0pt, font=\sffamily\tiny, text=black!60, pos=0.5] {drift $\rightarrow$ issue} ([yshift=0.2cm]s4.east);
      \node[draw=black!15, fill=white, rounded corners=4pt, anchor=north west, font=\sffamily\tiny,
            align=left, text width=14.7cm, inner sep=4pt] at (0.25,-1.3) {%
        \textbf{Step 4 checks:}\enspace
        {\color{ForestGreen}\faCheck}~schema\quad
        {\color{ForestGreen}\faCheck}~SHA-256 of the score file\quad
        {\color{ForestGreen}\faCheck}~labels at the pinned revision\quad
        {\color{ForestGreen}\faCheck}~every metric recomputed, $|\Delta| < 10^{-6}$\quad
        \\[1pt]\textbf{Result levels:}\enspace \checkmark\ scoring (metrics recomputed from the scores)\quad $\star$\ inference (a maintainer re-ran the model end to end)};
    \end{tikzpicture}
  \end{figpanel}
  \caption{Life of a submission, by actor. The contributor runs, uploads and submits; automation
    verifies every pull request; a maintainer merges; the Arena ranks the result and re-checks it
    every night, opening an issue on any drift.}
  \label{fig:arena-pipeline}
\end{figure}
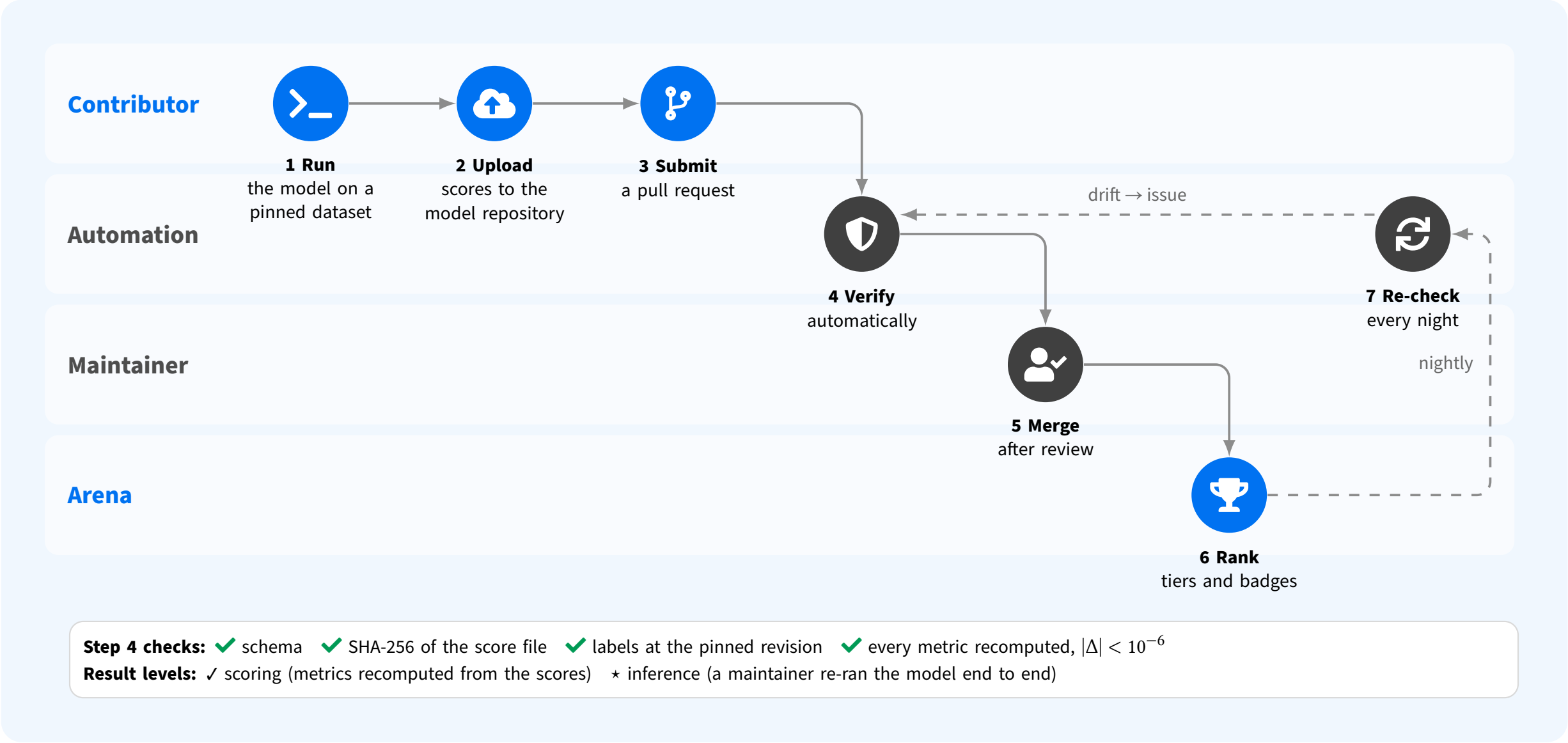

The Arena runs on public infrastructure: data, results and the leaderboard live on Hugging Face,
code and verification on GitHub (\cref{fig:arena-stack}). \Cref{fig:arena-pipeline} follows one
submission through it, and \cref{sec:release} links every component.

\begin{figure}[!htbp]
  \begin{figpanel}
    \begin{tikzpicture}[x=1cm, y=1cm,
        comp/.style={draw=black!15, fill=white, rounded corners=4pt, align=center,
                     font=\sffamily\tiny, text width=2.15cm, minimum height=1.25cm, inner sep=3pt},
        title/.style={font=\sffamily\scriptsize\bfseries, anchor=west},
        subtitle/.style={font=\sffamily\tiny\bfseries, text=black!55, anchor=north west},
        bigbox/.style={rounded corners=8pt, line width=0.8pt},
        subbox/.style={rounded corners=6pt, fill=white, fill opacity=0.6, draw=black!10},
        arr/.style={-latex, line width=0.7pt, draw=black!55, rounded corners=3pt},
        lab/.style={font=\sffamily\tiny, text=black!70, fill=tr-tint, inner sep=1.5pt,
                    rounded corners=2pt},
        labhf/.style={lab, fill=tr-hf-yellow!10}]
      \draw[bigbox, draw=tr-hf-orange!80!black, fill=tr-hf-yellow!10] (3.0,3.1) rectangle (15.2,6.4);
      \node[title, text=tr-hf-orange!70!black] at (3.15,6.12) {\hflogo[0.95em]\ Hugging Face};
      \draw[subbox] (3.2,3.3) rectangle (11.45,5.75);
      \node[subtitle] at (3.3,5.72) {Hub};
      \draw[subbox] (11.75,3.3) rectangle (15.0,5.75);
      \node[subtitle] at (11.85,5.72) {Spaces};
      \draw[bigbox, draw=black!70, fill=black!4] (3.0,0) rectangle (15.2,2.2);
      \node[title, text=black!75] at (3.15,1.93) {\faGithub\ GitHub};
      \node[comp] (model) at (4.5,4.45) {{\scriptsize\bfseries Model repos}\\[1pt]score files,\\metadata, model card};
      \node[comp] (data)  at (7.3,4.45) {{\scriptsize\bfseries Dataset repos}\\[1pt]34 repos: audio,\\labels, submissions};
      \node[comp] (man)   at (10.1,4.45) {{\scriptsize\bfseries Arena manifest}\\[1pt]Core Set, pinned\\revisions, provenance};
      \node[comp, draw=tr-hf-orange!80!black] (space) at (13.35,4.45) {{\scriptsize\bfseries Arena Space}\\[1pt]leaderboard, ranks,\\webhook, badges};
      \node[comp, text width=2.9cm] (repo) at (6.0,0.95) {{\scriptsize\bfseries\texttt{speech-spoof-bench}}\\[1pt]package and CLI, schemas,\\docs; installed with pip};
      \node[comp, text width=2.9cm] (ci) at (13.35,0.95) {{\scriptsize\bfseries GitHub Actions}\\[1pt]\texttt{verify-pr}, \texttt{post-merge-badge},\\\texttt{nightly-revalidate}};
      \node[comp, text width=2.0cm, minimum height=2.7cm, draw=tr-accent!60] (user) at (1.2,3.55)
        {{\large\faLaptopCode}\\[2pt]{\scriptsize\bfseries Contributor}\\[1pt]runs the model\\locally with the CLI};
      \draw[arr] (repo.west) -- node[lab, pos=0.76, above=1pt] {pip install} (1.2,0.95) -- (user.south);
      \draw[arr] (user.east |- {(0,4.45)}) -- node[lab, pos=0.32, above=1pt] {scores} (model.west);
      \draw[arr] (user.north) |- node[lab, pos=0.72, above=1pt] {pull request} (6.85,6.75) -- (6.85,5.07);
      \draw[arr] (data.south) -- (7.3,2.65) -- node[lab, pos=0.45, above=1pt] {audio and labels @ pinned revision} (user.east |- {(0,2.65)});
      \draw[arr] (7.75,5.07) -- (7.75,6.0) -- node[labhf, pos=0.5, above=1pt] {webhook on pull request} (13.35,6.0) -- (space.north);
      \draw[arr] (man.east) -- node[labhf, above=3pt] {Core Set} (space.west);
      \draw[arr] (space.south) -- node[lab, right=2pt, pos=0.55] {dispatch} (ci.north);
      \draw[arr] (ci.west) -- (10.1,0.95) -- node[lab, pos=0.5, left=2pt] {fetch scores, labels, manifest} (man.south);
    \end{tikzpicture}
  \end{figpanel}
  \caption{Components of the Arena. Data, results and the leaderboard live on Hugging Face; code and
    verification live on GitHub. Arrows show how they interact during a submission.}
  \label{fig:arena-stack}
\end{figure}
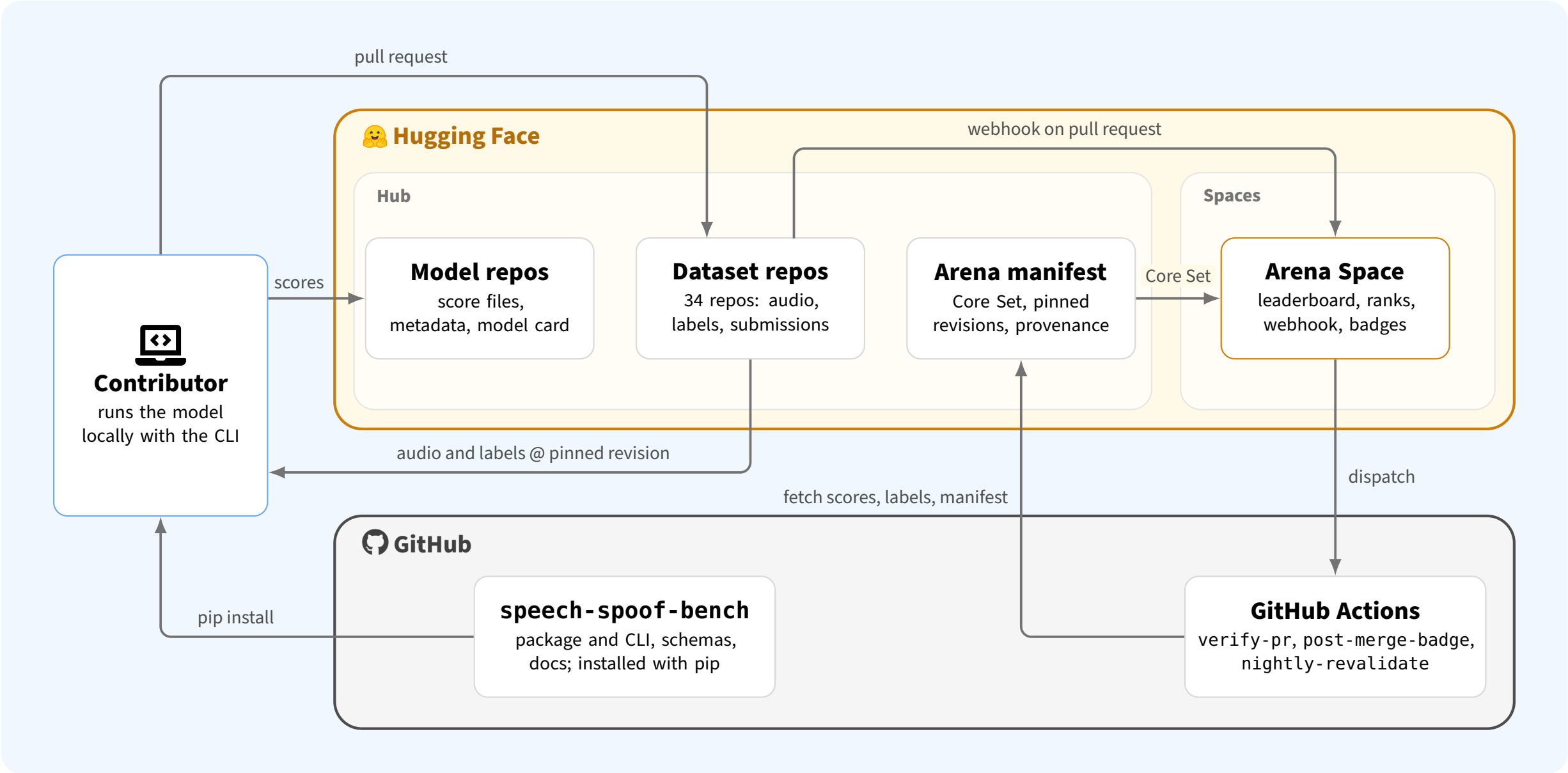

\paragraph{Submission} A model implements two functions, \texttt{load()} and
\texttt{score\_batch(audio)}: it receives 16\,kHz mono audio and returns one score per utterance,
higher meaning bona fide. The \texttt{speech-spoof-bench} tool runs it on a pinned dataset, the
scores go to the model's repository, and a pull request adds a small file that points to them,
together with the model's paper, size and declared training data.

\paragraph{Verification} Every pull request is checked automatically: each metric is recomputed
from the checksummed scores and must match the submitted value (\cref{fig:arena-pipeline}). This
proves that a number follows from its scores, not which model produced them, so results that a
maintainer re-ran end to end are marked $\star$ and the rest \checkmark; the second level lets
proprietary systems take part with scores alone. Merged results are re-checked every night.

\subsection{Ranking}
\label{sec:arena-ranking}
A model's \emph{coverage} is the share of active Core datasets on which it has verified results.
Coverage and publication status define its tier: \emph{gold} for results on all active datasets,
\emph{silver} for at least half, and \emph{bronze} for at least one. A ranked claim must be
traceable to a public description of the method, so all three tiers require a paper. Systems
without one form the \emph{unpublished} tier: they are ranked within that tier but do not enter
the board-wide ranking.

\paragraph{Two means}
The board ranks models by one of two averages of their per-dataset EER (or 1$-$SRR). The
\emph{aggregated} mean, the default view, is a plain average over the datasets a model ran,
ignoring the rest and any n/a$^{*}$ cells:
\begin{equation}
  \text{Agg}_m = \operatorname{mean}_{d \in R_m} \text{EER}_{m,d},
\end{equation}
where $R_m$ are the datasets with a counted result for model $m$. It is fair to models that skip
datasets; breadth is rewarded through the tier instead. The \emph{pooled} mean weights each active
dataset by its number of trials $n_d$ and counts every dataset outside $R_m$ as chance
($\text{EER}=50\%$):
\begin{equation}
  \text{Pool}_m = \frac{\sum_{d} n_d\, \text{EER}_{m,d}}{\sum_{d} n_d}.
\end{equation}
Skipping a large dataset such as ASVspoof~5 is therefore expensive in the pooled view. Ranks are
computed among papered systems in the selected view, with ties broken by name. The two views can
disagree sharply: the XLS-R-2B AntiDeepfake checkpoint~\citep{antideepfake} is
\#1 by the aggregated mean but
\#25 by the pooled mean, because 12 Core datasets
overlap its training data, while DF-Arena-1B~\citep{raptor} moves from
\#2 to
\#1.

\paragraph{Training-data overlap} If a model was trained on the same corpus or split as a test set,
its cell is shown as n/a$^{*}$: it is left out of the aggregated mean, counts as chance in the pooled
mean, still counts towards the tier and is never marked best. Overlaps are recorded in a public
provenance file; only the same data is flagged, not a shared pool such as Common Voice.

\subsection{Interface and badges}
\label{sec:arena-ui}
\begin{figure}[!htbp]
  \centering
  \includegraphics[width=\linewidth]{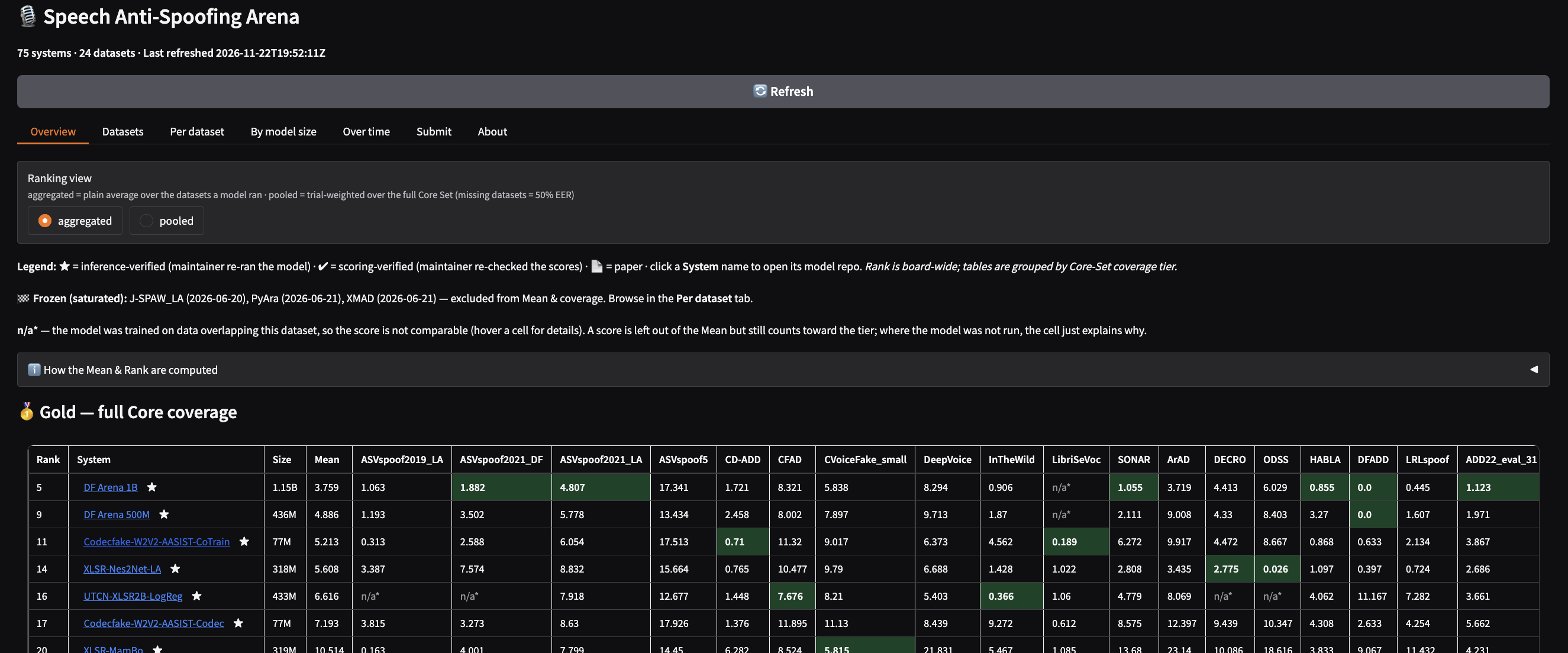}
  \caption{Overview tab of the leaderboard (snapshot of \protect2026-11-22): ranking view, legend and the
    gold tier. The best result on each dataset is highlighted.}
  \label{fig:arena-overview}
\end{figure}

The leaderboard (\cref{fig:arena-overview}) has one tab per question: an \emph{Overview} of tiers and
ranks with every per-dataset result, the \emph{Datasets} of the Core Set, the ranking on any
single dataset (\emph{Per dataset}), EER against parameter count (\emph{By model size}), the state
of the art as new systems arrive (\emph{Over time}), submission guides (\emph{Submit}), and the
versions, changelog and ranking rules (\emph{About}). The Overview switches between the aggregated
and pooled means, groups systems by tier, and highlights the best result on each dataset, in
green among published systems and in blue within the unpublished tier, which is ranked
separately. Each row is marked as inference-verified ($\star$) or scoring-verified
(\checkmark), frozen datasets are listed apart, and n/a$^{*}$ cells explain the overlap with
training data on hover. Selecting a system shows its description (\cref{fig:arena-details} in \cref{app:arena-ui}), links to its paper and model
card, and a ready-to-copy BibTeX entry.

\begin{figure}[!htbp]
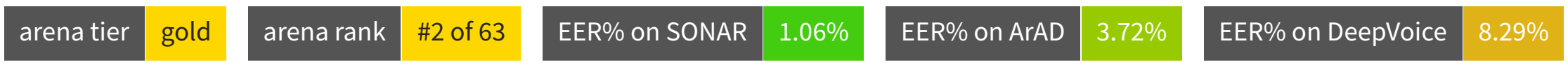

  \centering
  \shieldbadge[black!85]{arena tier}{gold}{tr-gold}\enspace
  \shieldbadge[black!85]{arena rank}{\#2 of 63}{tr-gold}\enspace
  \shieldbadge{EER\% on SONAR}{1.06\%}{tr-shield-brightgreen}\enspace
  \shieldbadge{EER\% on ArAD}{3.72\%}{tr-shield-green}\enspace
  \shieldbadge{EER\% on DeepVoice}{8.29\%}{tr-shield-yellow}
  \caption{Badges of DF-Arena-1B: live tier and rank (left) and per-dataset EER (right). Each
    badge links to the model's row on the board.}
  \label{fig:arena-badges}
\end{figure}

Results also travel with the models (\cref{fig:arena-badges}). The Space serves live badges for a model's tier and rank,
which always show its current standing, and every merge produces per-dataset EER badges, which
never change because results are pinned. Every badge links back to the model's row on the board,
so model cards and READMEs can show verified numbers instead of self-reported ones.

\subsection{Maintainer tooling}
\label{sec:arena-tooling}
\begin{figure}[!htbp]
  \begin{figpanel}
    \begin{tikzpicture}[
        ico/.style={circle, fill=tr-accent, text=white, minimum size=0.85cm, inner sep=0pt, font=\small},
        lbl/.style={font=\sffamily\scriptsize\bfseries, below=3pt, text=black!80},
        gate/.style={diamond, aspect=1, fill=black!75, text=white, inner sep=0pt,
                     minimum size=0.95cm, font=\small},
        arr/.style={-latex, line width=0.7pt, draw=black!40, rounded corners=4pt},
        brace/.style={decorate, decoration={brace, amplitude=4pt}, line width=0.6pt},
        who/.style={font=\sffamily\tiny, above=5pt}]
      \node[ico] (v) at (0,0)    {\faFileCode};     \node[lbl] at (v.south) {Vendor};
      \node[ico] (l) at (2.05,0) {\faLock};         \node[lbl] at (l.south) {Load};
      \node[ico] (p) at (4.1,0)  {\faBalanceScale}; \node[lbl] at (p.south) {Parity};
      \node[ico] (t) at (6.15,0) {\faVial};         \node[lbl] at (t.south) {Test};
      \node[ico] (e) at (8.2,0)  {\faBolt};         \node[lbl] at (e.south) {Export};
      \node[gate] (g) at (10.25,0) {\textbf{?}};    \node[lbl, align=center] at (g.south) {Match\\[-1pt]{\tiny\mdseries\color{black!55}TensorRT = PyTorch}};
      \node[ico, fill=black!75] (r) at (12.3,0) {\faCodeBranch}; \node[lbl] at (r.south) {Submit};
      \foreach \a/\b in {v/l,l/p,p/t,t/e,e/g} \draw[arr] (\a) -- (\b);
      \draw[arr] (g) -- (r);
      \draw[arr, dashed, draw=black!30] (g.north) -- (10.25,0.85) -- node[pos=0.5, above=0pt,
        font=\sffamily\tiny, text=black!55] {no: fix and retry} (4.1,0.85) -- (p.north);
      \draw[brace, draw=tr-accent] (-0.45,1.5) -- (10.7,1.5)
        node[who, midway, text=tr-accent] {\faRobot\enspace agent, following the Claude Code skill};
      \draw[brace, draw=black!70] (11.85,1.5) -- (12.75,1.5)
        node[who, midway, text=black!70] {\faUserCheck\enspace maintainer};
    \end{tikzpicture}
  \end{figpanel}
  \caption{Integrating a model into the Arena. An agent vendors the authors' code, loads the
    checkpoint strictly, checks parity, tests and exports the model to ONNX and TensorRT; TensorRT
    is accepted only when it matches PyTorch. A maintainer reviews and merges every result.}
  \label{fig:arena-tooling}
\end{figure}
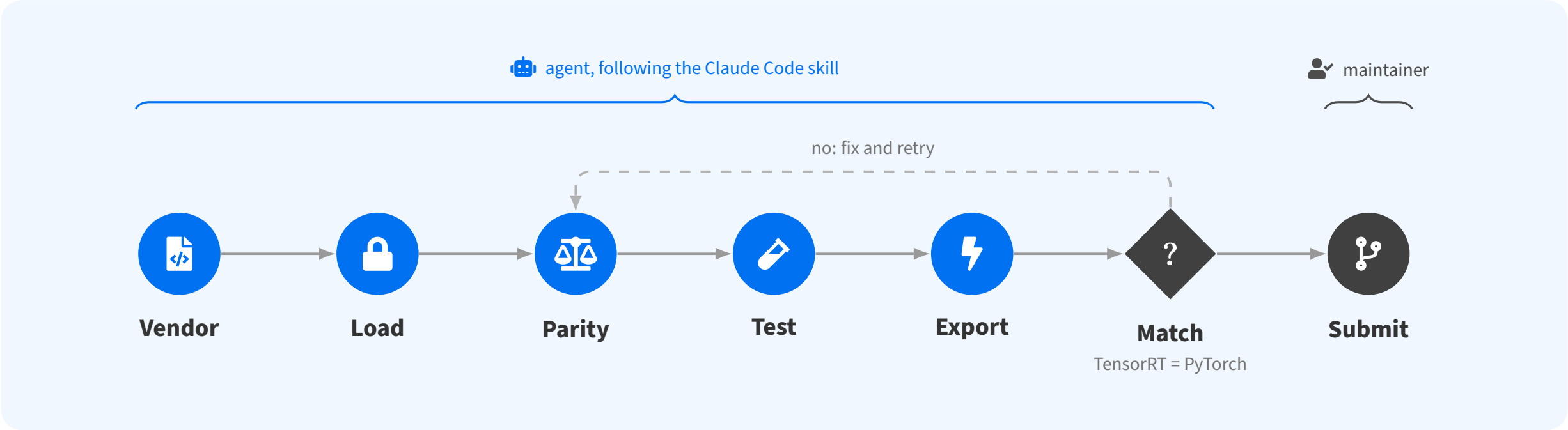

Most of the 76 systems were added by the maintainers,
so adding a model had to be fast, repeatable and faithful to its authors' code. We encoded the
procedure as two Claude Code skills, which we release with the Arena (\cref{sec:release}):
\texttt{submitting-arena-model} integrates and submits a model, and \texttt{adding-arena-dataset}
packages a new dataset. An agent follows the skill step by step (\cref{fig:arena-tooling}): it
reads the authors' code and vendors it into the Arena repository, loads the checkpoint strictly,
checks parity against the authors' implementation, writes tests, exports the model to ONNX and
TensorRT, creates the model repository and runs the submit--verify--merge--badge cycle. A
maintainer reviews every step and merges every result.

The procedure enforces a few rules. Checkpoints load strictly and must reproduce their authors'
outputs; almost every model passed on the first attempt. Downloaded code is read and vendored,
never run from the Hub. Whole-utterance models see the first 4\,s of audio. Every model runs on
TensorRT, accepted only if it matches PyTorch on J-SPAW (within 0.25\,pp of EER, Spearman
$\ge 0.999$), and its ONNX export is published with the checkpoint. Results at or above 45\% EER
are confirmed by a maintainer before they are merged. Everything runs on consumer hardware: five
GPUs with 16\,GB each (RTX~5060~Ti, and RTX~4060~Ti or RTX~4070~Ti~SUPER).

\begin{figure}[!htbp]
  \centering
  \includegraphics[width=0.75\linewidth]{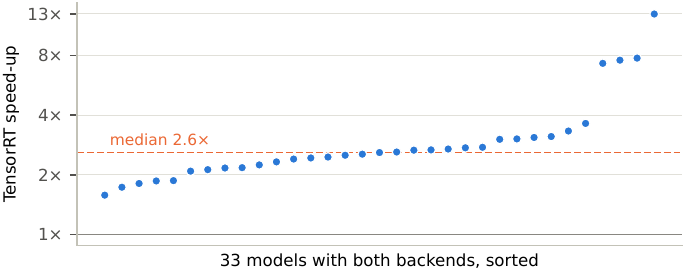}
  \caption{TensorRT speed-up over PyTorch for the 33 models with an engine for the
    RTX~5060~Ti, measured on dedicated cards (one job per card); sorted, log scale.}
  \label{fig:arena-runtime}
\end{figure}

\paragraph{Compute cost} TensorRT is what makes this hardware enough. Scoring all
2{,}369 results means
442\,M forward passes; timed on one dedicated RTX~5060~Ti, this takes
\textbf{4{,}428\,GPU-hours (184 days) in plain PyTorch} and
\textbf{2{,}657\,GPU-hours (111 days) with TensorRT}, 40\%
less. Per model, TensorRT is 2.6$\times$ faster at the
median and up to 13$\times$ (\cref{fig:arena-runtime}). The saving is a lower bound: about 25 models have
TensorRT engines only for a card that is no longer installed and are counted in PyTorch. With decoding and
input overhead included, the board as it stands took about 40 days on three
RTX~5060~Ti cards.

\subsection{State of the field}
\label{sec:arena-results}
On 2026-12-14 the board held 76 systems and
2{,}369 verified results. \Cref{tab:arena-top} lists the five
best systems with full coverage and the five best with partial coverage, and
\cref{fig:arena-heatmap} in \cref{app:arena-ui} shows every result of the full-coverage tier. All five partial-coverage
leaders are AntiDeepfake checkpoints~\citep{antideepfake}, which ran 22 of the 34 datasets because
they were trained on the other 12.
Bootstrap resampling of the test utterances shows that the ranking is
statistically solid: the 95\% confidence interval of a system's rank spans a median of
one position and never more than five.
Five findings stand out.

\begin{table}[!htbp]
  \centering
  \caption{The five best systems with full coverage (gold tier) and the five best with partial
    coverage (silver tier), by aggregated mean (snapshot of
    \protect2026-12-14). Coverage: datasets run out of 34.
    Rank CI: 95\% bootstrap confidence interval of the aggregated rank. Means in \% EER.}
  \label{tab:arena-top}
  \scriptsize
  \setlength{\tabcolsep}{2.6pt}
  \begin{tabular}{@{}l c r c r r r r l l@{}}
    \toprule
    \textbf{System} & \textbf{Cov.} & \textbf{Rank} & \textbf{Rank CI} & \textbf{Pooled rank} & \textbf{Agg.} & \textbf{Pooled} & \textbf{Params} & \textbf{Front-end} & \textbf{Training data} \\
    \midrule
    \tablegroup{10}{Full coverage (gold tier)}
    DF Arena 1B~\citep{raptor} & 34/34 & 2 & 2 & 1 & 6.50 & 7.90 & 1.15\,B & XLS-R-1B & Large multi-corpus \\
    DF Arena 500M~\citep{raptor} & 34/34 & 7 & 7 & 3 & 8.17 & 9.20 & 436\,M & XLS-R-300M & Large multi-corpus \\
    XLSR-Nes2Net-LA~\citep{multiapi} & 34/34 & 8 & 8 & 2 & 8.39 & 8.55 & 318\,M & XLS-R-300M & Large multi-corpus \\
    Codecfake-W2V2-AASIST-CoTrain~\citep{codecfake} & 34/34 & 11 & 10--11 & 4 & 9.41 & 10.50 & 77\,M & XLS-R-300M & CodecFake \\
    UTCN-XLSR2B-LogReg~\citep{ai4trust} & 34/34 & 15 & 15 & 5 & 10.67 & 12.34 & 433\,M & XLS-R-2B & Large multi-corpus \\
    \midrule
    \tablegroup{10}{Partial coverage (silver tier)}
    XLS-R-2B-AntiDeepfake-NDA~\citep{antideepfake} & 22/34 & 1 & 1 & 25 & 6.39 & 20.97 & 2.16\,B & XLS-R-2B & Large multi-corpus \\
    XLS-R-2B-AntiDeepfake~\citep{antideepfake} & 22/34 & 3 & 3 & 29 & 7.26 & 21.99 & 2.16\,B & XLS-R-2B & Large multi-corpus \\
    XLS-R-1B-AntiDeepfake-NDA~\citep{antideepfake} & 22/34 & 4 & 4--5 & 28 & 7.62 & 21.83 & 966\,M & XLS-R-1B & Large multi-corpus \\
    XLS-R-1B-AntiDeepfake~\citep{antideepfake} & 22/34 & 5 & 4--5 & 32 & 7.70 & 22.36 & 966\,M & XLS-R-1B & Large multi-corpus \\
    MMS-1B-AntiDeepfake-NDA~\citep{antideepfake} & 22/34 & 6 & 6 & 30 & 8.05 & 22.03 & 966\,M & MMS-1B & Large multi-corpus \\
    \bottomrule

  \end{tabular}
\end{table}

\begin{figure}[!htbp]
  \centering
  \includegraphics[width=\linewidth]{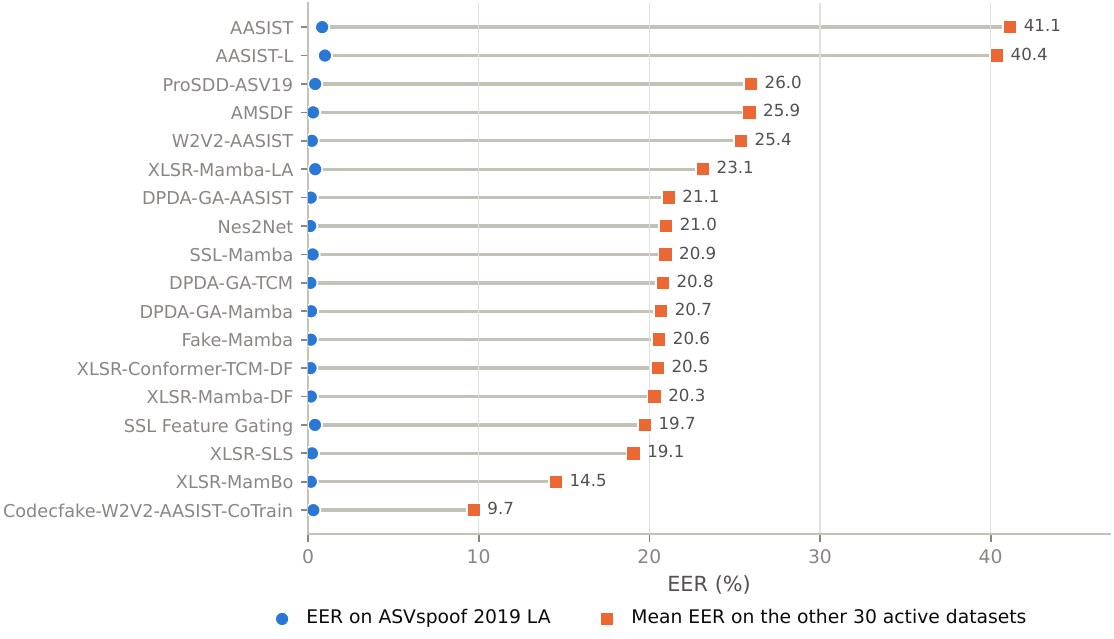}
  \caption{Every gold-tier system that reaches below 1\% EER on ASVspoof~2019~LA (blue), with its
    mean EER on the other 30 active datasets (orange). Near-perfect results on the classic benchmark
    say little about performance elsewhere, which ranges from 9.7\% to 41.1\%.}
  \label{fig:arena-19la}
\end{figure}

\paragraph{A solved benchmark is not a solved task} ASVspoof~2019~LA~\citep{asvspoof2019}, still the
most common training and test set in the literature, predicts performance elsewhere worse than any other active
dataset: across gold systems, the rank correlation between EER on it and mean EER on the other
datasets is only $\rho=0.37$, against
0.92 for RuASD~\citep{ruasd}.
Eighteen systems stay below 1\% EER on
it, yet average 9.7--41.1\% on the rest
(\cref{fig:arena-19la}). The newer ASVspoof~5~\citep{asvspoof5} is not much better
($\rho=0.46$).

\begin{figure}[!htbp]
  \centering
  \includegraphics[width=\linewidth]{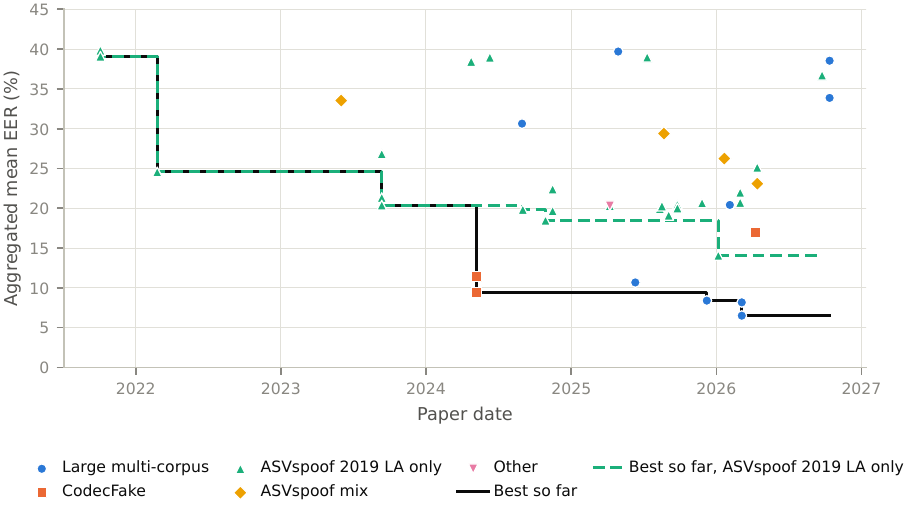}
  \caption{Aggregated mean of gold-tier systems by paper date. The best system keeps improving,
    driven by larger and more varied training data, while systems trained only on ASVspoof~2019~LA
    stay around 20--22\%.}
  \label{fig:arena-progress}
\end{figure}

Four further patterns complete the picture:
\begin{itemize}
  \item \textbf{Training data separates the field.} Systems trained only on ASVspoof~2019~LA have a
    median aggregated EER of 21.0\%,
    multi-corpus systems 10.1\%;
    the best 19LA-only system, XLSR-MamBo~\citep{xlsr_mambo}
    (14.1\%), is worse than the median multi-corpus one.
  \item \textbf{Without new data, progress stalls.} The best gold system improved from
    39.1\% in 2021 to
    6.5\% in 2026, while systems trained only on
    ASVspoof~2019~LA have stayed at 20--22\%
    since 2023 (\cref{fig:arena-progress}).
  \item \textbf{The best results come with the least documentation.} Systems with undocumented
    training data hold the best result on 28
    of the 34 datasets, which is why they form their own tier (\cref{sec:arena-ranking}).
  \item \textbf{Chance-level results are common.} 173
    of 2{,}072 counted results are at 45\% EER or above,
    33 of them on EmoSpoofTTS~\citep{emospoof} and 43 on EchoOfDysarthria and the two ArA-DF tracks.
\end{itemize}

\subsection{Accuracy versus model size}
\label{sec:arena-size}
\begin{figure}[!htbp]
  \centering
  \includegraphics[width=\linewidth]{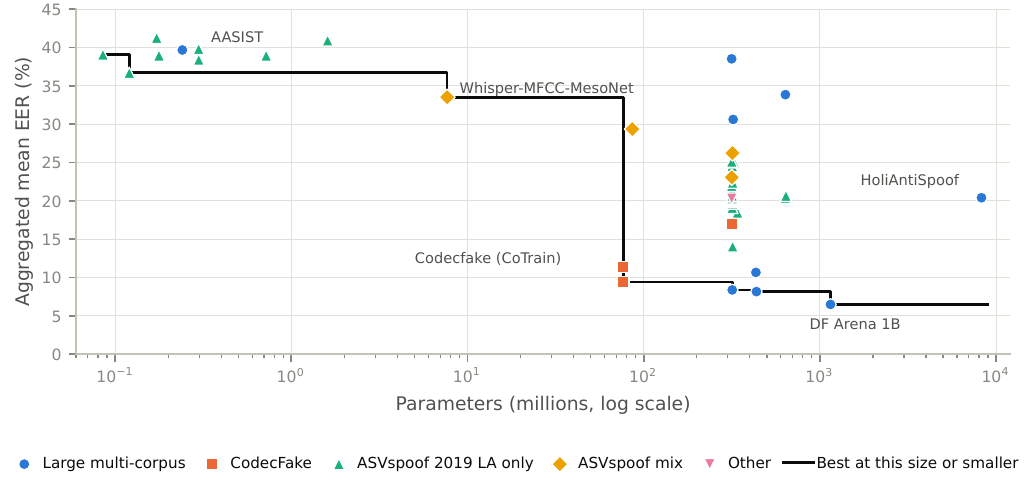}
  \caption{Aggregated mean against parameter count for gold-tier systems. The line is the best
    result at each size or below.}
  \label{fig:arena-size}
\end{figure}

Larger models do better, but size explains far less than training data (\cref{fig:arena-size},
\cref{tab:arena-size}). Across gold systems the rank correlation between parameter count and aggregated mean is only
$\rho=-0.60$, and the 26
systems with 300--350\,M parameters, almost all on XLS-R-300M~\citep{wav2vec_xlsr}, range from
8.4\% to 38.5\%.

\begin{table}[!htbp]
  \centering
  \caption{Gold-tier systems by size (snapshot of \protect2026-12-14).
    Aggregated mean EER in \%.}
  \label{tab:arena-size}
  \footnotesize
  \begin{tabular}{@{}l c r r l@{}}
    \toprule
    \textbf{Parameters} & \textbf{Systems} & \textbf{Best} & \textbf{Median} & \textbf{Best system} \\
    \midrule
    $<$\,10\,M & 10 & 33.5 & 39.0 & Whisper-MFCC-MesoNet~\citep{whisper_mesonet} \\
    10--100\,M & 3 & 9.4 & 11.4 & Codecfake-W2V2-AASIST-CoTrain~\citep{codecfake} \\
    100--500\,M & 28 & 8.2 & 20.3 & DF Arena 500M~\citep{raptor} \\
    0.5--1\,B & 3 & 20.4 & 20.7 & Vocoded-VoxCeleb2-SSL-P2~\citep{vocoded_voxceleb2} \\
    $>$\,1\,B & 2 & 6.5 & 13.5 & DF Arena 1B~\citep{raptor} \\
    \bottomrule

  \end{tabular}
\end{table}

The best result improves in one large step. Without a self-supervised front-end, systems such as
AASIST-L~\citep{aasist}, WST-Graph~\citep{wst_graph} and Whisper-MFCC-MesoNet~\citep{whisper_mesonet}
stay above 33.5\%; with one, the
Codecfake-trained W2V2-AASIST~\citep{codecfake} reaches 9.4\%
at 77\,M
parameters, and DF-Arena-500M and -1B~\citep{raptor} improve on it by only one to three points. With fixed
data, scaling saturates: the AntiDeepfake checkpoints~\citep{antideepfake} improve from
14.0\% (95\,M) to
7.7\% (XLS-R-1B) but gain almost nothing at
XLS-R-2B (7.3\%). The largest systems are not
the best either: the audio LLM HoliAntiSpoof~\citep{holiantispoof}
(8.3\,B) averages 20.4\%,
and the Qwen2-Audio detectors of~\citet{nii_slt26}, trained on speech mixed with environmental
sound, 36.9--39.5\%.

\begin{figure}[!htbp]
  \centering
  \includegraphics[width=\linewidth]{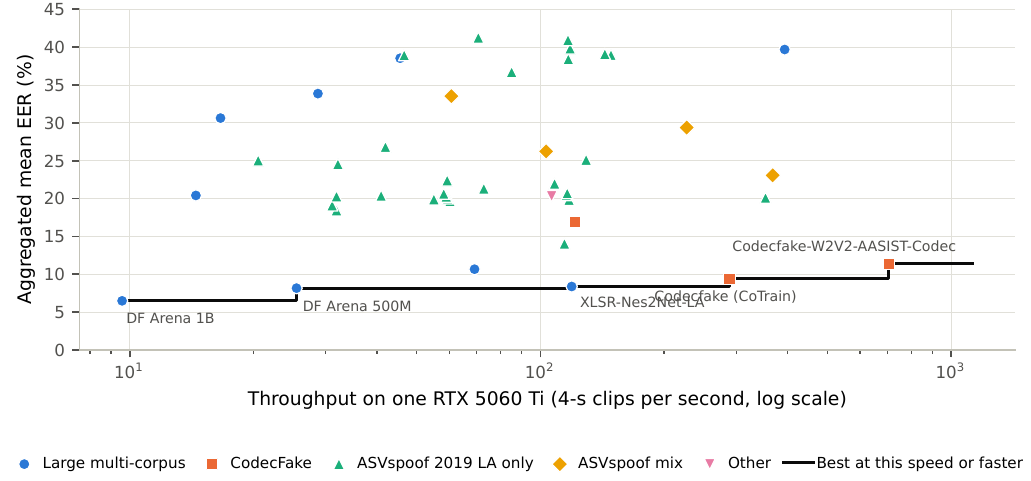}
  \caption{Aggregated mean against throughput for gold-tier systems, measured on a dedicated RTX~5060~Ti with
    the faster backend available for that card (TensorRT for 25 systems, PyTorch otherwise). The line is the
    best result at each throughput or above.}
  \label{fig:arena-throughput}
\end{figure}

\paragraph{Accuracy versus throughput} Speed predicts accuracy even less than size: across the
46 gold systems, the rank correlation between throughput on one RTX~5060~Ti
and aggregated mean is 0.13 (\cref{fig:arena-throughput}). The most accurate systems are
among the slowest: DF-Arena-1B~\citep{raptor} scores 10 clips per second, while the
Codecfake-trained W2V2-AASIST~\citep{codecfake} reaches 289 (CoTrain, 9.4\%) and
704 clips per second (Codec, 11.4\%), 30--70 times more for 3--5 points of EER.

\subsection{Model families}
\label{sec:arena-families}
\begin{figure}[!htbp]
  \centering
  \includegraphics[width=\linewidth]{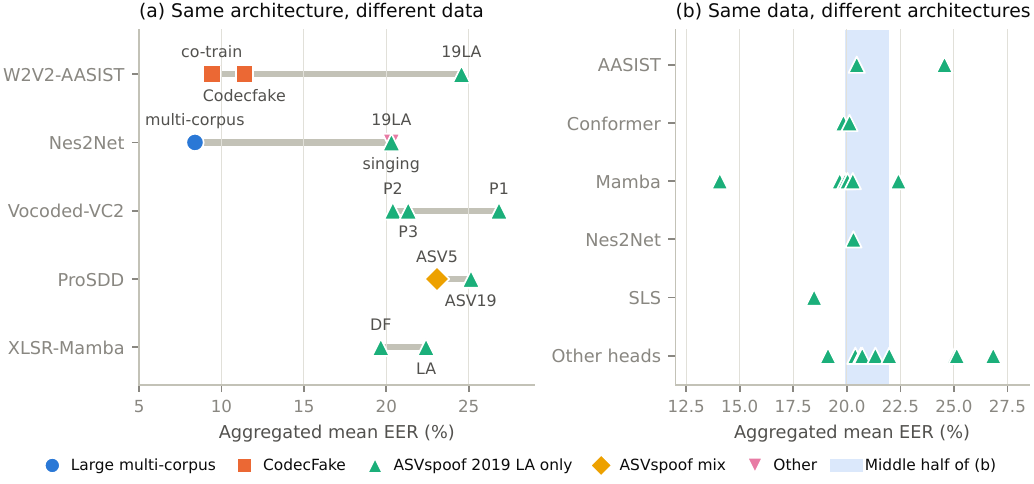}
  \caption{(a) Architectures evaluated with different training data; ``co-train'': ASVspoof~2019~LA
    and Codecfake together. (b) Gold-tier systems trained only on ASVspoof~2019~LA with a
    self-supervised front-end, by architecture; the shaded band holds the middle half of them.
    Changing the data moves results far more than changing the architecture.}
  \label{fig:arena-families}
\end{figure}

Several architectures appear on the board more than once, trained on different data, and many
different architectures appear trained on the same data. Together they separate the effect of
the architecture from that of the training data (\cref{fig:arena-families}); the answer is the same
as in our controlled study (\cref{sec:study}).

\paragraph{Same architecture, different data} The W2V2-AASIST architecture~\citep{Tak2022wav2vec}
averages 24.6\% when trained on
ASVspoof~2019~LA, 11.4\% when trained on
Codecfake~\citep{codecfake} and 9.4\% when trained on
both: a 2.6-fold reduction with no change to the model. Nes2Net~\citep{nes2net} goes from
20.3\% on ASVspoof~2019~LA to
8.4\% on the multi-corpus MultiAPI
Spoof~\citep{multiapi}. Smaller changes to the data move results by a few points: training on
ASVspoof~5~\citep{asvspoof5} instead of ASVspoof~2019 (ProSDD~\citep{prosdd},
25.1 to 23.1\%), adding codec augmentation (XLSR-Mamba~\citep{xlsr_mamba},
22.4 to 19.7\%), or changing the vocoded pre-training data
(Vocoded-VoxCeleb2~\citep{vocoded_voxceleb2}, 26.8 to 20.4\%).

\paragraph{Same data, different architectures} The reverse holds as well. The
21 gold systems that
pair a self-supervised front-end with training on ASVspoof~2019~LA alone span AASIST, Conformer-TCM~\citep{TCM},
Mamba, Nes2Net and SLS~\citep{xlsr_sls} heads, yet half of them fall between
19.9\% and 22.0\%.
The one clear outlier, XLSR-MamBo~\citep{xlsr_mambo} at 14.1\%, still
trails every multi-corpus system in the top ten. Training recipes matter little in comparison:
across the AntiDeepfake backbones~\citep{antideepfake}, RawBoost augmentation~\citep{tak2022rawboostrawdataboosting}
changes the mean by at most about one point, with one exception (HuBERT-XL,
12.7 vs 23.3\%).

\paragraph{The front-end sets the floor} What the architecture does decide is whether a
self-supervised front-end is used at all (\cref{tab:arena-frontends}). Systems on XLS-R include
every leader, Whisper features lag far behind, and systems without a self-supervised front-end
stay near chance whatever their head.

\begin{table}[!htbp]
  \centering
  \caption{Gold-tier systems by front-end (snapshot of \protect2026-12-14).
    Aggregated mean EER in \%.}
  \label{tab:arena-frontends}
  \footnotesize
  \begin{tabularx}{\linewidth}{@{}X c r r@{}}
    \toprule
    \textbf{Front-end} & \textbf{Systems} & \textbf{Best} & \textbf{Median} \\
    \midrule
    XLS-R / XLSR-53~\citep{wav2vec_xlsr} & 30 & 6.5 & 20.2 \\
    wav2vec~2.0~\citep{wav2vec2}, WavLM~\citep{wavlm}, UniSpeech-SAT~\citep{unispeech_sat} & 4 & 20.3 & 24.1 \\
    Audio LLM (Qwen2.5-Omni~\citep{qwen25omni}) & 1 & 20.4 & 20.4 \\
    Whisper~\citep{whisper} & 2 & 33.5 & 33.7 \\
    No self-supervised front-end (raw, spectral, wavelet) & 9 & 36.7 & 39.1 \\
    \bottomrule

  \end{tabularx}
\end{table}

\subsection{Benchmark analysis: redundancy and saturation}
\label{sec:arena-benchmarks}
Because every system runs on every dataset, the Arena also evaluates the benchmarks themselves:
which ones rank systems the same way, which ones still separate them, which generators still
evade detection, and what had to be fixed before a dataset could be used.

\paragraph{Redundancy} Across gold systems, the median rank correlation between two datasets is
$\rho=0.63$ (\cref{fig:arena-corr} in \cref{app:arena-ui}).
Vocoder re-synthesis and Chinese corpora form the tightest cluster: CFAD~\citep{cfad} and
LibriSeVoc~\citep{librisevoc} rank systems almost identically
($\rho=0.94$), as do CFAD and CVoiceFake~\citep{cvoicefake}
($\rho=0.90$), so a benchmark suite needs only one of them. Datasets built from one source agree
even more closely: the two rounds of ADD~2022~\citep{add22} give $\rho=0.99$, and VoiceWukong~\citep{wukong}
and its degraded copy $\rho=0.92$. The datasets that add the most independent information are
ASVspoof~2019~LA~\citep{asvspoof2019}, EmoSpoofTTS~\citep{emospoof}, ASVspoof~5~\citep{asvspoof5},
ASVspoof~2021~LA~\citep{asvspoof2021}, VoiceWukong-Hard and LRLspoof~\citep{lrlspoof}, with mean
correlations to the rest of 0.25--0.49. For
ASVspoof~2019~LA this independence is a weakness rather than a strength: its ranking is
unrelated, or even opposite, to rankings on modern zero-shot TTS such as CD-ADD~\citep{cd_add}
($\rho=-0.23$).

\begin{figure}[!htbp]
  \centering
  \includegraphics[width=\linewidth]{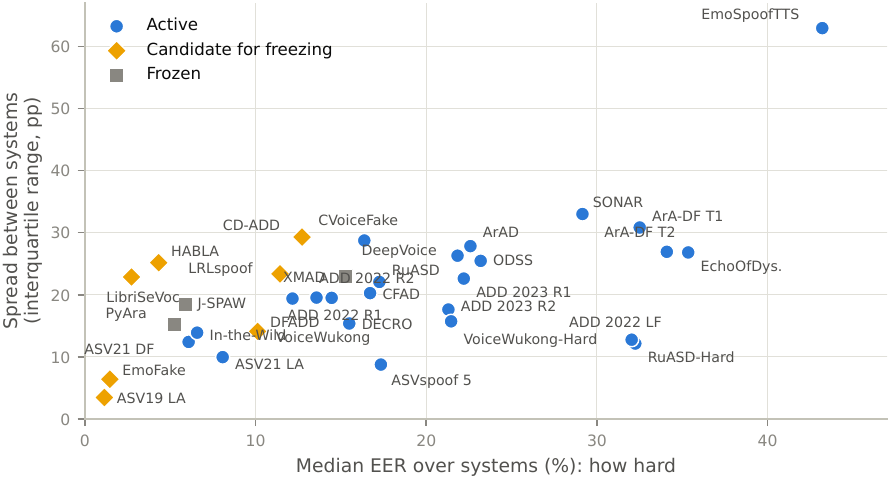}
  \caption{How hard each dataset is (median EER or 1$-$SRR over systems) against how strongly it
    separates them (interquartile range). Useful benchmarks sit up and to the right.}
  \label{fig:arena-difficulty}
\end{figure}

\paragraph{Difficulty and discrimination} A useful benchmark is hard enough to leave room for
progress and spreads systems apart (\cref{fig:arena-difficulty}). ASVspoof~2019~LA and
EmoFake~\citep{emofake} do neither: their median EERs are
1.1 and 1.5\% and systems differ by only a
few points, which is why both are candidates for freezing (\cref{sec:arena-core}).
ASVspoof~5 is hard (median 17.3\%) but separates systems
little (interquartile range 8.7\,pp): nearly all systems find it
similarly difficult. EmoSpoofTTS is the most extreme on both axes, with a median 1$-$SRR of
43.2\% and an interquartile range of 63\,pp:
a system either detects emotional zero-shot TTS or misses most of it. The datasets added most
recently are among the hardest: the median system reaches 32--35\% EER on RuASD-Hard~\citep{ruasd},
both ArA-DF tracks and EchoOfDysarthria (\cref{sec:dysarthric}).

\paragraph{Generators that still evade detection} Per-generator results
(\cref{tab:arena-generators}) explain where the difficulty comes from. Of the
371
generators scored by at least 20 gold systems, 37
are caught by the median system almost perfectly, among them the classic ASVspoof~2019 attacks.
Only seven push the median system to
chance level or worse (45\% or more). All seven are recent neural TTS models. Six are scored on
the spoof-only LRLspoof and EmoSpoofTTS, where a threshold transferred from DeepVoice decides
(\cref{sec:arena-threshold}); the seventh, a Russian fine-tune of F5-TTS in RuASD~\citep{ruasd}, is
scored as more genuine than real speech by most systems (median EER 78.7\%). For almost every generator, however, at least one system on the board
detects it nearly perfectly, so the problem is generalisation, not detectability.

\begin{table}[!htbp]
  \centering
  \caption{The generators that evade detection most often, among those scored by at least 20
    gold-tier systems (snapshot of \protect2026-12-14).
    Languages: ISO 639 codes, the most frequent first. EER, or 1$-$SRR for spoof-only datasets, in \%;
    Q3: upper quartile over systems.}
  \label{tab:arena-generators}
  \footnotesize
  \begin{tabular}{@{}l l l r r r@{}}
    \toprule
    \textbf{Generator} & \textbf{Dataset} & \textbf{Languages} & \textbf{Median} & \textbf{Q3} & \textbf{Best} \\
    \midrule
    F5-TTS (Russian fine-tune)~\citep{f5tts} & RuASD~\citep{ruasd} & ru & 78.7 & 86.4 & 6.13 \\
    Kokoro~\citep{kokoro} & LRLspoof~\citep{lrlspoof} & fr, pt, en, hi, +2 & 73.1 & 81.3 & 0.00 \\
    CosyVoice~\citep{cosyvoice} & EmoSpoofTTS~\citep{emospoof} & en & 69.8 & 84.8 & 0.81 \\
    F5-TTS~\citep{f5tts} & EmoSpoofTTS~\citep{emospoof} & en & 65.5 & 84.8 & 0.22 \\
    CosyVoice 3~\citep{cosyvoice3} & LRLspoof~\citep{lrlspoof} & ja, ko & 60.5 & 80.8 & 0.00 \\
    Zonos~\citep{zonos} & LRLspoof~\citep{lrlspoof} & ja & 51.1 & 71.4 & 0.00 \\
    OuteTTS~\citep{outetts} & LRLspoof~\citep{lrlspoof} & pl, be, lt, ka, +2 & 51.0 & 61.1 & 0.00 \\
    StyleTTS 2~\citep{styletts2} & EmoSpoofTTS~\citep{emospoof} & en & 43.5 & 76.1 & 0.05 \\
    FlashSpeech~\citep{flashspeech} & SONAR~\citep{sonar} & en & 42.2 & 62.9 & 0.85 \\
    kNN-VC~\citep{knnvc} & XMAD~\citep{xmad} & ar & 40.1 & 50.9 & 2.59 \\
    ElevenLabs & RuASD~\citep{ruasd} & ru & 40.0 & 44.6 & 9.08 \\
    QuickVC & VoiceWukong-Hard~\citep{wukong} & en & 39.9 & 43.9 & 21.07 \\
    \bottomrule

  \end{tabular}
\end{table}

\paragraph{Problems found during packaging} Turning public datasets into a reproducible benchmark
exposed problems in ten of them
(\cref{tab:arena-issues}). Some would have silently corrupted results: mislabelled bona fide
speech in SONAR~\citep{sonar}, inverted labels in ArAD~\citep{ArabicAudioDeepfakes}, and source files
that decode to silence without raising an error in In-the-Wild~\citep{in_the_wild}. Each was resolved
before the dataset was pinned.

\begin{table}[!htbp]
  \centering
  \caption{Problems found while packaging Core datasets, and how they were fixed.}
  \label{tab:arena-issues}
  \footnotesize
  \setlength{\tabcolsep}{4pt}
  \begin{tabularx}{\linewidth}{@{}l X X@{}}
    \toprule
    \textbf{Dataset} & \textbf{Problem} & \textbf{Fix} \\
    \midrule
    SONAR~\citep{sonar} & 600 Seed-TTS prompts are real speech but were labelled spoof & Excluded; 4{,}548 $\rightarrow$ 3{,}948 trials \\
    SONAR & Mixed sample rates and formats, MP3 data inside .wav files & Re-encoded to 16\,kHz mono FLAC \\
    ArAD~\citep{ArabicAudioDeepfakes} & Labels inverted relative to the Arena convention; 343 clips under 1\,s & Labels re-mapped; short clips dropped \\
    DECRO~\citep{decro} & File names collide between the English and Chinese subsets & Language prefix added to utterance IDs \\
    J-SPAW~\citep{j_spaw} & Release ships only the LA track; replay audio absent & LA track packaged only \\
    ODSS~\citep{odss} & VCTK subset contains spoofed speech only; licence differs between sources & Kept as released; licence taken from the source \\
    XMAD~\citep{xmad} & 46{,}773 bona fide entries point to missing files & Missing entries dropped; subsets kept spoof-only \\
    In-the-Wild~\citep{in_the_wild} & Float WAVs decode to silence when read as 16-bit & Read as float; non-silence check added to every builder \\
    LibriSeVoc~\citep{librisevoc} & 24\,kHz float audio & Re-encoded to 16\,kHz \\
    ADD 2022/2023~\citep{add22,add23} & Licence forbids redistributing the audio & Labels-only datasets \\
    Codecfake~\citep{codecfake} & Licence forbids derivatives & Not added to the Core Set \\
    \bottomrule
  \end{tabularx}
\end{table}

\subsection{Threshold transfer at scale}
\label{sec:arena-threshold}
\begin{figure}[!htbp]
  \centering
  \includegraphics[width=\linewidth]{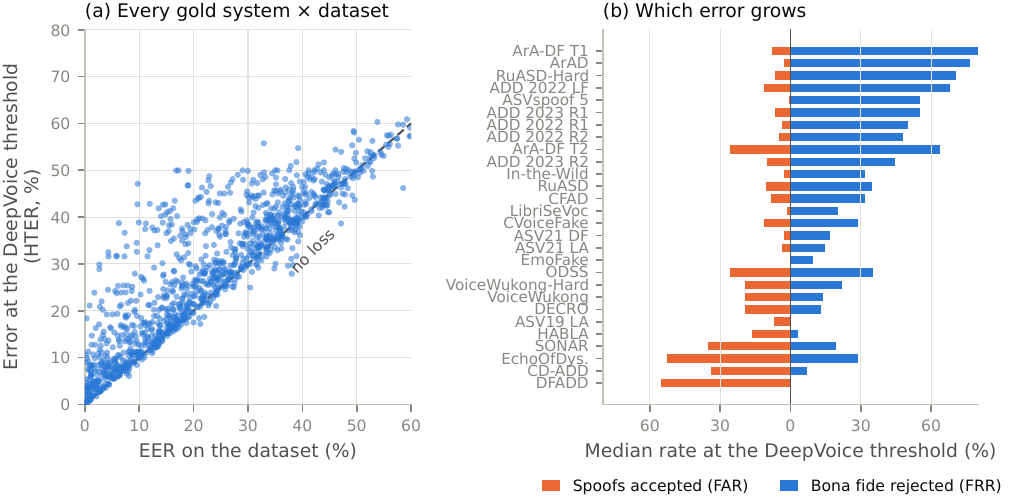}
  \caption{Threshold transfer with each system's EER threshold on DeepVoice. (a) EER against the
    error at the transferred threshold for every gold-tier system and binary dataset; points above
    the dashed line lose accuracy. (b) Median false acceptance and false rejection per dataset:
    unfamiliar real recordings are rejected, modern TTS is accepted.}
  \label{fig:arena-transfer}
\end{figure}

EER is computed at the best threshold for each dataset, which a deployed detector never knows.
The Arena already fixes one operating point per system, its EER threshold on
DeepVoice~\citep{DeepVoice}, to score the spoof-only datasets (\cref{sec:arena-core}). Applying the
same threshold to every other dataset turns the board into a large test of threshold transfer:
1{,}268 system--dataset pairs, measured by the
half-total error rate (HTER), the mean of false acceptance and false rejection
(\cref{fig:arena-transfer}). This is independent evidence for the threshold-transfer finding of our evaluation
(\cref{sec:results-threshold}).

\paragraph{Errors grow, unevenly} At the transferred threshold the median error rises from
21.6\% to 28.4\%.
The loss is small for most pairs but large for many: it exceeds 10 percentage points in
17\% of them and 20 points in
5\%. Better systems do not transfer better:
multi-corpus systems lose about as much as those trained only on ASVspoof~2019~LA.

\paragraph{Two failure modes} Which error grows depends on the dataset (\cref{fig:arena-transfer}b).
On most datasets the threshold becomes too strict and rejects real speech: the median false
rejection rate reaches 85\% on ArA-DF Track~1~\citep{aradf2026}, 77\% on ArAD~\citep{ArabicAudioDeepfakes},
71\% on RuASD-Hard~\citep{ruasd}, 68\% on ADD~2022 Track~1~\citep{add22} and 55\% on
ASVspoof~5~\citep{asvspoof5}, where the bona fide recordings differ most from DeepVoice. On modern
zero-shot and diffusion TTS the threshold becomes too lenient and accepts fakes: the median false
acceptance rate is 55\% on DFADD~\citep{dfaad},
35\% on SONAR~\citep{sonar} and 34\% on CD-ADD~\citep{cd_add}, and it reaches 53\% on the dysarthric
fakes of EchoOfDysarthria (\cref{sec:dysarthric}). The same
mechanism explains the spoof-only datasets, where 1$-$SRR is exactly the false acceptance rate at
this threshold: six of the seven generators that defeat the median system in \cref{tab:arena-generators}
are scored this way.

\paragraph{Where to calibrate} The choice of calibration data matters as much as the model
(\cref{fig:arena-transfer-matrix} in \cref{app:arena-ui}). Calibrating on the evaluation dataset itself gives a median
HTER of 19.6\%, calibrating on any other
dataset 27.4\% on average. The best sources,
ArA-DF Track~2, RuASD, ADD~2023 and ASVspoof~2021~LA~\citep{asvspoof2021}, lead to about
24\% elsewhere. ASVspoof~2019~LA~\citep{asvspoof2019},
the usual development set in the literature, is among the worst
(35.4\%), second only to DFADD.

\paragraph{Languages} On LRLspoof~\citep{lrlspoof}, the same threshold accepts almost no
synthetic speech in many low-resource languages but most of it in Lithuanian, Hindi, Telugu, French
and Korean (median 1$-$SRR above 56\%). Each
language, however, is synthesized by only one or two systems, so language and generator are
confounded here: the hardest languages come from OuteTTS~\citep{outetts} (Lithuanian),
Kokoro~\citep{kokoro} (Hindi, French), IndicTTS~\citep{indictts} (Telugu) and
CosyVoice~3~\citep{cosyvoice3} (Korean), and the easiest low-resource ones from
Silero~\citep{silero}. \Cref{sec:lrlspoof} analyses this corpus under controlled conditions.

\subsection{Governance and limitations}
\label{sec:arena-limitations}
The Arena is run by lab260, whose members
also submit models to it, among them the
Spectra models~\citep{spectra_aasist,spectra_aasist3,spectra_0},
AASIST3~\citep{aasist3}, Res2TCNGuard and
ResCapsGuard~\citep{Borodin_Kudryavtsev_Mkrtchian_Gorodnichev_2024}. Three rules keep this fair. Maintainer models go
through the same pull request, automatic verification and nightly re-validation as everyone else's;
there is no shortcut. Lab models without a paper stay in the unpublished tier and do not enter the
board-wide ranking. And every decision is public and versioned: dataset freezes and their dates,
the ranking rules, and every provenance entry live in the arena manifest and its changelog. Some
steps remain judgement calls by the maintainers, namely saturation reviews, matching training data
to test sets and confirming near-chance results; they are documented, and anyone can challenge a
result or a provenance entry on the Hugging Face discussion pages.

The Arena also has limitations that readers should keep in mind:
\begin{itemize}
  \item \textbf{Scores, not models.} A scoring-verified result proves that a number follows from
    the submitted scores, not that the stated model produced them; only inference-verified
    results were re-run end to end.
  \item \textbf{Declared training data.} The n/a$^{*}$ rule relies on what submitters declare and
    cannot detect undeclared overlap. Some systems, including our own
    Spectra models~\citep{spectra_aasist,spectra_aasist3,spectra_0},
    have undocumented training data, so their near-perfect results on several datasets should be read
    with care. At the time of writing, some declared overlaps are also missing because the
    submission tool drops the training-data field; these entries are being added by hand.
  \item \textbf{Metric choices.} 1$-$SRR uses a threshold calibrated on DeepVoice, a small dataset
    of 5{,}053 trials and 8 speakers; models that score whole utterances see only the first 4\,s,
    which may disadvantage models built for longer context; and the saturation rule and the choice
    of mean both change rankings (\cref{sec:arena-future}).
  \item \textbf{Coverage.} The Core Set has no replay or physical-access attacks, no partially
    spoofed utterances and little conversational or telephone speech, and English has the
    largest share of trials.
  \item \textbf{Licences.} Some datasets can only be hosted as labels (ADD~2022 and 2023) or carry
    non-commercial licences, so not all audio can be redistributed.
\end{itemize}

\subsection{Comparison with Speech DF Arena}
\label{sec:arena-dfarena}
Speech DF Arena~\citep{speechdfarena} introduced the idea of a public leaderboard for speech
deepfake detection, and the Speech Anti-Spoofing Arena continues and develops it. Both start from
the same observation, that published numbers are not comparable and detectors must be judged
across many datasets, and both find that no single model wins everywhere and that ASVspoof~2019
is among the datasets least aligned with average performance. Speech DF Arena's first phase
evaluated 15 systems on 14 evaluation sets in English and Chinese, ranked by a pooled EER under
one global threshold; it has since added three systems and an Elo ranking. As of
December~2026 its leaderboard is paused
while its next stage is prepared, whereas the Speech Anti-Spoofing Arena is active and updates
with every merged submission. \Cref{tab:arena-dfarena} compares the two.

The Arena develops the idea in three directions. It is broader: 34 datasets in 76
languages and 76 systems. It makes trust explicit rather than declarative: datasets and score
files are pinned, metrics are recomputed on every submission and every night, and overlap with
training data is recorded per dataset and excluded from scores, where Speech DF Arena instead
forbids such training by policy. And it keeps the benchmark current: coverage tiers separate full
from partial and papered from unpublished results, and solved datasets are frozen. The two
leaderboards also connect: DF-Arena-1B, released by the Speech DF Arena team~\citep{raptor}, is
evaluated on our board and leads its pooled ranking.

\begin{table}[!htbp]
  \centering
  \caption{Speech DF Arena (its publication~\citep{speechdfarena} and public Space, checked on
    2026-12-14) and the Speech Anti-Spoofing Arena (snapshot of \protect2026-12-14). ``Not described'':
    not stated in the publication or on the Space.}
  \label{tab:arena-dfarena}
  \footnotesize
  \setlength{\tabcolsep}{5pt}
  \begin{tabularx}{\linewidth}{@{}l X X@{}}
    \toprule
    & \textbf{Speech DF Arena} & \textbf{Speech Anti-Spoofing Arena (ours)} \\
    \midrule
    Status                & \textbf{Paused}: leaderboard and submissions on hold while the next stage is prepared & \textbf{Active}: updated with every merged submission and re-validated nightly \\
    Datasets              & 14 evaluation sets & 34 (31 active, 3 frozen) \\
    Languages             & English, Chinese & 76 \\
    Systems               & 18 (in its Elo ranking) & 76 (63 with a paper, 12 unpublished, 1 random baseline) \\
    Metrics               & EER, pooled EER (one global threshold), accuracy, F1 & EER; 1$-$SRR at a transferred threshold for spoof-only sets \\
    Ranking               & Pooled EER; Elo over pairwise per-dataset wins & Coverage tiers; aggregated and pooled means \\
    Submission            & Score files through a form, evaluated by the organisers & Pull request with checksummed score files \\
    Data versions         & Download links & Every dataset pinned to a commit \\
    Result verification   & API access for proprietary systems on request & Metrics recomputed on every submission and nightly; optional end-to-end re-run \\
    Training-data overlap & Training on public evaluation or development sets forbidden by policy & Declared per dataset in a public provenance file; overlapping cells excluded (n/a$^{*}$) \\
    Benchmark saturation  & Not described & Periodic review; solved datasets frozen \\
    Model artefacts       & Released weights & Vendored code, ONNX and TensorRT exports, model cards with live badges \\
    \bottomrule
  \end{tabularx}
\end{table}

\begin{figure}[!htbp]
  \begin{figpanel}
    \begin{tikzpicture}
      \begin{axis}[
          width=0.97\linewidth, height=6.4cm,
          xmode=log, ymode=log,
          xmin=0.04, xmax=100, ymin=0.04, ymax=100,
          xlabel={EER on Speech DF Arena (\%)}, ylabel={EER on our Arena (\%)},
          label style={font=\sffamily\small}, tick label style={font=\sffamily\footnotesize},
          grid=major, grid style={black!8},
          axis line style={black!35},
          legend style={font=\sffamily\footnotesize, draw=none, fill=white, fill opacity=0.85,
                        at={(0.03,0.97)}, anchor=north west},
          legend cell align=left]
        \addplot[black!35, dashed, domain=0.04:100, samples=2, forget plot] {x};
        \addplot[only marks, mark=*, mark size=2.4pt, draw=white, fill=tr-accent] coordinates {(7.45,7.46) (0.23,0.23) (18.76,18.76) (19.37,19.37) (7.54,7.48) (1.72,1.86) (24.72,24.19) (7.79,7.85) (0.18,0.15) (18.85,18.76) (23.42,23.43) (8.88,9.17) (2.27,2.27) (26.57,26.4) (7.75,8.48) (0.12,0.13) (22.05,22.25) (21.13,21.42) (11.14,11.52) (3.04,3.07) (31.53,33.33) (11.19,11.22) (0.22,0.22) (16.24,16.25) (27.74,27.75) (11.92,11.92) (11.13,11.21) (46.12,46.12) (6.7,9.22) (0.42,0.17) (14.4,20.01) (21.84,21.84) (10.69,10.7) (2.15,2.22) (24.26,24.27) (26.72,26.72) (5.83,5.83) (22.54,22.55) (41.24,43.7) (24.11,24.13) (15.28,15.36) (58.66,49.64) (43.0,43.01) (0.82,0.83) (35.53,35.53) (47.75,47.75) (41.86,39.0) (37.65,37.98) (57.47,57.61)};
        \addlegendentry{seven agreeing datasets}
        \addplot[only marks, mark=diamond*, mark size=3.2pt, draw=white, fill=tr-hf-orange] coordinates {(2.86,7.39) (1.91,3.93) (2.99,6.94) (2.14,3.51) (2.17,6.14) (1.49,3.61) (0.82,8.11) (6.63,8.32) (0.93,7.43) (1.88,4.08) (15.82,15.96) (11.46,12.35) (21.07,17.04)};
        \addlegendentry{ASVspoof 2021 LA and DF}
      \end{axis}
    \end{tikzpicture}
  \end{figpanel}
  \caption{The same seven systems evaluated independently by Speech DF Arena (EERs from its
    publication~\citep{speechdfarena}) and by our Arena, on nine shared datasets. Points on the
    dashed line agree exactly; 0\% is shown as 0.05\% on the log scale.}
  \label{fig:arena-dfarena}
\end{figure}
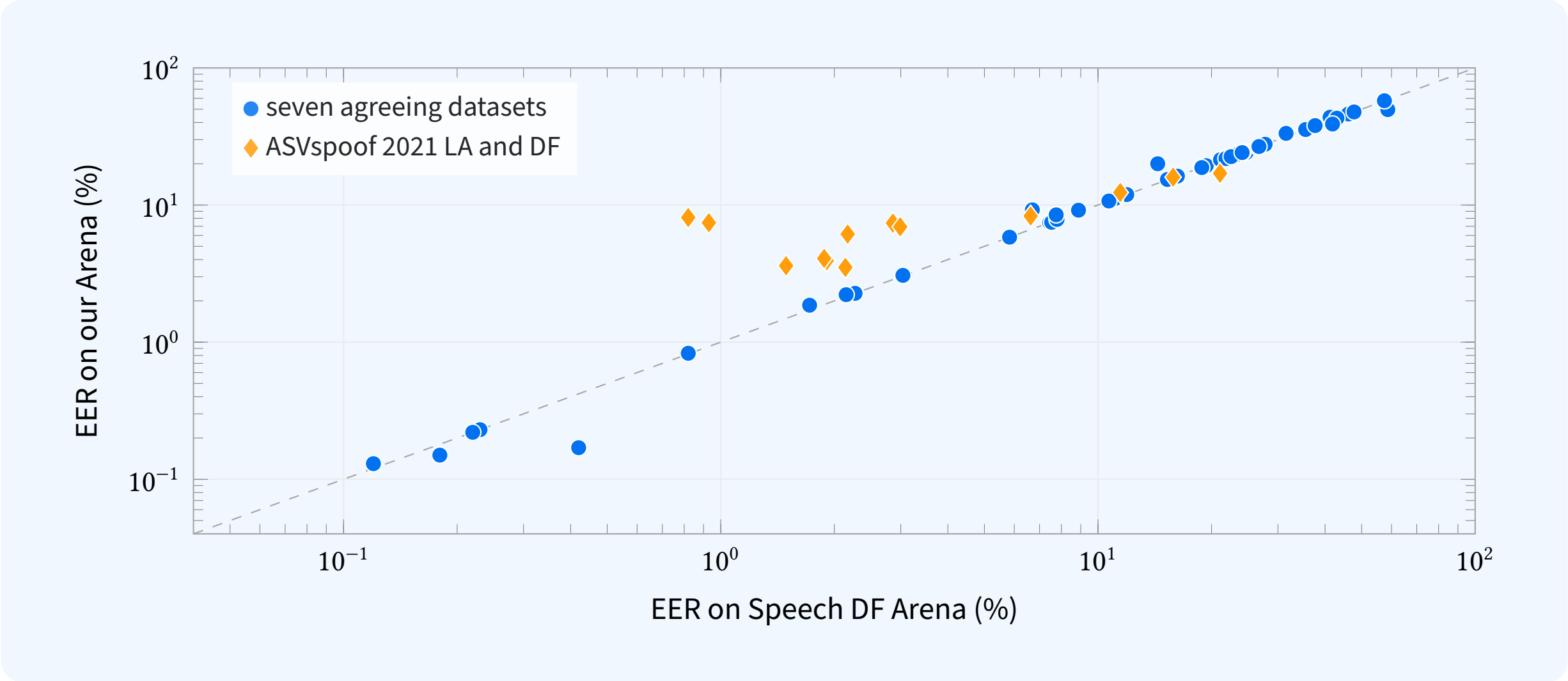

\paragraph{Agreement between the two leaderboards}
Seven systems were evaluated independently by both leaderboards on nine shared datasets, which
gives a rare check of reproducibility across platforms (\cref{fig:arena-dfarena}). Over these
62
results, the two boards rank systems almost identically (Spearman
$\rho=0.98$), and on seven of the nine datasets the
median absolute difference is at most 0.17
percentage points. The differences concentrate on ASVspoof~2021 LA and DF, where our EERs are
consistently higher (median differences of
4.0 and
2.1\,pp), although both boards score the
same evaluation subset. Version mismatches in the checkpoints or data, or differences in the
implementation of preprocessing or scoring, could explain the gap, but we did not find a
particular reason.

\subsection{Future work}
\label{sec:arena-future}
The analyses in this section point to the next steps for the Arena.

\paragraph{Benchmark}
\begin{itemize}
  \item \textbf{Saturation review.} Seven active datasets already meet the saturation rule
    (\cref{sec:arena-core}); we will review them and freeze those that no longer separate systems.
  \item \textbf{Many more datasets.} The Core Set has already grown from 24 to 34 datasets, with
    our own releases RuASD~\citep{ruasd} and EchoOfDysarthria (\cref{sec:ruasd,sec:dysarthric}),
    the ArA-DF-2026 tracks, VoiceWukong~\citep{wukong} and further ADD rounds, and we plan to grow it
    substantially. Next come public datasets we already use to train and evaluate AASIST4 but that
    are not yet on the board: DeepFakeEval~\citep{DeepFakeEval}, DDSD~\citep{ddsd}, DiffSSD~\citep{DiffSSD},
    Fake or Real~\citep{fakeorreal}, FMFCC~\citep{fmfcc}, LatinaVoice~\citep{LatinVoice},
    MASRI~\citep{masri}, Samromur synthetic~\citep{samromur},
    ShiftySpeech~\citep{shiftyspeech}, SpeechFake~\citep{speechfake},
    SpMis~\citep{spmis}, SpoofCeleb~\citep{spoofceleb}, TimitTTS~\citep{timittts}
    and WaveFake~\citep{WaveFake}, each subject to its licence and to
    the same packaging checks.
  \item \textbf{Fewer redundant, more informative datasets.} Datasets that rank systems almost
    identically, such as CFAD and LibriSeVoc or the two ADD~2022 rounds (\cref{sec:arena-benchmarks}), add little; new
    datasets should instead cover what is missing: modern zero-shot TTS, emotional and expressive
    speech, more languages, and conversational and telephone audio.
\end{itemize}

\paragraph{Ranking}
\begin{itemize}
  \item \textbf{Fairer aggregation.} We are looking for fairer ways to combine per-dataset results
    into one score, starting with replacing the aggregated and pooled means with macro- and
    micro-averaged EER.
  \item \textbf{Breakdowns.} Beyond one mean per system, we plan per-language, per-generator and
    per-channel aggregations, so that a model can be compared on the languages, spoofing systems
    and recording conditions that matter for a given use.
  \item \textbf{Fixed operating points.} Because errors grow sharply at a transferred threshold
    (\cref{sec:arena-threshold}), we plan to report the error at a fixed threshold alongside EER, so
    that calibration becomes part of the ranking rather than a separate analysis.
  \item \textbf{Efficiency.} Throughput is now measured on one reference GPU for 74 systems
    (\cref{sec:arena-tooling}); we plan to rank accuracy against inference cost, not only against parameter
    count (\cref{sec:arena-size}).
\end{itemize}

\paragraph{Process}
\begin{itemize}
  \item \textbf{Complete provenance.} The submission tool will keep declared training data, so
    that overlap with test sets is recorded automatically rather than added by hand.
  \item \textbf{Community.} We will reach out to model authors and encourage third-party
    submissions, so that the board is driven less by the maintainers' own integrations.
\end{itemize}
\section{Conclusion}
\label{sec:conclusion}

AASIST4 shows that speech deepfake detection can generalise far beyond its training benchmarks. With a W2V-BERT~2.0
front-end, a scaled AASIST graph back-end and 26{,}000 hours from 42 corpora, it reaches 4.05\% pooled EER on fifteen
public test sets, four times lower than the best released detector scored on all of them and three times lower on the
nine sets they all share, and is the best system on 16 of 20 test sets,
including Arabic, Russian and dysarthric speech that no detector has been tuned for (\cref{sec:results}).

The controlled study of more than 80 models turns this result into a recipe (\cref{sec:study-findings}):
\begin{enumerate}[leftmargin=1.4em, itemsep=1pt]
  \item the front-end decides first: W2V-BERT~2.0 beats XLS-R and OmniASR encoders up to five times its size;
  \item data beats architecture: the same model is two to five times better when trained on many corpora and
    generator families;
  \item augmentation is not optional: without it, the pooled EER is 59\% worse;
  \item the back-end still matters: a graph back-end over all SSL layers beats generic heads of equal size;
  \item only the hardest test sets reveal real differences; development data does not.
\end{enumerate}

The Speech Anti-Spoofing Arena (\cref{sec:arena}) confirms this independently on 76 systems and 34 datasets: training
data separates the field far more than size or architecture, near-perfect ASVspoof~2019~LA scores say almost nothing
about real-world performance, and fixed thresholds rarely transfer. The open problems are now explicit: adversarial
attacks, commercial generators, channel degradation and atypical speech. With AASIST4, the Arena and three new
datasets released openly, the field can measure them on common ground.

\subsection{Release}
\label{sec:release}
We release the model, the code, the datasets and the evaluation infrastructure of this report, together with the
papers that describe the individual components. \Cref{tab:release} collects the links; items marked TBA will be linked when
they are made public.

\newcommand{\relgroup}[1]{\multicolumn{3}{@{}l@{}}{\sffamily\bfseries\color{tr-accent}#1}\\[1pt]}
\newcommand{\rellink}[2]{\href{#1}{\texttt{\scriptsize #2}}}
\newcommand{\relpend}{{\scriptsize\itshape TBA}}
\definecolor{arxivred}{HTML}{B31B1B}
\newcommand{\arxivicon}{{\sffamily\bfseries\scriptsize\color{arxivred}arXiv}}
\begin{tcolorbox}[colback=white, colframe=tr-accent, boxrule=0pt, leftrule=2pt, arc=0pt, left=8pt, right=8pt,
  top=6pt, bottom=6pt]
\captionof{table}{Released artefacts.}\label{tab:release}
\footnotesize
\renewcommand{\arraystretch}{1.15}
\begin{tabularx}{\linewidth}{@{}c@{\hspace{6pt}}>{\raggedright\arraybackslash}X@{\hspace{8pt}}l@{}}
  \relgroup{Collection}
  \hficon & Everything in one place: model, datasets and Arena & \rellink{https://huggingface.co/collections/bitmanagerai-speech-lab/aasist4}{hf.co/collections/bitmanagerai-speech-lab/aasist4} \\[3pt]
  \relgroup{Models}
  \hficon & AASIST4 (PyTorch, ONNX, TensorRT) & \rellink{https://huggingface.co/lab260/AASIST4}{hf.co/lab260/AASIST4} \\
  \hficon & Spectra-AASIST (preliminary AASIST4 experiment) & \rellink{https://huggingface.co/lab260/Spectra-AASIST}{hf.co/lab260/Spectra-AASIST} \\
  \hficon & Spectra-AASIST3 (preliminary AASIST4 experiment) & \rellink{https://huggingface.co/lab260/Spectra-AASIST3}{hf.co/lab260/Spectra-AASIST3} \\
  \hficon & Spectra-0 (preliminary AASIST4 experiment) & \rellink{https://huggingface.co/lab260/spectra_0}{hf.co/lab260/spectra\_0} \\[3pt]
  \relgroup{Datasets}
  \hficon & LRLspoof~\citep{lrlspoof} & \rellink{https://huggingface.co/datasets/lab260/LRLspoof}{hf.co/datasets/lab260/LRLspoof} \\
  \hficon & EchoOfDysarthria (\cref{sec:dysarthric}) & \rellink{https://huggingface.co/datasets/lab260/EchoOfDysarthria}{hf.co/datasets/lab260/EchoOfDysarthria} \\
  \hficon & RuASD~\citep{ruasd} & \rellink{https://huggingface.co/datasets/lab260/RuASD}{hf.co/datasets/lab260/RuASD} \\
  \faListUl & Training mixture: list of sources & \cref{app:data} \\[3pt]
  \relgroup{Code}
  \faGithub & AASIST4 training and evaluation framework & \rellink{https://github.com/lab260ai/AASIST4}{github.com/lab260ai/AASIST4} \\
  \faGithub & speech-spoof-bench, with the Arena CI workflows and Claude Code skills & \rellink{https://github.com/lab260ai/speech_spoof_bench}{github.com/lab260ai/speech\_spoof\_bench} \\[3pt]
  \relgroup{Speech Anti-Spoofing Arena}
  \hficon & Leaderboard & \rellink{https://huggingface.co/spaces/SpeechAntiSpoofingBenchmarks/SpeechAntiSpoofingArena}{hf.co/spaces/SpeechAntiSpoofingBenchmarks/\ldots} \\
  \hficon & Organisation: benchmark datasets and evaluated models & \rellink{https://huggingface.co/SpeechAntiSpoofingBenchmarks}{hf.co/SpeechAntiSpoofingBenchmarks} \\
  \hficon & Arena manifest & \rellink{https://huggingface.co/datasets/SpeechAntiSpoofingBenchmarks/arena-manifest}{hf.co/datasets/\ldots/arena-manifest} \\[3pt]
  \relgroup{Papers}
  \arxivicon & AASIST4 & \relpend \\
  \arxivicon & EchoOfDysarthria & \relpend \\
  \arxivicon & LRLspoof: evaluation across 66 languages~\citep{lrlspoof} & \rellink{https://arxiv.org/abs/2603.02364}{arXiv:2603.02364} (\rellink{https://www.isca-archive.org/interspeech_2026/borodin26b_interspeech.html}{Interspeech 2026}) \\
  \arxivicon & RuASD: Russian anti-spoofing~\citep{ruasd} & \rellink{https://arxiv.org/abs/2604.02374}{arXiv:2604.02374} (\rellink{https://doi.org/10.1109/ACCESS.2026.3706003}{IEEE Access 2026}) \\
  \arxivicon & Towards Scalable AASIST~\citep{viakhirev2025scalableaasistrefininggraph} & \rellink{https://arxiv.org/abs/2507.11777}{arXiv:2507.11777} (preprint) \\
  \arxivicon & Interpreting multi-branch architectures~\citep{viakhirev2026interpreting} & \rellink{https://arxiv.org/abs/2602.17711}{arXiv:2602.17711} (\rellink{https://doi.org/10.3390/math14020381}{Mathematics 2026}) \\
  \arxivicon & Collapse, not invariance~\citep{lysikova2026collapse} & \rellink{https://arxiv.org/abs/2610.00539}{arXiv:2610.00539} (submitted to ICASSP 2027) \\
\end{tabularx}
\end{tcolorbox}

\section{Contributions and Acknowledgements}
\label{sec:contributions}

\newcommand{\contrib}[2]{\noindent{\sffamily\bfseries\color{tr-accent}#1.}\enspace #2\par\smallskip}
\contrib{Core contributors}{Kirill Borodin, Maxim Maslov}
\contrib{AASIST4 model}{Maxim Maslov, Kirill Borodin}
\contrib{Controlled study, augmentation study and cross-architecture transfer}{Maxim Maslov, Kirill Borodin}
\contrib{Evaluation of released systems}{Vasilii Kudryavtsev, Maxim Maslov, Kirill Borodin}
\contrib{Training and evaluation framework}{Maxim Maslov, Kirill Borodin, Vasilii Kudryavtsev, Ksenia Lysikova, Nikita Vasiliev}
\contrib{Training data: analysis and preparation}{Kirill Borodin, Maxim Maslov, German Berezin, Nikita Vasiliev}
\contrib{EchoOfDysarthria dataset}{German Berezin, Kirill Borodin, Grach Mkrtchian}
\contrib{LRLspoof}{Kirill Borodin, Vasilii Kudryavtsev, Maxim Maslov, Grach Mkrtchian}
\contrib{RuASD}{Ksenia Lysikova, Kirill Borodin, Grach Mkrtchian}
\contrib{Interpretability of the multi-branch back-end}{Ivan Viakhirev, Kirill Borodin}
\contrib{Auxiliary training objectives}{Ksenia Lysikova, Kirill Borodin, Maxim Maslov}
\contrib{Speech Anti-Spoofing Arena}{Kirill Borodin}
\contrib{Model release}{Kirill Borodin}
\contrib{Writing and formal analysis}{Kirill Borodin}
\contrib{Supervision, administration and resources}{Grach Mkrtchian}

\paragraph{Acknowledgements} We thank BitmanagerAI and its Speech Lab for bringing us on board and giving us the room to
pursue this work. We thank Grach Mkrtchian for his long-term supervision of our team: without his guidance this report
would not exist, and neither would the researchers who wrote it.
\section*{Limitations}
\phantomsection\addcontentsline{toc}{section}{Limitations}
\paragraph{Evaluation protocol} All results score a single random 4.04\,s crop per utterance, so long utterances are only
partly seen; averaging several windows helps on long recordings (\cref{sec:study-multiseg}) but is used only in the overview
of \cref{fig:results-radar}. We report both the pooled (micro) and the mean (macro) EER because they can disagree: the pooled value is
dominated by the largest test sets, ASVspoof~5 and VoiceWukong. The fifteen test sets are public benchmarks chosen by us;
other selections would give other aggregates.

\paragraph{Controlled study} Differences of a few tenths of a point between neighbouring rows of \cref{sec:study} are small, and we
read such results as trends. Some comparisons also differ in more than one factor, as noted in the text: the
full-data point of \cref{sec:study-fraction} uses weighted layers, and the 1B and 2B XLS-R models were trained for fewer
epochs.

\paragraph{Known weaknesses of AASIST4} AASIST4 is weakest on adversarially filtered attacks, on unit-selection
synthesis and on commercial generators (\cref{sec:results-failures}). A single decision threshold does not keep the
balance between false acceptances and false rejections across domains, and on ASVspoof~5 its scores are shifted
(\cref{sec:results-threshold}); deployments should tune the threshold or recalibrate the scores on in-domain data.

\paragraph{Scope} AASIST4 decides whether a whole utterance is bona fide or spoofed. Partially spoofed utterances,
singing voice, environmental sound, replay and physical-access attacks, and streaming or on-device operation are out of
scope and were not evaluated.

\paragraph{Released benchmarks} In EchoOfDysarthria the bona fide side is limited by the source corpora: the Russian part
has only 2{,}000 bona fide utterances against 15 spoofed trials for each of them. Whether the synthetic speech reproduces
dysarthric traits rather than generic degradation is supported only by objective measures, not by clinical listening
tests. LRLspoof contains only spoofed speech, so it is evaluated by the spoof rejection rate and does not measure false
rejections of bona fide speech in the same languages.

\section*{Ethics Statement}
\phantomsection\addcontentsline{toc}{section}{Ethics Statement}
\paragraph{Dual use} Detection research is dual use. We release a strong detector together with an analysis of where it
fails (\cref{sec:results-failures}), and a released detector can be used as a target to optimise generators against,
as the adversarial attacks of ASVspoof~5 were. We report weaknesses at the level of attack and generator categories, not
as recipes for evasion, and we believe that open detectors and benchmarks help defenders more than attackers, who already
have access to the generators.

\paragraph{Synthetic speech in the released data} LRLspoof, RuASD and EchoOfDysarthria contain synthetic speech that could
in principle be misused. LRLspoof and RuASD are generated from public texts with open or commercial TTS systems; the
commercial services were used within their terms of service, and no voice of a private person was cloned without
consent. All three are released for research on spoofing detection, under the licences stated in \cref{sec:release}.

\paragraph{Dysarthric speech} EchoOfDysarthria clones the voices of people with a speech disorder, in part with models
adapted to individual speakers. The bona fide speech comes from published dysarthric corpora collected with the
informed consent of their speakers, and our use and public release follow the licences of these corpora. The purpose
of the benchmark is protective: to measure and reduce the rate at which detectors reject the real speech of people with
atypical speech.

\paragraph{Fairness and use of the detector} Detectors can falsely reject real speech of under-represented groups, such
as speakers with atypical speech or of low-resource languages, and so exclude them from voice-based services. A single
threshold does not transfer reliably across domains (\cref{sec:results-threshold}). The score of AASIST4 should
therefore not be the sole basis for consequential decisions about a person; it should be calibrated for the target
domain and combined with human review.

\paragraph{Data} The training mixture uses public corpora under their licences and in-house data that is not
released.

\paragraph{Use of AI assistants} AI assistants were used only as tools, to help draft and edit parts of the text and
figures and the code that produced them. All ideas, the research design, the experiments and the conclusions are the
authors' own; all results were computed from our own experiments, and the authors checked and take responsibility for
the content.

\bibliography{references}

@INPROCEEDINGS{add22,
  author={Yi, Jiangyan and Fu, Ruibo and Tao, Jianhua and Nie, Shuai and Ma, Haoxin and Wang, Chenglong and Wang, Tao and Tian, Zhengkun and Bai, Ye and Fan, Cunhang and Liang, Shan and Wang, Shiming and Zhang, Shuai and Yan, Xinrui and Xu, Le and Wen, Zhengqi and Li, Haizhou},
  booktitle={ICASSP 2022 - 2022 IEEE International Conference on Acoustics, Speech and Signal Processing (ICASSP)}, 
  title={ADD 2022: the first Audio Deep Synthesis Detection Challenge}, 
  year={2022},
  volume={},
  number={},
  pages={9216-9220},
  doi={10.1109/ICASSP43922.2022.9746939}
}

@article{asvspoof2019,
    title = {ASVspoof 2019: A large-scale public database of synthesized, converted and replayed speech},
    journal = {Computer Speech and Language},
    volume = {64},
    pages = {101114},
    year = {2020},
    issn = {0885-2308},
    doi = {https://doi.org/10.1016/j.csl.2020.101114},
    url = {https://www.sciencedirect.com/science/article/pii/S0885230820300474},
    author = {Xin Wang and Junichi Yamagishi and Massimiliano Todisco and Héctor Delgado and Andreas Nautsch and Nicholas Evans and Md Sahidullah and Ville Vestman and Tomi Kinnunen and Kong Aik Lee and Lauri Juvela and Paavo Alku and Yu-Huai Peng and Hsin-Te Hwang and Yu Tsao and Hsin-Min Wang and Sébastien Le Maguer and Markus Becker and Fergus Henderson and Rob Clark and Yu Zhang and Quan Wang and Ye Jia and Kai Onuma and Koji Mushika and Takashi Kaneda and Yuan Jiang and Li-Juan Liu and Yi-Chiao Wu and Wen-Chin Huang and Tomoki Toda and Kou Tanaka and Hirokazu Kameoka and Ingmar Steiner and Driss Matrouf and Jean-François Bonastre and Avashna Govender and Srikanth Ronanki and Jing-Xuan Zhang and Zhen-Hua Ling},
    }

@misc{ArabicAudioDeepfakes,
  title = {Arabic Audio DeepFake Dataset (ArAD)},
  author = {{DeepFake-Audio-Rangers}},
  year = {2024},
  howpublished = {\url{https://huggingface.co/datasets/DeepFake-Audio-Rangers/Arabic_Audio_Deepfake}},
}

@inproceedings{add23,
  author    = {Jiangyan Yi and Jianhua Tao and Ruibo Fu and Xinrui Yan and Chenglong Wang and Tao Wang and Chu Yuan Zhang and Xiaohui Zhang and Yan Zhao and Yong Ren and Le Xu and Junzuo Zhou and Hao Gu and Zhengqi Wen and Shan Liang and Zheng Lian and Shuai Nie and Haizhou Li},
  title     = {ADD 2023: the Second Audio Deepfake Detection Challenge},
  booktitle = {Proceedings of IJCAI 2023 Workshop on Deepfake Audio Detection and Analysis (DADA 2023)},
  year      = {2023},
  pages     = {125--130},
  month     = {August},
  address   = {Macau, S.A.R},
  publisher = {CEUR Workshop Proceedings},
  volume    = {3597},
  issn      = {1613-0073},
  url       = {https://ceur-ws.org/Vol-3597/paper21.pdf},
}

@inproceedings{asvspoof5,
  title     = {ASVspoof 5: crowdsourced speech data, deepfakes, and adversarial attacks at scale},
  author    = {Xin Wang and Héctor Delgado and Hemlata Tak and Jee-weon Jung and Hye-jin Shim and Massimiliano Todisco and Ivan Kukanov and Xuechen Liu and Md Sahidullah and Tomi H. Kinnunen and Nicholas Evans and Kong Aik Lee and Junichi Yamagishi},
  year      = {2024},
  booktitle = {The Automatic Speaker Verification Spoofing Countermeasures Workshop (ASVspoof 2024)},
  pages     = {1--8},
  doi       = {10.21437/ASVspoof.2024-1},
}

@inproceedings{cd_add,
    title = "Cross-Domain Audio Deepfake Detection: Dataset and Analysis",
    author = "Yuang Li and Min Zhang and Mengxin Ren and Xiaosong Qiao and Miaomiao Ma and Daimeng Wei and Hao Yang",
    booktitle = "Proceedings of the 2024 Conference on Empirical Methods in Natural Language Processing (EMNLP)",
    year = "2024",
    pages = "4977--4983",
    url = "https://aclanthology.org/2024.emnlp-main.286",
    doi = "10.18653/v1/2024.emnlp-main.286"
}

@article{cfad,
    title = {CFAD: A Chinese dataset for fake audio detection},
    journal = {Speech Communication},
    volume = {164},
    pages = {103122},
    year = {2024},
    issn = {0167-6393},
    doi = {https://doi.org/10.1016/j.specom.2024.103122},
    url = {https://www.sciencedirect.com/science/article/pii/S0167639324000931},
    author = {Haoxin Ma and Jiangyan Yi and Chenglong Wang and Xinrui Yan and Jianhua Tao and Tao Wang and Shiming Wang and Ruibo Fu},
}

@ARTICLE{codecfake,
  author={Xie, Yuankun and Lu, Yi and Fu, Ruibo and Wen, Zhengqi and Wang, Zhiyong and Tao, Jianhua and Qi, Xin and Wang, Xiaopeng and Liu, Yukun and Cheng, Haonan and Ye, Long and Sun, Yi},
  journal={IEEE Transactions on Audio, Speech and Language Processing}, 
  title={The Codecfake Dataset and Countermeasures for the Universally Detection of Deepfake Audio}, 
  year={2025},
  volume={33},
  number={},
  pages={386-400},
  doi={10.1109/TASLPRO.2025.3525966}}

@inproceedings{cvoicefake,
  title     = {{SafeEar}: Content Privacy-Preserving Audio Deepfake Detection},
  author    = {Li, Xinfeng and Li, Kai and Zheng, Yifan and Yan, Chen and Ji, Xiaoyu and Xu, Wenyuan},
  booktitle = {Proceedings of the 2024 ACM SIGSAC Conference on Computer and Communications Security (CCS)},
  year      = {2024},
  doi       = {10.1145/3658644.3670285},
}

@inproceedings{decro,
    author = {Ba, Zhongjie and Wen, Qing and Cheng, Peng and Wang, Yuwei and Lin, Feng and Lu, Li and Liu, Zhenguang},
    title = {Transferring Audio Deepfake Detection Capability across Languages},
    year = {2023},
    isbn = {9781450394161},
    publisher = {Association for Computing Machinery},
    address = {New York, NY, USA},
    url = {https://doi.org/10.1145/3543507.3583222},
    doi = {10.1145/3543507.3583222},
    booktitle = {Proceedings of the ACM Web Conference 2023},
    pages = {2033–2044},
    numpages = {12},
    location = {Austin, TX, USA},
    series = {WWW '23}
}

@misc{DeepVoice,
      title={Real-time Detection of AI-Generated Speech for DeepFake Voice Conversion}, 
      author={Jordan J. Bird and Ahmad Lotfi},
      year={2023},
      eprint={2308.12734},
      archivePrefix={arXiv},
      primaryClass={cs.SD},
      url={https://arxiv.org/abs/2308.12734}, 
}

@inproceedings{DeepFakeEval,
    author = {Ba, Zhongjie and Wen, Qing and Cheng, Peng and Wang, Yuwei and Lin, Feng and Lu, Li and Liu, Zhenguang},
    title = {Transferring Audio Deepfake Detection Capability across Languages},
    year = {2023},
    isbn = {9781450394161},
    publisher = {Association for Computing Machinery},
    address = {New York, NY, USA},
    url = {https://doi.org/10.1145/3543507.3583222},
    doi = {10.1145/3543507.3583222},
    booktitle = {Proceedings of the ACM Web Conference 2023},
    pages = {2033–2044},
    numpages = {12},
    location = {Austin, TX, USA},
    series = {WWW '23}
}

@inproceedings{dfaad,
  title     = {{DFADD}: The Diffusion and Flow-Matching Based Audio Deepfake Dataset},
  author    = {Du, Jiawei and Lin, I-Ming and Chiu, I-Hsiang and Chen, Xuanjun and Wu, Haibin and Ren, Wenze and Tsao, Yu and Lee, Hung-yi and Jang, Jyh-Shing Roger},
  booktitle = {2024 IEEE Spoken Language Technology Workshop (SLT)},
  pages     = {921--928},
  year      = {2024},
}

@INPROCEEDINGS{ddsd,
  author={Firc, Anton and Malinka, Kamil and Hanáček, Petr},
  booktitle={2024 International Conference of the Biometrics Special Interest Group (BIOSIG)}, 
  title={Diffuse or Confuse: A Diffusion Deepfake Speech Dataset}, 
  year={2024},
  volume={},
  number={},
  pages={1-7},
  doi={10.1109/BIOSIG61931.2024.10786752}}

@inproceedings{emofake,
    title = "{E}mo{F}ake: An Initial Dataset for Emotion Fake Audio Detection",
    author = "Zhao, Yan  and
      Yi, Jiangyan  and
      Tao, Jianhua  and
      Wang, Chenglong  and
      Dong, Yongfeng",
    editor = "Maosong, Sun  and
      Jiye, Liang  and
      Xianpei, Han  and
      Zhiyuan, Liu  and
      Yulan, He",
    booktitle = "Proceedings of the 23rd Chinese National Conference on Computational Linguistics (Volume 1: Main Conference)",
    month = jul,
    year = "2024",
    address = "Taiyuan, China",
    publisher = "Chinese Information Processing Society of China",
    url = "https://aclanthology.org/2024.ccl-1.99/",
    pages = "1286--1297",
    language = "eng",
}

@inproceedings{emospoof,
  title     = {Can Emotion Fool Anti-spoofing?},
  author    = {Mahapatra, Aurosweta and Ulgen, Ismail Rasim and Naini, Abinay Reddy and Busso, Carlos and Sisman, Berrak},
  booktitle = {Interspeech 2025},
  year      = {2025},
  url       = {https://www.isca-archive.org/interspeech_2025/mahapatra25_interspeech.html},
}

@misc{fmfcc,
    doi = {10.21227/wsf7-6j26},
    url = {https://dx.doi.org/10.21227/wsf7-6j26},
    author = {Zhenyu Zhang and Yewei Gu and Xiaowei Yi and Xianfeng Zhao},
    publisher = {IEEE Dataport},
    title = {FMFCC-A DATASET},
    year = {2021} 
}

@inproceedings{in_the_wild,
  title     = {{Does Audio Deepfake Detection Generalize?}},
  author    = {{Nicolas Müller and Pavel Czempin and Franziska Diekmann and Adam Froghyar and Konstantin Böttinger}},
  year      = {{2022}},
  booktitle = {{Interspeech 2022}},
  pages     = {{2783--2787}},
  doi       = {{10.21437/Interspeech.2022-108}},
  issn      = {{2958-1796}},
}

@inproceedings{ai4trust,
  title     = {{Unmasking real-world audio deepfakes: A data-centric approach}},
  author    = {David Combei and Adriana Stan and Dan Oneata and Nicolas Müller and Horia Cucu},
  year      = {2025},
  booktitle = {{Interspeech 2025}},
  pages     = {5343--5347},
  doi       = {10.21437/Interspeech.2025-100},
  issn      = {2958-1796},
}

@inproceedings{TCM,
  title     = {{Temporal-Channel Modeling in Multi-head Self-Attention for Synthetic Speech Detection}},
  author    = {Duc-Tuan Truong and Ruijie Tao and Tuan Nguyen and Hieu-Thi Luong and Kong Aik Lee and Eng Siong Chng},
  year      = {2024},
  booktitle = {{Interspeech 2024}},
  pages     = {537--541},
  doi       = {10.21437/Interspeech.2024-659},
  issn      = {2958-1796},
}

@inproceedings{j_spaw,
  title     = {{J-SPAW: Japanese speaker verification and spoofing attacks recorded in-the-wild dataset}},
  author    = {Sayaka Shiota and Suzuka Horie and Kouta Kanno and Shinnosuke Takamichi},
  year      = {2025},
  booktitle = {{Interspeech 2025}},
  pages     = {3913--3917},
  doi       = {10.21437/Interspeech.2025-352},
  issn      = {2958-1796},
}

@misc{LatinVoice,
  author       = {Pablo Tamayo and Ruben Manrique},
  title        = {Latin-American voice anti-spoofing dataset},
  year         = {2022},
  publisher    = {Zenodo},
  version      = {1},
  doi          = {10.5281/zenodo.7370805},
  url          = {https://doi.org/10.5281/zenodo.7370805}
}

@inproceedings{liu2022convnet,
  title     = {A ConvNet for the 2020s},
  author    = {Liu, Zhuang and Mao, Hanzi and Wu, Chao-Yuan and Feichtenhofer, Christoph and Darrell, Trevor and Xie, Saining},
  booktitle = {Proceedings of the IEEE/CVF Conference on Computer Vision and Pattern Recognition (CVPR)},
  year      = {2022},
  pages     = {11976--11986}
}

@INPROCEEDINGS{aasist2,
  author={Zhang, Yuxiang and Lu, Jingze and Shang, Zengqiang and Wang, Wenchao and Zhang, Pengyuan},
  booktitle={ICASSP 2024 - 2024 IEEE International Conference on Acoustics, Speech and Signal Processing (ICASSP)}, 
  title={Improving Short Utterance Anti-Spoofing with Aasist2}, 
  year={2024},
  volume={},
  number={},
  pages={11636-11640},
  doi={10.1109/ICASSP48485.2024.10448049}}

@inproceedings{stourbe24_asvspoof,
  title     = {{Exploring WavLM back-ends for speech spoofing and deepfake detection}},
  author    = {Théophile Stourbe and Victor Miara and Theo Lepage and Reda Dehak},
  year      = {2024},
  booktitle = {{The Automatic Speaker Verification Spoofing Countermeasures Workshop (ASVspoof 2024)}},
  pages     = {72--78},
  doi       = {10.21437/ASVspoof.2024-11},
}

@inproceedings{conformer,
  title     = {{Conformer: Convolution-augmented Transformer for Speech Recognition}},
  author    = {Anmol Gulati and James Qin and Chung-Cheng Chiu and Niki Parmar and Yu Zhang and Jiahui Yu and Wei Han and Shibo Wang and Zhengdong Zhang and Yonghui Wu and Ruoming Pang},
  year      = {2020},
  booktitle = {{Interspeech 2020}},
  pages     = {5036--5040},
  doi       = {10.21437/Interspeech.2020-3015},
  issn      = {2958-1796},
}

@inproceedings{ecapa,
  title     = {{ECAPA-TDNN: Emphasized Channel Attention, Propagation and Aggregation in TDNN Based Speaker Verification}},
  author    = {Brecht Desplanques and Jenthe Thienpondt and Kris Demuynck},
  year      = {2020},
  booktitle = {{Interspeech 2020}},
  pages     = {3830--3834},
  doi       = {10.21437/Interspeech.2020-2650},
  issn      = {2958-1796},
}

@INPROCEEDINGS{aasist,
  author={Jung, Jee-weon and Heo, Hee-Soo and Tak, Hemlata and Shim, Hye-jin and Chung, Joon Son and Lee, Bong-Jin and Yu, Ha-Jin and Evans, Nicholas},
  booktitle={ICASSP 2022 - 2022 IEEE International Conference on Acoustics, Speech and Signal Processing (ICASSP)}, 
  title={AASIST: Audio Anti-Spoofing Using Integrated Spectro-Temporal Graph Attention Networks}, 
  year={2022},
  volume={},
  number={},
  pages={6367-6371},
  doi={10.1109/ICASSP43922.2022.9747766}}

@misc{snyder2015musanmusicspeechnoise,
      title={MUSAN: A Music, Speech, and Noise Corpus}, 
      author={David Snyder and Guoguo Chen and Daniel Povey},
      year={2015},
      eprint={1510.08484},
      archivePrefix={arXiv},
      primaryClass={cs.SD},
      url={https://arxiv.org/abs/1510.08484}, 
}

@misc{tak2022rawboostrawdataboosting,
      title={RawBoost: A Raw Data Boosting and Augmentation Method applied to Automatic Speaker Verification Anti-Spoofing}, 
      author={Hemlata Tak and Madhu Kamble and Jose Patino and Massimiliano Todisco and Nicholas Evans},
      year={2022},
      eprint={2111.04433},
      archivePrefix={arXiv},
      primaryClass={eess.AS},
      url={https://arxiv.org/abs/2111.04433}, 
}

@INPROCEEDINGS{librisevoc,
  author={Sun, Chengzhe and Jia, Shan and Hou, Shuwei and Lyu, Siwei},
  booktitle={2023 IEEE/CVF Conference on Computer Vision and Pattern Recognition Workshops (CVPRW)}, 
  title={AI-Synthesized Voice Detection Using Neural Vocoder Artifacts}, 
  year={2023},
  volume={},
  number={},
  pages={904-912},
  doi={10.1109/CVPRW59228.2023.00097}}

@INPROCEEDINGS{mlaad,
  author={Müller, Nicolas M. and Kawa, Piotr and Choong, Wei Herng and Casanova, Edresson and Gölge, Eren and Müller, Thorsten and Syga, Piotr and Sperl, Philip and Böttinger, Konstantin},
  booktitle={2024 International Joint Conference on Neural Networks (IJCNN)}, 
  title={MLAAD: The Multi-Language Audio Anti-Spoofing Dataset}, 
  year={2024},
  volume={},
  number={},
  pages={1-7},
  doi={10.1109/IJCNN60899.2024.10650962}}

@INPROCEEDINGS{odss,
  author={Yaroshchuk, Artem and Papastergiopoulos, Christoforos and Cuccovillo, Luca and Aichroth, Patrick and Votis, Konstantinos and Tzovaras, Dimitrios},
  booktitle={2023 IEEE International Workshop on Information Forensics and Security (WIFS)}, 
  title={An Open Dataset of Synthetic Speech}, 
  year={2023},
  volume={},
  number={},
  pages={1-6},
  doi={10.1109/WIFS58808.2023.10374863}}

@misc{viakhirev2025scalableaasistrefininggraph,
      title={Towards Scalable AASIST: Refining Graph Attention for Speech Deepfake Detection}, 
      author={Ivan Viakhirev and Daniil Sirota and Aleksandr Smirnov and Kirill Borodin},
      year={2025},
      eprint={2507.11777},
      archivePrefix={arXiv},
      primaryClass={cs.SD},
      url={https://arxiv.org/abs/2507.11777}, 
}

@misc{shiftyspeech,
      title={ShiftySpeech: A Large-Scale Synthetic Speech Dataset with Distribution Shifts}, 
      author={Ashi Garg and Zexin Cai and Lin Zhang and Henry Li Xinyuan and Leibny Paola García-Perera and Kevin Duh and Sanjeev Khudanpur and Matthew Wiesner and Nicholas Andrews},
      year={2025},
      eprint={2502.05674},
      archivePrefix={arXiv},
      primaryClass={eess.AS},
      url={https://arxiv.org/abs/2502.05674}, 
}

@misc{sonar,
      title={Where are we in audio deepfake detection? A systematic analysis over generative and detection models}, 
      author={Xiang Li and Pin-Yu Chen and Wenqi Wei},
      year={2025},
      eprint={2410.04324},
      archivePrefix={arXiv},
      primaryClass={cs.SD},
      url={https://arxiv.org/abs/2410.04324}, 
}

@misc{speech2latex,
      title={Speech-to-LaTeX: New Models and Datasets for Converting Spoken Equations and Sentences}, 
      author={Dmitrii Korzh and Dmitrii Tarasov and Artyom Iudin and Elvir Karimov and Matvey Skripkin and Nikita Kuzmin and Andrey Kuznetsov and Oleg Y. Rogov and Ivan Oseledets},
      year={2025},
      eprint={2508.03542},
      archivePrefix={arXiv},
      primaryClass={cs.CV},
      url={https://arxiv.org/abs/2508.03542}, 
}

@inproceedings{speechfake,
    title = "{S}peech{F}ake: A Large-Scale Multilingual Speech Deepfake Dataset Incorporating Cutting-Edge Generation Methods",
    author = "Huang, Wen  and
      Gu, Yanmei  and
      Wang, Zhiming  and
      Zhu, Huijia  and
      Qian, Yanmin",
    editor = "Che, Wanxiang  and
      Nabende, Joyce  and
      Shutova, Ekaterina  and
      Pilehvar, Mohammad Taher",
    booktitle = "Proceedings of the 63rd Annual Meeting of the Association for Computational Linguistics (Volume 1: Long Papers)",
    month = jul,
    year = "2025",
    address = "Vienna, Austria",
    publisher = "Association for Computational Linguistics",
    url = "https://aclanthology.org/2025.acl-long.493/",
    doi = "10.18653/v1/2025.acl-long.493",
    pages = "9985--9998",
    ISBN = "979-8-89176-251-0",
}

@ARTICLE{spoofceleb,
  author={Jung, Jee-weon and Wu, Yihan and Wang, Xin and Kim, Ji-Hoon and Maiti, Soumi and Matsunaga, Yuta and Shim, Hye-jin and Tian, Jinchuan and Evans, Nicholas and Chung, Joon Son and Zhang, Wangyou and Um, Seyun and Takamichi, Shinnosuke and Watanabe, Shinji},
  journal={IEEE Open Journal of Signal Processing}, 
  title={SpoofCeleb: Speech Deepfake Detection and SASV in the Wild}, 
  year={2025},
  volume={6},
  number={},
  pages={68-77},
  doi={10.1109/OJSP.2025.3529377}}

@ARTICLE{timittts,
  author={Salvi, Davide and Hosler, Brian and Bestagini, Paolo and Stamm, Matthew C. and Tubaro, Stefano},
  journal={IEEE Access}, 
  title={TIMIT-TTS: A Text-to-Speech Dataset for Multimodal Synthetic Media Detection}, 
  year={2023},
  volume={11},
  number={},
  pages={50851-50866},
  doi={10.1109/ACCESS.2023.3276480}}

@inproceedings{wukong,
    author = {Yan, Ziwei and Zhao, Yanjie and Wang, Haoyu},
    title = {VoiceWukong: benchmarking deepfake voice detection},
    year = {2025},
    isbn = {978-1-939133-52-6},
    publisher = {USENIX Association},
    address = {USA},
    booktitle = {Proceedings of the 34th USENIX Conference on Security Symposium},
    articleno = {235},
    numpages = {20},
    location = {Seattle, WA, USA},
    series = {SEC '25}
}

@inproceedings{voxceleb2,
  title     = {VoxCeleb2: Deep Speaker Recognition},
  author    = {Joon Son Chung and Arsha Nagrani and Andrew Zisserman},
  year      = {2018},
  booktitle = {Interspeech 2018},
  pages     = {1086--1090},
  doi       = {10.21437/Interspeech.2018-1929},
  issn      = {2958-1796},
}

@inproceedings{WaveFake,
  title     = {WaveFake: A Data Set to Facilitate Audio Deepfake Detection},
  author    = {Joel Frank and Lea Schönherr},
  booktitle = {35th Conference on Neural Information Processing Systems (NeurIPS 2021) Datasets and Benchmarks Track},
  year      = {2021},
  url       = {https://datasets-benchmarks-proceedings.neurips.cc/paper/2021/file/c74d97b01eae257e44aa9d5bade97baf-Paper-round2.pdf},
  note      = {Dataset available at \url{https://zenodo.org/record/5642694}.}
}

@inproceedings{xmad,
  title     = {{XMAD-Bench}: Cross-Domain Multilingual Audio Deepfake Benchmark},
  author    = {Ciobanu, Ioan-Paul and Hiji, Andrei-Iulian and Ristea, Nicolae-Catalin and Irofti, Paul and Rusu, Cristian and Ionescu, Radu Tudor},
  booktitle = {Findings of the Association for Computational Linguistics: EACL 2026},
  pages     = {3109--3120},
  year      = {2026},
  url       = {https://aclanthology.org/2026.findings-eacl.162},
}

@INPROCEEDINGS{DiffSSD,
  author={Bhagtani, Kratika and Yadav, Amit Kumar Singh and Bestagini, Paolo and Delp, Edward J.},
  booktitle={ICASSP 2025 - 2025 IEEE International Conference on Acoustics, Speech and Signal Processing (ICASSP)}, 
  title={DiffSSD: A Diffusion-Based Dataset For Speech Forensics}, 
  year={2025},
  volume={},
  number={},
  pages={1-5},
  doi={10.1109/ICASSP49660.2025.10889450}}

@misc{spmis,
      title={SpMis: An Investigation of Synthetic Spoken Misinformation Detection}, 
      author={Peizhuo Liu and Li Wang and Renqiang He and Haorui He and Lei Wang and Huadi Zheng and Jie Shi and Tong Xiao and Zhizheng Wu},
      year={2024},
      eprint={2409.11308},
      archivePrefix={arXiv},
      primaryClass={cs.CL},
      url={https://arxiv.org/abs/2409.11308}, 
}

@misc{masri,
  author    = {Carlos Daniel Hernández Mena and Albert Gatt and Claudia Borg and Andrea DeMarco and Lonneke van der Plas},
  title     = {MASRI Synthetic},
  year      = {2022},
  publisher = {Linguistic Data Consortium},
  address   = {Philadelphia},
  howpublished = {Web Download},
  note      = {LDC2022S08, 99 hours of synthesized Maltese speech, ISBN: 1-58563-995-8, ISLRN: 518-019-551-096-3},
  doi       = {10.35111/wc8h-h752},
  url       = {https://catalog.ldc.upenn.edu/LDC2022S08}
}

@misc{samromur,
  author = {Hernández Mena, Carlos Daniel and Örnólfsson, Gunnar and Gudnason, Jon},
  title = {Samrómur Synthetic},
  year = {2024},
  publisher = {Linguistic Data Consortium},
  address = {Philadelphia},
  howpublished = {Web Download},
  note = {LDC2024S12},
  doi = {10.35111/4fam-5358},
  url = {https://catalog.ldc.upenn.edu/LDC2024S12}
}

@misc{balalaika,
      title={A Data-Centric Framework for Addressing Phonetic and Prosodic Challenges in Russian Speech Generative Models}, 
      author={Kirill Borodin and Nikita Vasiliev and Vasiliy Kudryavtsev and Maxim Maslov and Mikhail Gorodnichev and Oleg Rogov and Grach Mkrtchian},
      year={2025},
      eprint={2507.13563},
      archivePrefix={arXiv},
      primaryClass={cs.CL},
      url={https://arxiv.org/abs/2507.13563}, 
}

@inproceedings{aasist3,
  title     = {AASIST3: KAN-enhanced AASIST speech deepfake detection using SSL features and additional regularization for the ASVspoof 2024 Challenge},
  author    = {Kirill Borodin and Vasiliy Kudryavtsev and Dmitrii Korzh and Alexey Efimenko and Grach Mkrtchian and Mikhail Gorodnichev and Oleg Y. Rogov},
  year      = {2024},
  booktitle = {The Automatic Speaker Verification Spoofing Countermeasures Workshop (ASVspoof 2024)},
  pages     = {48--55},
  doi       = {10.21437/ASVspoof.2024-8},
}

@inproceedings{wav2vec_xlsr,
  title     = {{XLS-R: Self-supervised Cross-lingual Speech Representation Learning at Scale}},
  author    = {Arun Babu and Changhan Wang and Andros Tjandra and Kushal Lakhotia and Qiantong Xu and Naman Goyal and Kritika Singh and Patrick {von Platen} and Yatharth Saraf and Juan Pino and Alexei Baevski and Alexis Conneau and Michael Auli},
  year      = {{2022}},
  booktitle = {{Interspeech 2022}},
  pages     = {{2278--2282}},
  doi       = {{10.21437/Interspeech.2022-143}},
  issn      = {{2958-1796}},
}

@inproceedings{Tak2022wav2vec,
  author = {Hemlata Tak and Massimiliano Todisco and Xin Wang and Jee-weon Jung and Junichi Yamagishi and Nicholas Evans},
  title = {Automatic speaker verification spoofing and deepfake detection using wav2vec 2.0 and data augmentation},
  booktitle = {Proc. Odyssey 2022: The Speaker and Language Recognition Workshop},
  pages = {112--119},   
  year = {2022},
  address = {Beijing, China},
  publisher = {ISCA},
  url = {https://arxiv.org/abs/2202.12233}
}

@article{Borodin_Kudryavtsev_Mkrtchian_Gorodnichev_2024,
    place={Greece}, 
    title={Capsule-based and TCN-based Approaches for Spoofing Detection in Voice Biometry}, 
    volume={14}, 
    url={https://etasr.com/index.php/ETASR/article/view/8906}, 
    DOI={10.48084/etasr.8906}, 
    number={6},
    journal={Engineering, Technology and; Applied Science Research}, 
    author={Borodin, Kirill and Kudryavtsev, Vasiliy and Mkrtchian, Grach and Gorodnichev, Mikhail}, 
    year={2024}, 
    month={Dec.}, 
    pages={18409–18414} }

@article{res2net,
    author = {Gao, Shang-Hua and Cheng, Ming-Ming and Zhao, Kai and Zhang, Xin-Yu and Yang, Ming-Hsuan and Torr, Philip},
    title = {Res2Net: A New Multi-Scale Backbone Architecture},
    year = {2021},
    issue_date = {Feb. 2021},
    publisher = {IEEE Computer Society},
    address = {USA},
    volume = {43},
    number = {2},
    issn = {0162-8828},
    url = {https://doi.org/10.1109/TPAMI.2019.2938758},
    doi = {10.1109/TPAMI.2019.2938758},
    journal = {IEEE Trans. Pattern Anal. Mach. Intell.},
    month = feb,
    pages = {652–662},
    numpages = {11}
}

@article{nes2net,
  title   = {{Nes2Net}: A Lightweight Nested Architecture for Foundation Model Driven Speech Anti-spoofing},
  author  = {Liu, Tianchi and Truong, Duc-Tuan and Das, Rohan Kumar and Lee, Kong Aik and Li, Haizhou},
  journal = {IEEE Transactions on Information Forensics and Security},
  year    = {2025},
  note    = {arXiv:2504.05657},
}

@inproceedings{xlsr_sls,
    author = {Zhang, Qishan and Wen, Shuangbing and Hu, Tao},
    title = {Audio Deepfake Detection with Self-Supervised XLS-R and SLS Classifier},
    year = {2024},
    isbn = {9798400706868},
    publisher = {Association for Computing Machinery},
    address = {New York, NY, USA},
    url = {https://doi.org/10.1145/3664647.3681345},
    booktitle = {Proceedings of the 32nd ACM International Conference on Multimedia},
    pages = {6765–6773},
    numpages = {9},
    location = {Melbourne VIC, Australia},
    series = {MM '24}
}

@inproceedings{asvspoof2021,
  title     = {ASVspoof 2021: accelerating progress in spoofed and deepfake speech detection},
  author    = {Junichi Yamagishi and Xin Wang and Massimiliano Todisco and Md Sahidullah and Jose Patino and Andreas Nautsch and Xuechen Liu and Kong Aik Lee and Tomi Kinnunen and Nicholas Evans and Héctor Delgado},
  year      = {2021},
  booktitle = {2021 Edition of the Automatic Speaker Verification and Spoofing Countermeasures Challenge},
  pages     = {47--54},
  doi       = {10.21437/ASVSPOOF.2021-8},
}

@ARTICLE{wavlm,
  author={Chen, Sanyuan and Wang, Chengyi and Chen, Zhengyang and Wu, Yu and Liu, Shujie and Chen, Zhuo and Li, Jinyu and Kanda, Naoyuki and Yoshioka, Takuya and Xiao, Xiong and Wu, Jian and Zhou, Long and Ren, Shuo and Qian, Yanmin and Qian, Yao and Wu, Jian and Zeng, Michael and Yu, Xiangzhan and Wei, Furu},
  journal={IEEE Journal of Selected Topics in Signal Processing}, 
  title={WavLM: Large-Scale Self-Supervised Pre-Training for Full Stack Speech Processing}, 
  year={2022},
  volume={16},
  number={6},
  pages={1505-1518},
  doi={10.1109/JSTSP.2022.3188113}}

@inproceedings{ssl_mamba,
  title     = {Leveraging {SSL} Speech Features and {Mamba} for Enhanced {DeepFake} Detection},
  author    = {Tran, Hoan My and Lolive, Damien and Guennec, David and Sini, Aghilas and Delhay, Arnaud and Marteau, Pierre-Fran{\c{c}}ois},
  booktitle = {Interspeech 2025},
  pages     = {5323--5327},
  year      = {2025},
  doi       = {10.21437/Interspeech.2025-1703},
}

@misc{pyara,
  title        = {{PyAra}: Russian Audio Deepfake Detection Dataset},
  author       = {{PyAra authors}},
  howpublished = {Kaggle dataset, \url{https://www.kaggle.com/datasets/alep079/pyara}},
  year         = {2025},
  note         = {Accessed 2026-11-22},
}

@inproceedings{habla,
  title     = {{HABLA}: A Dataset of {Latin-American} {Spanish} Accents for Voice Anti-spoofing},
  author    = {Tamayo Fl{\'o}rez, Pablo Andr{\'e}s and Manrique, Rub{\'e}n and Pereira Nunes, Bernardo},
  booktitle = {Interspeech 2023},
  year      = {2023},
  doi       = {10.21437/Interspeech.2023-2272},
}

@inproceedings{lrlspoof,
  title     = {When Spoof Detectors Travel: Evaluation Across 66 Languages in the Low-Resource Language Spoofing Corpus},
  author    = {Borodin, Kirill and Kudryavtsev, Vasiliy and Maslov, Maxim and Gorodnichev, Mikhail and Mkrtchian, Grach},
  booktitle = {Interspeech 2026},
  year      = {2026},
  note      = {arXiv:2603.02364},
}

@inproceedings{antideepfake,
  title     = {Post-training for Deepfake Speech Detection},
  author    = {Ge, Wanying and Wang, Xin and Liu, Xuechen and Yamagishi, Junichi},
  booktitle = {2025 IEEE Automatic Speech Recognition and Understanding Workshop (ASRU)},
  year      = {2025},
  note      = {arXiv:2506.21090},
}

@misc{raptor,
  title         = {Do Compact {SSL} Backbones Matter for Audio Deepfake Detection? {A} Controlled Study with {RAPTOR}},
  author        = {Kulkarni, Ajinkya and Dowerah, Sandipana and Kulkarni, Atharva and Alum{\"a}e, Tanel and Magimai-Doss, Mathew},
  year          = {2026},
  eprint        = {2603.06164},
  archivePrefix = {arXiv},
}

@misc{spectra_aasist,
  title        = {{Spectra-AASIST}},
  author       = {{lab260}},
  year         = {2026},
  howpublished = {Hugging Face model, \url{https://huggingface.co/lab260/Spectra-AASIST}},
}

@misc{spectra_aasist3,
  title        = {{Spectra-AASIST3}},
  author       = {{lab260}},
  year         = {2026},
  howpublished = {Hugging Face model, \url{https://huggingface.co/lab260/Spectra-AASIST3}},
}

@misc{spectra_0,
  title        = {{Spectra-0}},
  author       = {{lab260}},
  year         = {2026},
  howpublished = {Hugging Face model, \url{https://huggingface.co/lab260/spectra_0}},
}

@article{speechdfarena,
  title   = {Speech {DF} Arena: A Leaderboard for Speech DeepFake Detection Models},
  author  = {Dowerah, Sandipana and Kulkarni, Atharva and Kulkarni, Ajinkya and Tran, Hoan My and Kalda, Joonas and Fedorchenko, Artem and Fauve, Benoit and Lolive, Damien and Alum{\"a}e, Tanel and Magimai-Doss, Mathew},
  journal = {IEEE Open Journal of Signal Processing},
  year    = {2026},
  note    = {arXiv:2509.02859},
}

@inproceedings{multiapi,
  title     = {{MultiAPI Spoof}: A Multi-{API} Dataset and Local-Attention Network for Speech Anti-spoofing Detection},
  author    = {Zhang, Xueping and Zhang, Zhenshan and Wang, Yechen and Li, Linxi and Jin, Liwei and Li, Ming},
  booktitle = {Interspeech 2026},
  year      = {2026},
  note      = {arXiv:2512.07352},
}

@inproceedings{xlsr_mambo,
  title     = {{XLSR-MamBo}: Scaling the Hybrid Mamba-Attention Backbone for Audio Deepfake Detection},
  author    = {Ng, Kwok-Ho and Song, Tingting and Wu, Yongdong and Xia, Zhihua},
  booktitle = {Findings of the Association for Computational Linguistics: ACL 2026},
  year      = {2026},
  note      = {arXiv:2601.02944},
}

@misc{holiantispoof,
  title         = {{HoliAntiSpoof}: Audio {LLM} for Holistic Speech Anti-Spoofing},
  author        = {Xu, Xuenan and Ren, Yiming and Liu, Liwei and Wu, Wen and Li, Baoxiang and Lu, Chaochao and Wang, Shuai and Zhang, Chao},
  year          = {2026},
  eprint        = {2602.04535},
  archivePrefix = {arXiv},
}

@inproceedings{nii_slt26,
  title     = {What Do Deepfake Audio Detectors Hear? {From} Self-Supervised Models to Audio {LLMs}},
  author    = {Ge, Wanying and Wang, Xin and Yamagishi, Junichi},
  booktitle = {2026 IEEE Spoken Language Technology Workshop (SLT)},
  year      = {2026},
  note      = {arXiv:2610.17617},
}

@inproceedings{whisper_mesonet,
  title     = {Improved DeepFake Detection Using Whisper Features},
  author    = {Kawa, Piotr and Plata, Marcin and Czuba, Micha{\l} and Szyma{\'n}ski, Piotr and Syga, Piotr},
  booktitle = {Interspeech 2023},
  year      = {2023},
  note      = {arXiv:2306.01428},
}

@misc{wst_graph,
  title         = {{WST-Graph}: Topology-Preserving Wavelet Scattering Front-End for Speech Deepfake Detection},
  author        = {Ng, Kwok-Ho and Song, Tingting and Feng, Bingwen and Xia, Zhihua},
  year          = {2026},
  eprint        = {2609.29372},
  archivePrefix = {arXiv},
}

@inproceedings{vocoded_voxceleb2,
  title     = {Can Large-Scale Vocoded Spoofed Data Improve Speech Spoofing Countermeasure with a Self-Supervised Front End?},
  author    = {Wang, Xin and Yamagishi, Junichi},
  booktitle = {ICASSP 2024 - 2024 IEEE International Conference on Acoustics, Speech and Signal Processing (ICASSP)},
  year      = {2024},
  note      = {arXiv:2309.06014},
}

@article{mms,
  title   = {Scaling Speech Technology to 1,000+ Languages},
  author  = {Pratap, Vineel and Tjandra, Andros and Shi, Bowen and Tomasello, Paden and Babu, Arun and Kundu, Sayani and Elkahky, Ali and Ni, Zhaoheng and Vyas, Apoorv and Fazel-Zarandi, Maryam and Baevski, Alexei and Adi, Yossi and Zhang, Xiaohui and Hsu, Wei-Ning and Conneau, Alexis and Auli, Michael},
  journal = {Journal of Machine Learning Research},
  volume  = {25},
  number  = {97},
  pages   = {1--52},
  year    = {2024},
}

@inproceedings{wav2vec2,
  title     = {wav2vec 2.0: A Framework for Self-Supervised Learning of Speech Representations},
  author    = {Baevski, Alexei and Zhou, Henry and Mohamed, Abdelrahman and Auli, Michael},
  booktitle = {Advances in Neural Information Processing Systems (NeurIPS)},
  volume    = {33},
  pages     = {12449--12460},
  year      = {2020},
}

@article{xlsr_mamba,
  title   = {{XLSR-Mamba}: A Dual-Column Bidirectional State Space Model for Spoofing Attack Detection},
  author  = {Xiao, Yang and Das, Rohan Kumar},
  journal = {IEEE Signal Processing Letters},
  year    = {2025},
  note    = {arXiv:2411.10027},
}

@misc{prosdd,
  title         = {{ProSDD}: Learning Prosodic Representations for Speech Deepfake Detection against Expressive and Emotional Attacks},
  author        = {Mahapatra, Aurosweta and Ulgen, Ismail Rasim and Lee, Kong Aik and Andrews, Nicholas and Sisman, Berrak},
  year          = {2026},
  eprint        = {2604.13229},
  archivePrefix = {arXiv},
}

@misc{qwen25omni,
  title         = {{Qwen2.5-Omni} Technical Report},
  author        = {Xu, Jin and Guo, Zhifang and He, Jinzheng and Hu, Hangrui and He, Ting and Bai, Shuai and Chen, Keqin and Wang, Jialin and others},
  year          = {2025},
  eprint        = {2503.20215},
  archivePrefix = {arXiv},
}

@inproceedings{whisper,
  title     = {Robust Speech Recognition via Large-Scale Weak Supervision},
  author    = {Radford, Alec and Kim, Jong Wook and Xu, Tao and Brockman, Greg and McLeavey, Christine and Sutskever, Ilya},
  booktitle = {Proceedings of the 40th International Conference on Machine Learning (ICML)},
  pages     = {28492--28518},
  year      = {2023},
}

@inproceedings{unispeech_sat,
  title     = {{UniSpeech-SAT}: Universal Speech Representation Learning with Speaker Aware Pre-Training},
  author    = {Chen, Sanyuan and Wu, Yu and Wang, Chengyi and Chen, Zhengyang and Chen, Zhuo and Liu, Shujie and Wu, Jian and Qian, Yao and Wei, Furu and Li, Jinyu and Yu, Xiangzhen},
  booktitle = {ICASSP 2022 - 2022 IEEE International Conference on Acoustics, Speech and Signal Processing (ICASSP)},
  pages     = {6152--6156},
  year      = {2022},
}

@misc{cosyvoice,
  title = {{CosyVoice}: A Scalable Multilingual Zero-shot Text-to-speech Synthesizer based on Supervised Semantic Tokens},
  author = {Du, Zhihao and Chen, Qian and Zhang, Shiliang and Hu, Kai and Lu, Heng and Yang, Yexin and others},
  year = {2024}, eprint = {2407.05407}, archivePrefix = {arXiv},
}

@misc{cosyvoice3,
  title = {{CosyVoice 3}: Towards In-the-wild Speech Generation via Scaling-up and Post-training},
  author = {Du, Zhihao and Gao, Changfeng and Wang, Yuxuan and Yu, Fan and Zhao, Tianyu and Wang, Hao and others},
  year = {2025}, eprint = {2505.17589}, archivePrefix = {arXiv},
}

@misc{f5tts,
  title = {{F5-TTS}: A Fairytaler that Fakes Fluent and Faithful Speech with Flow Matching},
  author = {Chen, Yushen and Niu, Zhikang and Ma, Ziyang and Deng, Keqi and Wang, Chunhui and Zhao, Jian and others},
  year = {2024}, eprint = {2410.06885}, archivePrefix = {arXiv},
}

@inproceedings{styletts2,
  title = {{StyleTTS 2}: Towards Human-Level Text-to-Speech through Style Diffusion and Adversarial Training with Large Speech Language Models},
  author = {Li, Yinghao Aaron and Han, Cong and Raghavan, Vinay S. and Mischler, Gavin and Mesgarani, Nima},
  booktitle = {Advances in Neural Information Processing Systems (NeurIPS)},
  year = {2023},
}

@misc{flashspeech,
  title = {{FlashSpeech}: Efficient Zero-Shot Speech Synthesis},
  author = {Ye, Zhen and Ju, Zeqian and Liu, Haohe and Tan, Xu and Chen, Jianyi and Lu, Yiwen and others},
  year = {2024}, eprint = {2404.14700}, archivePrefix = {arXiv},
}

@inproceedings{knnvc,
  title = {Voice Conversion With Just Nearest Neighbors},
  author = {Baas, Matthew and van Niekerk, Benjamin and Kamper, Herman},
  booktitle = {Interspeech 2023},
  year = {2023},
}

@inproceedings{vits,
  title = {Conditional Variational Autoencoder with Adversarial Learning for End-to-End Text-to-Speech},
  author = {Kim, Jaehyeon and Kong, Jungil and Son, Juhee},
  booktitle = {Proceedings of the 38th International Conference on Machine Learning (ICML)},
  year = {2021},
}

@misc{kokoro,
  title = {{Kokoro-82M}}, author = {{hexgrad}}, year = {2025},
  howpublished = {Hugging Face model, \url{https://huggingface.co/hexgrad/Kokoro-82M}},
}

@misc{zonos,
  title = {{Zonos-v0.1}}, author = {{Zyphra}}, year = {2025},
  howpublished = {Hugging Face model, \url{https://huggingface.co/Zyphra/Zonos-v0.1-transformer}},
}

@misc{outetts,
  title = {{OuteTTS}}, author = {{OuteAI}}, year = {2025},
  howpublished = {Hugging Face models, \url{https://huggingface.co/OuteAI}},
}

@inproceedings{indictts,
  title     = {Towards Building Text-to-Speech Systems for the Next Billion Users},
  author    = {Kumar, Gokul Karthik and S V, Praveen and Kumar, Pratyush and Khapra, Mitesh M. and Nandakumar, Karthik},
  booktitle = {ICASSP 2023 - 2023 IEEE International Conference on Acoustics, Speech and Signal Processing (ICASSP)},
  year      = {2023},
}

@misc{silero,
  title = {{Silero Models}}, author = {{Silero Team}}, year = {2021},
  howpublished = {\url{https://github.com/snakers4/silero-models}},
}

@article{ruasd,
  title   = {Evaluating Generalization and Robustness in {Russian} Anti-Spoofing: The {RuASD} Initiative},
  author  = {Lysikova, Ksenia and Borodin, Kirill and Mkrtchian, Grach},
  journal = {IEEE Access},
  volume  = {14},
  pages   = {102394--102410},
  year    = {2026},
  doi     = {10.1109/ACCESS.2026.3706003},
  note    = {arXiv:2604.02374},
}

@inproceedings{fakeorreal,
  title     = {{FoR}: A Dataset for Synthetic Speech Detection},
  author    = {Reimao, Ricardo and Tzerpos, Vassilios},
  booktitle = {2019 International Conference on Speech Technology and Human-Computer Dialogue (SpeD)},
  year      = {2019},
}

@misc{tonespeak,
  title = {{ToneSpeak}}, author = {{Vikhrmodels}}, year = {2025},
  howpublished = {Hugging Face dataset, \url{https://huggingface.co/datasets/Vikhrmodels/ToneSpeak}},
}

@misc{voxcelebspoof,
  title = {{VoxCelebSpoof}}, author = {{MattyB95}}, year = {2024},
  howpublished = {Hugging Face dataset, \url{https://huggingface.co/datasets/MattyB95/VoxCelebSpoof}},
}

@misc{geminiflash,
  title = {{Gemini Flash 2.0 Speech}}, author = {{shb777}}, year = {2025},
  howpublished = {Hugging Face dataset, \url{https://huggingface.co/datasets/shb777/gemini-flash-2.0-speech}},
}

@inproceedings{yourtts,
  title = {{YourTTS}: Towards Zero-Shot Multi-Speaker {TTS} and Zero-Shot Voice Conversion for Everyone},
  author = {Casanova, Edresson and Weber, Julian and Shulby, Christopher and Junior, Arnaldo Candido and G{\"o}lge, Eren and Ponti, Moacir Antonelli},
  booktitle = {Proceedings of the 39th International Conference on Machine Learning (ICML)},
  pages = {2709--2720}, year = {2022},
}

@inproceedings{fastpitch,
  title = {{FastPitch}: Parallel Text-to-Speech with Pitch Prediction},
  author = {{\L}a{\'n}cucki, Adrian},
  booktitle = {Proceedings of the IEEE International Conference on Acoustics, Speech and Signal Processing (ICASSP)},
  pages = {6588--6592}, year = {2021},
}

@misc{tortoise,
  title = {Better Speech Synthesis through Scaling},
  author = {Betker, James}, year = {2023},
  eprint = {2305.07243}, archivePrefix = {arXiv},
}

@misc{mailabs,
  title = {The {M-AILABS} Speech Dataset}, author = {{M-AILABS}}, year = {2019},
  howpublished = {\url{https://www.caito.de/2019/01/03/the-m-ailabs-speech-dataset/}},
}

@inproceedings{indicsynth,
  title = {{IndicSynth}: A Large-Scale Multilingual Synthetic Speech Dataset for Low-Resource {I}ndian Languages},
  author = {Sharma, Divya V. and Ekbote, Vijval and Gupta, Anubha},
  booktitle = {Proceedings of the 63rd Annual Meeting of the Association for Computational Linguistics (ACL)},
  pages = {22037--22060}, year = {2025},
}

@inproceedings{commonvoice,
  title = {Common Voice: A Massively-Multilingual Speech Corpus},
  author = {Ardila, Rosana and Branson, Megan and Davis, Kelly and Kohler, Michael and Meyer, Josh and Henretty, Michael and Morais, Reuben and Saunders, Lindsay and Tyers, Francis and Weber, Gregor},
  booktitle = {Proceedings of the 12th Language Resources and Evaluation Conference (LREC)},
  pages = {4218--4222}, year = {2020},
}

@misc{piper,
  title = {Piper: A Fast, Local Neural Text-to-Speech System}, author = {{Rhasspy contributors}}, year = {2023},
  howpublished = {\url{https://github.com/rhasspy/piper}},
}

@misc{espeakng, title = {{eSpeak NG}: Open Source Speech Synthesizer}, author = {{eSpeak NG contributors}}, year = {2026},
  howpublished = {\url{https://github.com/espeak-ng/espeak-ng}}}

@misc{rhvoice, title = {{RHVoice}: A Free and Open-Source Speech Synthesizer}, author = {{RHVoice contributors}}, year = {2026},
  howpublished = {\url{https://github.com/RHVoice/RHVoice}}}

@misc{ahotts, title = {{AhoTTS}}, author = {{Aholab Signal Processing Laboratory}}, year = {2026},
  howpublished = {\url{https://github.com/aholab/AhoTTS}}}

@inproceedings{speecht5,
  title = {{SpeechT5}: Unified-Modal Encoder-Decoder Pre-Training for Spoken Language Processing},
  author = {Ao, Junyi and Wang, Rui and Zhou, Long and Wang, Chengyi and Ren, Shuo and Wu, Yu and Liu, Shujie and Ko, Tom and Li, Qing and Zhang, Yu and Wei, Zhihua and Qian, Yao and Li, Jinyu and Wei, Furu},
  booktitle = {Proceedings of the 60th Annual Meeting of the Association for Computational Linguistics (ACL)},
  pages = {5723--5738}, year = {2022}}

@inproceedings{matchatts,
  title = {{Matcha-TTS}: A Fast {TTS} Architecture with Conditional Flow Matching},
  author = {Mehta, Shivam and Tu, Ruibo and Beskow, Jonas and Sz{\'e}kely, {\'E}va and Henter, Gustav Eje},
  booktitle = {Proceedings of the IEEE International Conference on Acoustics, Speech and Signal Processing (ICASSP)}, year = {2024}}

@misc{parlertts,
  title = {Natural Language Guidance of High-Fidelity Text-to-Speech with Synthetic Annotations},
  author = {Lyth, Dan and King, Simon}, year = {2024}, eprint = {2402.01912}, archivePrefix = {arXiv}}

@misc{melotts, title = {{MeloTTS}: High-Quality Multi-Lingual Multi-Accent Text-to-Speech}, author = {Zhao, Wenliang and Yu, Xumin and Qin, Zengyi}, year = {2023},
  howpublished = {\url{https://github.com/myshell-ai/MeloTTS}}}

@inproceedings{turkictts,
  title = {Multilingual Text-to-Speech Synthesis for {T}urkic Languages Using Transliteration},
  author = {Yeshpanov, Rustem and Mussakhojayeva, Saida and Khassanov, Yerbolat},
  booktitle = {Interspeech 2023}, pages = {5521--5525}, year = {2023}}

@inproceedings{imstoucan,
  title = {The {IMS} {T}oucan System for the {B}lizzard {C}hallenge 2021},
  author = {Lux, Florian and Koch, Julia and Schweitzer, Antje and Vu, Ngoc Thang},
  booktitle = {The Blizzard Challenge 2021}, pages = {14--19}, year = {2021}}

@misc{qirimtatartts, title = {{QirimtatarTTS}: Text-to-Speech for {C}rimean {T}atar}, author = {Paniv, Yurii}, year = {2026},
  howpublished = {\url{https://github.com/robinhad/qirimtatar-tts}}}

@inproceedings{xtts,
  title = {{XTTS}: A Massively Multilingual Zero-Shot Text-to-Speech Model},
  author = {Casanova, Edresson and Davis, Kelly and G{\"o}lge, Eren and G{\"o}knar, G{\"o}rkem and Gulea, Iulian and Hart, Logan and Aljafari, Aya and Meyer, Joshua and Morais, Reuben and Olayemi, Samuel and Weber, Julian},
  booktitle = {Interspeech 2024}, pages = {4978--4982}, year = {2024}}

@misc{xtts2, title = {{XTTS-v2}}, author = {{Coqui}}, year = {2023}, howpublished = {\url{https://huggingface.co/coqui/XTTS-v2}}}

@misc{chatterbox, title = {Chatterbox: Open-Source Text-to-Speech Models}, author = {{Resemble AI}}, year = {2025},
  howpublished = {\url{https://github.com/resemble-ai/chatterbox}}}

@misc{fishspeech,
  title = {{Fish-Speech}: Leveraging Large Language Models for Advanced Multilingual Text-to-Speech Synthesis},
  author = {Liao, Shijia and Wang, Yuxuan and Li, Tianyu and Cheng, Yifan and Zhang, Ruoyi and Zhou, Rongzhi and Xing, Yifan},
  year = {2024}, eprint = {2411.01156}, archivePrefix = {arXiv}}

@misc{bark, title = {Bark: Text-Prompted Generative Audio Model}, author = {{Suno AI}}, year = {2023},
  howpublished = {\url{https://github.com/suno-ai/bark}}}

@inproceedings{gradtts,
  title = {{Grad-TTS}: A Diffusion Probabilistic Model for Text-to-Speech},
  author = {Popov, Vadim and Vovk, Ivan and Gogoryan, Vladimir and Sadekova, Tasnima and Kudinov, Mikhail},
  booktitle = {Proceedings of the 38th International Conference on Machine Learning (ICML)},
  pages = {8599--8608}, year = {2021}}

@inproceedings{golos,
  title = {Golos: {R}ussian Dataset for Speech Research},
  author = {Karpov, Nikolay and Denisenko, Alexander and Minkin, Fedor},
  booktitle = {Interspeech 2021}, pages = {1419--1423}, year = {2021}}

@misc{openstt, title = {{Russian Open Speech To Text (STT/ASR) Dataset}}, author = {Slizhikova, Anna and Veysov, Alexander and Nurtdinova, Dilyara and Voronin, Dmitry},
  year = {2020}, howpublished = {\url{https://github.com/snakers4/open_stt}}}

@misc{sova, title = {{SOVA} Dataset}, author = {{SOVA.ai}}, year = {2021}, howpublished = {\url{https://github.com/sovaai/sova-dataset}}}

@inproceedings{nisqa,
  title = {{NISQA}: A Deep {CNN}-Self-Attention Model for Multidimensional Speech Quality Prediction with Crowdsourced Datasets},
  author = {Mittag, Gabriel and Naderi, Babak and Chehadi, Assmaa and M{\"o}ller, Sebastian},
  booktitle = {Interspeech 2021}, pages = {2127--2131}, year = {2021}}

@article{torgo,
  title = {The {TORGO} Database of Acoustic and Articulatory Speech from Speakers with Dysarthria},
  author = {Rudzicz, Frank and Namasivayam, Aravind Kumar and Wolff, Talya},
  journal = {Language Resources and Evaluation}, volume = {46}, number = {4}, pages = {523--541}, year = {2012}}

@inproceedings{uaspeech,
  title = {Dysarthric Speech Database for Universal Access Research},
  author = {Kim, Heejin and Hasegawa-Johnson, Mark and Perlman, Adrienne and Gunderson, Jon and Huang, Thomas S. and Watkin, Kenneth and Frame, Simone},
  booktitle = {Interspeech 2008}, pages = {1741--1744}, year = {2008}}

@inproceedings{lora,
  title = {{LoRA}: Low-Rank Adaptation of Large Language Models},
  author = {Hu, Edward J. and Shen, Yelong and Wallis, Phillip and Allen-Zhu, Zeyuan and Li, Yuanzhi and Wang, Shean and Wang, Lu and Chen, Weizhu},
  booktitle = {International Conference on Learning Representations (ICLR)}, year = {2022}}

@misc{vibevoice, title = {{VibeVoice} Technical Report}, author = {Peng, Y. and others}, year = {2025},
  eprint = {2508.19205}, archivePrefix = {arXiv}}

@misc{megatts3, title = {Sparse Alignment Enhanced Latent Diffusion Transformer for Zero-Shot Speech Synthesis},
  author = {Jiang, Ziyue and others}, year = {2025}, eprint = {2502.18924}, archivePrefix = {arXiv}}

@misc{indextts2, title = {{IndexTTS2}: A Breakthrough in Emotionally Expressive and Duration-Controlled Auto-Regressive Zero-Shot Text-to-Speech},
  author = {Zhou, Siyi and others}, year = {2025}, eprint = {2506.21619}, archivePrefix = {arXiv}}

@misc{qwen3tts, title = {{Qwen3-TTS} Technical Report}, author = {Hu, H. and others}, year = {2026},
  eprint = {2601.15621}, archivePrefix = {arXiv}}

@misc{omnivoice, title = {{OmniVoice}: Towards Omnilingual Zero-Shot Text-to-Speech with Diffusion Language Models},
  author = {Zhu, H. and others}, year = {2026}, eprint = {2604.00688}, archivePrefix = {arXiv}}

@misc{fishs2, title = {{Fish Audio S2} Technical Report}, author = {Liao, Shijia and others}, year = {2026},
  eprint = {2603.08823}, archivePrefix = {arXiv}}

@misc{echotts, title = {{Echo-TTS}}, author = {Darefsky, Jordan}, year = {2025},
  howpublished = {Hugging Face model card, \url{https://huggingface.co/jordand/echo-tts-base}}}

@misc{rawdyspeech, title = {{RAWDysPeech}: A Preprocessed Raw Audio Dataset for Speech Dysarthria},
  author = {Shah, A.}, year = {2024}, howpublished = {Mendeley Data, V1}, doi = {10.17632/3mhnr7frht.1}}

@inproceedings{mdsc,
  title = {Enhancing Voice Wake-Up for Dysarthria: {M}andarin Dysarthria Speech Corpus Release and Customized System Design},
  author = {Gao, Ming and Chen, Hang and Du, Jun and Xu, Xin and Guo, Hongxiao and Bu, Hui and Yang, Jianxing and Li, Ming and Lee, Chin-Hui},
  booktitle = {Interspeech 2024}, year = {2024}}

@misc{hds, title = {Hyperkinetic Dysarthria Speech ({HDS})}, author = {Hashan, A. M. and Bredikhin, B. A. and Nigamatova, A. A. and Popenov, I.},
  year = {2023}, howpublished = {Kaggle dataset}, doi = {10.34740/KAGGLE/DS/3415744}}

@article{hds_paper,
  title = {Hyperkinetic Dysarthria Voice Abnormalities: A Neural Network Solution for Text Translation},
  author = {Hashan, A. M. and others}, journal = {International Journal of Speech Technology},
  volume = {27}, number = {1}, pages = {255--265}, year = {2024}, doi = {10.1007/s10772-024-10098-5}}

@inproceedings{distillmos,
  title = {Distillation and Pruning for Scalable Self-Supervised Representation-Based Speech Quality Assessment},
  author = {Stahl, Benjamin and Gamper, Hannes},
  booktitle = {Proceedings of the IEEE International Conference on Acoustics, Speech and Signal Processing (ICASSP)}, year = {2025}}

@inproceedings{ko2017rirs,
  title = {A Study on Data Augmentation of Reverberant Speech for Robust Speech Recognition},
  author = {Ko, Tom and Peddinti, Vijayaditya and Povey, Daniel and Seltzer, Michael L. and Khudanpur, Sanjeev},
  booktitle = {Proceedings of the IEEE International Conference on Acoustics, Speech and Signal Processing (ICASSP)},
  pages = {5220--5224}, year = {2017},
}

@inproceedings{rawgatst,
  title = {End-to-End Spectro-Temporal Graph Attention Networks for Speaker Verification Anti-Spoofing and Speech Deepfake Detection},
  author = {Tak, Hemlata and Jung, Jee-weon and Patino, Jose and Kamble, Madhu and Todisco, Massimiliano and Evans, Nicholas},
  booktitle = {Proceedings of the 2021 Edition of the Automatic Speaker Verification and Spoofing Countermeasures Challenge (ASVspoof)},
  pages = {1--8}, year = {2021},
}

@misc{spaarsist,
  title = {{SpAArSIST}: Sparsified {AASIST} for Efficient and Reliable Anti-Spoofing},
  author = {Firc, Anton and Stan{\v{e}}k, Vojt{\v{e}}ch and Li{\v{c}}ka, Zbyn{\v{e}}k and Malinka, Kamil and Pere{\v{s}}{\'i}ni, Martin},
  year = {2026}, eprint = {2606.11674}, archivePrefix = {arXiv},
}

@misc{seamless,
  title = {Seamless: Multilingual Expressive and Streaming Speech Translation},
  author = {{Seamless Communication} and Barrault, Lo{\"i}c and others},
  year = {2023}, eprint = {2312.05187}, archivePrefix = {arXiv},
}

@misc{dpdaga,
  title = {Addressing Gradient Misalignment in Data-Augmented Training for Robust Speech Deepfake Detection},
  author = {Truong, Duc-Tuan and Liu, Tianchi and Li, Junjie and Tao, Ruijie and Lee, Kong Aik and Chng, Eng Siong},
  year = {2025}, eprint = {2509.20682}, archivePrefix = {arXiv},
}

@inproceedings{redimnet,
  title     = {Reshape Dimensions Network for Speaker Recognition},
  author    = {Yakovlev, Ivan and Makarov, Rostislav and Balykin, Andrei and Malov, Pavel and Okhotnikov, Anton and Torgashov, Nikita},
  booktitle = {Proc. Interspeech},
  year      = {2024}
}

@inproceedings{voxblink2,
  title     = {{VoxBlink2}: A 100K+ Speaker Recognition Corpus and the Open-Set Speaker-Identification Benchmark},
  author    = {Lin, Yuke and Cheng, Ming and Zhang, Fulin and Gao, Yingying and Zhang, Shilei and Li, Ming},
  booktitle = {Proc. Interspeech},
  year      = {2024}
}

@misc{qwen3omni,
  title  = {{Qwen3-Omni} Technical Report},
  author = {Xu, Jin and others},
  year   = {2025},
  note   = {arXiv preprint}
}

@misc{usm,
  title  = {{Google USM}: Scaling Automatic Speech Recognition Beyond 100 Languages},
  author = {Zhang, Yu and others},
  year   = {2023},
  note   = {arXiv preprint}
}

@misc{omnilingualasr,
  title  = {Omnilingual {ASR}: Open-Source Multilingual Speech Recognition for 1600+ Languages},
  author = {{Omnilingual ASR team}},
  year   = {2025},
  note   = {Meta AI}
}

@article{viakhirev2026interpreting,
  title     = {Interpreting Multi-Branch Anti-Spoofing Architectures: Correlating Internal Strategy with Empirical Performance},
  author    = {Viakhirev, Ivan and Borodin, Kirill and Gorodnichev, Mikhail and Mkrtchian, Grach},
  journal   = {Mathematics},
  volume    = {14},
  number    = {2},
  pages     = {381},
  year      = {2026},
  publisher = {MDPI},
  doi       = {10.3390/math14020381}
}

@misc{lysikova2026collapse,
  title         = {Collapse, Not Invariance: Diagnosing Auxiliary Objectives in Speech Anti-Spoofing},
  author        = {Lysikova, Ksenia and Borodin, Kirill and Maslov, Maxim and Mkrtchian, Grach},
  year          = {2026},
  eprint        = {2610.00539},
  archivePrefix = {arXiv},
  primaryClass  = {cs.SD},
  note          = {Submitted to IEEE ICASSP 2027}
}

@misc{aradf2026,
  title        = {{ArA-DF-2026}: Arabic Speech Deepfake Detection Challenge},
  author       = {{ArabicSpeech}},
  year         = {2026},
  howpublished = {\url{https://huggingface.co/datasets/ArabicSpeech/ArA-DF-2026}}
}

\appendix
\section{Full Training Data}
\label{app:data}
\Cref{tab:data-full} lists every source used for training, development and testing, as summarised in
\cref{tab:data-overview}.

{\footnotesize\setlength{\tabcolsep}{4pt}
\begin{longtable}{@{}p{6.2cm} l l r r l@{}}
  \caption{All data used in this study, by source. Use: training, development (checkpoint selection) or test.
    Hours as reported for each source; --: not available.
    $^{\dagger}$Same data as ADD~2022 train; counted once in the training totals. $^{*}$Additional test set, reported separately (\cref{sec:results-new}); not in the pooled test EER.}
  \label{tab:data-full}\\
  \toprule
  \textbf{Source} & \textbf{Code} & \textbf{Use} & \textbf{Spoofed (h)} & \textbf{Bona fide (h)} & \textbf{Link} \\
  \midrule
  \endfirsthead
  \toprule
  \textbf{Source} & \textbf{Code} & \textbf{Use} & \textbf{Spoofed (h)} & \textbf{Bona fide (h)} & \textbf{Link} \\
  \midrule
  \endhead
  \bottomrule
  \endfoot
    ADD2022 dev~\citep{add22} & AD2DV & dev & 22.8 & 2.1 & \href{https://zenodo.org/records/12188127}{link} \\
    ADD2022 track 1 adoption~\citep{add22} & ADADP & train & 0.6 & 0.4 & \href{https://zenodo.org/records/12188083}{link} \\
    ADD2022 track 1 eval~\citep{add22} & AD2EV & test & 75.1 & 31.5 & \href{https://zenodo.org/records/10843991}{link} \\
    ADD2022 track 3 adoption~\citep{add22} & ADADP & train & 0.8 & 0.0 & \href{https://zenodo.org/records/12188083}{link} \\
    ADD2022 track 3.2R1 eval~\citep{add22} & AD2R1 & test & 81.0 & 16.1 & \href{https://zenodo.org/records/12188035}{link} \\
    ADD2022 track 3.2R2 eval~\citep{add22} & AD2R2 & test & 100.2 & 16.1 & \href{https://zenodo.org/records/12188055}{link} \\
    ADD2022 train~\citep{add22} & AD2TR & train & 21.0 & 2.7 & \href{https://zenodo.org/records/12188127}{link} \\
    ADD2023 track 1.2 dev~\citep{add23} & AD3DV & dev & 22.8 & 2.1 & \href{https://zenodo.org/records/12151404}{link} \\
    ADD2023 track 1.2 train$^{\dagger}$~\citep{add23} & AD3TR & train & 21.0 & 2.7 & \href{https://zenodo.org/records/12151404}{link} \\
    ADD2023 track 1.2R1 eval~\citep{add23} & AD3R1 & test & 69.8 & 101.6 & \href{https://zenodo.org/records/12175884}{link} \\
    ADD2023 track 1.2R2 eval~\citep{add23} & AD3R2 & test & 60.0 & 101.7 & \href{https://zenodo.org/records/12176326}{link} \\
    ArA-DF-2026 Track 1~\citep{aradf2026} & ARDF1 & test$^{*}$ & 270.0 & 96.2 & \href{https://huggingface.co/datasets/ArabicSpeech/ArA-DF-2026}{link} \\
    ArA-DF-2026 Track 2~\citep{aradf2026} & ARDF2 & test$^{*}$ & 245.9 & 83.2 & \href{https://huggingface.co/datasets/ArabicSpeech/ArA-DF-2026}{link} \\
    Arabic Audio Deepfakes~\citep{ArabicAudioDeepfakes} & ARADF & train & 12.4 & 1.9 & \href{https://huggingface.co/datasets/DeepFake-Audio-Rangers/Arabic_Audio_Deepfake}{link} \\
    ASVspoof2019 dev~\citep{asvspoof2019} & AS19D & dev & 21.5 & 2.5 & \href{https://datashare.ed.ac.uk/handle/10283/3336}{link} \\
    ASVspoof2019 test~\citep{asvspoof2019} & AS19E & test & 54.6 & 6.9 & \href{https://datashare.ed.ac.uk/handle/10283/3336}{link} \\
    ASVspoof2019 train~\citep{asvspoof2019} & AS19T & train & 21.7 & 2.4 & \href{https://datashare.ed.ac.uk/handle/10283/3336}{link} \\
    ASVspoof2021 DF~\citep{asvspoof2021} & AS21D & dev & 487.0 & 20.7 & \href{https://zenodo.org/records/4835108}{link} \\
    ASVspoof2021 LA~\citep{asvspoof2021} & AS21L & dev & 116.1 & 16.4 & \href{https://zenodo.org/records/4837263}{link} \\
    ASVspoof5 dev~\citep{asvspoof5} & AS24D & dev & 216.0 & 61.3 & \href{https://zenodo.org/records/14498691}{link} \\
    ASVspoof5 test~\citep{asvspoof5} & AS24E & test & 1{,}066.4 & 274.4 & \href{https://zenodo.org/records/14498691}{link} \\
    ASVspoof5 train~\citep{asvspoof5} & AS24T & train & 526.1 & 77.9 & \href{https://zenodo.org/records/14498691}{link} \\
    CD-ADD LibriTTS dev/test~\citep{cd_add} & CDDEV & dev & 77.0 & 16.2 & \href{https://openxlab.org.cn/datasets/lyaleo/CD-ADD/tree/main}{link} \\
    CD-ADD LibriTTS train~\citep{cd_add} & CDTRN & train & 228.5 & 49.6 & \href{https://openxlab.org.cn/datasets/lyaleo/CD-ADD/tree/main}{link} \\
    CD-ADD Tedlium~\citep{cd_add} & CDTED & test & 10.1 & 2.6 & \href{https://openxlab.org.cn/datasets/lyaleo/CD-ADD/tree/main}{link} \\
    CFAD~\citep{cfad} & CHFAD & train & 224.5 & 171.2 & \href{https://zenodo.org/records/8122764}{link} \\
    CodecFake~\citep{codecfake} & CDCFK & train & 960.0 & 217.0 & \href{https://github.com/xieyuankun/Codecfake}{link} \\
    CVoiceFake~\citep{cvoicefake} & CVCFK & train & 178.5 & 36.4 & \href{https://zenodo.org/records/11124319}{link} \\
    DDSD~\citep{ddsd} & DORCF & train & 330.9 & 0.0 & \href{https://zenodo.org/records/15260248}{link} \\
    DECRO~\citep{decro} & DECRO & train & 102.4 & 35.2 & \href{https://zenodo.org/records/7603208}{link} \\
    DeepFakeEval~\citep{DeepFakeEval} & DFEVL & train & 21.8 & 40.4 & \href{https://huggingface.co/datasets/nuriachandra/Deepfake-Eval-2024}{link} \\
    DeepVoice~\citep{DeepVoice} & DPVCE & train & 7.3 & 1.0 & \href{https://www.kaggle.com/datasets/birdy654/deep-voice-deepfake-voice-recognition}{link} \\
    DFADD dev~\citep{dfaad} & DFDDV & train & 3.4 & 0.8 & \href{https://huggingface.co/datasets/isjwdu/DFADD/tree/main}{link} \\
    DFADD test~\citep{dfaad} & DFDTS & test & 3.4 & 0.8 & \href{https://huggingface.co/datasets/isjwdu/DFADD/tree/main}{link} \\
    DFADD train~\citep{dfaad} & DFDTR & train & 176.5 & 40.9 & \href{https://huggingface.co/datasets/isjwdu/DFADD/tree/main}{link} \\
    DiffSSD~\citep{DiffSSD} & DFSSD & train & 150.9 & 0.0 & \href{https://huggingface.co/datasets/purdueviperlab/diffssd}{link} \\
    EchoOfDysarthria (ours) & EODYS & test$^{*}$ & 272.3 & 39.5 & \href{https://huggingface.co/datasets/lab260/EchoOfDysarthria}{link} \\
    ElevenLabs (in-house, RUHRD) & RUHRD & test & 1.2 & 0.0 & -- \\
    ElevenLabs Speech 1 & ELTRN & train & 0.9 & 0.0 & \href{https://huggingface.co/datasets/Bluebomber182/Elevenlabs-Voices}{link} \\
    ElevenLabs Speech 10 & ELTRN & train & 0.0 & 0.0 & \href{https://huggingface.co/datasets/WpythonW/elevenlabs_multilingual_v2-technical-speech}{link} \\
    ElevenLabs Speech 11 & ELTRN & train & 0.8 & 0.0 & \href{https://huggingface.co/datasets/WpythonW/elevenlabs_cut_audios}{link} \\
    ElevenLabs Speech 12 & ELTRN & train & 9.6 & 0.0 & \href{https://huggingface.co/datasets/WpythonW/elevenlabs-0.9test}{link} \\
    ElevenLabs Speech 13 & ELTRN & train & 9.6 & 0.0 & \href{https://huggingface.co/datasets/Sh1man/elevenlabs}{link} \\
    ElevenLabs Speech 2 & ELTRN & train & 0.3 & 0.0 & \href{https://huggingface.co/datasets/sidneygercom/elevenlabsgrave002}{link} \\
    ElevenLabs Speech 3 & ELTRN & train & 2.3 & 0.0 & \href{https://huggingface.co/datasets/skypro1111/elevenlabs_dataset}{link} \\
    ElevenLabs Speech 4 & ELTRN & train & 1.2 & 0.0 & \href{https://huggingface.co/datasets/velocity-engg/eleven_labs_dataset}{link} \\
    ElevenLabs Speech 5 & ELTRN & train & 0.4 & 0.0 & \href{https://huggingface.co/datasets/velocity-engg/elevenlabs_questions_gpt_responses_1}{link} \\
    ElevenLabs Speech 6 & ELTRN & train & 0.2 & 0.0 & \href{https://huggingface.co/datasets/velocity-engg/elevenlabs_exclamations_gpt_responses_1}{link} \\
    ElevenLabs Speech 7 & ELTRN & train & 0.2 & 0.0 & \href{https://huggingface.co/datasets/velocity-engg/elevenlabs_exclamations_gpt_responses_1_latin}{link} \\
    ElevenLabs Speech 8 & ELTRN & train & 1.2 & 0.0 & \href{https://huggingface.co/datasets/velocity-engg/eleven_labs_datase_latin}{link} \\
    ElevenLabs Speech 9 & ELTRN & train & 0.2 & 0.0 & \href{https://huggingface.co/datasets/velocity-engg/elevenlabs_questions_gpt_responses_1_latin}{link} \\
    EmoFake dev~\citep{emofake} & EMFDV & dev & 4.6 & 2.8 & \href{https://zenodo.org/records/10443769}{link} \\
    EmoFake test~\citep{emofake} & EMFTS & test & 11.2 & 2.7 & \href{https://zenodo.org/records/10443769}{link} \\
    EmoFake train~\citep{emofake} & EMFTR & train & 12.9 & 7.9 & \href{https://zenodo.org/records/10443769}{link} \\
    EmoSpoof~\citep{emospoof} & EMSPF & train & 29.8 & 0.0 & \href{https://zenodo.org/records/15557842}{link} \\
    Fake or Real~\citep{fakeorreal} & FOROR & train & 22.6 & 50.2 & \href{https://www.kaggle.com/datasets/mohammedabdeldayem/the-fake-or-real-dataset}{link} \\
    FMFCC~\citep{fmfcc} & FMFCC & train & 6.2 & 40.3 & \href{https://github.com/Amforever/FMFCC-A}{link} \\
    Gemini Flash 2.0~\citep{geminiflash} & GMNFL & train & 142.2 & 0.0 & \href{https://huggingface.co/datasets/shb777/gemini-flash-2.0-speech}{link} \\
    In-house multilingual (proprietary) & DSPML & train & 312.6 & 180.0 & -- \\
    In-the-Wild~\citep{in_the_wild} & ITWLD & test & 17.1 & 20.8 & \href{https://owncloud.fraunhofer.de/index.php/s/JZgXh0JEAF0elxa}{link} \\
    J-SPAW~\citep{j_spaw} & JSPAW & train & 1.0 & 17.6 & \href{https://ss-takashi.sakura.ne.jp/corpus/j-spaw/j-spaw_ver1.zip}{link} \\
    LatinaVoice~\citep{LatinVoice} & LVOIC & train & 78.5 & 40.7 & \href{https://doi.org/10.5281/zenodo.7370805}{link} \\
    LibriSeVoc dev~\citep{librisevoc} & LSVDV & dev & 42.0 & 7.0 & -- \\
    LibriSeVoc test~\citep{librisevoc} & LSVTS & test & 41.8 & 7.0 & -- \\
    LibriSeVoc train~\citep{librisevoc} & LSVTR & train & 124.2 & 20.9 & -- \\
    M-AILABS & MLABS & train & 0.0 & 991.1 & \href{https://github.com/i-celeste-aurora/m-ailabs-dataset}{link} \\
    MASRI~\citep{masri} & MASRI & train & 99.3 & 0.0 & \href{https://huggingface.co/datasets/MLRS/masri_synthetic/tree/main}{link} \\
    MLAAD~\citep{mlaad} & MLAAD- & train & 485.3 & 0.0 & \href{https://huggingface.co/datasets/mueller91/MLAAD/tree/main/fake}{link} \\
    ODSS~\citep{odss} & ODSSP & train & 17.1 & 6.8 & \href{https://zenodo.org/records/8370669}{link} \\
    OpenSTT (Balalaika), RUHRD~\citep{balalaika} & RUHRD & test & 0.0 & 115.5 & \href{https://huggingface.co/datasets/MTUCI/openstt_balalaika}{link} \\
    PyAra~\citep{pyara} & PYARA & train & 187.7 & 111.8 & \href{https://www.kaggle.com/datasets/alep079/pyara}{link} \\
    RuASD (ours) & RUASD & test$^{*}$ & 691.6 & 234.1 & \href{https://huggingface.co/datasets/lab260/RuASD}{link} \\
    RuASD-Hard (ours) & RUAHD & test$^{*}$ & 320.3 & 167.2 & \href{https://huggingface.co/datasets/SpeechAntiSpoofingBenchmarks/RuASD-Hard}{link} \\
    Samromur synthetic~\citep{samromur} & SAMRM & train & 72.9 & 0.0 & \href{https://huggingface.co/datasets/language-and-voice-lab/samromur_synthetic}{link} \\
    ShiftySpeech~\citep{shiftyspeech} & SHFTS & train & 4{,}172.2 & 94.0 & \href{https://huggingface.co/datasets/ash56/ShiftySpeech}{link} \\
    SONAR~\citep{sonar} & SONAR & test & 2.5 & 5.4 & \href{https://drive.google.com/drive/folders/1kSqjuHiElNigCvGxD6sVKiyVaXA3xO5A}{link} \\
    Speech2latex~\citep{speech2latex} & SP2LT & train & 473.7 & 163.4 & \href{https://huggingface.co/datasets/marsianin500/Speech2Latex}{link} \\
    SpeechFake~\citep{speechfake} & SPCFK & train & 4{,}466.3 & 388.3 & \href{https://github.com/YMLLG/SpeechFake}{link} \\
    SpMis~\citep{spmis} & SPMIS & train & 4{,}154.0 & 0.0 & \href{https://huggingface.co/datasets/amphion/spmis}{link} \\
    SpoofCeleb~\citep{spoofceleb} & SPCLB & train & 2{,}089.2 & 0.0 & \href{https://huggingface.co/datasets/jungjee/spoofceleb}{link} \\
    TimitTTS~\citep{timittts} & TIMIT & train & 84.9 & 0.0 & \href{https://zenodo.org/records/6560159}{link} \\
    ToneSpeak~\citep{tonespeak} & TNSPK & train & 29.2 & 0.0 & \href{https://huggingface.co/datasets/Vikhrmodels/ToneSpeak}{link} \\
    VoiceWukong~\citep{wukong} & WUKNG & test & 284.7 & 317.5 & \href{https://zenodo.org/records/13731918}{link} \\
    VoxCeleb2~\citep{voxceleb2} & VCLB2 & train & 0.0 & 2{,}355.2 & \href{https://www.robots.ox.ac.uk/~vgg/data/voxceleb/vox2.html}{link} \\
    VoxCelebSpoof~\citep{voxcelebspoof} & VCSPF & train & 234.9 & 0.0 & \href{https://huggingface.co/datasets/MattyB95/VoxCelebSpoof}{link} \\
    WaveFake~\citep{WaveFake} & WAVFK & train & 216.2 & 0.0 & \href{https://zenodo.org/records/5642694}{link} \\
    XMAD~\citep{xmad} & XMADB & train & 340.9 & 228.3 & \href{https://github.com/ristea/xmad-bench/?tab=readme-ov-file}{link} \\
\end{longtable}}

\section{Interpreting the Multi-Branch Back-End}
\label{app:interpretability}
The multi-branch graph back-end of AASIST3, the direct predecessor of AASIST4, was analysed at the component level
in our companion study~\citep{viakhirev2026interpreting}. The intermediate activations of its branches and global
attention modules (fourteen components in total) are summarised by covariance operators whose leading eigenvalues form
low-dimensional spectral signatures. A CatBoost meta-classifier trained on these signatures, explained with TreeSHAP, gives
the share of each branch in the decision and a confidence score $C$; together they characterise the strategy the model
uses for each attack.

On the 13 attacks of the ASVspoof~2019 LA evaluation set (A07--A19), the model follows one of four strategies:
\emph{effective specialisation}, where one branch carries the decision and the attack is detected almost perfectly
(e.g.\ A09, EER 0.04\%, $C=1.56$); \emph{effective consensus}, where several branches agree and redundancy keeps the
decision stable (e.g.\ A07, A16); \emph{ineffective consensus}, where branches share the decision but none is reliable
(e.g.\ A08, EER 3.14\%, $C=0.33$); and \emph{flawed specialisation}, where the model places high confidence in a branch
that is wrong, while the other branches give weak or conflicting signals. Flawed specialisation coincides with the
largest errors: A17 (14.26\%) and A18 (28.63\%).

Two conclusions of that study motivate the design of AASIST4. First, the branches are not redundant copies: they
specialise, and which branch dominates depends on the attack, so more branches give the model more distinct experts to
draw on. Second, reliance on a single expert branch is a point of failure, both for difficult attacks and potentially for
adversarial attacks aimed at that branch. AASIST4 uses eight deeper branches whose outputs are merged by an element-wise
maximum (\cref{sec:model-arch}); the scaling study (\cref{sec:study-branches}) shows that this wider and deeper graph
helps most on the hardest benchmarks. Whether it also reduces flawed specialisation is a question we leave to
future work.

\section{Auxiliary Training Objectives}
\label{app:aux-objectives}
AASIST4 is trained with plain cross-entropy (\cref{sec:model-train}). A common alternative is to add an auxiliary
objective that shapes the embedding space, for example to make it invariant to codecs and channels. Our companion
study~\citep{lysikova2026collapse} tests whether such objectives help. It compares seven auxiliary configurations with
cross-entropy alone: consistency between two augmented views of an utterance (mean-squared, mean-absolute or cosine
distance), a contrastive NT-Xent term, domain-adversarial training (DANN and a gradient-reversal variant) and label
smoothing. They are applied to AASIST3 trained on ASVspoof~5 at three seeds and to four pre-trained detectors
(DF Arena 500M, XLSR-SLS, Res2TCNGuard and Whisper-MFCC-MesoNet) fine-tuned in three modes, 113 runs in total, evaluated on
ASVspoof~5 and on four corpora disjoint from training (ASVspoof~2021 DF, In-the-Wild, VoiceWukong and RuASD).

EER, a pure ranking metric, does not show whether an objective shapes the space, so the study measures the embedding
space of the 24 AASIST3 runs directly. Three findings stand out. First, the raw displacement between augmented views
makes cosine consistency look effective, but the gain is a 42\% smaller space, not a more stable one: normalised by the
spread between utterances, no configuration is more invariant than cross-entropy on every seed. Second, every trained
space is dominated by the single decision axis expected for two classes, and its training-set structure does not carry
over to evaluation data; four runs collapse to a near-constant output that displacement rewards and EER reports only as
poor accuracy. Third, rankings are unstable across seeds: one objective beats cross-entropy by 12\% at one seed and
trails every run at another.

No auxiliary objective keeps an advantage over cross-entropy across architectures, corpora and seeds. This is why AASIST4
uses plain cross-entropy and spends its robustness budget on data and augmentation instead (\cref{sec:study-data,sec:study-aug}).

\section{Cross-Architecture Transfer: Full Results}
\label{app:transfer}
This appendix lists every result of the transfer study (\cref{sec:study-transfer}). \Cref{tab:transfer-runs} describes the
36 training runs. \Cref{tab:transfer-full-eer,tab:transfer-full-mindcf,tab:transfer-full-cllr} give the test EER,
minDCF and $C_\text{llr}$ of every run on every subset, and \cref{tab:transfer-full-val} the validation EER at the selected
checkpoint. The scores were stored in bfloat16, so many of them are tied; test EERs are therefore computed at the crossing
of the false-acceptance and false-rejection rates with ties interpolated, which equals the expected EER under random tie
breaking.

\begin{table}[!htbp]
  \centering
  \caption{Cross-architecture transfer runs. Spoof: spoofed training utterances (plus 200{,}000 bona fide in every run);
    Sel.: validation round of the selected checkpoint / number of rounds; Val: pooled validation EER (\%) at that
    checkpoint; Test mean: mean test EER (\%) over all subsets of \cref{tab:transfer-full-eer}.}
  \label{tab:transfer-runs}
  \scriptsize
  \setlength{\tabcolsep}{4pt}
  \begin{tabular}{@{}r l l l r r r r@{}}
    \toprule
    \textbf{ID} & \textbf{Protocol} & \textbf{Scope} & \textbf{Trained on} & \textbf{Spoof} & \textbf{Sel.} & \textbf{Val} & \textbf{Test mean} \\
    \midrule
    01 & Leave one out & TTS & TTS $-$ AR-RNN & 200{,}000 & 9/27 & 21.50 & 15.76 \\
    02 & Leave one out & TTS & TTS $-$ AR-LLM & 200{,}000 & 8/28 & 24.69 & 20.09 \\
    03 & Leave one out & TTS & TTS $-$ NAR Transf. & 200{,}000 & 8/27 & 22.25 & 16.98 \\
    04 & Leave one out & TTS & TTS $-$ Diffusion & 200{,}000 & 17/28 & 19.46 & 13.37 \\
    05 & Leave one out & TTS & TTS $-$ Flow match. & 200{,}000 & 5/28 & 22.07 & 17.33 \\
    06 & Leave one out & TTS & TTS $-$ Norm. flow & 200{,}000 & 8/28 & 22.45 & 18.06 \\
    07 & Leave one out & Vocoder & Vocoder $-$ Classical & 161{,}340 & 26/28 & 21.26 & 18.44 \\
    08 & Leave one out & Vocoder & Vocoder $-$ Neural AR & 161{,}340 & 19/28 & 20.49 & 18.99 \\
    09 & Leave one out & Vocoder & Vocoder $-$ Neural GAN & 161{,}340 & 24/28 & 30.25 & 26.02 \\
    10 & Leave one out & Vocoder & Vocoder $-$ Neural diff. & 161{,}340 & 9/28 & 22.05 & 20.41 \\
    11 & Leave one out & Vocoder & Vocoder $-$ Neural flow & 200{,}000 & 18/30 & 17.85 & 17.65 \\
    12 & Leave one out & VC & VC $-$ GAN VC & 200{,}000 & 18/30 & 27.17 & 23.69 \\
    13 & Leave one out & VC & VC $-$ Diffusion VC & 189{,}072 & 19/29 & 25.01 & 19.96 \\
    14 & Leave one out & VC & VC $-$ Other VC & 189{,}072 & 10/29 & 33.33 & 29.03 \\
    15 & Leave one out & Global & Voc.+VC+Codec & 199{,}998 & 15/30 & 9.01 & 9.13 \\
    16 & Leave one out & Global & TTS+VC+Codec & 199{,}827 & 11/29 & 10.12 & 7.80 \\
    17 & Leave one out & Global & TTS+Voc.+Codec & 199{,}998 & 11/29 & 7.93 & 6.53 \\
    18 & Leave one out & Global & TTS+Voc.+VC & 199{,}798 & 15/29 & 6.63 & 5.23 \\
    19 & One vs rest & TTS & AR-RNN & 50{,}000 & 14/23 & 32.31 & 28.39 \\
    20 & One vs rest & TTS & AR-LLM & 50{,}000 & 19/21 & 25.05 & 22.03 \\
    21 & One vs rest & TTS & NAR Transformer & 50{,}000 & 11/22 & 35.77 & 32.40 \\
    22 & One vs rest & TTS & TTS diffusion & 50{,}000 & 1/22 & 30.61 & 29.22 \\
    23 & One vs rest & TTS & Flow matching & 50{,}000 & 15/21 & 33.91 & 29.65 \\
    24 & One vs rest & TTS & Normalizing flow & 50{,}000 & 12/21 & 31.80 & 26.27 \\
    25 & One vs rest & Vocoder & Classical voc. & 50{,}000 & 6/22 & 45.86 & 44.61 \\
    26 & One vs rest & Vocoder & Neural AR voc. & 50{,}000 & 21/22 & 34.02 & 29.49 \\
    27 & One vs rest & Vocoder & Neural GAN voc. & 50{,}000 & 7/22 & 25.25 & 24.98 \\
    28 & One vs rest & Vocoder & Neural diff. voc. & 50{,}000 & 3/22 & 40.05 & 35.50 \\
    29 & One vs rest & Vocoder & Neural flow voc. & 40{,}335 & 9/21 & 43.79 & 40.84 \\
    30 & One vs rest & VC & GAN VC & 50{,}000 & 3/22 & 40.61 & 39.19 \\
    31 & One vs rest & VC & Diffusion VC & 50{,}000 & 8/22 & 46.80 & 44.60 \\
    32 & One vs rest & VC & Other VC & 50{,}000 & 16/22 & 30.56 & 26.69 \\
    33 & One vs rest & Global & TTS & 50{,}000 & 10/21 & 23.64 & 18.37 \\
    34 & One vs rest & Global & Vocoder & 50{,}000 & 11/22 & 23.17 & 21.57 \\
    35 & One vs rest & Global & VC & 50{,}000 & 21/22 & 26.89 & 24.45 \\
    36 & One vs rest & Global & Codec & 50{,}000 & 16/22 & 29.14 & 26.39 \\
    \bottomrule
  \end{tabular}
\end{table}

\begin{landscape}
\begin{table}[p]
  \centering
  \caption{Cross-architecture transfer, complete results: EER (\%) of all 36 runs on every subset (\cref{tab:transfer-taxonomy}).
    Rows: training classes of each run ($-$: class held out). The three speaker-split TTS columns are additional views of the
    TTS test data, not training classes. Mean: unweighted mean over the subsets; they overlap (shared bona fide set, full
    sets contain the class sets), so it is not a pooled value. Highlighted: best per column.}
  \label{tab:transfer-full-eer}
  \scriptsize
  \setlength{\tabcolsep}{2.4pt}
  \renewcommand{\arraystretch}{1.05}
  \newcommand{\rot}[1]{\rotatebox{90}{#1}}
  \begin{tabular}{@{}r l r r r r r r r r r r r r r r r r r r r r r r@{}}
    \toprule
    \textbf{ID} & \textbf{Trained on} & \rot{Codec} & \rot{TTS AR LLM} & \rot{TTS AR RNN} & \rot{TTS NAR Tr.} & \rot{TTS diffusion} & \rot{TTS flow m.} & \rot{TTS norm. flow} & \rot{TTS (all)} & \rot{TTS multi-spk.} & \rot{TTS single-spk.} & \rot{TTS zero-shot} & \rot{Voc. classical} & \rot{Voc. neural AR} & \rot{Voc. GAN} & \rot{Voc. diffusion} & \rot{Voc. flow} & \rot{Vocoder (all)} & \rot{VC GAN} & \rot{VC diffusion} & \rot{VC other} & \rot{VC (all)} & \rot{Mean} \\
    \midrule
    \multicolumn{24}{@{}l}{\textit{Experiment 1: leave one out}} \\
    01 & TTS $-$ AR-RNN & 33.92 & 3.58 & 5.37 & 0.90 & \best{3.25} & 0.75 & 1.48 & \best{2.96} & 1.49 & 2.41 & \best{3.69} & 40.87 & 35.26 & 39.84 & 25.60 & 36.16 & 37.83 & 20.36 & 10.09 & 12.64 & 12.47 & 15.76 \\
    02 & TTS $-$ AR-LLM & 41.90 & 14.78 & 1.37 & 1.04 & 3.67 & 1.27 & 2.16 & 7.58 & 20.62 & 6.41 & 10.58 & 31.57 & 39.79 & 43.86 & 26.75 & 43.18 & 41.04 & 21.93 & 31.77 & 13.59 & 17.09 & 20.09 \\
    03 & TTS $-$ NAR Transf. & 34.88 & 4.06 & 1.21 & 4.97 & 3.62 & 0.65 & 2.96 & 3.71 & 3.31 & 8.12 & 4.11 & 35.32 & 28.74 & 37.39 & 23.60 & 34.78 & 35.20 & 19.71 & 25.53 & 22.52 & 22.17 & 16.98 \\
    04 & TTS $-$ Diffusion & 29.37 & 2.61 & 0.60 & 0.35 & 8.34 & 0.31 & \best{0.78} & 4.81 & \best{1.09} & 1.92 & 5.31 & 28.62 & 28.43 & 35.37 & 20.35 & 26.67 & 32.44 & 13.90 & 18.33 & 9.65 & 11.51 & 13.37 \\
    05 & TTS $-$ Flow match. & 25.89 & 6.48 & 2.98 & 2.10 & 5.18 & 3.86 & 4.66 & 5.12 & 7.64 & 12.17 & 5.53 & 35.68 & 31.82 & 36.15 & 22.64 & 31.61 & 33.88 & 14.16 & 19.38 & 29.48 & 27.44 & 17.33 \\
    06 & TTS $-$ Norm. flow & 31.32 & 4.38 & 2.38 & 1.42 & 4.54 & 0.78 & 10.26 & 5.82 & 8.62 & 21.40 & 4.13 & 32.40 & 30.69 & 38.65 & 25.74 & 35.58 & 36.52 & 18.33 & 17.68 & 25.01 & 23.70 & 18.06 \\
    07 & Vocoder $-$ Classical & 23.05 & 33.70 & 17.09 & 16.89 & 17.64 & 14.70 & 35.82 & 26.45 & 5.42 & 55.52 & 23.89 & 32.16 & 1.39 & \best{3.97} & 0.84 & 1.25 & 6.40 & 12.05 & 18.27 & 21.01 & 19.83 & 18.44 \\
    08 & Vocoder $-$ Neural AR & 24.97 & 33.76 & 18.59 & 18.43 & 22.56 & 16.97 & 36.66 & 28.92 & 8.63 & 48.78 & 26.62 & 3.00 & 14.49 & 4.48 & 1.22 & 1.70 & 5.11 & 12.09 & 22.60 & 24.80 & 24.38 & 18.99 \\
    09 & Vocoder $-$ Neural GAN & 41.33 & 38.18 & 17.35 & 21.67 & 33.76 & 35.56 & 33.00 & 33.95 & 19.79 & 32.89 & 35.69 & \best{1.05} & \best{0.51} & 37.77 & \best{0.20} & 0.72 & 30.94 & 20.44 & 43.44 & 33.31 & 34.88 & 26.02 \\
    10 & Vocoder $-$ Neural diff. & 22.87 & 32.27 & 18.51 & 19.39 & 24.28 & 16.51 & 37.62 & 28.87 & 14.12 & 55.05 & 26.33 & 4.92 & 3.44 & 8.38 & 7.06 & 4.33 & 7.39 & 10.34 & 26.29 & 31.19 & 29.45 & 20.41 \\
    11 & Vocoder $-$ Neural flow & 24.89 & 35.49 & 18.63 & 14.99 & 21.67 & 16.76 & 34.51 & 28.10 & 7.03 & 49.18 & 25.38 & 2.31 & 1.66 & 4.46 & 0.88 & 4.23 & \best{3.94} & 13.33 & 19.29 & 22.43 & 21.57 & 17.65 \\
    12 & VC $-$ GAN VC & 35.20 & 19.20 & 18.72 & 8.18 & 21.29 & 27.77 & 15.71 & 18.77 & 37.36 & 17.33 & 15.90 & 33.99 & 31.43 & 39.76 & 33.70 & 47.95 & 38.22 & 31.08 & 0.13 & \best{0.44} & 5.42 & 23.69 \\
    13 & VC $-$ Diffusion VC & 33.18 & 17.50 & 11.73 & 6.08 & 15.65 & 22.47 & 11.99 & 14.55 & 20.49 & 12.71 & 13.21 & 31.24 & 31.27 & 39.05 & 23.14 & 45.67 & 36.74 & \best{0.70} & 22.45 & 0.52 & 8.87 & 19.96 \\
    14 & VC $-$ Other VC & 33.56 & 25.43 & 23.70 & 23.14 & 31.82 & 33.51 & 32.50 & 30.44 & 21.68 & 42.66 & 29.46 & 23.09 & 34.86 & 41.70 & 27.41 & 37.89 & 38.26 & \best{0.70} & 0.31 & 40.57 & 37.00 & 29.03 \\
    15 & Voc.+VC+Codec & 2.75 & 17.18 & 8.68 & 6.53 & 14.05 & 13.70 & 15.68 & 14.97 & 7.24 & 40.86 & 15.03 & 7.44 & 4.05 & 4.84 & 0.99 & 4.55 & 4.73 & 4.94 & 0.79 & 1.20 & 1.49 & 9.13 \\
    16 & TTS+VC+Codec & 2.41 & 5.30 & 3.44 & 1.65 & 3.72 & 1.82 & 4.20 & 4.28 & 1.57 & 9.28 & 4.72 & 21.61 & 14.72 & 31.42 & 9.99 & 9.39 & 27.03 & 4.04 & 0.63 & 1.26 & \best{1.42} & 7.80 \\
    17 & TTS+Voc.+Codec & 5.47 & 4.83 & 4.06 & 1.74 & 3.84 & 2.61 & 4.31 & 4.33 & 1.68 & 8.66 & 4.54 & 9.31 & 6.18 & 12.20 & 1.62 & 5.07 & 10.77 & 8.10 & 16.59 & 10.54 & 10.78 & 6.53 \\
    18 & TTS+Voc.+VC & 17.81 & 3.89 & 4.12 & 1.33 & 4.35 & 3.26 & 3.78 & 3.88 & 2.68 & 7.02 & 3.89 & 9.61 & 7.97 & 8.70 & 2.23 & 7.68 & 8.22 & 5.52 & 1.20 & 1.15 & 1.56 & 5.23 \\
    \multicolumn{24}{@{}l}{\textit{Experiment 2: one versus rest}} \\
    19 & AR-RNN & 37.73 & 27.25 & \best{0.48} & 3.69 & 24.01 & 24.10 & 14.13 & 21.79 & 25.55 & 26.88 & 26.05 & 46.89 & 44.29 & 43.80 & 29.09 & 31.07 & 41.99 & 20.86 & 50.61 & 26.20 & 29.64 & 28.39 \\
    20 & AR-LLM & 33.40 & \best{1.99} & 18.49 & 13.54 & 19.06 & 8.04 & 19.20 & 15.23 & 1.24 & 17.35 & 5.22 & 30.05 & 32.41 & 43.78 & 33.52 & 47.08 & 41.22 & 26.04 & 22.31 & 16.30 & 17.15 & 22.03 \\
    21 & NAR Transformer & 49.54 & 31.30 & 14.39 & \best{0.17} & 26.59 & 20.84 & 20.93 & 25.25 & 34.96 & 19.88 & 28.49 & 41.55 & 45.33 & 50.04 & 44.51 & 39.72 & 47.76 & 34.43 & 45.46 & 28.53 & 30.81 & 32.40 \\
    22 & TTS diffusion & 38.48 & 19.27 & 16.88 & 10.73 & 8.05 & 13.90 & 20.60 & 16.26 & 21.98 & 40.10 & 15.66 & 51.87 & 47.94 & 40.86 & 36.79 & 42.73 & 41.51 & 28.39 & 42.68 & 28.83 & 30.12 & 29.22 \\
    23 & Flow matching & 54.36 & 20.91 & 20.60 & 15.18 & 22.89 & \best{0.22} & 26.65 & 23.18 & 22.55 & 13.85 & 19.66 & 50.72 & 44.54 & 47.36 & 33.44 & 39.77 & 46.02 & 31.52 & 39.34 & 23.62 & 26.37 & 29.65 \\
    24 & Normalizing flow & 41.58 & 22.71 & 7.84 & 11.63 & 16.03 & 6.17 & 0.92 & 14.84 & 31.40 & \best{1.07} & 20.11 & 52.76 & 49.20 & 43.67 & 50.41 & 31.49 & 44.54 & 33.14 & 30.04 & 19.85 & 22.19 & 26.27 \\
    25 & Classical voc. & 44.60 & 49.53 & 48.13 & 44.26 & 49.85 & 46.21 & 40.86 & 47.51 & 51.63 & 33.31 & 47.96 & 1.90 & 56.84 & 50.43 & 43.46 & 46.55 & 48.35 & 40.19 & 58.61 & 42.38 & 44.20 & 44.61 \\
    26 & Neural AR voc. & 35.60 & 38.96 & 17.87 & 14.89 & 34.34 & 40.44 & 32.49 & 33.77 & 36.32 & 44.77 & 35.83 & 19.94 & 0.56 & 38.24 & 12.85 & 19.47 & 33.00 & 25.32 & 46.87 & 27.29 & 30.49 & 29.49 \\
    27 & Neural GAN voc. & 19.21 & 34.63 & 23.99 & 23.22 & 23.97 & 16.81 & 40.46 & 30.72 & 16.58 & 62.87 & 28.94 & 37.28 & 14.06 & 6.51 & 12.55 & 8.75 & 10.66 & 17.20 & 22.72 & 38.10 & 35.47 & 24.98 \\
    28 & Neural diff. voc. & 42.24 & 39.89 & 28.00 & 26.23 & 36.63 & 37.99 & 34.17 & 35.42 & 24.23 & 44.55 & 40.36 & 43.73 & 35.65 & 42.52 & 1.06 & 29.99 & 40.11 & 28.87 & 59.16 & 36.17 & 38.48 & 35.50 \\
    29 & Neural flow voc. & 49.00 & 49.09 & 29.63 & 38.37 & 43.90 & 48.28 & 39.85 & 43.57 & 50.00 & 38.40 & 48.27 & 37.81 & 45.10 & 44.88 & 30.69 & \best{0.19} & 42.18 & 35.05 & 67.33 & 36.15 & 39.89 & 40.84 \\
    30 & GAN VC & 32.33 & 34.82 & 38.58 & 29.81 & 40.96 & 45.09 & 38.83 & 38.32 & 41.90 & 49.08 & 37.45 & 27.91 & 41.24 & 41.84 & 42.17 & 47.88 & 40.94 & 3.61 & 55.18 & 47.64 & 47.44 & 39.19 \\
    31 & Diffusion VC & 44.05 & 37.66 & 50.01 & 44.04 & 47.88 & 43.92 & 49.22 & 45.69 & 40.44 & 48.20 & 42.02 & 46.81 & 52.64 & 48.00 & 44.00 & 48.68 & 48.12 & 39.26 & \best{0.12} & 60.86 & 54.88 & 44.60 \\
    32 & Other VC & 38.61 & 21.52 & 15.28 & 7.78 & 23.53 & 27.76 & 15.10 & 20.21 & 39.22 & 13.41 & 18.55 & 32.44 & 37.19 & 42.72 & 31.59 & 51.01 & 41.06 & 32.79 & 34.47 & 0.60 & 15.64 & 26.69 \\
    33 & TTS & 43.88 & 3.90 & 4.39 & 1.81 & 3.44 & 1.98 & 2.00 & 3.21 & 1.77 & 3.24 & 4.14 & 44.01 & 38.70 & 48.73 & 22.22 & 46.04 & 45.22 & 23.27 & 22.32 & 9.55 & 12.03 & 18.37 \\
    34 & Vocoder & 21.91 & 34.66 & 19.36 & 21.07 & 23.54 & 16.75 & 40.25 & 30.26 & 11.14 & 58.30 & 27.03 & 12.09 & 6.15 & 6.51 & 3.42 & 5.79 & 6.66 & 12.95 & 30.46 & 32.87 & 31.73 & 21.57 \\
    35 & VC & 41.69 & 26.52 & 16.38 & 12.73 & 22.20 & 40.83 & 16.85 & 21.61 & 38.09 & 25.49 & 20.00 & 27.96 & 32.95 & 41.43 & 27.33 & 43.42 & 38.71 & 9.75 & 5.12 & 1.31 & 3.14 & 24.45 \\
    36 & Codec & \best{1.49} & 34.19 & 21.04 & 21.64 & 26.73 & 14.87 & 37.43 & 31.19 & 5.95 & 45.14 & 28.08 & 33.87 & 16.37 & 33.07 & 23.19 & 17.34 & 30.57 & 10.46 & 43.75 & 39.61 & 38.24 & 26.39 \\
    \bottomrule
  \end{tabular}
\end{table}
\end{landscape}

\begin{landscape}
\begin{table}[p]
  \centering
  \caption{Cross-architecture transfer, complete results: normalised minDCF ($P_\text{spoof}=0.05$, $C_\text{miss}=1$, $C_\text{fa}=10$, bona fide as target) of all 36 runs on every subset (\cref{tab:transfer-taxonomy}).
    Rows: training classes of each run ($-$: class held out). The three speaker-split TTS columns are additional views of the
    TTS test data, not training classes. Mean: unweighted mean over the subsets; they overlap (shared bona fide set, full
    sets contain the class sets), so it is not a pooled value. Highlighted: best per column.}
  \label{tab:transfer-full-mindcf}
  \scriptsize
  \setlength{\tabcolsep}{2.4pt}
  \renewcommand{\arraystretch}{1.05}
  \newcommand{\rot}[1]{\rotatebox{90}{#1}}
  \begin{tabular}{@{}r l r r r r r r r r r r r r r r r r r r r r r r@{}}
    \toprule
    \textbf{ID} & \textbf{Trained on} & \rot{Codec} & \rot{TTS AR LLM} & \rot{TTS AR RNN} & \rot{TTS NAR Tr.} & \rot{TTS diffusion} & \rot{TTS flow m.} & \rot{TTS norm. flow} & \rot{TTS (all)} & \rot{TTS multi-spk.} & \rot{TTS single-spk.} & \rot{TTS zero-shot} & \rot{Voc. classical} & \rot{Voc. neural AR} & \rot{Voc. GAN} & \rot{Voc. diffusion} & \rot{Voc. flow} & \rot{Vocoder (all)} & \rot{VC GAN} & \rot{VC diffusion} & \rot{VC other} & \rot{VC (all)} & \rot{Mean} \\
    \midrule
    \multicolumn{24}{@{}l}{\textit{Experiment 1: leave one out}} \\
    01 & TTS $-$ AR-RNN & 0.77 & 0.08 & 0.15 & 0.03 & \best{0.06} & 0.02 & 0.04 & \best{0.07} & 0.04 & 0.07 & \best{0.07} & 1.00 & 0.79 & 0.87 & 0.66 & 0.76 & 0.86 & 0.45 & 0.24 & 0.33 & 0.32 & 0.37 \\
    02 & TTS $-$ AR-LLM & 0.89 & 0.40 & 0.04 & 0.03 & 0.08 & 0.04 & 0.06 & 0.17 & 0.47 & 0.16 & 0.26 & 0.89 & 0.79 & 0.93 & 0.69 & 0.88 & 0.91 & 0.52 & 0.78 & 0.38 & 0.44 & 0.47 \\
    03 & TTS $-$ NAR Transf. & 0.81 & 0.09 & 0.03 & 0.14 & 0.07 & 0.02 & 0.07 & 0.08 & 0.07 & 0.16 & 0.08 & 0.83 & 0.75 & 0.85 & 0.66 & 0.84 & 0.84 & 0.42 & 0.58 & 0.65 & 0.63 & 0.41 \\
    04 & TTS $-$ Diffusion & 0.78 & 0.05 & 0.01 & 0.01 & 0.18 & 0.01 & \best{0.02} & 0.10 & \best{0.02} & 0.05 & 0.12 & 0.79 & 0.76 & 0.90 & 0.57 & 0.75 & 0.85 & 0.39 & 0.50 & 0.26 & 0.30 & 0.35 \\
    05 & TTS $-$ Flow match. & 0.68 & 0.16 & 0.08 & 0.06 & 0.12 & 0.11 & 0.13 & 0.13 & 0.21 & 0.29 & 0.13 & 1.00 & 0.78 & 0.80 & 0.62 & 0.74 & 0.80 & 0.35 & 0.45 & 0.76 & 0.68 & 0.43 \\
    06 & TTS $-$ Norm. flow & 0.77 & 0.10 & 0.05 & 0.04 & 0.09 & 0.02 & 0.23 & 0.12 & 0.19 & 0.48 & 0.08 & 0.81 & 0.78 & 0.89 & 0.71 & 0.92 & 0.88 & 0.41 & 0.40 & 0.72 & 0.67 & 0.45 \\
    07 & Vocoder $-$ Classical & 0.52 & 0.72 & 0.36 & 0.38 & 0.46 & 0.35 & 0.74 & 0.58 & 0.16 & 1.00 & 0.55 & 0.69 & 0.03 & \best{0.11} & 0.02 & 0.04 & 0.14 & 0.30 & 0.52 & 0.55 & 0.53 & 0.42 \\
    08 & Vocoder $-$ Neural AR & 0.59 & 0.79 & 0.43 & 0.45 & 0.60 & 0.37 & 0.79 & 0.67 & 0.25 & 1.00 & 0.63 & 0.07 & 0.34 & 0.12 & 0.03 & 0.05 & 0.13 & 0.27 & 0.63 & 0.72 & 0.70 & 0.46 \\
    09 & Vocoder $-$ Neural GAN & 0.82 & 0.92 & 0.33 & 0.55 & 0.83 & 0.98 & 0.74 & 0.82 & 0.57 & 0.95 & 0.86 & \best{0.03} & \best{0.01} & 0.72 & \best{0.01} & 0.02 & 0.55 & 0.47 & 0.94 & 0.92 & 0.91 & 0.62 \\
    10 & Vocoder $-$ Neural diff. & 0.56 & 0.86 & 0.42 & 0.50 & 0.67 & 0.42 & 0.81 & 0.75 & 0.40 & 1.00 & 0.69 & 0.13 & 0.09 & 0.22 & 0.20 & 0.12 & 0.20 & 0.27 & 0.72 & 0.90 & 0.85 & 0.51 \\
    11 & Vocoder $-$ Neural flow & 0.57 & 0.75 & 0.35 & 0.33 & 0.53 & 0.37 & 0.69 & 0.61 & 0.20 & 1.00 & 0.58 & 0.05 & 0.04 & 0.11 & 0.03 & 0.12 & \best{0.10} & 0.28 & 0.55 & 0.61 & 0.60 & 0.40 \\
    12 & VC $-$ GAN VC & 0.94 & 0.52 & 0.51 & 0.20 & 0.55 & 0.80 & 0.37 & 0.48 & 0.93 & 0.46 & 0.44 & 0.89 & 0.87 & 0.98 & 0.91 & 1.00 & 0.98 & 0.86 & 0.00 & \best{0.01} & 0.07 & 0.61 \\
    13 & VC $-$ Diffusion VC & 0.87 & 0.47 & 0.33 & 0.18 & 0.42 & 0.65 & 0.33 & 0.40 & 0.58 & 0.36 & 0.36 & 0.78 & 0.81 & 0.95 & 0.66 & 1.00 & 0.92 & \best{0.02} & 0.65 & 0.01 & 0.15 & 0.52 \\
    14 & VC $-$ Other VC & 0.88 & 0.70 & 0.64 & 0.58 & 0.83 & 0.94 & 0.86 & 0.80 & 0.63 & 1.00 & 0.78 & 0.63 & 0.84 & 0.99 & 0.72 & 0.94 & 0.92 & 0.02 & 0.01 & 1.00 & 0.79 & 0.74 \\
    15 & Voc.+VC+Codec & 0.07 & 0.50 & 0.21 & 0.18 & 0.34 & 0.31 & 0.34 & 0.39 & 0.17 & 0.95 & 0.39 & 0.19 & 0.11 & 0.13 & 0.03 & 0.11 & 0.12 & 0.11 & 0.02 & 0.02 & \best{0.03} & 0.22 \\
    16 & TTS+VC+Codec & 0.06 & 0.13 & 0.09 & 0.05 & 0.07 & 0.05 & 0.10 & 0.10 & 0.04 & 0.23 & 0.10 & 0.59 & 0.36 & 0.59 & 0.25 & 0.22 & 0.55 & 0.09 & 0.02 & 0.03 & 0.04 & 0.18 \\
    17 & TTS+Voc.+Codec & 0.13 & 0.13 & 0.10 & 0.04 & 0.08 & 0.06 & 0.10 & 0.10 & 0.04 & 0.23 & 0.11 & 0.24 & 0.15 & 0.31 & 0.04 & 0.13 & 0.26 & 0.19 & 0.38 & 0.30 & 0.31 & 0.16 \\
    18 & TTS+Voc.+VC & 0.49 & 0.09 & 0.09 & 0.03 & 0.08 & 0.07 & 0.09 & 0.08 & 0.06 & 0.15 & 0.08 & 0.23 & 0.16 & 0.19 & 0.06 & 0.19 & 0.18 & 0.12 & 0.03 & 0.03 & 0.04 & 0.12 \\
    \multicolumn{24}{@{}l}{\textit{Experiment 2: one versus rest}} \\
    19 & AR-RNN & 0.93 & 0.67 & \best{0.01} & 0.09 & 0.55 & 0.67 & 0.33 & 0.49 & 0.61 & 0.70 & 0.61 & 1.00 & 0.78 & 0.94 & 0.73 & 0.78 & 0.92 & 0.52 & 0.99 & 0.74 & 0.78 & 0.66 \\
    20 & AR-LLM & 0.82 & \best{0.05} & 0.54 & 0.35 & 0.41 & 0.15 & 0.53 & 0.34 & 0.03 & 0.50 & 0.11 & 0.86 & 0.84 & 0.97 & 0.88 & 1.00 & 0.96 & 0.68 & 0.64 & 0.44 & 0.49 & 0.55 \\
    21 & NAR Transformer & 1.00 & 0.74 & 0.32 & \best{0.00} & 0.63 & 0.60 & 0.49 & 0.59 & 0.91 & 0.57 & 0.68 & 0.98 & 0.78 & 1.00 & 0.89 & 0.95 & 0.97 & 0.90 & 1.00 & 0.82 & 0.87 & 0.75 \\
    22 & TTS diffusion & 0.90 & 0.55 & 0.42 & 0.31 & 0.22 & 0.38 & 0.58 & 0.42 & 0.63 & 1.00 & 0.41 & 1.00 & 0.80 & 0.89 & 0.89 & 0.84 & 0.89 & 0.69 & 1.00 & 0.82 & 0.87 & 0.69 \\
    23 & Flow matching & 1.00 & 0.55 & 0.55 & 0.41 & 0.59 & \best{0.00} & 0.69 & 0.60 & 0.65 & 0.38 & 0.51 & 1.00 & 0.86 & 1.00 & 0.93 & 1.00 & 1.00 & 0.79 & 1.00 & 0.68 & 0.74 & 0.71 \\
    24 & Normalizing flow & 0.98 & 0.56 & 0.19 & 0.29 & 0.39 & 0.17 & 0.03 & 0.34 & 0.80 & \best{0.03} & 0.48 & 1.00 & 0.79 & 0.98 & 0.88 & 0.84 & 0.96 & 0.81 & 0.67 & 0.54 & 0.59 & 0.59 \\
    25 & Classical voc. & 1.00 & 1.00 & 0.97 & 0.91 & 1.00 & 1.00 & 1.00 & 1.00 & 1.00 & 0.95 & 1.00 & 0.05 & 1.00 & 1.00 & 1.00 & 1.00 & 0.93 & 0.76 & 1.00 & 1.00 & 0.99 & 0.93 \\
    26 & Neural AR voc. & 0.89 & 0.99 & 0.38 & 0.43 & 0.88 & 1.00 & 0.78 & 0.85 & 1.00 & 1.00 & 0.92 & 0.56 & 0.01 & 0.87 & 0.37 & 0.50 & 0.76 & 0.69 & 1.00 & 0.77 & 0.84 & 0.74 \\
    27 & Neural GAN voc. & 0.52 & 0.90 & 0.64 & 0.66 & 0.67 & 0.42 & 0.90 & 0.78 & 0.48 & 1.00 & 0.74 & 0.85 & 0.39 & 0.18 & 0.35 & 0.25 & 0.27 & 0.43 & 0.60 & 1.00 & 0.95 & 0.62 \\
    28 & Neural diff. voc. & 0.95 & 0.97 & 0.71 & 0.66 & 0.85 & 1.00 & 0.91 & 0.88 & 0.70 & 1.00 & 0.97 & 0.92 & 0.82 & 0.90 & 0.03 & 0.67 & 0.82 & 0.73 & 1.00 & 1.00 & 1.00 & 0.83 \\
    29 & Neural flow voc. & 0.97 & 0.98 & 0.49 & 0.86 & 0.96 & 1.00 & 0.89 & 0.93 & 1.00 & 1.00 & 1.00 & 0.93 & 0.78 & 0.89 & 0.77 & \best{0.01} & 0.84 & 0.74 & 1.00 & 0.99 & 0.99 & 0.86 \\
    30 & GAN VC & 0.90 & 0.98 & 0.98 & 0.78 & 0.99 & 1.00 & 1.00 & 1.00 & 1.00 & 1.00 & 0.99 & 0.76 & 1.00 & 0.99 & 0.89 & 1.00 & 0.99 & 0.08 & 1.00 & 1.00 & 0.95 & 0.92 \\
    31 & Diffusion VC & 1.00 & 0.91 & 1.00 & 1.00 & 1.00 & 1.00 & 1.00 & 1.00 & 0.97 & 1.00 & 0.98 & 1.00 & 1.00 & 1.00 & 1.00 & 1.00 & 1.00 & 0.94 & \best{0.00} & 1.00 & 0.85 & 0.94 \\
    32 & Other VC & 0.99 & 0.60 & 0.33 & 0.20 & 0.54 & 0.69 & 0.31 & 0.47 & 0.83 & 0.27 & 0.48 & 0.90 & 0.83 & 0.97 & 0.85 & 1.00 & 0.96 & 0.88 & 0.99 & 0.01 & 0.22 & 0.64 \\
    33 & TTS & 0.86 & 0.09 & 0.12 & 0.05 & 0.06 & 0.05 & 0.05 & 0.07 & 0.05 & 0.09 & 0.08 & 1.00 & 0.79 & 0.89 & 0.61 & 0.77 & 0.89 & 0.52 & 0.52 & 0.27 & 0.33 & 0.39 \\
    34 & Vocoder & 0.56 & 0.84 & 0.45 & 0.54 & 0.63 & 0.40 & 0.85 & 0.73 & 0.31 & 1.00 & 0.68 & 0.30 & 0.17 & 0.17 & 0.09 & 0.16 & 0.17 & 0.34 & 0.76 & 0.93 & 0.89 & 0.52 \\
    35 & VC & 0.95 & 0.71 & 0.47 & 0.37 & 0.62 & 0.99 & 0.48 & 0.60 & 0.99 & 0.74 & 0.56 & 0.74 & 0.84 & 0.98 & 0.78 & 1.00 & 0.98 & 0.23 & 0.07 & 0.02 & 0.04 & 0.63 \\
    36 & Codec & \best{0.04} & 0.76 & 0.57 & 0.58 & 0.70 & 0.37 & 0.88 & 0.75 & 0.17 & 1.00 & 0.66 & 0.70 & 0.37 & 0.70 & 0.60 & 0.39 & 0.65 & 0.25 & 0.88 & 1.00 & 0.95 & 0.62 \\
    \bottomrule
  \end{tabular}
\end{table}
\end{landscape}

\begin{landscape}
\begin{table}[p]
  \centering
  \caption{Cross-architecture transfer, complete results: $C_\text{llr}$ (bits) on the raw bona fide logits; the scores are not calibrated, so values above 1 are expected of all 36 runs on every subset (\cref{tab:transfer-taxonomy}).
    Rows: training classes of each run ($-$: class held out). The three speaker-split TTS columns are additional views of the
    TTS test data, not training classes. Mean: unweighted mean over the subsets; they overlap (shared bona fide set, full
    sets contain the class sets), so it is not a pooled value. Highlighted: best per column.}
  \label{tab:transfer-full-cllr}
  \scriptsize
  \setlength{\tabcolsep}{2.4pt}
  \renewcommand{\arraystretch}{1.05}
  \newcommand{\rot}[1]{\rotatebox{90}{#1}}
  \begin{tabular}{@{}r l r r r r r r r r r r r r r r r r r r r r r r@{}}
    \toprule
    \textbf{ID} & \textbf{Trained on} & \rot{Codec} & \rot{TTS AR LLM} & \rot{TTS AR RNN} & \rot{TTS NAR Tr.} & \rot{TTS diffusion} & \rot{TTS flow m.} & \rot{TTS norm. flow} & \rot{TTS (all)} & \rot{TTS multi-spk.} & \rot{TTS single-spk.} & \rot{TTS zero-shot} & \rot{Voc. classical} & \rot{Voc. neural AR} & \rot{Voc. GAN} & \rot{Voc. diffusion} & \rot{Voc. flow} & \rot{Vocoder (all)} & \rot{VC GAN} & \rot{VC diffusion} & \rot{VC other} & \rot{VC (all)} & \rot{Mean} \\
    \midrule
    \multicolumn{24}{@{}l}{\textit{Experiment 1: leave one out}} \\
    01 & TTS $-$ AR-RNN & 1.78 & 0.18 & 0.26 & 0.12 & \best{0.18} & 0.12 & \best{0.13} & \best{0.17} & 0.14 & \best{0.17} & \best{0.19} & 2.43 & 1.83 & 2.05 & 1.42 & 1.84 & 2.00 & 0.97 & 0.49 & 0.70 & 0.68 & 0.85 \\
    02 & TTS $-$ AR-LLM & 2.27 & 1.30 & 0.29 & 0.18 & 0.37 & 0.30 & 0.39 & 0.60 & 1.59 & 0.89 & 0.74 & 2.23 & 1.97 & 2.35 & 1.84 & 2.29 & 2.26 & 1.44 & 1.98 & 1.36 & 1.44 & 1.34 \\
    03 & TTS $-$ NAR Transf. & 1.36 & 0.29 & 0.21 & 0.38 & 0.24 & 0.15 & 0.26 & 0.27 & 0.34 & 0.48 & 0.25 & 1.49 & 1.19 & 1.43 & 1.18 & 1.42 & 1.39 & 0.81 & 1.09 & 1.09 & 1.06 & 0.78 \\
    04 & TTS $-$ Diffusion & 0.96 & 0.24 & 0.21 & 0.21 & 0.37 & 0.21 & 0.22 & 0.28 & 0.22 & 0.25 & 0.29 & 1.05 & 0.90 & 1.08 & 0.82 & 0.94 & 1.04 & 0.59 & 0.70 & 0.50 & 0.53 & 0.55 \\
    05 & TTS $-$ Flow match. & 1.64 & 0.41 & 0.23 & 0.16 & 0.29 & 0.30 & 0.32 & 0.32 & 0.60 & 0.71 & 0.32 & 2.32 & 1.76 & 2.03 & 1.42 & 1.88 & 1.96 & 0.81 & 1.18 & 1.59 & 1.45 & 1.03 \\
    06 & TTS $-$ Norm. flow & 1.79 & 0.34 & 0.25 & 0.18 & 0.30 & 0.19 & 0.58 & 0.37 & 0.59 & 1.17 & 0.29 & 2.00 & 1.73 & 2.21 & 1.64 & 2.16 & 2.11 & 1.00 & 0.98 & 1.61 & 1.45 & 1.09 \\
    07 & Vocoder $-$ Classical & 2.68 & 3.62 & 1.67 & 2.47 & 2.69 & 1.60 & 3.40 & 3.02 & 1.97 & 4.55 & 2.98 & 3.14 & 0.20 & 0.55 & 0.16 & 0.25 & 0.67 & 1.57 & 3.35 & 3.85 & 3.62 & 2.29 \\
    08 & Vocoder $-$ Neural AR & 1.63 & 2.11 & 1.13 & 1.33 & 1.61 & 0.92 & 2.04 & 1.80 & 1.17 & 2.72 & 1.76 & 0.19 & 0.94 & 0.33 & 0.11 & 0.16 & 0.33 & 0.75 & 1.94 & 2.30 & 2.14 & 1.30 \\
    09 & Vocoder $-$ Neural GAN & 2.28 & 2.54 & 1.02 & 1.92 & 2.36 & 2.59 & 2.14 & 2.29 & 2.36 & 2.58 & 2.48 & \best{0.11} & \best{0.05} & 2.08 & \best{0.04} & \best{0.11} & 1.58 & 1.37 & 2.58 & 2.59 & 2.51 & 1.79 \\
    10 & Vocoder $-$ Neural diff. & 1.27 & 1.79 & 0.92 & 1.23 & 1.47 & 0.89 & 1.66 & 1.56 & 1.35 & 2.22 & 1.55 & 0.30 & 0.26 & 0.52 & 0.57 & 0.31 & 0.47 & 0.71 & 1.69 & 1.95 & 1.82 & 1.17 \\
    11 & Vocoder $-$ Neural flow & 1.13 & 1.47 & 0.73 & 0.91 & 1.10 & 0.72 & 1.33 & 1.22 & 0.85 & 1.85 & 1.22 & 0.18 & 0.17 & 0.34 & 0.14 & 0.45 & \best{0.30} & 0.65 & 1.27 & 1.41 & 1.34 & 0.89 \\
    12 & VC $-$ GAN VC & 2.78 & 1.53 & 1.38 & 0.63 & 1.57 & 2.30 & 0.92 & 1.33 & 2.81 & 1.23 & 1.23 & 2.74 & 2.58 & 3.05 & 2.73 & 3.53 & 2.97 & 2.53 & 0.03 & 0.04 & 0.20 & 1.82 \\
    13 & VC $-$ Diffusion VC & 2.84 & 1.88 & 1.38 & 0.90 & 1.50 & 2.61 & 1.05 & 1.45 & 2.44 & 1.68 & 1.32 & 2.85 & 2.71 & 3.03 & 2.69 & 3.26 & 2.96 & 0.05 & 2.67 & \best{0.03} & 0.44 & 1.89 \\
    14 & VC $-$ Other VC & 3.88 & 3.72 & 3.35 & 2.72 & 3.90 & 4.16 & 3.80 & 3.76 & 3.80 & 4.51 & 3.84 & 3.46 & 3.79 & 4.18 & 3.60 & 4.15 & 4.02 & \best{0.04} & 0.02 & 4.37 & 3.43 & 3.45 \\
    15 & Voc.+VC+Codec & \best{0.17} & 1.01 & 0.40 & 0.50 & 0.65 & 0.53 & 0.61 & 0.71 & 0.41 & 1.84 & 0.72 & 0.46 & 0.26 & \best{0.31} & 0.10 & 0.27 & 0.30 & 0.22 & 0.09 & 0.09 & \best{0.10} & 0.46 \\
    16 & TTS+VC+Codec & 0.26 & 0.39 & 0.30 & 0.25 & 0.26 & 0.27 & 0.30 & 0.30 & 0.25 & 0.59 & 0.31 & 1.22 & 0.73 & 1.16 & 0.70 & 0.60 & 1.07 & 0.29 & 0.15 & 0.19 & 0.19 & 0.46 \\
    17 & TTS+Voc.+Codec & 0.36 & 0.39 & 0.32 & 0.19 & 0.27 & 0.22 & 0.29 & 0.30 & 0.26 & 0.67 & 0.30 & 0.65 & 0.40 & 0.63 & 0.20 & 0.38 & 0.57 & 0.44 & 0.91 & 0.87 & 0.84 & 0.45 \\
    18 & TTS+Voc.+VC & 0.86 & 0.34 & 0.35 & 0.23 & 0.30 & 0.30 & 0.32 & 0.31 & 0.40 & 0.50 & 0.29 & 0.55 & 0.45 & 0.48 & 0.32 & 0.48 & 0.46 & 0.36 & 0.25 & 0.26 & 0.27 & 0.38 \\
    \multicolumn{24}{@{}l}{\textit{Experiment 2: one versus rest}} \\
    19 & AR-RNN & 3.77 & 3.17 & \best{0.04} & 0.69 & 2.52 & 3.56 & 1.75 & 2.33 & 2.98 & 3.39 & 2.87 & 3.99 & 3.18 & 3.83 & 3.11 & 3.27 & 3.71 & 2.68 & 4.07 & 3.35 & 3.38 & 2.94 \\
    20 & AR-LLM & 2.97 & \best{0.09} & 1.65 & 1.02 & 1.30 & 0.39 & 1.60 & 1.01 & \best{0.07} & 1.70 & 0.26 & 3.16 & 2.89 & 3.68 & 3.24 & 4.17 & 3.54 & 2.24 & 2.21 & 1.87 & 1.90 & 1.95 \\
    21 & NAR Transformer & 5.38 & 4.09 & 1.65 & \best{0.04} & 3.42 & 4.02 & 2.62 & 3.14 & 4.88 & 3.92 & 3.74 & 5.05 & 4.11 & 5.23 & 4.72 & 4.89 & 5.08 & 4.78 & 5.35 & 4.65 & 4.74 & 4.07 \\
    22 & TTS diffusion & 1.70 & 1.33 & 1.04 & 1.04 & 0.78 & 1.01 & 1.31 & 1.09 & 1.49 & 1.90 & 1.02 & 2.03 & 1.69 & 1.77 & 1.74 & 1.78 & 1.77 & 1.35 & 1.90 & 1.66 & 1.67 & 1.48 \\
    23 & Flow matching & 2.98 & 1.97 & 2.10 & 1.33 & 1.96 & \best{0.03} & 2.21 & 1.96 & 2.37 & 1.73 & 1.86 & 2.91 & 2.66 & 2.86 & 2.70 & 2.82 & 2.84 & 2.41 & 2.78 & 2.49 & 2.53 & 2.26 \\
    24 & Normalizing flow & 2.69 & 1.58 & 0.50 & 0.71 & 1.08 & 0.61 & 0.14 & 0.93 & 2.29 & 0.25 & 1.35 & 2.97 & 2.41 & 2.75 & 2.65 & 2.31 & 2.72 & 2.22 & 1.88 & 1.64 & 1.70 & 1.68 \\
    25 & Classical voc. & 3.84 & 3.96 & 3.79 & 3.61 & 4.04 & 4.00 & 3.90 & 3.95 & 4.08 & 3.85 & 3.98 & 0.22 & 4.01 & 3.93 & 3.95 & 3.90 & 3.65 & 3.11 & 4.04 & 4.00 & 3.95 & 3.70 \\
    26 & Neural AR voc. & 5.26 & 5.81 & 2.82 & 4.78 & 5.50 & 5.91 & 4.93 & 5.31 & 5.92 & 6.03 & 5.64 & 5.11 & 0.06 & 5.41 & 3.95 & 4.02 & 4.90 & 5.00 & 6.01 & 5.71 & 5.70 & 4.94 \\
    27 & Neural GAN voc. & 1.12 & 1.78 & 1.36 & 1.36 & 1.35 & 0.85 & 1.87 & 1.58 & 1.20 & 2.41 & 1.51 & 1.76 & 0.96 & 0.40 & 0.83 & 0.59 & 0.57 & 0.97 & 1.37 & 2.07 & 1.88 & 1.32 \\
    28 & Neural diff. voc. & 1.54 & 1.56 & 1.40 & 1.40 & 1.44 & 1.62 & 1.55 & 1.50 & 1.47 & 1.67 & 1.57 & 1.54 & 1.41 & 1.50 & 0.19 & 1.30 & 1.38 & 1.31 & 1.67 & 1.60 & 1.59 & 1.44 \\
    29 & Neural flow voc. & 4.99 & 5.01 & 2.85 & 4.65 & 4.86 & 5.12 & 4.44 & 4.72 & 5.21 & 5.03 & 5.03 & 4.75 & 4.01 & 4.69 & 4.34 & 0.16 & 4.44 & 4.06 & 5.28 & 4.93 & 4.92 & 4.45 \\
    30 & GAN VC & 2.50 & 2.58 & 2.65 & 2.30 & 2.71 & 2.84 & 2.71 & 2.65 & 2.85 & 2.94 & 2.63 & 2.33 & 2.65 & 2.68 & 2.53 & 2.80 & 2.63 & 0.32 & 2.87 & 2.86 & 2.70 & 2.56 \\
    31 & Diffusion VC & 3.76 & 3.72 & 3.77 & 3.76 & 3.76 & 3.76 & 3.77 & 3.76 & 3.75 & 3.77 & 3.74 & 3.76 & 3.78 & 3.76 & 3.76 & 3.77 & 3.76 & 3.74 & \best{0.01} & 3.79 & 3.21 & 3.56 \\
    32 & Other VC & 4.06 & 2.34 & 1.34 & 0.87 & 2.19 & 2.86 & 1.14 & 1.85 & 3.59 & 1.07 & 1.89 & 3.90 & 3.43 & 4.14 & 3.53 & 4.53 & 4.03 & 3.54 & 4.03 & 0.04 & 0.87 & 2.63 \\
    33 & TTS & 1.75 & 0.22 & 0.25 & 0.16 & 0.20 & 0.17 & 0.17 & 0.20 & 0.20 & 0.27 & 0.22 & 2.04 & 1.61 & 1.86 & 1.21 & 1.67 & 1.79 & 1.00 & 1.01 & 0.65 & 0.72 & 0.83 \\
    34 & Vocoder & 3.35 & 4.80 & 2.56 & 3.34 & 3.56 & 2.08 & 4.63 & 4.07 & 2.79 & 6.02 & 3.94 & 1.66 & 1.00 & 0.86 & 0.46 & 0.97 & 0.89 & 2.04 & 4.55 & 5.70 & 5.27 & 3.07 \\
    35 & VC & 3.44 & 2.99 & 2.49 & 1.49 & 2.94 & 3.73 & 1.60 & 2.52 & 3.70 & 3.20 & 2.62 & 3.03 & 3.36 & 3.60 & 3.49 & 3.82 & 3.54 & 0.75 & 0.25 & 0.09 & 0.16 & 2.51 \\
    36 & Codec & 0.25 & 2.37 & 2.40 & 2.17 & 2.34 & 2.19 & 2.52 & 2.39 & 1.69 & 2.62 & 2.33 & 2.28 & 1.57 & 2.08 & 2.14 & 1.38 & 2.04 & 1.41 & 2.50 & 2.60 & 2.50 & 2.08 \\
    \bottomrule
  \end{tabular}
\end{table}
\end{landscape}

\begin{landscape}
\begin{table}[p]
  \centering
  \caption{Cross-architecture transfer, complete results: validation EER (\%) at the selected checkpoint, as logged during training (validation bona fide: 9{,}347 utterances) of all 36 runs on every subset (\cref{tab:transfer-taxonomy}).
    Rows: training classes of each run ($-$: class held out). The three speaker-split TTS columns are additional views of the
    TTS test data, not training classes. Mean: unweighted mean over the subsets; they overlap (shared bona fide set, full
    sets contain the class sets), so it is not a pooled value. Highlighted: best per column.}
  \label{tab:transfer-full-val}
  \scriptsize
  \setlength{\tabcolsep}{2.4pt}
  \renewcommand{\arraystretch}{1.05}
  \newcommand{\rot}[1]{\rotatebox{90}{#1}}
  \begin{tabular}{@{}r l r r r r r r r r r r r r r r r r r r r r r r@{}}
    \toprule
    \textbf{ID} & \textbf{Trained on} & \rot{Codec} & \rot{TTS AR LLM} & \rot{TTS AR RNN} & \rot{TTS NAR Tr.} & \rot{TTS diffusion} & \rot{TTS flow m.} & \rot{TTS norm. flow} & \rot{TTS (all)} & \rot{TTS multi-spk.} & \rot{TTS single-spk.} & \rot{TTS zero-shot} & \rot{Voc. classical} & \rot{Voc. neural AR} & \rot{Voc. GAN} & \rot{Voc. diffusion} & \rot{Voc. flow} & \rot{Vocoder (all)} & \rot{VC GAN} & \rot{VC diffusion} & \rot{VC other} & \rot{VC (all)} & \rot{Mean} \\
    \midrule
    \multicolumn{24}{@{}l}{\textit{Experiment 1: leave one out}} \\
    01 & TTS $-$ AR-RNN & 34.44 & 3.64 & 5.65 & 1.06 & \best{3.19} & 0.91 & 1.53 & \best{3.02} & 1.78 & 2.80 & \best{3.58} & 42.25 & 36.44 & 40.89 & 25.49 & 36.44 & 39.19 & 20.53 & 10.43 & 12.14 & 12.61 & 16.10 \\
    02 & TTS $-$ AR-LLM & 41.26 & 14.66 & 1.38 & 1.05 & 3.52 & 1.57 & 2.06 & 7.81 & 21.60 & 5.88 & 10.22 & 31.85 & 39.71 & 43.99 & 27.30 & 43.43 & 41.60 & 21.74 & 31.85 & 13.11 & 16.73 & 20.11 \\
    03 & TTS $-$ NAR Transf. & 35.53 & 4.18 & 1.22 & 5.16 & 3.84 & 0.83 & 2.81 & 3.88 & 3.78 & 7.12 & 3.80 & 35.53 & 29.87 & 38.73 & 24.50 & 35.40 & 35.97 & 19.43 & 25.71 & 22.79 & 22.79 & 17.28 \\
    04 & TTS $-$ Diffusion & 30.69 & 2.62 & 0.76 & 0.48 & 9.04 & 0.45 & \best{0.80} & 5.42 & \best{1.33} & 2.10 & 5.26 & 30.44 & 30.37 & 37.37 & 21.98 & 28.27 & 34.77 & 15.09 & 19.01 & 9.64 & 12.17 & 14.19 \\
    05 & TTS $-$ Flow match. & 25.63 & 6.33 & 3.26 & 2.37 & 5.01 & 3.94 & 4.70 & 5.19 & 8.21 & 12.14 & 5.39 & 36.02 & 32.15 & 36.33 & 22.37 & 31.27 & 34.46 & 13.99 & 18.88 & 29.24 & 27.84 & 17.37 \\
    06 & TTS $-$ Norm. flow & 31.25 & 4.53 & 2.36 & 1.66 & 4.59 & 0.98 & 10.04 & 6.40 & 9.03 & 21.99 & 3.78 & 32.78 & 31.56 & 39.49 & 26.20 & 34.84 & 37.21 & 17.76 & 17.95 & 25.24 & 24.19 & 18.28 \\
    07 & Vocoder $-$ Classical & 26.12 & 35.95 & 18.73 & 19.35 & 21.41 & 17.59 & 38.16 & 28.79 & 6.98 & 51.73 & 27.90 & 35.26 & 1.41 & \best{3.92} & 0.90 & 1.17 & 6.43 & 13.48 & 22.46 & 26.93 & 26.12 & 20.51 \\
    08 & Vocoder $-$ Neural AR & 26.15 & 35.62 & 18.99 & 18.70 & 24.17 & 17.69 & 38.85 & 29.85 & 9.03 & 47.52 & 28.47 & 2.98 & 14.11 & 4.33 & 1.34 & 1.49 & 4.81 & 12.15 & 23.34 & 28.47 & 26.75 & 19.75 \\
    09 & Vocoder $-$ Neural GAN & 40.60 & 38.47 & 17.25 & 23.65 & 35.99 & 38.32 & 34.54 & 34.64 & 23.36 & 36.02 & 36.91 & \best{1.10} & 0.54 & 38.47 & \best{0.27} & 0.82 & 31.07 & 21.27 & 43.54 & 36.97 & 37.10 & 27.19 \\
    10 & Vocoder $-$ Neural diff. & 24.01 & 34.52 & 18.60 & 20.18 & 26.21 & 17.58 & 38.20 & 30.33 & 16.16 & 56.02 & 28.87 & 5.16 & 3.32 & 8.55 & 7.56 & 4.49 & 7.93 & 10.75 & 27.38 & 34.29 & 32.60 & 21.56 \\
    11 & Vocoder $-$ Neural flow & 25.20 & 35.76 & 18.82 & 15.67 & 21.49 & 17.02 & 34.64 & 27.89 & 7.34 & 49.75 & 26.24 & 2.45 & 1.68 & 4.76 & 0.97 & 4.13 & \best{3.96} & 13.30 & 18.82 & 22.31 & 21.39 & 17.79 \\
    12 & VC $-$ GAN VC & 36.10 & 19.51 & 18.88 & 8.57 & 21.30 & 29.12 & 15.39 & 19.51 & 38.17 & 17.28 & 16.09 & 35.49 & 33.81 & 41.11 & 36.00 & 48.35 & 39.62 & 32.71 & 0.17 & \best{0.49} & 4.84 & 24.41 \\
    13 & VC $-$ Diffusion VC & 37.20 & 20.65 & 12.88 & 6.84 & 17.09 & 27.44 & 12.83 & 16.37 & 25.44 & 13.40 & 14.92 & 36.37 & 35.98 & 43.94 & 28.24 & 47.74 & 40.92 & \best{0.75} & 27.51 & \best{0.49} & 8.58 & 22.65 \\
    14 & VC $-$ Other VC & 37.40 & 28.63 & 26.27 & 25.32 & 36.24 & 38.99 & 37.35 & 33.66 & 25.32 & 48.80 & 32.74 & 26.73 & 37.59 & 44.40 & 30.35 & 41.36 & 41.91 & 0.82 & 0.26 & 45.14 & 41.91 & 32.44 \\
    15 & Voc.+VC+Codec & 2.87 & 17.80 & 8.91 & 7.20 & 14.74 & 14.32 & 16.31 & 15.79 & 6.91 & 42.81 & 15.61 & 7.56 & 3.91 & 4.79 & 0.95 & 4.25 & 4.51 & 5.06 & 0.81 & 1.16 & 1.28 & 9.41 \\
    16 & TTS+VC+Codec & 2.59 & 5.30 & 3.68 & 1.79 & 3.90 & 1.83 & 4.11 & 4.57 & 1.76 & 8.92 & 4.62 & 22.31 & 15.16 & 32.19 & 10.08 & 9.48 & 26.94 & 4.29 & 0.70 & 1.22 & \best{1.26} & 7.94 \\
    17 & TTS+Voc.+Codec & 5.55 & 4.85 & 3.75 & 1.85 & 3.63 & 2.58 & 4.23 & 4.11 & 1.79 & 7.12 & 4.36 & 9.77 & 6.09 & 12.07 & 1.51 & 4.83 & 10.94 & 8.22 & 16.01 & 10.36 & 10.62 & 6.39 \\
    18 & TTS+Voc.+VC & 19.08 & 4.04 & 3.95 & 1.58 & 4.42 & 3.47 & 3.75 & 4.30 & 3.26 & 7.22 & 3.69 & 9.95 & 8.05 & 8.89 & 2.45 & 7.57 & 8.49 & 5.99 & 1.48 & 1.09 & 1.47 & 5.44 \\
    \multicolumn{24}{@{}l}{\textit{Experiment 2: one versus rest}} \\
    19 & AR-RNN & 39.46 & 28.89 & \best{0.51} & 4.24 & 24.98 & 26.15 & 14.84 & 22.68 & 27.74 & 27.98 & 26.19 & 48.24 & 44.15 & 44.47 & 30.15 & 32.16 & 43.48 & 21.88 & 52.59 & 28.01 & 31.37 & 29.53 \\
    20 & AR-LLM & 32.84 & \best{2.22} & 17.97 & 13.43 & 18.71 & 8.15 & 19.00 & 15.68 & 1.48 & 17.79 & 5.26 & 30.15 & 32.80 & 43.68 & 34.79 & 48.95 & 41.70 & 26.26 & 22.01 & 15.77 & 16.91 & 22.17 \\
    21 & NAR Transformer & 53.04 & 31.34 & 14.44 & \best{0.19} & 27.14 & 21.12 & 20.37 & 24.62 & 34.58 & 19.87 & 29.43 & 42.73 & 46.76 & 51.32 & 46.76 & 39.77 & 49.00 & 34.43 & 46.76 & 29.58 & 31.60 & 33.09 \\
    22 & TTS diffusion & 38.36 & 19.73 & 17.08 & 11.29 & 8.09 & 13.75 & 21.08 & 15.89 & 22.54 & 41.24 & 15.79 & 52.05 & 47.82 & 41.23 & 37.17 & 43.32 & 42.32 & 28.46 & 43.32 & 28.82 & 30.36 & 29.51 \\
    23 & Flow matching & 54.37 & 22.10 & 22.03 & 16.66 & 24.99 & \best{0.26} & 28.40 & 24.57 & 25.60 & 15.06 & 21.03 & 50.23 & 44.59 & 48.76 & 35.35 & 41.30 & 47.37 & 33.21 & 39.62 & 26.30 & 29.00 & 30.99 \\
    24 & Normalizing flow & 42.60 & 23.16 & 7.94 & 11.77 & 16.69 & 6.25 & 1.16 & 15.19 & 31.82 & \best{1.39} & 20.16 & 52.10 & 48.32 & 45.35 & 50.97 & 33.18 & 45.36 & 34.21 & 31.58 & 20.66 & 22.87 & 26.80 \\
    25 & Classical voc. & 45.62 & 49.99 & 48.53 & 45.62 & 53.77 & 45.92 & 45.62 & 48.67 & 53.77 & 35.70 & 50.56 & 2.04 & 55.58 & 53.70 & 45.62 & 46.67 & 49.10 & 40.81 & 60.23 & 45.62 & 45.62 & 46.13 \\
    26 & Neural AR voc. & 41.08 & 42.74 & 18.95 & 20.33 & 41.08 & 47.72 & 35.34 & 39.21 & 43.32 & 48.90 & 41.08 & 26.75 & \best{0.49} & 41.17 & 15.72 & 21.38 & 37.09 & 31.29 & 49.12 & 34.02 & 37.82 & 34.03 \\
    27 & Neural GAN voc. & 18.90 & 35.03 & 24.77 & 23.30 & 24.10 & 16.80 & 40.92 & 30.61 & 16.60 & 63.45 & 29.50 & 38.71 & 13.85 & 6.23 & 12.20 & 8.62 & 10.33 & 17.63 & 22.01 & 38.93 & 36.93 & 25.21 \\
    28 & Neural diff. voc. & 44.63 & 42.68 & 33.58 & 33.20 & 40.11 & 43.78 & 40.11 & 40.11 & 33.33 & 49.40 & 44.63 & 44.63 & 39.09 & 44.63 & 1.25 & 33.41 & 41.19 & 34.28 & 55.64 & 42.24 & 42.68 & 39.27 \\
    29 & Neural flow voc. & 51.34 & 49.64 & 30.52 & 41.21 & 46.05 & 51.14 & 43.79 & 44.27 & 51.63 & 43.87 & 48.43 & 41.30 & 46.05 & 46.05 & 32.85 & \best{0.18} & 44.22 & 37.81 & 67.47 & 39.61 & 43.79 & 42.92 \\
    30 & GAN VC & 32.26 & 35.31 & 39.15 & 31.07 & 42.27 & 46.91 & 40.57 & 39.15 & 42.99 & 52.34 & 38.00 & 29.90 & 43.00 & 43.00 & 43.00 & 48.37 & 41.94 & 3.76 & 59.20 & 50.04 & 49.11 & 40.54 \\
    31 & Diffusion VC & 46.82 & 46.80 & 51.21 & 46.79 & 50.98 & 46.79 & 52.06 & 47.57 & 46.79 & 49.43 & 46.80 & 50.62 & 56.09 & 52.34 & 46.80 & 51.53 & 51.59 & 46.80 & \best{0.12} & 62.93 & 54.76 & 47.89 \\
    32 & Other VC & 39.84 & 22.17 & 15.08 & 7.96 & 24.05 & 29.11 & 15.38 & 20.77 & 40.11 & 13.61 & 19.12 & 34.33 & 38.69 & 43.98 & 33.18 & 51.60 & 42.75 & 34.33 & 36.45 & 0.63 & 15.07 & 27.53 \\
    33 & TTS & 44.31 & 4.02 & 4.48 & 1.97 & 3.38 & 2.03 & 1.63 & 3.25 & 1.79 & 3.24 & 3.89 & 43.36 & 39.01 & 48.47 & 22.60 & 45.47 & 45.22 & 23.48 & 21.99 & 9.89 & 11.80 & 18.35 \\
    34 & Vocoder & 23.28 & 42.00 & 19.28 & 22.51 & 27.31 & 17.42 & 42.00 & 34.64 & 11.50 & 57.70 & 30.58 & 12.01 & 6.38 & 6.23 & 3.25 & 5.72 & 6.52 & 13.63 & 32.83 & 43.43 & 42.00 & 23.82 \\
    35 & VC & 43.49 & 28.44 & 17.27 & 12.90 & 23.55 & 43.49 & 17.27 & 23.09 & 42.66 & 29.32 & 21.75 & 29.90 & 35.93 & 43.49 & 29.90 & 45.59 & 43.49 & 9.66 & 5.73 & 1.26 & 2.86 & 26.24 \\
    36 & Codec & \best{1.50} & 34.49 & 23.55 & 24.29 & 29.15 & 17.06 & 41.25 & 32.86 & 6.11 & 47.44 & 29.14 & 34.49 & 17.05 & 34.49 & 24.29 & 18.25 & 31.29 & 11.74 & 45.74 & 41.25 & 41.25 & 27.94 \\
    \bottomrule
  \end{tabular}
\end{table}
\end{landscape}

\clearpage

\section{Multi-Segment Averaging: Full Results}
\label{app:multiseg}
Per-set results of the multi-segment evaluation of \cref{sec:study-multiseg}.

\begin{table}[!htbp]
  \centering
  \caption{Test-time averaging over $N$ windows of 4.04\,s, for three models with the AASIST4 back-end. EER (\%); micro: one
    EER over all trials of the group pooled; macro: mean of the per-set EERs. Highlighted: best per column within each
    model (not marked where all values are equal).}
  \label{tab:study-multiseg}
  \scriptsize
  \setlength{\tabcolsep}{2.1pt}
  \newcommand{\rot}[1]{\rotatebox{90}{#1}}
  \begin{tabular}{@{}l | rr | r r r r r r r r r r r r r r r | rr@{}}
    \toprule
    & \multicolumn{2}{c|}{\textbf{Dev}} & \multicolumn{15}{c|}{\textbf{Test sets}} & \multicolumn{2}{c}{\textbf{Test}} \\
    \textbf{Windows} & \rot{Micro} & \rot{Macro} & \rot{AD2R1} & \rot{AD2R2} & \rot{AD2EV} & \rot{AD3R1} & \rot{AD3R2} & \rot{AS19E} & \rot{AS24E} & \rot{CDTED} & \rot{DFDTS} & \rot{EMFTS} & \rot{RUHRD} & \rot{ITWLD} & \rot{LSVTS} & \rot{SONAR} & \rot{WUKNG} & \rot{Micro} & \rot{Macro} \\
    \midrule
    \multicolumn{20}{@{}l}{\textit{W2V-BERT~2.0 (AASIST4)}} \\
    $N=1$ & 1.07 & 0.56 & 0.55 & 0.55 & 8.01 & 0.97 & 3.97 & 0.05 & 10.30 & 0.00 & 0.00 & 0.00 & 0.97 & 0.97 & 0.01 & 1.26 & 4.46 & 4.03 & 2.14 \\
    $N=2$ & 1.05 & 0.55 & \best{0.54} & 0.55 & 7.93 & 0.93 & 3.95 & \best{0.04} & 10.13 & 0.00 & 0.00 & 0.00 & 0.97 & 0.93 & 0.01 & 1.12 & 4.45 & 3.95 & 2.10 \\
    $N=4$ & 1.03 & 0.53 & 0.55 & 0.54 & 7.87 & 0.94 & 3.95 & \best{0.04} & 10.08 & 0.00 & 0.00 & 0.00 & 0.97 & 0.93 & 0.01 & 1.21 & \best{4.44} & 3.91 & 2.10 \\
    $N=8$ & 1.02 & \best{0.52} & \best{0.54} & \best{0.53} & 7.83 & 0.93 & \best{3.94} & \best{0.04} & 10.02 & 0.00 & 0.00 & 0.00 & 0.97 & \best{0.90} & \best{0.00} & \best{1.10} & \best{4.44} & 3.89 & \best{2.08} \\
    $N=16$ & \best{1.01} & \best{0.52} & \best{0.54} & 0.54 & \best{7.79} & 0.93 & \best{3.94} & \best{0.04} & 9.99 & 0.00 & 0.00 & 0.00 & 0.97 & \best{0.90} & \best{0.00} & 1.14 & \best{4.44} & \best{3.88} & \best{2.08} \\
    $N=32$ & \best{1.01} & \best{0.52} & \best{0.54} & \best{0.53} & 7.81 & \best{0.92} & \best{3.94} & \best{0.04} & \best{9.98} & 0.00 & 0.00 & 0.00 & 0.97 & \best{0.90} & \best{0.00} & 1.12 & \best{4.44} & \best{3.88} & \best{2.08} \\
    \midrule
    \multicolumn{20}{@{}l}{\textit{OmniASR 1B}} \\
    $N=1$ & 1.19 & 0.52 & 0.98 & \best{1.20} & 12.52 & 2.66 & 8.11 & 0.32 & 9.00 & 0.00 & 0.00 & 0.26 & 5.65 & 0.97 & 0.00 & 0.22 & \best{7.63} & 5.71 & 3.30 \\
    $N=2$ & 1.18 & 0.51 & 0.98 & 1.21 & 12.45 & 2.53 & 7.97 & \best{0.30} & 8.66 & 0.00 & 0.00 & \best{0.25} & 4.23 & 0.97 & 0.00 & 0.13 & 7.64 & 5.59 & 3.15 \\
    $N=4$ & 1.16 & 0.50 & \best{0.97} & \best{1.20} & 12.37 & 2.46 & 7.88 & 0.31 & 8.50 & 0.00 & 0.00 & \best{0.25} & 3.62 & \best{0.94} & 0.00 & \best{0.08} & 7.64 & 5.54 & 3.08 \\
    $N=8$ & 1.14 & 0.50 & \best{0.97} & \best{1.20} & 12.38 & 2.42 & 7.83 & 0.31 & 8.44 & 0.00 & 0.00 & \best{0.25} & 3.24 & 0.97 & 0.00 & \best{0.08} & \best{7.63} & 5.52 & 3.05 \\
    $N=16$ & \best{1.13} & \best{0.49} & \best{0.97} & \best{1.20} & 12.37 & 2.41 & 7.81 & 0.31 & 8.42 & 0.00 & 0.00 & \best{0.25} & 3.24 & 0.95 & 0.00 & \best{0.08} & \best{7.63} & 5.50 & 3.04 \\
    $N=32$ & \best{1.13} & \best{0.49} & \best{0.97} & \best{1.20} & \best{12.34} & \best{2.38} & \best{7.79} & 0.31 & \best{8.41} & 0.00 & 0.00 & \best{0.25} & \best{2.91} & \best{0.94} & 0.00 & \best{0.08} & \best{7.63} & \best{5.49} & \best{3.01} \\
    \midrule
    \multicolumn{20}{@{}l}{\textit{OmniASR 3B}} \\
    $N=1$ & 1.31 & 0.47 & 0.64 & 1.01 & 12.58 & 1.69 & 6.01 & 0.15 & 9.37 & 0.00 & 0.10 & 0.47 & 4.20 & 1.09 & 0.03 & 0.25 & 8.89 & 6.11 & 3.10 \\
    $N=2$ & 1.27 & 0.44 & \best{0.62} & 0.97 & 12.32 & 1.60 & 5.84 & 0.14 & 9.24 & 0.00 & 0.10 & 0.47 & 3.56 & 1.07 & 0.01 & 0.26 & \best{8.88} & 6.04 & 3.00 \\
    $N=4$ & 1.26 & 0.43 & 0.63 & 0.96 & 12.17 & 1.57 & 5.76 & 0.12 & 9.13 & 0.00 & 0.02 & 0.47 & 3.53 & \best{1.05} & \best{0.00} & \best{0.20} & \best{8.88} & 5.99 & 2.97 \\
    $N=8$ & \best{1.25} & \best{0.42} & \best{0.62} & \best{0.95} & 12.14 & 1.56 & 5.73 & \best{0.11} & 9.08 & 0.00 & \best{0.00} & \best{0.46} & 3.56 & 1.07 & \best{0.00} & 0.26 & \best{8.88} & 5.98 & 2.96 \\
    $N=16$ & \best{1.25} & \best{0.42} & 0.63 & \best{0.95} & \best{12.12} & \best{1.55} & 5.72 & \best{0.11} & 9.08 & 0.00 & \best{0.00} & \best{0.46} & 3.32 & \best{1.05} & \best{0.00} & 0.25 & \best{8.88} & 5.98 & 2.94 \\
    $N=32$ & \best{1.25} & \best{0.42} & \best{0.62} & \best{0.95} & \best{12.12} & \best{1.55} & \best{5.71} & \best{0.11} & \best{9.07} & 0.00 & \best{0.00} & \best{0.46} & \best{3.25} & \best{1.05} & \best{0.00} & 0.23 & \best{8.88} & \best{5.97} & \best{2.93} \\
    \bottomrule
  \end{tabular}
\end{table}

\section{Arena: Additional Figures}
\label{app:arena-ui}
\begin{figure}[!htbp]
  \centering
  \includegraphics[width=\linewidth]{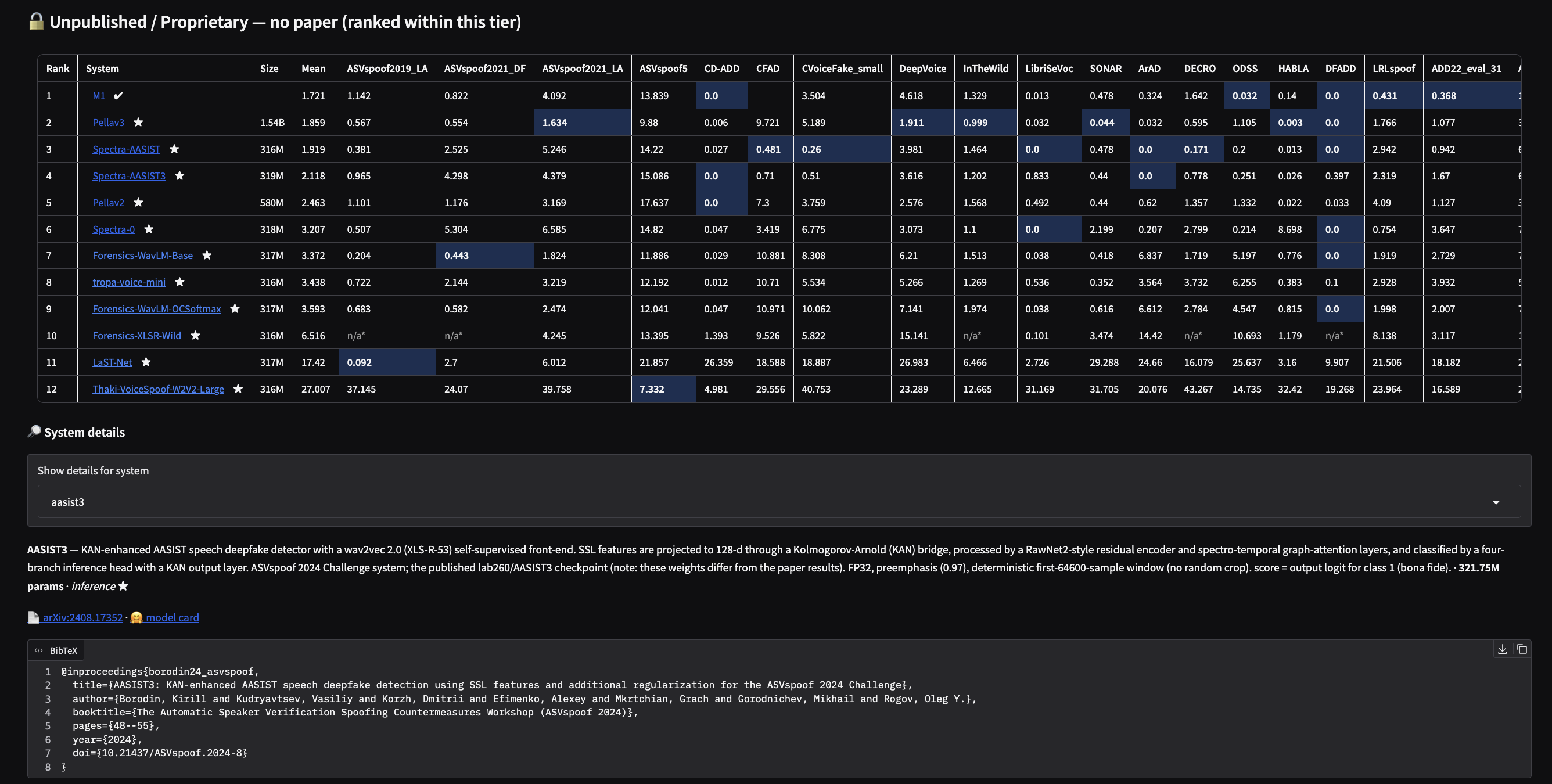}
  \caption{The unpublished tier, ranked separately, and the system-details panel with links to the
    paper and model card and a ready-to-copy BibTeX entry (snapshot of
    2026-11-22).}
  \label{fig:arena-details}
\end{figure}

\begin{figure}[!htbp]
  \centering
  \includegraphics[width=\linewidth]{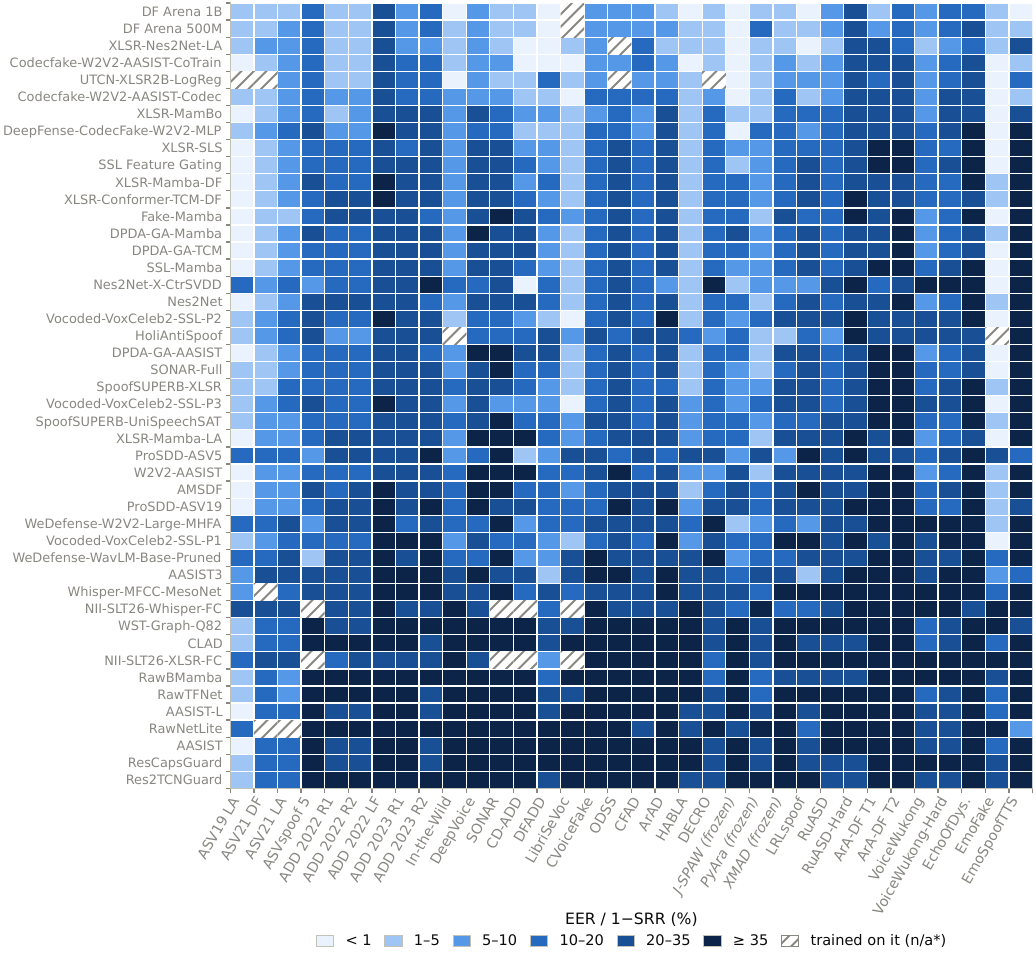}
  \caption{Every result of the gold tier: systems sorted by aggregated mean (best at the top),
    datasets grouped as in \cref{tab:arena-core}. Lighter is better; hatched cells overlap the
    system's training data (n/a$^{*}$).}
  \label{fig:arena-heatmap}
\end{figure}

\begin{figure}[!htbp]
  \centering
  \includegraphics[width=\linewidth]{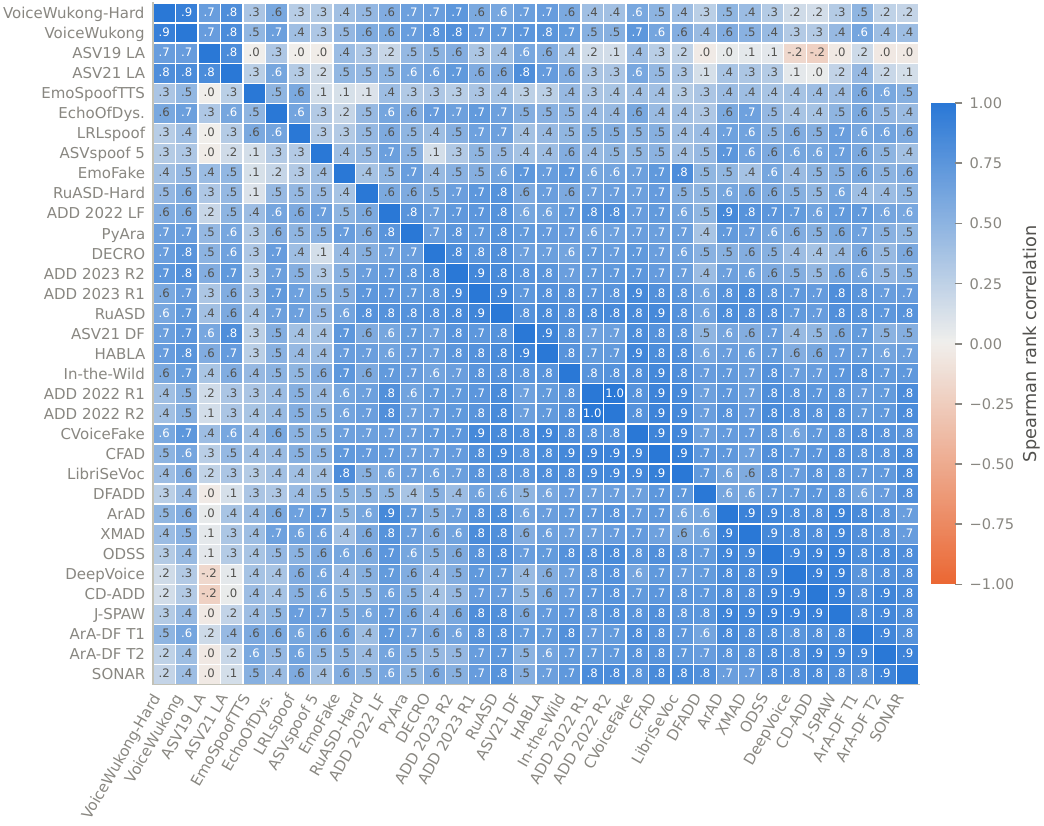}
  \caption{Rank correlation between datasets over gold-tier systems, clustered so that datasets
    that rank systems alike sit together. Blue: same ranking; orange: opposite ranking.}
  \label{fig:arena-corr}
\end{figure}

\begin{figure}[!htbp]
  \centering
  \includegraphics[width=\linewidth]{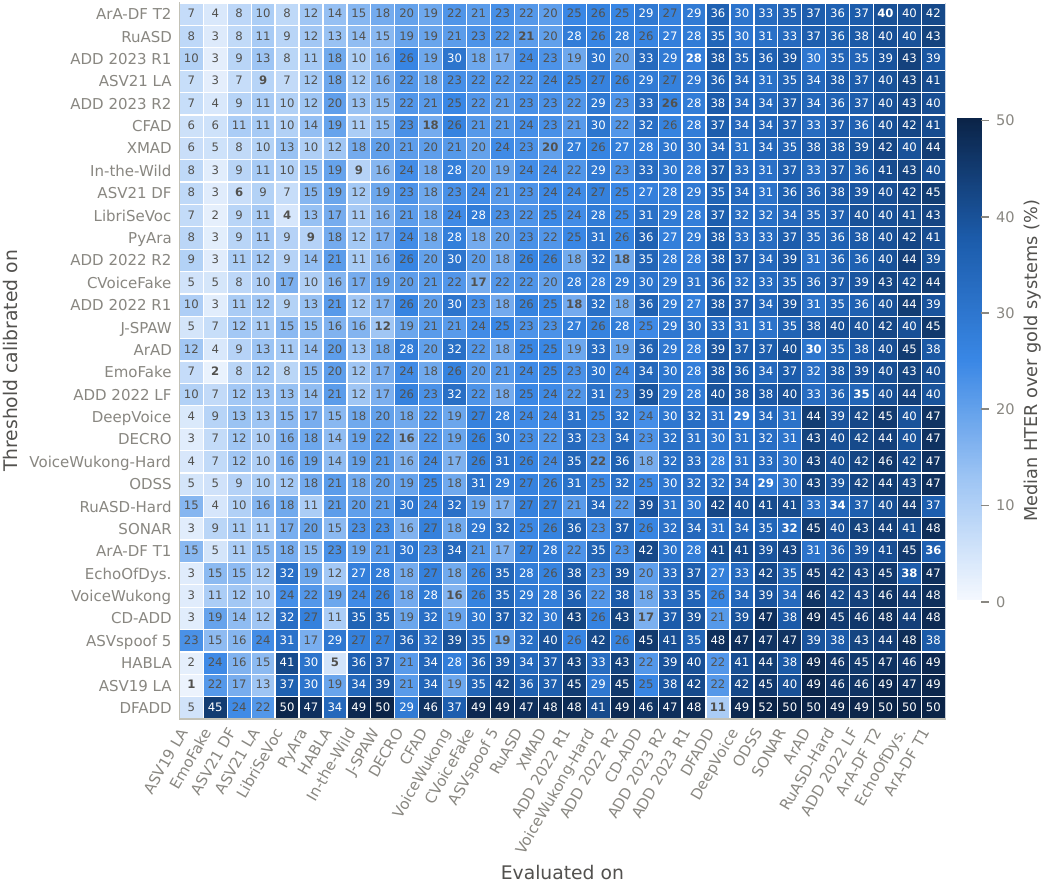}
  \caption{Median HTER over gold-tier systems when the threshold is calibrated on one dataset (rows,
    best source at the top) and applied to another (columns, easiest target on the left). Bold:
    calibration and evaluation on the same dataset.}
  \label{fig:arena-transfer-matrix}
\end{figure}

\Cref{fig:arena-heatmap} shows every result of the gold tier (\cref{sec:arena-results}),
\cref{fig:arena-corr} the rank correlation between datasets (\cref{sec:arena-benchmarks}),
\cref{fig:arena-transfer-matrix} the calibration transfer matrix (\cref{sec:arena-threshold}), and
\cref{fig:arena-details} the unpublished tier of the leaderboard and the system-details panel
described in \cref{sec:arena-ui}.

\end{document}